\documentclass{article}

\usepackage{PRIMEarxiv}
\usepackage{iftex}
\usepackage{comment}
\ifPDFTeX
  \usepackage[utf8]{inputenc} % allow utf-8 input
  \usepackage[T1]{fontenc}    % use 8-bit T1 fonts
  \usepackage{times}           % scalable Times, Helvetica and Courier, the Times look of PRIMEarxiv
  \DeclareRobustCommand{\bn}[2]{\textit{#2}}
  \DeclareRobustCommand{\bno}[2]{\textit{#2}}
  \DeclareRobustCommand{\bnt}[3]{\textit{#2} (#3)}
  \DeclareRobustCommand{\bnorig}[1]{}   % the Bangla original of a translated quotation is left out under pdfLaTeX
\else
  \usepackage{fontspec}
  \ifLuaTeX
    \newfontfamily\bengalifont{NotoSerifBengali}[Path=fonts/, Extension=.ttf, UprightFont=*-Regular, BoldFont=*-Bold, Script=Bengali, Renderer=HarfBuzz, Scale=0.92]
  \else
    \newfontfamily\bengalifont{NotoSerifBengali}[Path=fonts/, Extension=.ttf, UprightFont=*-Regular, BoldFont=*-Bold, Script=Bengali, Scale=0.92]
  \fi
  \DeclareRobustCommand{\bn}[2]{{\bengalifont #1}~(\textit{#2})} % Bangla, then transliteration
  \DeclareRobustCommand{\bno}[2]{{\bengalifont #1}}               % Bangla only
  \DeclareRobustCommand{\bnt}[3]{{\bengalifont #1}~(\textit{#2}, #3)} % Bangla, transliteration and meaning
  \DeclareRobustCommand{\bnorig}[1]{~({\bengalifont #1})}       % the Bangla original of a translated quotation
\fi

\PassOptionsToPackage{hyphens}{url} % long URLs may also break after hyphens
\usepackage{hyperref}       % hyperlinks
\usepackage{url}            % simple URL typesetting
\urldef{\screenshotarchive}\url{https://drive.google.com/file/d/14tnpuykrNKMVASnrhnWMjHWIslbvPU0_}
\makeatletter\def\UrlBigBreaks{\do@url@hyp}\makeatother   % no line break right after "https:"
\usepackage{booktabs}       % professional-quality tables
\usepackage{amsfonts}       % blackboard math symbols
\usepackage{nicefrac}       % compact symbols for 1/2, etc.
\usepackage{microtype}      % microtypography
\usepackage{graphicx}
\graphicspath{{media/}}     % organize your images and other figures under media/ folder
\usepackage{subcaption}
\usepackage{float}
\usepackage[round]{natbib}  % natbib with author-year citations, round parentheses

\hypersetup{
    pdftitle  = {Amar Bornomala, My Bangla Alphabet: a family-voiced primer built with AI to explore the distance between standard and everyday Bangla in Bangladesh},
    pdfauthor = {Mahbub Ul Alam, mahbub.ul.alam.anondo@gmail.com},
    pdfsubject  = {Amar Bornomala, My Bangla Alphabet: a family-voiced primer built with AI to explore the distance between standard and everyday Bangla in Bangladesh},
    pdfkeywords = {Bangla, Bengali, Bangladesh, Bangladeshi Bangla, Bangladeshi pronunciation, Bangla primer, Bengali diaspora, personalisation, language standardisation, standard language ideology, pluricentric languages, heritage language, early literacy, additive literacy, digital primer, oral spelling, nursery rhymes, family language policy, culturally sustaining pedagogy, privacy by design, local-first software, generative AI, AI-assisted software development, family memory, digital heirloom, research through design},
    colorlinks = true,
    linkcolor  = blue,
    urlcolor   = blue,
    citecolor  = blue
}
\usepackage{orcidlink}

\ifXeTeX
\fi
\usepackage{longtable}      % long tables in the appendices
\usepackage{array}

\providecommand{\keywords}[1]{\par\addvspace{\baselineskip}\noindent\textit{Keywords:}\enspace#1}

\makeatletter
\renewcommand{\@toptitlebar}{%
  \hrule height 2\p@
  \vskip 0.12in      % top rule to title (was 0.25in)
  \vskip -\parskip}
\renewcommand{\@bottomtitlebar}{%
  \vskip 0.12in      % title to bottom rule (was 0.29in)
  \vskip -\parskip
  \hrule height 2\p@
  \vskip 0.04in}     % below the rule (was 0.09in)
\renewcommand{\@maketitle}{%
  \vbox{%
    \hsize\textwidth
    \linewidth\hsize
    \vskip 0.05in    % above the top rule (was 0.1in)
    \@toptitlebar
    \centering
    {\LARGE \@title\par}
    \@bottomtitlebar
    \def\And{%
      \end{tabular}\hfil\linebreak[0]\hfil%
      \begin{tabular}[t]{c}\bf\rule{\z@}{12\p@}\ignorespaces%
    }%
    \def\AND{%
      \end{tabular}\hfil\linebreak[4]\hfil%
      \begin{tabular}[t]{c}\bf\rule{\z@}{12\p@}\ignorespaces%
    }%
    \begin{tabular}[t]{c}\bf\rule{\z@}{12\p@}\@author\end{tabular}%  strut was 24pt
    \vskip 0.05in     % name to abstract (was 0.4in + empty \center + 0.2in)
  }%
}
\makeatother

\renewenvironment{abstract}
  {\centerline{\large\bfseries\scshape Abstract}%
   \vspace{-2pt}%
   \list{}{\setlength{\leftmargin}{1.0em}\setlength{\rightmargin}{1.0em}%
           \setlength{\topsep}{4pt}}\item\relax}
  {\endlist}

\title{Amar Bornomala (\bno{আমার বর্ণমালা}{}), My Bangla Alphabet: a~family-voiced primer built with AI to explore the distance between standard and everyday Bangla in Bangladesh%
\thanks{\bnt{আমার বর্ণমালা}{Amar Bornomala}{My Bangla Alphabet} is free to use at \href{https://mahbub.se/primer/}{mahbub.se/primer}.}}

\author{
  \orcidlink{0000-0002-1101-3793} 
  \bno{মাহবুব উল আলম (আনন্দ)}{}, Mahbub Ul Alam (Anondo), 
 Uppsala University, Sweden \\
  \texttt{mahbub.ul.alam@igp.uu.se, mahbub.ul.alam.anondo@gmail.com} %\\
  }

\begin{document}

\begin{figure}[H]
  \centering
  \includegraphics[width=0.155\textwidth]{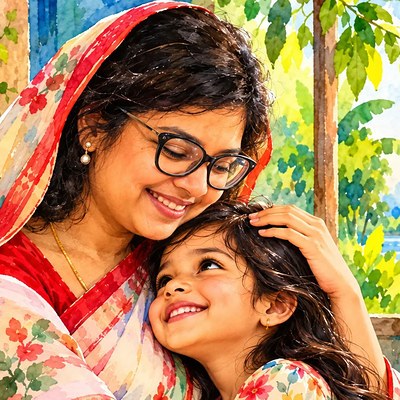}\hfill%
  \includegraphics[width=0.155\textwidth]{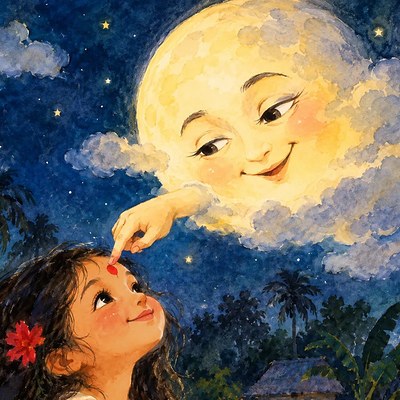}\hfill%
  \includegraphics[width=0.155\textwidth]{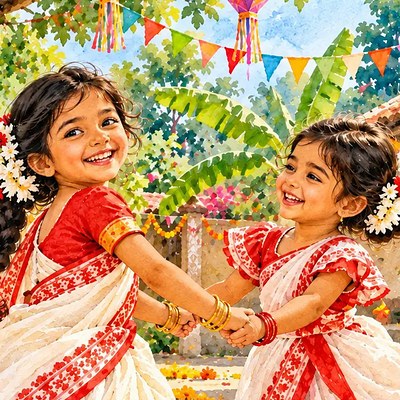}\hfill%
  \includegraphics[width=0.155\textwidth]{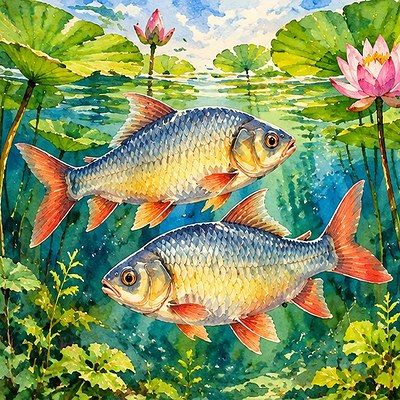}\hfill%
  \includegraphics[width=0.155\textwidth]{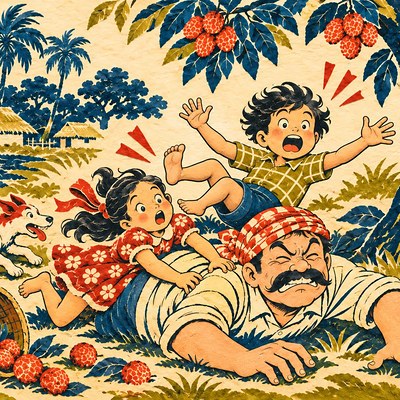}\hfill%
  \includegraphics[width=0.155\textwidth]{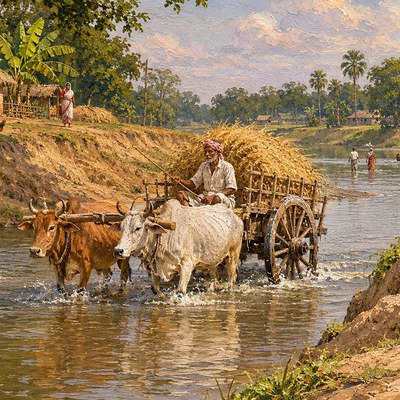}
\end{figure}

\maketitle
\setcounter{footnote}{0} % the title's footnote uses a symbol, so the footnotes of the text start at 1

\begin{abstract}

\bno{বাংলা}{} (Bangla), also known as Bengali, is a plural language whose roughly 280 million speakers share an alphabet. Yet in Bangladesh, where most of its speakers live, the standard (the prescribed pronunciation, vocabulary and register) remains far removed from much of everyday speech.  Given this distance, can a child learn a shared alphabet without first being taught to distrust the speech of home? I explore this question through the main contribution of this paper, \bnt{আমার বর্ণমালা}{Amar Bornomala}{My Bangla Alphabet}\footnote{The source code is freely available under the MIT licence: \href{https://github.com/anondo1969/amar-bornomala}{github.com/anondo1969/amar-bornomala}.}, a free digital primer\footnote{A video introducing the primer is available on YouTube: \href{https://youtu.be/WV4XYiqXjTU}{youtu.be/WV4XYiqXjTU}.} that I initially developed for my own child.

The historical model for the standard lies in the educated speech of Kolkata and the old Nadia district, a region itself divided by the border of 1947. I trace three strands of division within Bangla: class, cultural differences associated with religion, and the national border. I examine how these strands have become knotted together, drawing on historical, social and cultural developments, especially the lives and legacies of Rabindranath Tagore and Kazi Nazrul Islam, two towering figures of Bangla literature. I argue that the distance between prescribed and everyday Bangla constitutes a fourth division growing out of this knot. In the context of early literacy, when the standard is taught as a correction rather than as an addition, children in Bangladesh and the diaspora may learn that the language of their own family is wrong.

Drawing on research on heritage speakers, family language policy and culturally sustaining pedagogy, I argue for additive literacy grounded in the language and voices of the family. My concern is sequence, not the abolition of a shared standard. Using research through design, I give this approach a practical form in the primer. It includes rhymes, works offline and keeps family data on the family's own device. Families can personalise words, pictures, voices and sentences, as well as add rhymes of their own, while sharing the same alphabet and rules of oral spelling. For me, personalisation and privacy are inseparable. I also examine how generative AI (artificial intelligence) enabled me to build the primer, reflecting on its implications for software engineering, its creative possibilities, linguistic and cultural biases, ethical concerns and the continuing importance of human judgement and responsibility. I also ask a more personal question. Can a primer filled with familiar voices and photographs become a family's digital heirloom?

At the national scale, recent political developments on both sides of the border give the question of linguistic recognition a renewed urgency, particularly as differences within Bangla are once again being used to question cultural belonging and even citizenship. I pay homage to Tagore by returning to his own proposal that disputed usage be settled by examining what most people actually say. From this reasoning, I develop a separate proposal for recognising Bangladeshi norms within a pluricentric Bangla, while preserving the legitimacy of regional, minority and family varieties and rejecting the use of linguistic differences as evidence of nationality.

\end{abstract}
\enlargethispage{\baselineskip}

\keywords{Bangla, Bengali, Bangladesh, Bangladeshi Bangla, Bangladeshi pronunciation, Bangla primer, Bengali diaspora, personalisation, language standardisation, standard language ideology, pluricentric languages, heritage language, early literacy, additive literacy, digital primer, oral spelling, nursery rhymes, family language policy, culturally sustaining pedagogy, privacy by design, local-first software, generative AI, AI-assisted software development, family memory, digital heirloom, research through design}

\section{Introduction}
\label{sec:intro}

\begin{figure}[tbp]
  \centering
  \includegraphics[width=\textwidth]{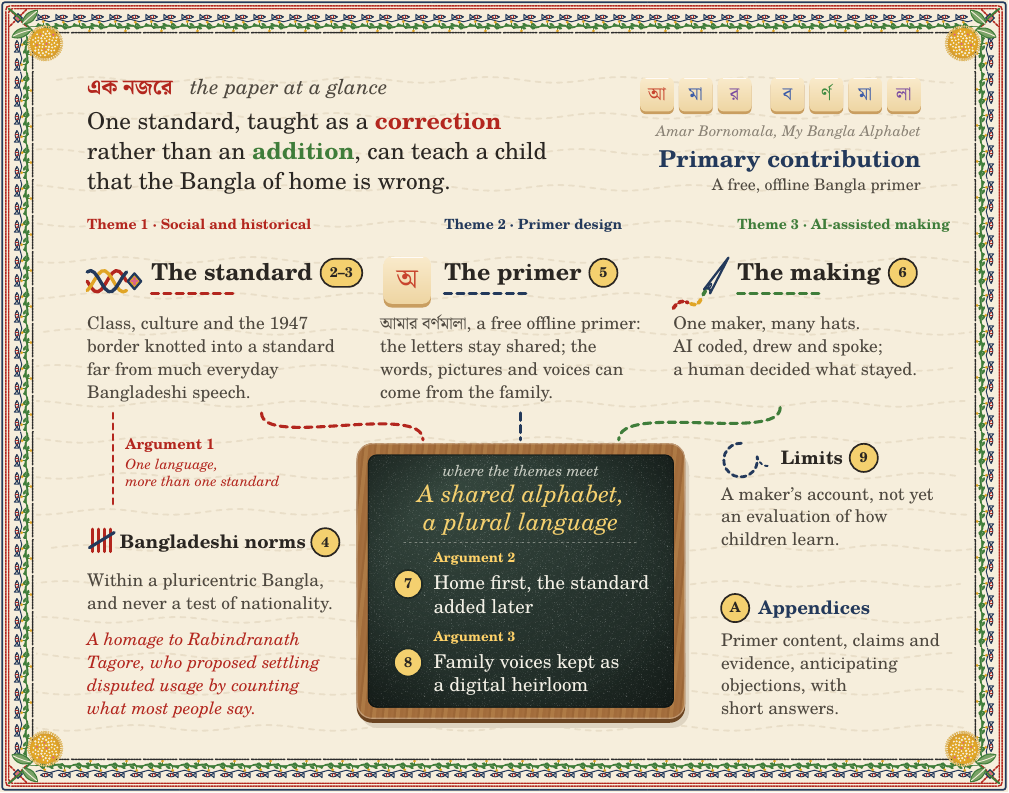}
  \caption{The paper at a glance: three themes and their intersection, three arguments, and the homage to Tagore. Circled numbers indicate sections. \textbf{Readers whose primary interest is the primer can turn directly to Section~\ref{sec:tool}.}}
  \label{fig:overview}
\end{figure}

Most speakers of Bangla live in Bangladesh and neighbouring India. Many children of Bangladeshi families today grow up far from Bangladesh, notably in Britain, North America, the Middle East and elsewhere in Europe. For most of them, their first encounter with Bangla is at home. Yet the Bangla they hear is often different from the language found in books and on television. It may be a regional variety, such as Sylheti, and children may mix it with the language of the country in which they live \citep{lawson2004}. Schools rarely offer Bangla instruction, and even where they do, as in the case of mother tongue instruction in Sweden, it remains an optional subject with limited teaching hours and weak institutional support \citep{ganuza2015}. Much of the responsibility for teaching children to read and write in Bangla therefore falls on parents, who often make do with whatever materials they can find. These materials, whether printed or digital, almost always present one form of Bangla as the correct one. They use standard vocabulary, standard pronunciation and pictures drawn from someone else's everyday life. For a child whose grandmother speaks differently, a first lesson in Bangla letters can also become a lesson that the family's own speech is wrong.

A child can face the same problem in Bangladesh itself. Standard Bangla was modelled on the educated speech of Kolkata and the historical Nadia district, which was divided by the border of 1947. The authority that shaped it was separated from most of what is now Bangladesh by class and culture, and, since 1947, by a national border. In Bangladesh, where most Bangla speakers live, the prescribed pronunciation and register remain far from much everyday speech. In the settings I am familiar with, people often describe that prescribed form as artificial. A first reader may teach a child more than the alphabet. If it uses only a standard far removed from the speech of home, it may also teach the child that Bangla itself belongs to someone else.

Children also encounter English and Hindi, often through content they enjoy. While such exposure is not a problem in itself, the social and economic value associated with these languages comes at a cost to learning Bangla (Section~\ref{sec:distance}).

My interest in this problem began at home. My experience as a Bangladeshi Bangla speaker, writer and parent forms part of the argument. It points to a distance between public notions of correctness and ordinary speech that many people feel but find difficult to discuss openly. This led me to ask a simple question. Could a child learn a shared alphabet without first being taught to distrust the speech of home?

The answer I explore in this paper is deliberately limited in scope. I argue for an additive, family-voiced approach to literacy.

I do not treat Kolkata Bangla as foreign or inferior, Bangladeshi Bangla as uniform, or regional speech as inherently more authentic. A shared standard serves an important purpose in literature, schooling, administration and communication across regions \citep{haugen1966}. Nor is distance from the speech of home harmful in itself. My concern is narrower. When the standard is taught as a correction rather than as an addition, it can teach children to devalue the language of home. The issue is sequence and respect, not the abolition of a common norm (Section~\ref{sec:shared}).

I would also like to clarify what I mean by sequence. My preference is for a child to encounter the letters through the Bangla of home and add the standard later. I do not claim that this is the right sequence for every family. Some families will want to begin with the standard. Some children grow up with several varieties at once. Many homes mix languages freely. The claim I hold without exception is narrower. No child should have to learn that the speech of home is shameful in order to enter literacy. Within that principle, the family chooses the order.

I wanted to give families this choice and explore the idea in practice. I therefore designed and built a free primer called \bnt{আমার বর্ণমালা}{Amar Bornomala}{My Bangla Alphabet}. The primer is the main contribution of this paper. Its design begins with the distinction between what families can share and what should remain theirs to choose. Families share the same alphabet, the order of its letters and the rules of oral spelling. Each family can supply its own words, pictures, voices and sentences. The primer thus gives the argument a concrete form. This is consistent with research through design. By making an artefact, the designer explores a question and gives shape to a possible answer \citep{zimmerman2007,gaver2012}. The primer is therefore not merely an illustration of the proposition, but the artefact through which I explore it. Readers whose primary interest is in the primer itself, for example from the perspective of educational technology (EdTech), human--computer interaction (HCI) or AI-assisted software engineering, can turn directly to Section~\ref{sec:tool}.

Three further arguments emerge from this work, distinct from the primary contribution of the paper. I develop these arguments by bringing together three related themes.

The first theme is social and historical (Sections~\ref{sec:divides} to~\ref{sec:ownstandard}). I examine how three strands of division within Bangla, namely class, cultural differences associated with religion, and the national border, have become knotted together and shaped the standard. In tracing these developments, I pay particular attention to the lives and legacy of Rabindranath Tagore and Kazi Nazrul Islam, two of the most influential figures in the history of Bangla literature and culture (Section~\ref{sec:poets}). I argue that the distance between prescribed and everyday Bangla has become a fourth division growing out of this knot. When taught as corrections, the prescribed pronunciation and register can discourage people from using and learning their own language (Section~\ref{sec:standard}).

My first argument then takes the form of a proposal that emerges from this theme but remains distinct from the primer (Section~\ref{sec:ownstandard}). I begin with Tagore's own reasoning about how a standard is chosen (Section~\ref{sec:tagore-own}). I then consider precedents (Section~\ref{sec:precedent}) and set out the volatile political context as it stood in November 2026 (Section~\ref{sec:fitsnow}). Finally, I make the case for recognising Bangladeshi norms within a pluricentric Bangla. My proposal includes an explicit safeguard against using any variety of Bangla as a test of nationality (Section~\ref{sec:casefor}).

The second theme returns to the design of the primer itself. I describe its features and customisation options. I then explain the artistic choices behind the distinct imaginative world of each rhyme. I also discuss how privacy and personalisation come together in the design (Section~\ref{sec:tool}).

The third theme moves from the design of the primer to the process through which I made it. I built the primer with three generative artificial intelligence (AI) tools. In doing so, I took on roles that would normally belong to several different professionals. I examine how these tools changed the nature of my work, what they made possible and where they failed. Their defaults sometimes reproduced the very linguistic standard and cultural gaze that this paper questions. Drawing on this experience, I reflect on creative agency and the ethics of generated work. I consider the distinction between being able to produce something and having the expertise to judge it. I discuss the limits of human oversight. I also distinguish between using AI to make an educational resource and making AI part of a child's learning experience (Section~\ref{sec:ai}).

My second and third arguments draw on all three themes. The first theme provides their ethical and historical motivation. The second gives them material form. The third addresses their feasibility and the replaceability of the defaults.

In my second argument, I explore personalisation as a response to standardisation (Section~\ref{sec:personal}). I then turn to memory in my third argument (Section~\ref{sec:memory}). Can a primer filled with a family's voices and photographs become a small archive of its heritage?.

Figure~\ref{fig:overview} gives an overview of the paper, including its homage to Tagore.

\subsection*{Scope, terms and where I stand}

First, I want to distinguish what these arguments propose from what they establish. This paper is a descriptive design report. I present my arguments as the maker of the primer. It is not an efficacy study. The paper does not measure learning outcomes or claim to represent Bangladesh or its diaspora in their entirety. Nor does it offer a new historiography. Its historical discussion draws together published work for the purposes of a design argument. It does not adjudicate religious belonging or national loyalty.

A few terms also require clarification. Throughout the paper, I use Bangla for the language as a whole. I use \emph{variety} as a neutral term for any of its forms, whether standard or regional. I avoid the term \emph{dialect} because it often implies a hierarchy. By the standard, I mean the prescribed norm of pronunciation, vocabulary and register that is taught and enforced in schools, broadcasting and recitation. I distinguish it from the historical Nadia model, from formal written Bangla, and from the educated spoken standard of Dhaka that phoneticians describe as \emph{Bangladeshi Standard Bengali} \citep{khan2010}. In keeping with my use of Bangla, I call it Bangladeshi Standard Bangla. I discuss these distinctions more fully in Section~\ref{sec:standard}. 

My use of the term \emph{variety} warrants a further clarification. The linguistic status of Sylheti is itself contested. Linguists in the SOAS (School of Oriental and African Studies) Sylheti Project describe it as a minoritised Eastern Indo-Aryan language, while also noting that many speakers identify their language as Bengali or Sylheti-Bengali \citep{simard2020}. I refer to Sylheti as a variety here without attempting to settle that question.

Sylheti also has a script of its own called Syloti Nagri. It was used to write \bn{পুঁথি}{puthi}, or verse narratives. These range from fairy tales to religious stories. People traditionally recited them to family and neighbours. The last presses to print in Syloti Nagri were destroyed in 1971. The new state discouraged its use. Meanwhile, literacy in standard Bangla spread. In the years that followed, the script largely fell out of use \citep[p.~7]{simard2020}.

In the Sylheti-speaking areas of Bangladesh and India, however, standard Bangla is the usual language of education and literacy \citep[p.~4]{simard2020}. How far that standard lies from home varies. Sylheti speakers who have never learned standard Bangla often report that they can understand very little of it \citep[p.~5]{simard2020}. For a child growing up abroad with Sylheti and English, some of the words in my primer may be as unfamiliar as the letters themselves. What matters to me is that a Sylheti-speaking parent can teach that child the Bangla alphabet in the speech they share at home, with words the child already knows.

Beyond the question of Sylheti, I also want to emphasise that Bangla is not the mother tongue of every Bangladeshi. For speakers of Chakma, Marma, Tripura, Garo, Sadri, Santali and other languages, and for Urdu-speaking Bangladeshis, Bangla is the dominant language around them (Section~\ref{sec:casefor}). What this paper argues about correction and addition applies to them as much as to speakers of regional Bangla.

I use the word \emph{spelling} in three senses in this paper. When I say that spelling is shared in the primer, I mean the way a teacher spells a word aloud, giving the traditional names of its letters and signs in order (Section~\ref{sec:parts} and Table~\ref{tab:spellex}). These rules of oral spelling, together with the script and the order of the letters, form the fixed layer of the primer. How a word is written is another matter. I have followed conventional spelling for the ready-made words, but a family is free to write its own words as it wishes (Section~\ref{sec:fixed}). The third sense concerns the national spelling rules laid down by the Bangla Academy (Section~\ref{sec:precedent}).

A separate clarification concerns transliteration and translation. I retain the established English spellings of published names. Other Bangla words are presented in a broad phonetic transliteration that follows Bangladeshi pronunciation. Translations from Bangla are mine. I transliterate words borrowed from English in the same way. I follow their Bangla pronunciation rather than their English spelling. For example, I write \bno{কার্ড}{kard} as \emph{kard}, not \emph{card}.

My experience as a parent, speaker and writer shapes my approach to this problem, as does my technical training. I have a Master of Science in computational linguistics from the University of Stuttgart, Germany \citep{Alam2017Masters}, and a PhD in healthcare AI from Stockholm University, Sweden \citep{Alam2024PhD}. During my master's degree, I focused on laboratory phonology and speech processing, as well as computational syntax and semantics. My background in computational linguistics shaped how I break words into their spoken parts in the primer (Section~\ref{sec:tool}) and how I listen to the gap between prescribed and spoken pronunciation (Section~\ref{sec:pronunciation}). My background in AI shapes how I use and judge the AI tools discussed in Section~\ref{sec:ai}. However, I want to emphasise that neither degree constitutes training in sociolinguistic fieldwork, and my observations in Section~\ref{sec:standard} still need to be tested. This is why, as noted earlier, the paper is a description and argument from the perspective of the maker of the tool, not an independent evaluation. In Section~\ref{sec:limits}, I set out the limitations of that position and the questions that a future evaluation should address.

For me, positionality in design \citep{singh2025positionality} was a practical matter. I made this primer from within the Bangla-speaking community. What sounded like home, how a teacher spelled a word aloud and which pictures felt wrong were judgements I drew from my own experience. I could neither delegate those judgements to AI tools nor claim that they represented all Bangladeshis.

This position also matters for how the evidence in the paper should be understood. Where Sections~\ref{sec:divides} to~\ref{sec:ownstandard} say ``in my observation'' or ``in my experience'', I draw on my lived experience as a speaker and writer of Bangladeshi Bangla, rather than on systematic fieldwork. To make the nature of the argument transparent, I distinguish four types of claims: \emph{documented} (supported by the cited sources), \emph{observed} (my own observation), \emph{interpreted} (my reading of sources or observations) and \emph{proposed} (a design or policy proposal). Appendix~\ref{app:claims} lists the main claims of the paper with their status and the evidence that would test them.

This paper brings together history, politics, pedagogy and software. I therefore expect objections from several directions. In Appendix~\ref{app:objections} I list the possible objections together with short answers.

\section{Bangla: a language that still divides}
\label{sec:divides}

Bangla has a long history of linguistic, cultural and religious diversity. It developed from the speech of eastern South Asia. Its oldest known texts are the Buddhist songs of the \bnt{চর্যাপদ}{Chorja-pod}{songs of practice}, composed roughly a thousand years ago. Over the centuries that followed, Bangla carried Hindu devotional poetry as well as a large body of writing on Islamic themes \citep{uddin2006}.

Bangla did not win its place in religious literature easily. The literary historian Dinesh Chandra Sen quotes a verse warning that hell awaited anyone who heard the \emph{Ramayana} recited in Bangla. Another denounces two poets by name, Krittibas Ojha, translator of the \emph{Ramayana}, and Kashiram Das, translator of the \emph{Mahabharata} \citep[pp.~5--9]{sen1911}. Yet Bengal's Muslim rulers sponsored some of the earliest Bangla versions of the Hindu epics, including Kavindra Parameshwar's \emph{Mahabharata}, and Hindu rajas followed their example \citep[pp.~9--15]{sen1911}.

``I am afraid in my heart,'' wrote the seventeenth-century poet `Abd al-Nabi, ``lest God should be annoyed with me for having rendered Islamic scriptures in Bengali.'' He had done so, he explained, ``for the good of common people'' \citep[ch.~10]{eaton1993}. ``The Lord understands all languages,'' wrote another poet of the same century, Abdul Hakim \citep{zami2016, banglapedia_hakim}.

I find a certain irony in this history. Some of the very poets who helped win Bangla its place in religious literature had to defend writing in it. Today, many of us would be deeply offended if anyone suggested that Bangla was inherently inferior to another language. Yet we readily dismiss a fellow Bangla speaker's pronunciation or choice of words as inferior, uncultured or incorrect. The hierarchy has, in a sense, moved inside the language itself.

The language was never spoken in only one way. It was, and remains, a continuum of regional varieties. A single written standard emerged alongside colonial rule, the expansion of print and the establishment of formal schooling \citep{vanschendel2023}.

A standard emerges through a social process of selecting, codifying and elaborating one variety and gaining acceptance for it. Its authority is therefore a social achievement, not an inherent property of its sounds \citep{haugen1966}. In nineteenth-century prose, writers used the \bnt{সাধু ভাষা}{shadhu bhasha}{the chaste language}, a formal register that drew heavily on Sanskrit.

Ishwar Chandra Vidyasagar's \bnt{বর্ণপরিচয়}{Bornoporichoy}{Introduction to the alphabet}, published in 1855, was itself part of this process. The primer helped establish the set and order of letters that generations of children would learn. Its importance thus extended beyond literacy, placing the primer at the centre of language-making itself \citep{sengupta2011}. This historical relationship between a primer and the language it teaches is central to the design argument I develop later in the paper (Section~\ref{sec:shared}).

In the twentieth century, writers moved towards the \bnt{চলিত ভাষা}{cholito bhasha}{the colloquial language}, a colloquial standard based on the educated speech of the Kolkata region. For decades, Bangla exhibited what \citet{ferguson1959} called diglossia. One form served writing and formal life, while another served everyday speech. The two carried different levels of prestige.

The movement towards a colloquial standard had its own advocates. Pramatha Chaudhuri's journal \bnt{সবুজ পত্র}{Shobuj potro}{The green leaf} was first published in 1914. It established \bnt{চলিত ভাষা}{cholito bhasha}{the colloquial language} as a language for literature. Tagore inspired the journal and wrote in its first issue \citep{banglapedia_sabujpatra}. The colloquial standard that ultimately prevailed was therefore itself a reform of its time, challenging an older understanding of correctness. What is recognised as a standard today was once an alternative to an established one. I return to this point through Tagore's own words in Section~\ref{sec:tagore-own}.

The history of Bangla extends beyond its literary development and the making of its standard. It is also a history of struggles over political recognition, cultural identity and belonging.

At Partition in 1947, the eastern part of Bengal became a province of Pakistan. The new province was named East Bengal and was formally renamed East Pakistan in 1956. Although most of Pakistan's citizens spoke Bangla, its leaders proposed Urdu as the sole state language. Students in Dhaka protested, and on 21 February 1952, several protesters were killed when police fired on them. Bangla became a state language of Pakistan in 1956. The language question became central to the development of the Bengali nationalism that led to Bangladesh's independence in 1971 \citep{musa1996,oldenburg1985}. In 1999, UNESCO declared 21 February International Mother Language Day \citep{unesco_nd}. Few languages carry such a direct memory of people who died for the right to speak them.

Yet the memory of those who died for Bangla does not belong to one country alone. On 19 May 1961, paramilitary forces fired on protesters in Silchar in the Barak Valley of Assam, India. The protesters opposed a law that made Assamese the state's only official language besides English. Eleven people were killed. \citep{dailystar2014silchar,tbs2026silchar}. The youngest among them, Kamala Bhattacharya, was sixteen \citep{dailystar2014silchar}. Born in the Sylhet district, she had moved with her family to Silchar after the communal violence of 1950 in East Pakistan \citep{istiak2021}. Assam later made Bangla an official language of Cachar district \citep{dailystar2014silchar}.

The collective memory of sacrifice associated with Bangla therefore crosses the very border that divided it. This matters for my argument in Section~\ref{sec:casefor}. For me, that memory gives the subject its gravity. It also brings a difficult tension into view. A language that has united people in their struggle for recognition can continue to divide the very people who speak it (Section~\ref{sec:fitsnow}).

I believe that respect for the sacrifices made for Bangla should not be used to discourage discussion of the standard or to suggest that questioning it is disrespectful or disloyal.

\subsection{Three strands of division}
\label{sec:lines}

The language movements of 1952 in Dhaka and 1961 in Silchar did not settle the question of what Bangla is, whose speech should define its standard, or how its different varieties should be valued. I see three strands of division that still run through the language. I call them strands because they neither follow identical boundaries nor exist independently of one another.

I present them as an interpretive synthesis for the purposes of a design argument, not a new historiography. A long historical sequence is not automatically a single causal chain. Where I connect events across centuries, I try to identify the mechanisms through which particular forms of Bangla acquired authority. Who taught, printed and broadcast which forms of Bangla? Who corrected whose Bangla, and by what standard? Who decided which forms candidates had to use to pass examinations and earn qualifications?

\subsubsection{First strand: culture}
\label{sec:strand-culture}

The first strand is cultural difference associated with religion. By this, I mean differences in vocabulary, names, customs and styles of speech that developed within Bengal's religious communities. Bangla has long carried this diversity. My concern is not with faith itself. Rather, I explore how political actors have deliberately used this diversity to divide communities at different moments in history. I pay particular attention to those who exercised state power.

In Pakistan, some leaders treated the Sanskrit roots of Bangla and its Hindu writers as evidence that Bengali Muslims were under Hindu influence \citep{oldenburg1985}. There were also attempts to make the language more Islamic in vocabulary and even in script \citep{musa1996,uddin2006}. These tensions did not disappear after independence. After 1971, Bangladeshi politics also moved between a nationalism grounded in Bangla language and culture and one that gave Islam a larger place \citep{uddin2006,thompson2007}.

Beyond these political developments, people still read religious identity from Bangla words and styles of speech \citep{wilce2010}. Many Muslim families say \bn{পানি}{pani} for water and \bn{নানী}{nani} for maternal grandmother, while many Hindu families say \bnt{জল}{jol}{water} and \bnt{দিদিমা}{didima}{maternal grandmother}. These pairs should be understood as tendencies, not tests.

Afia Dil went further in her doctoral study at Stanford. She described two distinct dialects of Bangla, one Hindu and one Muslim. She based this distinction partly on the word pairs discussed above. \citep[pp.~171, 174--175]{dil1972}. Dil recorded eight highly educated residents of California. Four were Hindu and four were Muslim. She asked them to speak standard colloquial Bangla. Her basic word list began with Hindu and Muslim synonyms she had compiled herself \citep[pp.~68--72]{dil1972}. The differences lay chiefly in kinship terms, names, food and dress. Grammar barely differed. Bangla then had over 100 million speakers \citep[pp.~1, 32--33]{dil1972}. Those eight cannot speak for two entire communities. \citet[p.~72]{das2023bengali} also note the overrepresentation of surnames from dominant Hindu castes in Dil's study.

I do not subscribe to this religious division of Bangla into two dialects. Region, generation, family history, urban life and intermarriage blur the distinctions between these pairs, and many families use both forms. I use them to illustrate how vocabulary can carry a sense of community, not as a means of identifying anyone's faith.

Sometimes, a single written word can also hold two worlds. In many Bangladeshi Muslim families \bn{দাদা}{dada} means paternal grandfather, while in many Hindu families and in Kolkata it means elder brother. The letters are identical, but the relationships they evoke are different.

These examples also have practical implications for the design of a primer. The photograph a family chooses for a primer card tells the child which \bn{দাদা}{dada} is theirs, and therein lies the need for personalisation. However, it is important to distinguish these examples from the default content of my own primer. None of the 98 ready-made words means water or names a grandparent. For \bn{ন}{donto no}, the default is \bnt{নদী}{nodi}{river} and the additional word is \bnt{নৌকা}{nouka}{boat} (Table~\ref{tab:words}). The \bn{ন-তে নানী}{no for nani} of the app's welcome and about pages (Section~\ref{sec:welcome-and-about} and Appendix~\ref{app:letter}) is a personalisation the letter imagines, not a default (Section~\ref{sec:familiar}). Personalisation allows these choices to come from the family. The primer does not prescribe them.

Here, a further distinction is essential. The question of pronunciation that this paper raises is independent of religion. The educated spoken standard of Dhaka that \citet{khan2010} describes is spoken by Bangladeshis of every faith. The eastern speech that was mocked in Kolkata belonged to Hindu as well as Muslim East Bengalis (Section~\ref{sec:knot}).

\subsubsection{Second strand: class}
\label{sec:strand-class}

The second strand is class. Although it intersects with the first, it has a history of its own. Its roots extend well beyond the present school system and involve caste as well as class.

Bengal's Muslim majority grew largely among cultivators and indigenous communities of the eastern delta who occupied a low position within the Brahmanical caste order or stood outside it \citep{eaton1993}. Under the Sultans and the Mughals, many of the scribes and record-keepers who served Muslim rulers came from the literate Hindu castes. They worked in both Persian and Bangla \citep{chatterjee2010}. The \bnt{আশরাফ}{ashraf}{the noble-born} formed an elite minority among Bengal's Muslims. Among them were many officials as well as nobles, soldiers and religious scholars. They claimed foreign ancestry, often Arab, Central Asian or Afghan \citep[ch.~4]{eaton1993}.

Eastern Bengal also had a large Hindu peasantry. Among them were the Namasudras. They shared the low social position of many of their Muslim neighbours. In the late colonial period, they organised against caste discrimination \citep{bandyopadhyay1997,roy1994}.

What strikes me is how differently the lines of class and religion fell. A Namasudra cultivator shared his religion with the Hindu \bnt{ভদ্রলোক}{bhodro-lok}{the respectable people} of Kolkata \citep{chatterji1994}. His Muslim neighbour, in turn, shared a faith with the \bnt{আশরাফ}{ashraf}{the noble-born}, many of whom looked to Urdu and Persian for cultural prestige \citep{ahmed1981}. The \bnt{আশরাফ}{ashraf}{the noble-born}, writes \citet[p.~27]{roy1994}, considered Bangla a crude language and held the speech of the rural majority in particular contempt.

The prestige I question has never belonged to one religious community alone. Yet, as \citet{wilce1996} points out, historians of Bangla have often seen its divisions in terms of religion and community, while sociolinguists have tended to see them in terms of class and literacy.

In Bengali literature, the way a character spoke could be enough to mark him as \bnt{ছোটলোক}{chhotolok}{low people}, \bnt{ছোট জাত}{chhoto jat}{low caste} or \bnt{চাষাভুষা}{chashabhusha}{rustics}. Writers often put regional speech in the mouths of labourers and domestic servants \citep[p.~66]{whittington2019}.

Even within nineteenth-century Kolkata, class divided the world of Bangla print. The educated \bnt{ভদ্রলোক}{bhodro-lok}{the respectable people} favoured a Sanskritised literary prose. Many of the printers and publishers of Battala came from lower-caste families of smiths and artisans \citep[p.~4332]{ghosh2002}. Their cheap editions of almanacs, romances and songs found readers in the city's lower-middle-class homes and in the countryside. Much of what the \bnt{ভদ্রলোক}{bhodro-lok}{the respectable people} dismissed as vulgar was written in a Bangla closer to everyday speech \citep{ghosh2006}.

Battala printed primers too. The Sanskrit Press published Vidyasagar's \bnt{বর্ণপরিচয়}{Bornoporichoy}{Introduction to the alphabet}, which I discussed earlier in Section~\ref{sec:divides}. It also published Madanmohan Tarkalankar's \bnt{শিশুশিক্ষা}{Shishu-shikkha}{Education for children}. Both were recognised as the standard texts for children. Battala editions of \bnt{শিশুবোধক}{Shishu-bodhok}{The child's instructor} and \bnt{বাল্যশিক্ষা}{Ballo-shikkha}{Early education} also sold in large numbers \citep{moitra2018}.

In the twentieth century, the advocates of \bnt{চলিত ভাষা}{cholito bhasha}{the colloquial language} wanted to open up literature to a wider public (Section~\ref{sec:divides}). They used the speech of Kolkata and the surrounding districts as their model. \citep[pp.~66, 224]{mitra2020}. But whose speech in Kolkata? As \citet[p.~40, n.~98]{mitra2009} points out, the speech of the city's upper-class \bnt{ভদ্রলোক}{bhodro-lok}{the respectable people} was preferred even to that of its clerks. Literature came closer to everyday speech, but how close depended on who was speaking.

In 1915, the journal \emph{Al Islam} objected that a literary language modelled on the speech of Kolkata would be unintelligible in Chittagong. S.~Wajed Ali, a Cambridge-educated barrister from Hooghly, took a different view. Writing in 1928, he found the speech of western Bengal more cultured and pleasing to the ear and expected educated Bengalis to adopt it. \citet[pp.~134--135]{bhattacharya2014} notes how closely Ali's education and career resembled Pramatha Chaudhuri's (Section~\ref{sec:divides}). On this question, Ali had more in common with his fellow barrister, a Hindu, than with his fellow Muslims at \emph{Al Islam}.

In my reading, the prestige of the Bangla of Kolkata and the stigma attached to much of the speech of eastern Bengal owe as much to class and caste as to cultural differences associated with religion.

The question of whose Bangla a child should learn had arisen much earlier. In 1882, Nawab Abdul Latif told Lord Ripon's Education Commission that children from poorer Muslim families in Bengal should receive their primary education in Bangla. He wanted the language stripped of what he saw as an excess of Sanskrit \citep[p.~71]{panda2019}.

In 1905, an education committee proposed that primary school textbooks be written in four regional varieties of Bangla. Tagore objected. Why, he asked his readers, did a cultivator send his son to school?

The father wanted his son to be able to write letters and speak for others at the zamindar's (landlord's) office. He also wanted to hear one of the \bnt{ভদ্রলোক}{bhodro-lok}{the respectable people} remark on how well his son spoke. ``But tell a cultivator, `You must send your son to the cultivator's school, not to the school of the respectable', and he will lose all enthusiasm''\bnorig{কিন্তু চাষাকে যদি বলা হয়, তোর ছেলেকে তুই চাষার পাঠশালায় পাঠাইবি, ভদ্রের পাঠশালায় নয়, তবে তাহার উৎসাহের কারণ কিছুই থাকিবে না} (\citealp{tagore1905}; my translation).

Tagore called the standard \bnt{ভদ্রভাষা}{bhodro bhasha}{the language of the respectable}. He trusted the cultivator to see through any arrangement that would keep his son in his place.

In Bangladesh today, English-medium private schools carry the highest prestige \citep{imam2005}. What interests me here is the Bangla in ``Bangla-medium''. As one university teacher interviewed by \citet[Section~4.1.2]{sultana2024} observed, what we usually mean by it is the Bangla of the urban middle class. A student from Noakhali studying in Dhaka, the teacher pointed out, has to move away from the Bangla of home whether the language of instruction is English or standard Bangla.

Within Bangla, a standard accent signals education. A regional accent often invites correction or ridicule (\citealp[pp.~178--181]{hasan2014}; Section~\ref{sec:pronunciation}). In one of the conversations Hasan and Rahaman describe, two young corporate employees agreed that no one should face discrimination for speaking a regional variety. A little later, they spent at least ten minutes mimicking acquaintances who used regional Bangla in formal settings.

At a private university in Dhaka, a student educated in English-medium schools told \citet[Section~5.3]{sultana2013} about a class project she had to do with a young man from a village. She divided up the work and kept in touch with him by telephone. She found the way he spoke unacceptable.

\citet{bourdieu1977} described this kind of situation as a linguistic market. The same words can acquire greater value in one accent than in another, making accent a strong marker of social position. \citet{milroy2001} calls the belief that one variety is simply correct the standard language ideology. Its power comes partly from how easily it passes as common sense.

In a village in Tangail, the well-to-do and their less affluent neighbours appeared to speak much the same Bangla. It was in the cities that the researchers found people associating standard Bangla with the upper middle class \citep[pp.~178--181]{hasan2014}.

I think of Tagore's cultivator here. His son, too, had a right to learn the standard. What matters to me is whether a child can learn standard Bangla without also learning that the Bangla spoken at home is wrong.

One conversation in the study by \citet[pp.~176--177]{hasan2014} has stayed with me. A young mother who worked at an English-medium school and held a master's degree told them why she had sent her three-year-old son to an English-medium day-care centre. She was afraid he would pick up regional Bangla from the women who worked in her home. While she was speaking to the researchers, her own mother rang. She switched to the Bangla of Barisal, another regional variety.

\subsubsection{Third strand: border}
\label{sec:strand-border}

The third strand is the border and the migrations that followed it. The first two strands developed within the social and cultural history of Bengal. The Partition of 1947 gave these differences a new political and geographical dimension.

In 1947, the Radcliffe line divided Bengal, and roughly two-thirds of its territory became East Bengal \citep{chatterji2007}. The border, however, did not harden all at once. For five years, people crossed it with permits. When a passport system came into force on 15 October 1952, movement between the two Bengals declined immediately \citep{nehru1952}. The wars of 1965 and 1971, followed by decades of policing and fencing, transformed a line on a map into a border in everyday life \citep{vanschendel2005}. In the border regions, it also became what a historian calls an \emph{affective border} \citep{datta2012}.

In Bengal, Partition produced migration that continued for decades across a porous border \citep{gupta2020}. According to \citet{chatterji2007}, at least six million Hindu refugees moved from East to West Bengal between 1947 and 1967. A smaller but still substantial number of Muslims moved in the other direction. Such figures vary with the period and with who is counted as a refugee. In 1971, about ten million people fled East Pakistan for India \citep{unhcr2000}. Although nearly all returned following the independence of Bangladesh, to my knowledge, no official census has established how many remained in India.

Violence both drove these migrations and met the migrants at their destinations. The Partition of 1947 was accompanied by widespread communal violence that drove people across the newly drawn borders \citep{chatterji2007,dsengupta2011}. The exodus of 1971 was a flight from genocide. The Pakistani army's campaign in East Pakistan struck Bengalis of both faiths and singled out Hindus \citep{bass2013, mascarenhas1971}. In India, too, refugees and settlers from East Bengal faced massacres. In 1979, the West Bengal government blockaded Dalit Hindu refugees who had settled on an island in the Sundarbans. It then forcibly evicted them. These events are remembered as the Marichjhapi massacre. The refugees shared both language and religion with those who drove them out \citep{mallick1999,dsengupta2011}. In Assam in 1983, during the movement against ``foreigners'', mobs killed Bengali Muslims at Nellie and Bengali Hindus at Khoirabari, and attacked Bengali villages around Silapathar \citep{kimura2013,sgupta2018,upi1983silapathar}. Bengali Hindus and Muslims alike were among the victims. I read the violence in Assam as primarily linguistic and ethnic, pitting Assamese speakers against Bengali speakers more than one religious community against another. At Nellie the two divisions coincided \citep{sgupta2018}. Assam's National Register of Citizens was published in 2019 \citep{aljazeera2019nrc}. The Nellie inquiry reports were finally released in 2025 \citep{pti2025nellie}. Both developments show that the question remains unresolved in Assam.

Urdu-speaking Muslims from Bihar and other Indian provinces settled in East Bengal. They formed a linguistic minority and retained Urdu as their community language. Many of them sided with Pakistan in 1971 \citep{amnesty2014}, and they too suffered violence. Early in 1971, Bengalis killed many Urdu speakers \citep{mascarenhas1971}. After independence, many were branded collaborators, dispossessed and pushed into camps \citep{redclift2011}. Here, too, the line ran through language and politics rather than faith, since they shared the same religion as most of the Bengalis who turned against them. Many remained stateless until Bangladesh's courts confirmed their citizenship in 2003 and 2008 \citep{southwick2011}. Their camps have continued to face attacks, as in Dhaka in 2014 \citep{amnesty2014}.

These migrations did more than redistribute populations: they also redistributed the language.

Many of the people who first left East Bengal were educated, upper- and middle-caste Hindus \citep{chatterji2007}. They included much of the social group that had carried the Kolkata-modelled standard in the east. I return to what happened to their own speech in Kolkata in Section~\ref{sec:knot}.

In my reading, the departure of so much of the older Bangla-writing class from the east also created space for the spoken standard of Dhaka that phoneticians now describe in its own right (\citealp{khan2010}; Section~\ref{sec:standard}).

The story of migration does not end at the border between the two Bengals. Later migrations carried Bangla farther. In Britain, many families of Bangladeshi origin speak Sylheti at home while their children study standard Bangla in community classes \citep{lawson2004}. Teachers, parents and students in such classes debate what counts as the language and what counts as the heritage \citep{blackledge2008}. A child in the diaspora can therefore inherit not only the language of the homeland, but also its older linguistic hierarchies.

The third strand brings us back to the educational problem I raised at the start of this paper. Physical distance from Bangladesh does not necessarily mean distance from the social distinctions carried by Bangla.

\subsection{The knot of class, culture and border}
\label{sec:knot}

What I find particularly revealing is the position of those who helped uphold the authority of the standard in eastern Bengal. Some of these very people could be laughed at in Kolkata for the Bangla they spoke at home. An educated Hindu from eastern Bengal might share both his religion and his social standing with the man who laughed at him.

Before Partition, the Bangla-writing elite was concentrated in Kolkata. This elite consisted largely of Hindu professionals, landholders and the educated \bnt{ভদ্রলোক}{bhodro-lok}{the respectable people}. The \emph{bhodro-lok} led Bengal's politics from the first partition in 1905 onwards \citep{chatterji1994}. During the late colonial period, the Hindu elite of western Bengal controlled most of Bengal's commerce and held substantial power in professional and rural life. Eastern Bengal had long been neglected in favour of the west \citep{britannica_ndb}.

Yet even within Kolkata, the speech of the clerk had been passed over in favour of that of the upper-class \bnt{ভদ্রলোক}{bhodro-lok}{the respectable people}. A Muslim barrister could share the linguistic tastes of a Hindu barrister more readily than those of his fellow Muslims (Section~\ref{sec:strand-class}). In much of eastern Bengal, meanwhile, the cultural distance between the Muslim peasantry and the \bnt{আশরাফ}{ashraf}{the noble-born} was considerable \citep{ahmed1981}. A Bengali Muslim literary public took shape. Through it, Bengali Muslims could explore for themselves what it meant to belong both to Bengal and to Islam \citep{bose2014}.

The political history of Bengal offers a particularly interesting reversal. The partition of Bengal in 1905 created a Muslim-majority province in the east. The Hindu political and cultural leadership centred in Kolkata opposed the partition. Many have argued that the arrangement served the interests of the Muslim peasant majority of eastern Bengal. Many Bengali Muslims resented its annulment in 1911 \citep{ahmedAnnulment,vanschendel2023}.

On 31 January 1912, Muslim leaders in Dhaka told the Viceroy, Lord Hardinge, that they feared the annulment would set back their community's education. He promised to recommend a university in Dhaka. On 16 February, a deputation led by the Kolkata lawyer Rash Behary Ghose warned him that a university there might itself amount to an ``internal partition'' of Bengal. Hardinge replied that it would be open to all \citep[p.~122]{calcutta1919dacca}. According to \citet{mazid2021}, Hindu zamindars from Dhaka, Mymensingh and other eastern districts went with Ghose, and the deputation argued that most Muslims in eastern Bengal were cultivators and would therefore gain nothing from a university. The cultivator in Tagore's essay wanted his son to learn to speak for others at the zamindar's office (Section~\ref{sec:strand-class}). I wonder what he would have made of the zamindars speaking for him.

Some Muslims in western Bengal and Bihar objected that a university in Dhaka would do little for their own children \citep{ohasan2021}. By May, Ghose himself was on the committee appointed to plan it \citep{chakraborty_nathan}. The University of Calcutta feared losing public funds to Dhaka. The University of Calcutta must remain the foremost in India, its Syndicate argued in December 1912. Kolkata, it reasoned, was the intellectual centre of Bengal \citep[pp.~54--55]{ahmad1981bengal}.\footnote{At Ananda Mohan College in Mymensingh, students could study Bangla for a Calcutta degree from 1914. The college remained affiliated to the University of Calcutta until the Partition of 1947. Its affiliation then passed to the University of Dhaka \citep{shamsuzzaman_amc}.} In 1920, Muhammad Shahidullah was doing research at the University of Calcutta. There he argued for the place of the \bn{চর্যাপদ}{Chorja-pod} in the history of Bangla. The University of Dhaka opened in 1921. Shahidullah drew up its first reading list for Bangla. Among the texts he taught his first students were the Buddhist songs with which I began this section \citep[pp.~9--10]{shahed2015chorja}.

The Hindu \bnt{ভদ্রলোক}{bhodro-lok}{the respectable people} had developed a communal identity of their own through culture. By 1947, large sections of this group were themselves demanding partition \citep{chatterji1994}. In my view, language played a part on both sides. It helped make each community appear alien to the other, even when people denied its role. Class, cultural differences associated with religion and geography had become difficult to disentangle long before an international border separated the two Bengals.

The \bnt{বাঙাল}{bangal}{East Bengali} was already a familiar figure of fun in Kolkata. From the second half of the nineteenth century, middle-class Hindus from eastern Bengal came to the city to study and work. Many in Kolkata ridiculed their speech and manners as uncultured \citep[para.~12]{sghosh2013}. By the 1860s, the \bnt{বাঙাল}{bangal}{East Bengali} had become a stock comic figure on the Calcutta stage \citep[p.~2147]{chakrabarty1996}.

A \bnt{ঘটি}{ghoti}{native of western Bengal} could mock the ``harsh and unrefined dialect'' of a \bnt{বাঙাল}{bangal}{East Bengali} and dismiss him as a peasant \citep{nandy2017}. The man he called a peasant might well have come to Kolkata to attend college.

After 1947, far greater numbers of East Bengalis came to Kolkata as refugees (Section~\ref{sec:strand-border}). Many became part of the city's lower middle class. Popular films cast them as buffoons and country bumpkins. The city's educated elite looked down on them as ignorant villagers \citep[pp.~122--123]{shah2014}. The Dhaka-born comedian Bhanu Bandyopadhyay made a career out of the very accent Kolkata laughed at (\citealp[pp.~2147--2148]{chakrabarty1996}; \citealp{latif2024}).

There is a further irony here. In Kolkata, the city's own variety served as the written and spoken standard. The Bangla of the \bnt{বাঙাল}{bangal}{East Bengali} remained mainly a spoken idiom. Refugee experience entered print largely through translation into the standard \citep{gupta2020}. The speech of the refugee was familiar enough to be imitated on the stage and screen, yet his own story often reached the reader in somebody else's Bangla.

I do not wish to read hostility into every instance of this rivalry. Amartya Sen recalls that when he came to Santiniketan from Dhaka as a schoolboy, his classmates nicknamed him \emph{Kaibo}. Where they said \emph{bolbo} for `I would say', he said \emph{kaibo}. Sen remembers much of the teasing as harmless banter and notes how little the rivalry had to do with religion \citep[pp.~30--31]{sen2021}. Today the rivalry is often affectionate. It lives on in the Kolkata football derby between Mohun Bagan and East Bengal. The latter club was founded in the city in 1920 by East Bengalis (\citealp{nandy2017}; \citealp[p.~613]{kbandyopadhyay2018}).

What concerns me is how readily a judgement about one aspect of a person's identity becomes a judgement about another. A pronunciation that tells us something about where a person grew up can invite quite mistaken conclusions about their education and social standing. A word associated with a religious community can be judged unworthy of a school textbook. With the drawing of a national border, a way of speaking older than either country can even be taken as evidence of foreign nationality (Section~\ref{sec:fitsnow}).

This is what I mean by the knot. For me, this is the most sensitive part of the subject. The histories of all three strands are marked by violence.

We have little difficulty in recognising a regional origin in the speech of a \bnt{বাঙাল}{bangal}{East Bengali}. What we so easily forget is that the speech on which the standard was modelled also belonged to a particular region. Even there, it belonged to a particular class.

Recognising this takes nothing away from the extraordinary literature written in that standard. Nor does it diminish the value of the standard as a shared means of communication. It does, however, invite us to ask how the speech of some acquired authority over the speech of others.

\subsection{Tagore and Nazrul: two lives, every strand}
\label{sec:poets}

I regard Rabindranath Tagore (1861--1941) as both the greatest writer in Bangla and a giant of world literature. His poems, songs, novels, short stories and plays expanded what the language could express. His experiments with metre, rhythm and poetic form helped transform modern Bangla poetry. His pioneering short stories brought the everyday lives of ordinary people into literary fiction. Many were inspired by his years in eastern Bengal. His poetry and songs encompass an extraordinary range of human experience, from childhood, love and nature to spirituality, freedom and the complexities of human relationships \citep{chaudhuri2020poetry,akhter_tagore}. His educational work gave his ideas a lasting institutional life as well. In 1913, he became the first non-European to receive the Nobel Prize in Literature \citep{nobel_nd,visvabharati_ndc}. The scale of his achievement gives his legacy an authority that reaches far beyond literature.

If Tagore is the central figure of modern Bangla literature, Kazi Nazrul Islam (1899--1976) is its rebel. He is remembered as \bn{বিদ্রোহী কবি}{bidrohi kobi}, the rebel poet, after his poem \bnt{বিদ্রোহী}{Bidrohi}{The rebel}. He wrote against colonial rule and communal hatred, composed thousands of songs, and drew freely on Islamic and Hindu traditions. At a time when Tagore's literary influence was pervasive, Nazrul developed a poetic voice distinctly his own. He enriched Bangla poetry with new vocabulary, rhythms, imagery and themes. His literary achievement extends well beyond rebellion, encompassing love, nature, spirituality and human equality. His pioneering work in Bangla ghazals and devotional songs, together with his integration of classical and folk musical traditions, helped reshape modern Bangla music \citep{islam2012,mcdermott2023}.

The lives and legacies of these two poets touch every strand of the knot described in Section~\ref{sec:knot}. Tagore has a further significance for my argument. The institutions he founded helped shape both the standard and the primers through which children first encounter it. Here, I examine the meanings and authority that others have attached to the two poets. In Section~\ref{sec:tagore-own}, I turn to Tagore's own writing on standard Bangla and pay homage to his achievement.

Tagore's relationship with the cultural and political identity of Bengal is perhaps most beautifully expressed through one of his most familiar songs. To call for unity and to protest against the partition of 1905 (Section~\ref{sec:knot}), he wrote \bn{আমার সোনার বাংলা}{amar shonar Bangla}, ``my golden Bengal'' \citep{ramaswamy_nd}. The song would later become the national anthem of Bangladesh. In Bangladesh, Tagore is one of the foremost secular cultural icons and a symbol of Bengali identity across religious divisions \citep{anisuzzaman2008,quayum2026}. In West Bengal, he is also invoked as an emblem of a secular and non-communal Bengali inheritance \citep{pti2020}.

Yet reading Tagore exclusively through a secular lens loses much of the nuance and beauty of his work. Acknowledging Tagore's religious inheritance helps us appreciate the traditions through which he expressed himself. It does not call his secular public standing into question. His writing is deeply rooted in a religious, and therefore also cultural, inheritance. His Hibbert Lectures of 1930 formed the basis of \emph{The Religion of Man}. In it, he described a spirituality centred on love and creativity rather than on dogma. It drew on the Brahmo tradition and on the Baul singers' longing for ``the man of my heart'', the \bn{মনের মানুষ}{moner manush} of their songs \citep{tagore1931}. I cannot treat the religious concepts discussed below as mere footnotes when they help give his Bangla its meaning.

Tagore's secular public standing coexists with a deeply religious imagination. A religious poet and thinker shaped by the Brahmo tradition, he developed a philosophy of religion of his own \citep{visvabharati_ndc}. He is still honoured as \bnt{গুরুদেব}{Gurudeb}{revered teacher}, although he himself resisted being placed on a guru's pedestal \citep{dasgupta2024}. I find this coexistence particularly important. Tagore's public image as a secular thinker can obscure the sacred language through which he wrote and thought. Scholarship on his plays also identifies this tension \citep{choudhuri2022}.

Prayer and devotion occupy a substantial place in Tagore's poetry and songs. According to \citet[pp.~6--9]{lal2023}, his \bnt{গীতবিতান}{Git-bitan}{Garden of songs} classifies 617 songs under \bn{পূজা}{Puja}, \emph{worship}, and another 83 under \bn{পূজা ও প্রার্থনা}{Puja o Prarthona}, \emph{worship and prayer}. These figures reflect one arrangement of the songs. Devotional meanings also appear in works classified under love and other themes. \bn{চিত্ত যেথা ভয়শূন্য}{chitto jetha bhoyshunno}, ``Where the mind is without fear'', first appeared in \bnt{নৈবেদ্য}{Noibeddo}{Offerings} in 1901 as a prayer addressed to the Father. The English \bnt{গীতাঞ্জলি}{Gitanjoli}{Song Offerings} retained that address as ``my Father'' \citep{tagore1901,tagore1912}. India's national anthem, \bnt{জন গণ মন}{jono gono mono}{the minds of the people}, is also the first stanza of one of Tagore's Brahmo hymns \citep{iiitnagpur_nd}.

The same writer can therefore be honoured as a secular cultural icon and encountered as a devotional poet. His religious inheritance remains part of the legacy that later institutions present as a shared national culture.

I do not see these two dimensions as contradictory. Religious imagination can become part of a shared cultural inheritance without determining the religious belonging of those who inherit it.

The strand of class is equally visible in Tagore's life. He belonged to the landed elite at the centre of the class divide. His family were zamindars (landlords) in eastern Bengal. From the early 1890s, he personally managed the family estates at Shilaidaha (in present-day Kushtia), Shahzadpur and Patisar \citep{robinson_nd,shahjalal2026}. His grandfather had bought the zamindari at Patisar in 1830. Bangladesh's national encyclopedia notes Patisar for its association with Tagore as a zamindar \citep{rafique_nd}.

Yet there is more to the story of Tagore as a zamindar. According to the national encyclopaedia, he founded an agricultural bank for his tenants at Patisar in 1905 \citep{rafique_nd}. A later report says that in 1914 he deposited his Nobel Prize money in the bank. The sum amounted to more than one lakh (100,000) rupees \citep{downtoearth2024}.

His position within the landed elite and the steps he took to improve the lives of his tenants are both parts of the same biography.

%Shilaidaha, where he managed his estates, and the tomb of the Baul poet Lalon Shah both lie in today's Kushtia district, a region that belonged to the old Nadia district of undivided Bengal until 1947 \citep{banglapedia_kushtia}. The poet most closely associated with the standard therefore worked and wrote in the part of Nadia that is now Bangladesh, close to the shrine of the Baul tradition whose \bnt{মনের মানুষ}{moner manush}{the man of my heart} he drew on.

Shilaidaha, where Tagore managed his estates, lies in present-day Kushtia district. So does the tomb of Lalon Shah, the most famous of the Baul poets. Until 1947, this area was part of the old Nadia district of undivided Bengal \citep{banglapedia_kushtia}. The poet most closely associated with the standard thus worked and wrote in the part of Nadia that is now in Bangladesh, close to Lalon's shrine. Tagore himself drew on the Baul concept of \bnt{মনের মানুষ}{moner manush}{the man of my heart}.

His life reminds us that the cultural geography of Bangla cannot be reduced to a border drawn after his death.

Beyond his literary work, Tagore's influence also acquired a lasting institutional form. The institutions he founded later became leading centres for teaching Bangla. They also shaped ideas about how ``correct'' Bangla should sound. Tagore opened his school at Santiniketan in 1901. It grew into Visva-Bharati, a university he founded in 1921. India's Parliament declared it a central university and an institution of national importance in 1951 \citep{robinson_nd,visvabharati_ndb}. Visva-Bharati published his primer \bnt{সহজ পাঠ}{Shohoj Path}{Easy reading} in 1930. Children in West Bengal still learn the alphabet from it. A recent reading finds his views on class, caste and gender ``inextricably intertwined'' with its pedagogy \citep{modak2024}.

Like Vidyasagar's \bnt{বর্ণপরিচয়}{Bornoporichoy}{Introduction to the alphabet} before it (Section~\ref{sec:divides}), the book illustrates something fundamental to this paper. A primer carries a social world alongside its letters. I begin my own primer from the same recognition, but I give the family the choice of that world (Section~\ref{sec:personal}).

Tagore's institutional legacy also extends to the teaching and preservation of his songs. Visva-Bharati's Music Board was constituted in 1944. It was entrusted with teaching Tagore's songs, examining and certifying singers, and preserving the ``correct versions'' of the songs \citep{visvabharati_nda}. While Visva-Bharati held the copyright, critics complained about its autocratic discretion in banning songs and singers \citep{ganguly2016}. I return to this ideal of trained correctness in Section~\ref{sec:pronunciation}.

The desire to preserve an extraordinary artistic inheritance thus also raised the question of who had the authority to determine its correct expression.

Questions of class, politics and religion thus come together in Tagore, the central figure in Bangla literature. He is also central to West Bengal's identity. I have no wish to diminish his achievement. I do, however, think that the meanings and authority attached to that achievement still need to be examined. No single reading does justice to Tagore's Bangla. The two Bengals have read him very differently. Studies of Tagore's reception in East Pakistan and later in Bangladesh show how closely his literary legacy remains tied to questions of political and religious belonging. This is particularly evident in the recurring disputes over Bangladesh's national anthem \citep{anisuzzaman2008,quayum2026}.

Nazrul, now Bangladesh's national poet, was born in Churulia in present-day West Bengal. He lived and worked in Kolkata for most of his life. He was brought to Dhaka in 1972. By then, he had lost almost all his mental faculties to an illness that had begun decades earlier. He died four years later \citep{islam2012}.

Even Nazrul's choice of words brings us back to the knot I have been tracing. I find this all the more striking given his deep roots in Kolkata's literary and cultural life. Kolkata's self-appointed guardians of literary tradition mocked his Persian and Arabic words as a pollution of the language \citep{hasan2026}.

Tagore, a central figure in the cultural identity of West Bengal, spent important years of his creative life in what is now Bangladesh. Nazrul, the national poet of Bangladesh, spent most of his life in what is now India. Their lives remind us how much of Bengal's shared cultural inheritance precedes and crosses the border through which it is now often understood.

Tagore and Nazrul respected each other. Nazrul called Tagore \bnt{গুরুদেব}{Gurudeb}{revered teacher}. In 1923, Tagore dedicated his play \bnt{বসন্ত}{Boshonto}{Spring} to Nazrul. Nazrul was then in a British jail for writing a poem. When he went on hunger strike, Tagore urged him by telegram to end it because ``our literature claims you'' \citep{hasan2026,mohaiemen2012}.

I find Tagore's choice of the word \emph{our} particularly moving. It expresses a sense of shared literary belonging that stands in contrast to the ways in which the two poets have subsequently been placed in opposing cultural and religious camps.

Others have repeatedly set the two poets against each other for communal purposes. During the Pakistan period, the state tried to keep Tagore off the radio \citep{quayum2026} while promoting Nazrul as a ``Muslim'' counterpoint to the ``Hindu'' Tagore \citep{anisuzzaman2008,mohaiemen2012}. Pakistan issued 328 stamps between 1947 and 1971. According to \citet{mohaiemen2012}, only one honoured a Bengali. That Bengali was Nazrul. The poets themselves did not share this rivalry, but it is still used as a political tool \citep{hasan2026}.

Alongside his Islamic devotional songs, Nazrul composed Hindu devotional songs, including the \bnt{শ্যামাসংগীত}{Shyama Shonggit}{songs to the goddess Kali}. The reception of his work has split along the same lines as Tagore's, but in reverse. Rachel McDermott describes a Nazrul who has become \bnt{খণ্ডিত}{khondito}{divided}. Before 1971, there was an effort to ``de-Hinduise'' him. Publishers rejected works on Hindu themes, and words were changed to suit Islamic sentiment. While one part of his song tradition became popular in Bangladesh, in India it was mainly the \bn{শ্যামাসংগীত}{Shyama Shonggit} that received appreciation \citep{rayhan2023}. Bangladesh has often presented him as a voice of Muslim renewal, while West Bengal remembers a secular icon \citep{cornellsun2016}. In my experience, his Hindu devotional songs are seldom heard in Bangladesh.

What interests me here is what is lost when the poet is approached through only one of these traditions. To separate them too neatly is also to divide the imaginative world in which much of his work was created.

Even secular critics have judged the same devotional Bangla by different standards. It mattered whose Bangla it was.

Perhaps the most telling example comes from a critic committed to reason. Humayun Azad (1947--2004) was one of Bangladesh's best-known freethinking writers. He survived a near-fatal attack in February 2004 and was found dead in Munich in August of the same year \citep{dawn2004}. I take Azad's criticism seriously. I have no wish to turn this into a contest between freethought and faith. I examine his criticism here because it illustrates the double standard I have been tracing.

Azad wrote that Nazrul had made him uneasy since his youth. This was not because he considered Nazrul a mediocre writer. It was because he saw him as a ``superstition-ridden, confused''\bnorig{কুসংস্কারাচ্ছন্ন বিভ্রান্ত} one. In Nazrul's Islamic songs, he found ``no rebel''\bnorig{কোনো বিদ্রোহীকে পাচ্ছি না}. Instead, he found a man ``blind with Islam''\bnorig{ইসলাম অন্ধ}. He also described Nazrul's songs to Kali as idolatrous. The word he used was \bno{পৌত্তলিক}{pouttolik} (\citealp[pp.~40--41]{azad1997}; my translation). In the same book, Azad describes Tagore as ``the supreme form of belief''\bnorig{বিশ্বাসের পরম রূপ}. He notes that Tagore's Supreme Being has none of the heaven, hell or compulsory worship associated with traditional religion. He also writes that Tagore's sincerity and beauty overwhelm him ``even in what I do not believe'', \bno{যা বিশ্বাস করি না, তাও}{ja bishshash kori na, tao} in his words (\citealp[pp.~26--28]{azad1997}; my translation).

Azad draws a sharp line between personal faith and ritual devotion. I find that line far clearer in his judgements than in the works of either poet. Hundreds of Tagore's songs are classified as worship \citep{lal2023}. Many are prayers addressed to God. Many of Nazrul's songs address the divine just as intimately. The very line Azad quotes is a prayer that the heart may chant God's name ``day and night''\bnorig{তোমারি নাম জপে যেন হৃদয় দিবস-রাত}. Prayer in one poet becomes the supreme form of belief. Prayer in the other becomes superstition. Nor does this distinction follow religious boundaries. Azad condemned Nazrul's songs to Kali as well as his Islamic songs. In my reading, the distinction is between devotion that carries cultural prestige and devotion that does not.

This double standard is not confined to one camp. As discussed above, the Pakistani state judged the same two poets in the opposite manner. A fairer assessment would compare parallel passages from their works using the same criteria. Whom does each poem address? How specific are its ritual references? How open is its theology? What aesthetic purpose does its devotion serve? Given Azad's commitment to reason and freethought, I would have expected him to apply these criteria to both poets. Only then could I have taken his distinction seriously. Without such a comparison, I see little more than cultural prestige dressed up as critical judgement.

If even Azad, so committed to reason, failed to apply the same standards to both poets, prestige can pass for reason in anyone. The same mechanism lets a standard language ideology pass for common sense \citep{milroy2001}. Would we hear the same prayer differently if we did not know whose poem it was? And if Tagore and Nazrul had exchanged vocabularies, would our judgements follow the words or the names?

The two poets also have a direct and, for me, particularly meaningful presence in the primer (Section~\ref{sec:rhymes}). Its ready-made rhymes include two poems by each. Tagore's are \bn{আমাদের ছোটো নদী}{Amader chhoto nodi}, \emph{Our little river}, and \bn{অন্য মা}{Onno ma}, \emph{Another mother} (Figure~\ref{fig:rhyme-tagore}). Nazrul's are \bn{লিচু চোর}{Lichu chor}, \emph{The lychee thief}, and \bn{খুকি ও কাঠবেড়ালি}{Khuki o kathberali}, \emph{The little girl and the squirrel} (Figure~\ref{fig:rhyme-nazrul}). For many children in the diaspora, the primer may be their first encounter with both poets.

A child can meet Tagore through a little river and Nazrul through a mischievous lychee thief. The child need not yet know about the political, religious and cultural divisions that have shaped how adults understand the two poets. There is something rather beautiful in meeting them first through the ordinary joys of childhood. I would like children to find the two poets side by side in the primer, as part of the same literary inheritance. The habit of placing them in opposing camps has consequences beyond literary history. It bears on what a first reader quietly teaches about whose Bangla belongs together.

\section{The distance between prescribed and everyday Bangla in Bangladesh}
\label{sec:standard}

When I came to prepare the recordings for my primer, I had to ask myself another question. In whose Bangla would a child hear Tagore and Nazrul?

In Bangladesh, even a question of pronunciation can be politically sensitive. The legacies of both poets are deeply entangled in the histories of class, culture and the border, histories marked by violence (Sections~\ref{sec:strand-border}, \ref{sec:knot} and~\ref{sec:poets}). I believe this is one reason why so many people are reluctant to examine this knot. Pointing to class or regional bias in the standard can be perceived as an attack on a religion or a neighbouring country, and those who raise the issue can be called bigots. I take no side between religious communities or between the two countries. I examine this knot because I believe it helps explain the authority of the standard in Bangladesh today.

Out of this knot, I argue, has grown a fourth division between the Bangla people speak in everyday life and the Bangla they are taught to recognise as correct. The distance between the two is central to the design of my primer and is the subject of this section.

A linguistic standard is usually built around a particular regional variety, especially in its pronunciation. Standard Bangla took the educated speech of the Kolkata region as its model (Section~\ref{sec:divides}). The standard colloquial form rests on the cultivated speech of Kolkata and the small towns along the Bhagirathi river \citep{britannica_nda,chatterji1926}. Linguists refer to this as the Nadia standard, after the historical district north of Kolkata. Speakers also call it \bn{শুদ্ধ}{shuddho}, \emph{pure}, or \bn{ভালো}{bhalo}, \emph{good}, Bangla, names that themselves reveal the ideology surrounding the standard \citep{dailystar2018,khan2009}. The national encyclopedia of Bangladesh describes the country's standard as similar to the Nadia standard, though with more Persian and Arabic words, and notes that dialects are often treated as inferior \citep{morshed_nd}.

Bangladesh occupies an unusual position in relation to this standard. The literature on pluricentric languages, languages with more than one national centre of norms, describes national standards as almost always asymmetrical. Usually, however, the non-dominant varieties are associated with countries with fewer speakers \citep{clyne1992}. Bangla presents an inversion of this pattern: the prescribed model for a language spoken chiefly within Bangladesh rests on a variety centred beyond its border.

Two facts bring this inversion into focus. The first concerns the geography of the standard itself: Nadia was divided. The Kushtia region belonged to the Nadia district of undivided Bengal, and in 1947 its Kushtia, Chuadanga and Meherpur subdivisions became the Kushtia district of East Bengal \citep{banglapedia_kushtia}. The geographical home of the standard was therefore itself divided by the border, not simply left outside Bangladesh, which is one reason why everyday speech along Bangladesh's western edge, around Kushtia, comes closest to it. Elsewhere, the full prescribed norm is not the everyday Bangla I hear people grow up speaking.

The second fact concerns the number of speakers. Bangladesh's 2022 census, after adjustment, counted about 170 million people \citep{dhakatribune2023}, nearly all of whom speak Bangla, while India's 2011 census recorded about 97 million people whose mother tongue was Bengali \citep{censusindia2011}. The larger community long took its spoken norms from the smaller one.

Such inversions are not unknown. The United States, Brazil and the countries of Spanish America all took their linguistic norms for a time from smaller former metropoles. The case of Bangla, however, has a different historical character. Its centre of linguistic authority was not a former imperial metropole but the cultural centre of an undivided Bengal, subsequently separated from Bangladesh by a national border. Today, the prescribed pronunciation remains modelled on the speech of a region in India, where Bangla is one official language among many. What I find particularly striking is that Bangladesh, home to most of the language's speakers and a country whose founding history begins with a language movement, continues to prescribe a form of its own language that remains far removed from much of its everyday speech.

Who maintains that norm inside Bangladesh? It is not imposed from across the border. Bangladeshi institutions and people sustain it through the Bangla Academy's pronouncing dictionary, recitation and song training, and broadcasting (Section~\ref{sec:pronunciation}). The asymmetry is therefore as much a matter of class within Bangladesh as of nationality, which fits the class strand (Section~\ref{sec:strand-class}) and weakens any nationalist reading of my argument.

When \citet{khan2010,khan2014} speaks of \emph{Bangladeshi Standard Bengali}, he uses the term descriptively, referring to the standard variety widely spoken in Dhaka and other urban areas of Bangladesh. What I find particularly telling is that even this spoken standard differs from the pronunciation held up as correct in Bangladesh.

My concern in this section is with prescription. By ``the standard'', I mean the pronunciation, vocabulary and register presented as correct in teaching, formal broadcasting and performance. I also distinguish this prescribed norm from the historical Nadia model and from formal written Bangla.

My concern is not with the existence of a shared standard. Distance from home speech is not harmful in itself. A shared standard carries literature, schooling and communication across regions \citep{haugen1966}. I argue instead that the way Bangladesh prescribes and teaches the standard can discourage people from using and learning their own language when it is enforced as a correction rather than offered as an addition. For me, this is the strongest reason to include local forms in a primer, in Bangladesh as well as in the diaspora.

Three clarifications establish the scope of this argument.

First, when I say that the prescribed norm is not the everyday Bangla of most Bangladeshis, I mean the full combination of its pronunciation, vocabulary and register as the habitual variety of ordinary life. Most Bangladeshis can produce many standard forms, use formal Bangla where it is expected, and recognise the Bangladeshi spoken standard that \citet{khan2010} describes.

Second, three different mechanisms can be at work, and the evidence for them is not the same. A home accent can differ from what school teaches; teachers or institutions can explicitly correct or ridicule it; and a child can come to dislike or avoid the language as a result. The sources and observations in this section establish the first and provide examples of the second, but they do not establish how often such experiences lead children to dislike or avoid the language.

Third, a defender of the standard could reasonably argue that a shared formal norm does not have to resemble anyone's home speech and that many languages have school and public registers that nobody speaks all day, without those registers being oppressive. I agree. The fact that a formal standard differs from home speech is not itself an injury. My concern arises when instruction presents that difference as a defect in the child's family or region.

A linguistic norm also serves different purposes in different domains, which require different standards of evidence (Table~\ref{tab:domains}). Years of training in an artistic tradition do not by themselves amount to domination; every specialised practice requires discipline. The ethical force of my argument lies in shaming, restricted access and false hierarchy, not in the mere fact that a norm has to be learned.

Table~\ref{tab:domains} distinguishes the legitimate work of a norm in each domain from the evidence that would be needed to establish harmful correction. The distinction is important because the discipline of an artistic tradition and the treatment of a child's home speech are not the same question.

\begin{table}[tbp]
  \centering
  \small
  \caption{Domains of a pronunciation norm: what the norm may legitimately do, and what would have to be shown before its use in that domain counts as harmful correction in early literacy.}
  \label{tab:domains}
  \begin{tabular}{@{}p{0.2\textwidth}p{0.33\textwidth}p{0.4\textwidth}@{}}
    \toprule
    Domain & What the norm may legitimately do & What would have to be shown \\
    \midrule
    Home and family & Sustain intimacy and local continuity & That public correction leads families to devalue their own forms \\
    Early literacy and school & Teach shared written forms and public registers & That correction presents the child's home speech as defective and affects participation, belonging or learning \\
    Formal broadcasting & Keep an intelligible public style & How its norms are enforced, and how they reach children \\
    Poetry recitation & Preserve the conventions of a genre & Why a convention of the genre should count as a judgement on home speech \\
    \bnt{রবীন্দ্রসংগীত}{Rabindro Shonggit}{Tagore's songs} & Maintain a historically situated artistic pronunciation & How the discipline of the art turns into wider social correction \\
    Literature and administration & Support wide communication and continuity & Which tasks need the prescribed pronunciation rather than shared spelling and register \\
    \bottomrule
  \end{tabular}
\end{table}

Having clarified what I mean by the standard, the scope of my argument and the distinction between legitimate linguistic instruction and harmful correction, I now examine this fourth division through pronunciation, vocabulary, idiom and register and consider why the distance continues to widen.

\subsection{Pronunciation: a norm learned as discipline}
\label{sec:pronunciation}

I hear the distance between prescribed and everyday Bangla most clearly in pronunciation. In the everyday Bangladeshi speech I have heard throughout my life, several sounds differ from the forms presented as correct. Examples include the initial sounds of \bn{ফুল}{ful}, \emph{flower}, \bn{যদি}{jodi}, \emph{if}, and \bn{ঢল}{dhol}, \emph{flood}, as well as the nasal vowel marked by the \bnt{চন্দ্রবিন্দু}{chondro-bindu}{the moon-dot nasal sign} in \bn{ষাঁড়}{shar}, \emph{bull}.

Phonetic description supports part of this pattern. The oral-nasal vowel contrast of the Kolkata standard is not characteristic of the Bangladeshi standard spoken in Dhaka. Dhaka Bangla also has a single r-sound where the Kolkata standard distinguishes two, and some speakers restore the Kolkata distinctions only in formal registers \citep{khan2010}.

The prescribed pronunciation has to be learned rather than simply inherited. Consider how Bangladesh's institutions teach it. Bangladesh has national pronouncing dictionaries devoted to it \citep{biswas1999}. Even defenders of the norm describe its mastery as \bn{সাধনা}{shadhona}, \emph{a discipline}. One writer recalls a Dhaka College professor from Barisal who made it his personal task to shed his regional accent. The same writer judges that most regional speakers who attempt the standard ``fall far short'' of it and presents newsreaders as models \citep{rahman2009}.

This discipline is particularly visible among poetry reciters and singers of \bnt{রবীন্দ্রসংগীত}{Rabindro Shonggit}{Tagore's songs} who train for years, with pronunciation forming an explicit part of that training. The reciter Nemai Mondal, for example, attended workshops in pronunciation and recitation and trained under Naren Biswas, who compiled the Bangla Academy pronouncing dictionary \citep{showtimedesk2019}.

Guides for singing Tagore's songs also teach the ``correct'' sound of each letter \citep{geetabitan_nda}. One such guide explicitly adopts the Kolkata-derived norm for music and oral performance. It rejects the pronunciations of \bnt{ফুল}{ful}{flower} and \bnt{ভুল}{bhul}{mistake} that it represents as ``full'' and ``vul'' \citep{geetabitan_ndb}. The correction I am describing is therefore present in the instructional guidance itself. Within this performance tradition, the ideal of correctness leads back to Santiniketan, whose Music Board long certified singers of Tagore's songs and guarded authorised versions (Section~\ref{sec:poets}).

In my observation, singers in most other popular genres receive much less training in this pronunciation. I therefore see the prescribed pronunciation as an imposed norm rather than one that has been broadly adopted. Most speakers cannot map it directly onto a variety they know.

This tradition, however, has a second history in Bangladesh, and fairness requires that I acknowledge it here. Under Pakistan, the regime discouraged Tagore's music (Section~\ref{sec:poets}), and singing his songs in the trained manner became an assertion of Bengali identity. Chhayanaut was founded in Dhaka at the end of 1961, on the occasion of Tagore's birth centenary, and among its annual programmes is the celebration of the Bangla New Year under the banyan tree at Ramna \citep{banglapedia_chhayanaut}. On 14 April 2001, a bomb attack on that gathering killed several people \citep{dhakatribune2014ramna}.

Many Bangladeshi cultural activists experience ``correct'' pronunciation as part of that inheritance of resistance. The norm came from the west; in the east, it also became a badge of defiance. My quarrel is not with this art or its discipline. It is with the use of its pronunciation as a correction for young children who have not chosen to practise it.

The distinction matters: a practice that one person experiences as correction can be experienced by another as part of a history of resistance.

Outside the arts, the enforcement of linguistic norms has also taken an institutional form. In 2012, the High Court ordered private radio and television, especially their programmes for young people, to stop broadcasting ``distorted'' Bangla: English words mixed into Bangla speech, which the press called ``Banglish'', and distorted pronunciation \citep{afp2012}. The order did not concern regional speech; it was aimed at the very mixing that Section~\ref{sec:vocabulary} describes as ordinary. I read this as clear evidence that a norm of correct Bangla is enforced from above. How far the norm is enforced in classrooms is less well documented. An analysis of textbooks and teachers' guides would test this (Appendix~\ref{app:claims}).

For the design of a primer, there is another question: how much of the prescribed pronunciation does a child actually need to learn the shared writing system? The gap in pronunciation has an important limit: it costs children very little in spelling. Bangla spelling preserves distinctions that no living variety consistently pronounces: \bn{ন}{donto no} and \bn{ণ}{murdhonno no}; \bn{শ}{talobbo sho}, \bn{ষ}{murdhonno sho} and \bn{স}{donto sho}; \bn{জ}{borgio jo} and \bn{য}{ontostho jo}; \bn{ই}{hrosso i} and \bn{ঈ}{dirgho i}; \bn{উ}{hrosso u} and \bn{ঊ}{dirgho u}. Every child learns these distinctions as conventions of the writing system. The traditional names of the letters still exist precisely to distinguish them.

The traditional letter names are, of course, more than labels for distinguishing letters. They are deeply rooted in the Sanskrit grammatical and phonetic tradition: \bnt{দন্ত্য}{donto}{dental}, \bnt{মূর্ধন্য}{murdhonno}{retroflex}, and \bnt{তালব্য}{talobbo}{palatal} describe places of articulation; \bn{বর্গীয়}{borgio} denotes membership in a consonant series, while \bn{অন্তঃস্থ}{ontostho} denotes a semivowel, literally `standing between'; and \bnt{হ্রস্ব}{hrosso}{short} and \bnt{দীর্ঘ}{dirgho}{long} refer to vowel duration \citep{whitney1950sanskrit}. However, many of the historical phonetic distinctions embodied in these names no longer correspond systematically to distinct sounds in contemporary Bangla as spoken in Bangladesh \citep{khan2010,sircar2019}. From the perspective of a child learning to read and write, the immediate value of these names lies in their ability to distinguish letters that everyday speech does not consistently distinguish. The historical and linguistic knowledge behind the names is worth learning in its own right, but neither an understanding of that history nor the ability to reproduce those phonetic distinctions needs to be a prerequisite for learning the shared writing system.

This distinction between the historical significance and the immediate pedagogical function of the traditional letter names is reflected in the design of the primer. The primer retains these names in oral spelling (Table~\ref{tab:lettersnames}), and its listening games allow children to practise distinguishing between them. The easy vowel game pairs \bn{ই}{hrosso i} with \bn{ঈ}{dirgho i} and \bn{উ}{hrosso u} with \bn{ঊ}{dirgho u}, while one consonant level brings together \bn{শ}{talobbo sho}, \bn{ষ}{murdhonno sho} and \bn{স}{donto sho}, so that children learn to distinguish these letters by their names. Only in the final consonant level, which draws letters at random from the whole alphabet, are letters belonging to the same group kept apart by default. Families can enable the setting \bnt{ব্যঞ্জনবর্ণের চূড়ান্ত স্তরে কাছাকাছি শব্দের বর্ণ}{byonjonborner churanto store kachhakachhi shobder borno}{letters of similar sound in the final consonant level}, allowing these letters to ``appear in the same question''\bnorig{একই প্রশ্নে আসতে পারে} and offering a more demanding exercise in distinguishing their names (Section~\ref{sec:games}).

On the basis of the phonetic description cited above \citep{khan2010}, the prescribed pronunciation helps a speaker of the Dhaka standard with spelling for only a handful of further contrasts, chiefly the nasal vowels written with the \bn{চন্দ্রবিন্দু}{chondro-bindu} and the difference between \bn{ড়}{do-ye shunno ro} and \bn{র}{ro}. Other features of Bangladeshi pronunciation change nothing on the written page: \bn{ফ}{fo} is written the same whether it is pronounced as an aspirated stop or as ``f''.

For more strongly regional varieties, additional letters are at stake, for example where the breathy quality of some consonants weakens. This is precisely where teacher-style oral spelling helps, because it names the letters regardless of how anyone pronounces them. This answers the objection a teacher is most likely to raise: that children who learn through local pronunciation will misspell. It also identifies which spelling errors an evaluation should watch for.

Take the names of two of our rivers. For \bn{দ্মা}{do+mo-fola} in \bn{পদ্মা}{Podda, with a nasalised final a}, the dictionary gives a doubled \emph{d} followed by a nasalised \emph{a} \bnorig{পদ্‌দাঁ}. For \bn{হ্ম}{ho+mo-fola} in \bn{ব্রহ্মপুত্র}{Brom-ho-putro} \bnorig{ব্রোম্‌হোপুত্‌ত্রো}, it gives \emph{mo+ho} \citep{ypsa_nd}. I could teach my child to pronounce both names exactly as prescribed and still have to explain where the \bn{ম-ফলা}{mo-fola} goes.

A child can learn the conventions of a shared writing system without first abandoning the sounds through which they already know the language.

\subsubsection{One famous speech, three voices: hearing the distance in pronunciation}
\label{sec:mujib-speech}

I hear the same distance from the prescribed norm in the speeches of Sheikh Mujibur Rahman, the country's most celebrated orator. One particularly accessible recording is his speech of 7 March 1971, which UNESCO inscribed in its Memory of the World Register in 2017 \citep{unesco_mow2017}.

The original speech excerpt (the first 1 minute and 34 seconds) can be heard at \url{https://mahbub.se/media/speech-original.wav}, alongside two synthetic readings, one in the standard pronunciation of Dhaka (\url{https://mahbub.se/media/speech-recitation-bd.wav}) and the other in that of Kolkata (\url{https://mahbub.se/media/speech-recitation-wb.wav}). The original audio recording was obtained from the archive of the Center for Bangladesh Genocide Research (CBGR) \citep{jamil2017march7}. The Bangla text of the excerpt, together with its transliteration and English translation, is provided in Appendix~\ref{app:speech}.

I could not find a recording of a trained reciter performing the speech itself. I therefore generated the two readings using the same text-to-speech model that produced the primer's voices (Section~\ref{sec:ai-voices}). Both follow the same transcription word for word, with identical instructions for voice and delivery: a mature man with a deep voice, addressing a crowd, grave at first and gradually rising to controlled indignation. Only the requested pronunciation differs, and neither voice is a clone of anyone's.

When I listen to the three recordings while following the written text, I am reminded of a central idea behind the primer: the same written text can be read in different ways without changing its meaning.

The passage is particularly useful for comparison because it contains several of the sounds discussed in Section~\ref{sec:pronunciation}: the breathy-voiced retroflex stop at the beginning of \bn{ঢাকা}{Dhaka}, as in \bn{ঢল}{dhol}; the \bn{জ}{borgio jo} in \bn{হাজির}{hajir}, also the initial sound of \bn{যদি}{jodi}, which Bangladeshi speech often realises as a fricative close to English \emph{z} rather than as an affricate; the absence of vowel nasalisation in \bn{বাঁচতে}{bachte}, despite the presence of the chondro-bindu in the spelling; and the two \emph{r}-letters, \bn{র}{ro} in \bn{রক্তে}{rokte} and \bn{ড়}{do-ye shunno ro} in \bn{গড়ে}{gore}, which the Kolkata norm distinguishes as an alveolar tap and a retroflex flap. Listening to the three recordings side by side, one can hear how these sounds differ.

The recordings also differ in other sounds. The strength of the release varies noticeably across the stops: the unaspirated \bn{ক}{ko} in \bn{কী}{ki} compared with the aspirated \bn{খ}{kho} in \bn{দুঃখ}{dukkho}, lengthened after the \bn{ঃ}{bishorgo}; and the plain \bno{ব}{bo} in \bn{বাংলা}{Bangla} and \bn{বাংলাদেশ}{Bangladesh} compared with the breathy-voiced \bn{ভ}{bho} in \bn{ভায়েরা}{bhayera} and \bn{ভোট}{bhot}. The contrast between the plain affricate \bn{জ}{borgio jo} in \bn{জানেন}{janen} and its breathy-voiced counterpart \bn{ঝ}{jho} in \bn{বোঝেন}{bojhen} is small. Listening for stress, I hear the three voices give different weight to particular syllables and words.

Some distinctions are absent from all three recordings. The short and long \emph{u}, \bn{উ}{hrosso u} and \bn{ঊ}{dirgho u}, both present in \bn{মুমূর্ষু}{mumurshu}, are pronounced alike, with no difference in vowel length. Similarly, the three sibilant letters \bn{স}{donto sho}, \bn{শ}{talobbo sho} and \bn{ষ}{murdhonno sho} are realised as the same sound in \bn{সামনে}{shamne}, \bn{ইতিহাস}{itihash}, \bn{দেশ}{desh}, \bn{তেইশ}{teish}, \bn{শাসনতন্ত্র}{shashontontro} and \bn{মুমূর্ষু}{mumurshu}. The spelling preserves these distinctions, but the pronunciation does not.

It is important to clarify what is being compared here. The original recording captures an orator speaking in his own voice, while the two synthetic readings were generated to resemble the speech of trained reciters from Dhaka and Kolkata. The comparison is therefore between the orator's own pronunciation and two forms of trained pronunciation, rather than between the everyday speech of the two cities.

A researcher could extend this listening exercise into a systematic phonetic analysis. Appendix~\ref{app:speech} outlines several directions for such a study.

\subsection{Vocabulary and idiom: the language people use}
\label{sec:vocabulary}

A similar distance is visible in vocabulary and idiom. In my observation, the Bangla Academy, the national authority on the standard, has done too little to recognise new words or to develop and disseminate technical terms. The novelist Hasan Azizul Huq observed that the Academy had tried and failed to establish a grammar for both the standard and the dialects. He also noted that people often speak a mixture of Bangla, English and Hindi \citep{rahman2020}.

Research on young adults in Bangladesh likewise documents language practices that cross the boundaries of named languages and formal registers \citep{sultana2014}. Everyday speech fills these gaps with English and regional words. To give a few examples, by no means an exhaustive list, people \emph{charge} their phones, \bn{ফোন চার্জ দেয়}{fon charj dey}; they \emph{miss} a train, \bn{ট্রেন মিস করে}{tren mis kore}; they have \emph{gas} in the stomach, \bn{পেটে গ্যাস হয়}{pete gyas hoy}; and they lose their temper for \emph{nothing}, \bn{হুদাই রেগে যায়}{hudai rege jay}. They also ``eat'' water and cigarettes, \bnt{পানি খাওয়া}{pani khaoa}{eating water} and \bnt{সিগারেট খাওয়া}{sigaret khaoa}{eating a cigarette}. More polished formal usage, by contrast, favours \bn{পান করা}{pan kora}, to drink, and \bn{ধূমপান করা}{dhumpan kora}, to smoke.

These examples primarily illustrate the distance between colloquial and formal usage. The differences between the colloquial varieties of Kolkata and Dhaka are more apparent in other examples. Tagore himself noted the eastern \bn{সাথে}{shathe} alongside his own \bn{সঙ্গে}{shong-ge} (Section~\ref{sec:tagore-own}). Other commonly cited pairs include \bn{মরিচ}{morich} and \bn{লঙ্কা}{longka} for chilli, \bn{বাসা}{basha} and \bn{বাড়ি}{bari} for the place where one lives, and the religion-associated \bn{গোসল}{goshol} and \bn{স্নান}{snan} for bathing. The differences extend to verb forms, such as the Dhaka \bn{করসি}{korsi},  \bn{করতেছি}{kortechhi}, or \bn{করতিছি}{kortichhi} in place of \bn{করছি}{korchhi}, meaning I am doing.

Bangladeshi writers have been bringing the speech of Bangladesh into literature for decades. Examples range from Syed Shamsul Haq's sonnet sequence \bnt{পরানের গহীন ভিতর}{Poraner gohin bhitor}{Deep inside the heart} (1980), written in the speech of the northern districts, to Akhteruzzaman Elias's novel \bnt{খোয়াবনামা}{Khoab-nama}{The book of dreams} (1996) and the colloquial dialogue of Humayun Ahmed's novels and television plays. The shift towards colloquial Bangladeshi Bangla therefore draws not only on the energy of mockery (Section~\ref{sec:dist-affective}) but also on a literary tradition of its own.

\subsection{Register: a voice put on and taken off}
\label{sec:register}

Pronunciation and vocabulary come together in register: when, and by whom, the prescribed form is used. I often hear intellectuals, actors and newsreaders complete a formal statement in polished standard Bangla, only to return to colloquial pronunciation, vocabulary and idiom a moment later. This resembles diglossia in Ferguson's sense \citep{ferguson1959}, but I see an important difference. In the Bangladesh I know, the prescribed high variety, with its particular combination of pronunciation, vocabulary, idiom and register, is rarely anyone's ordinary speech. It is a voice that people put on and take off. In terms of Bourdieu's linguistic market, discussed in Section~\ref{sec:strand-class}, it is a currency people spend in public and put away at home.

Two concepts from sociolinguistics help explain why this switch occurs and what it reveals. Enregisterment describes how a particular regional way of speaking comes to be recognised as the voice of refinement, as \citet{agha2003} shows for Received Pronunciation in English. In my reading, the Kolkata-derived pronunciation has been enregistered in Bangladesh in much the same way: it is the voice that a microphone or a stage seems to call for. Linguistic insecurity describes the gap between how speakers talk and how they believe they ought to talk, a phenomenon that \citet{labov1966} measured in New York. The switch makes this gap audible: people put on the prescribed voice because they believe it is correct, and take it off because it is not theirs. \citet{lippigreen2012} shows how schools, the media and the workplace sustain such beliefs by treating an accent as a deficit rather than a difference. Sections~\ref{sec:pronunciation} and~\ref{sec:distance} describe how this happens in Bangladesh.

These concepts also make my observations open to empirical investigation. One could ask Bangladeshi listeners to rate recordings of the same sentence in the prescribed standard and the Dhaka standard, varying pronunciation, vocabulary and idiom, and ask speakers how they evaluate their own speech. The three recordings in Section~\ref{sec:mujib-speech} could serve as an initial set for investigating pronunciation. If the prescribed form is a voice for public occasions, the next question is how many occasions still call for it.

\subsection{A widening distance}
\label{sec:distance}

The distance described in Section~\ref{sec:standard} is not fixed, and I see it widening. To understand how and why it is widening, however, I need to look beyond the linguistic differences in pronunciation, vocabulary and register discussed in Sections~\ref{sec:pronunciation} to~\ref{sec:register}. The question is not only how far everyday Bangla departs from the prescribed norm, but also how people's relationship with that norm is changing. I therefore use the term \emph{distance} in a broader sense and distinguish four kinds. \emph{Social and affective} distance concerns the extent to which people admire the prescribed norm, identify with it and accept it as legitimate. \emph{Political} distance concerns the growing association of linguistic differences with national and communal identity. \emph{Functional} distance concerns the occasions and incentives that remain for using the prescribed form in education, work and entertainment. Finally, \emph{linguistic} distance, the most literal of the four, is the gap between the prescribed pronunciation, vocabulary and register and the Bangla that people actually use.

These four kinds of distance are related, but they need not widen together. Declining respect for a pronunciation norm does not in itself show that the norm has moved further from everyday speech. The growth of English-medium schooling can weaken people's command of formal Bangla without changing the structure of colloquial Bangla. Political estrangement can make two varieties seem further apart even if neither has changed much.

The first two kinds of distance are most visible in relations across the border: the centre from which the norm came has lost much of its authority for younger Bangladeshis (Section~\ref{sec:dist-affective}), and politics has made linguistic difference a marker of national and communal identity on both sides (Section~\ref{sec:dist-political}). The other two concern Bangladesh itself: the occasions on which people need the prescribed form have become fewer as English has taken over the domains that bring income and standing (Section~\ref{sec:dist-functional}), and, when no one corrects them, more of the Bangla people write follows their own speech rather than the norm (Section~\ref{sec:dist-linguistic}).

I discuss linguistic distance last because it is the hardest of the four to observe directly. Section~\ref{sec:dist-why} then brings the four together. As elsewhere in this section, much of what follows rests on my own observations. Appendix~\ref{app:claims} outlines how these observations could be tested.

\subsubsection{Social and affective distance: the standing of the centre}
\label{sec:dist-affective}

Social and affective distance is most visible in the relationship with West Bengal, where contact and closeness have moved in opposite directions. From around 1980 to 2000, direct contact remained limited for most Bangladeshis for social, economic and political reasons. Travel was uncommon, and Indian television reached Bangladesh mainly through Doordarshan, India's national broadcaster, which offered very limited entertainment programming. Reception was restricted to areas where an antenna could pick up the signal, primarily along the border. Literature remained an open and highly regarded channel of cultural exchange. Bangladeshis read Sunil Gangopadhyay, Shirshendu Mukhopadhyay, Samaresh Majumdar and Buddhadeb Guha. Two of these four writers were born in what is now Bangladesh: Sunil Gangopadhyay in Faridpur in 1934 and Shirshendu Mukhopadhyay in Mymensingh in 1935. Their prose is itself part of the migration of East Bengali speakers described in Section~\ref{sec:strand-border}.

An older generation, partly out of nostalgia for an undivided Bengal, came to regard this Bangla as the high standard. In my reading, that respect rested on a selective comparison: Kolkata at its literary best was set against everyday speech at home.

Kolkata's screen culture once carried the same prestige as its literature. In my observation, the screen pairing of Uttam Kumar and Suchitra Sen, together with the clothes and styles they popularised, stood for refinement among an older generation of Bangladeshis. After 2000, satellite television brought Kolkata's Bangla channels into Bangladeshi homes on a scale those films had never reached. In 2016, The Daily Star reported a survey conducted by Dhaka University's Department of Population Sciences involving more than 11,500 women across 11 districts. Of these women, 60\% watched Indian channels, a figure the newspaper's headline attributed to Star Jalsha alone \citep{dailystar2016}.

As the reach grew, the prestige fell. After Eid in 2014, Bangladeshi newspapers blamed the craze for a dress named after Pakhi, a character in the Star Jalsha serial \emph{Bojhena She Bojhena}, for deaths and a divorce. A writ petition sought to have Star Jalsha, Zee Bangla and Star Plus shut down \citep{dhakatribune2014pakhi}. A daily serial is not a classic film, so part of the change lies in the cultural products themselves. Yet the gesture being judged had not changed: a Bangladeshi woman adopting the style of a Kolkata screen heroine. What had once been a matter of aspiration had become a subject of ridicule. As one columnist noted, the ridicule fell mainly on the women who watched \citep{rayhana2014}, much as correction in speech falls hardest on those with the least power to refuse it.

In my reading, the comparison had also become less selective. Classic films had once been set against everyday life in Bangladesh; now daily serials about family life in West Bengal arrived in Bangladeshi homes every evening. Serials, too, offer a dramatised view of life, but they dwell on the everyday rather than the exceptional. In this comparison of everyday life on both sides, neither looked superior. In my observation, respect gave way to scrutiny. Research on intergroup contact helps explain why greater exposure did not lead to greater warmth. Contact generally reduces prejudice when groups meet as equals \citep{pettigrew2006}, yet this contact was unequal: Bangladeshi channels have long been difficult to watch in West Bengal \citep{bss2019}. Moreover, negative contact predicts an increase in prejudice more strongly than positive contact predicts a reduction in prejudice \citep{barlow2012}.

What interests me is how readily admiration for Kolkata's writers and actors once extended to the way people thought Bangla ought to sound. In speaking of reverence and disdain, I am describing prices in the linguistic market (Section~\ref{sec:strand-class}), not judging the films or serials.

For many younger Bangladeshis, the respect that older readers had for Kolkata's writers has given way to ridicule of contemporary prose from the city. A telling example is their response to the Kolkata newspaper \bn{আনন্দবাজার পত্রিকা}{Anondobazar Patrika}, particularly its practice of respelling even Bangladeshi proper names according to its own house style. The practice itself is not new; what has changed is how it is read. The cricketer whose name Bangladeshi newspapers spell \bn{সাকিব আল হাসান}{Sakib Al Hasan} appears in \bn{আনন্দবাজার পত্রিকা}{Anondobazar Patrika} as \bn{শাকিব আল হাসান}{Shakib Al Hasan}, as one of the newspaper's recent posts shows \citep{risingbd2024,anandabazar2026}. In my observation, names such as \bn{কিশওয়ার}{Kishwar} and \bn{মাহবুব}{Mahbub} have likewise appeared as \bn{কিশ্বর}{Kishbor} and \bn{মেহবুব}{Mehbub}.

Respelling names according to a house style is ordinary newspaper practice, and these spellings may follow different conventions for rendering Persian and Arabic names. The spelling \bn{শাকিব}{Shakib} may reflect the player's own English spelling, \emph{Shakib}, rendered back into Bangla, while \bn{মেহবুব}{Mehbub} resembles the Hindi and Urdu \emph{Mehboob}. If so, these spellings reflect two linguistic centres following different conventions rather than one centre correcting the other. That possibility does not weaken the point; it is the point. If the practice is innocent and unchanged, the difference lies in how readers perceive it.

Older readers, in my observation, took such corrections as a sign of an elder brother's affection. Many younger Bangladeshis, more confident culturally and economically and accustomed to seeing different linguistic standards around the world, read the same corrections as \bn{দাদাগিরি}{dadagiri}, or bossiness, as though even their names had to be corrected to conform to the standard. In terms of the linguistic market (Section~\ref{sec:strand-class}), the practice has retained its form but lost its price.

I do not share the mockery, nor do I see it as progress. Idolising a variety and mocking it are expressions of the same error: both judge a way of using Bangla by the social position of its speakers rather than by anything in the language itself. The ridicule is the old hierarchy with its direction reversed, not its end.

This account of the shift rests on my own observations and should be tested rather than assumed, for example by presenting readers of different generations with the same respellings and asking how they interpret them (Appendix~\ref{app:claims}).

I hear a related shift in attitudes towards the prescribed pronunciation itself. In the Bangladeshi settings I know, I have often heard listeners describe this pronunciation as artificial, theatrical, insincere or affected rather than refined, and I have seen it irritate them. These are their words about its use in everyday public life, not a judgement on the art of recitation, whose second history in Bangladesh I described in Section~\ref{sec:pronunciation}. My impression, which I cannot support with viewing data, is that cultural institutions have not made this pronunciation attractive to younger audiences.

Cultural exchange has not stopped, but it no longer runs in only one direction. Films now sometimes cross the border as remakes rather than in their original form. Chanchal Chowdhury's Bangladeshi film \bnt{মনপুরা}{Monpura}{named after a river island}, for example, was remade in Kolkata as \bnt{অচিন পাখি}{Achin Pakhi}{The unknown bird} \citep{dailystar2023}. Bangladeshi actors also work with Kolkata filmmakers. Chowdhury himself played Mrinal Sen in \emph{Padatik}, directed by Srijit Mukherji \citep{tbs2024padatik}. Mosharraf Karim went further. In Bratya Basu's \emph{Hubba} (2024), released in both countries on the same day, he played the title character, a gangster based on a real criminal from Hooghly in West Bengal. Bangladeshi reviewers praised his West Bengal accent, while the Kolkata press praised his performance \citep{tbs2024hubba,dailysun2024hubba}.

In \emph{Hubba}, I hear what that widening distance sounds like. Bangladeshi audiences know Karim for the colloquial Bangla of his television roles; in \emph{Hubba}, he adopted the colloquial speech of a West Bengal gangster. Neither conforms to the prescribed standard of its respective country, yet both have earned him praise. What audiences on both sides of the border seem to value is speech that belongs to a place and a person, rather than speech that conforms to a norm. The prescribed standard remains the voice of formal occasions (Section~\ref{sec:register}), but it is no longer the only measure of good Bangla.

What I no longer see is the shared literary attention of that earlier generation. Sunil Gangopadhyay, widely read in Bangladesh, is reported to have called Humayun Ahmed more popular than Saratchandra \citep{haque2012}. Sunil and Humayun both died in 2012 \citep{haque2012,businessstandard2012}, and in my observation no writers since then have commanded that kind of attention on both sides of the border. That does not mean that shared cultural attention has ceased: the films and actors described above sustain some of it in other forms. In my reading, though, they do not lend the prescribed norm the authority that a shared literature once lent it. Across the border, then, contact has grown while the authority of the norm has diminished. As the authority the norm drew from Kolkata's prestige weakens, the question is whether Bangladesh names its own norms with respect (Section~\ref{sec:ownstandard}), or leaves the gap to mockery.

\subsubsection{Political distance: when a variety becomes a label}
\label{sec:dist-political}

Political distance is of a different kind. It can grow even when the varieties themselves have hardly changed, because it concerns who is speaking rather than how they speak. Politics and social media platforms have done much to widen it. The tensions described in Section~\ref{sec:fitsnow} have made these exchanges less a matter of good faith. Research on social media elsewhere has found that posts about an opposing group attract more engagement than other posts \citep{rathje2021}, and in my observation these platforms have also carried the worst of the exchanges on both sides: mockery of Kolkata Bangla in Bangladesh is mirrored by insults from West Bengal directed at Bangladeshis, often from people seeking attention online.

In India, ``Bangladeshi'' has also become a label of suspicion \citep{altnews2025,thewire2026}. In my reading, this gives speakers in West Bengal a reason of their own to distinguish their Bangla from Bangladeshi Bangla, widening the distance from both sides. A difference of accent or vocabulary is then heard as a difference of nationality, and at times of religion, as the campaign described in Section~\ref{sec:fitsnow} shows.

\subsubsection{Functional distance: fewer occasions, other rewards}
\label{sec:dist-functional}

Functional distance concerns where people still need the prescribed form and what rewards its use brings. Within Bangladesh, the occasions for using it have become fewer in education, work and entertainment.

The narrowing begins at school. Bangladesh does not have one school system but several. Alongside the Bangla-medium schools following the national curriculum are Bangla-medium kindergartens outside any education board; two kinds of madrasa, the Alia madrasas under a government board and the Qawmi madrasas under their own private boards; an English version of the national curriculum; English-medium kindergartens; and schools that prepare pupils for British examinations or the International Baccalaureate. Bangla is taught as a subject in almost all of these settings, in some for a few years and in others up to the twelfth grade.

In my observation, the young people who come closest to the prescribed form have mostly attended Bangla-medium schools following the national curriculum or Alia madrasas. I often meet young people from other educational backgrounds who speak Bangla easily at home and with friends, yet, even after years of lessons, understand formal Bangla only in part, read it aloud haltingly and write it with difficulty. None of this means that they lack Bangla. It means that the prescribed form reaches them, if at all, as a school subject. Since many families who can afford it choose English-medium schooling, the prescribed form is not securely the language of the elite either (Section~\ref{sec:strand-class}).

The question of how Bangla is taught matters as much as where it is taught. Across the different kinds of classrooms I know, Bangla is taught more as a set of correct answers than as a language to use. Understanding spoken Bangla is seldom taught or tested. Free and creative writing has little place. As a result, pupils learn model answers by heart, reproduce them in examinations and leave school without the habit of writing Bangla of their own.

Most Bangladeshis speak the Bangla of their own region. So do most teachers I have heard in class. I do not hold that against them. Yet they mark their pupils' work by a different norm.

Outside school, children encounter formal Bangla mainly in print and on the news, and in my observation books and newspapers reach fewer homes than one might expect in a country of this size. A child often meets the prescribed form in corrections on the page without hearing it from anyone nearby, even the teacher. For me, the test of correction (Section~\ref{sec:pronunciation}) comes when a pupil answers in the very Bangla the teacher speaks. What does the teacher mark wrong?

Beyond the classroom, the domains in which people need the prescribed form have also narrowed. Government offices, the press, literature and public ceremonies use formal Bangla. In much of the rest of working life, English decides. In my observation, a job seeker without English is less likely to be hired or to advance once hired, however good their Bangla. Offices in which every employee and every client speaks Bangla keep their records and correspondence in English. The higher courts, medicine and engineering work largely in English, and meetings in which everyone present speaks Bangla are often held in English without any need.

The same pattern is visible in the public landscape of Dhaka: shop signs, advertisements and notices in much of the city are in English, and forms and documents usually include English alongside Bangla. A person can study, work and live comfortably in Bangladesh with little formal Bangla.

This asymmetry is also visible in what people find embarrassing. I have watched educated Bangladeshis agonise over a single misspelling in an English letter or a single mispronounced word in an English speech, yet depart from prescribed Bangla many times in a single conversation without a second thought. To say that someone speaks or writes excellent English is a form of praise; to say that someone speaks or writes excellent Bangla is seldom heard, and seldom felt to matter. I do not read this as disrespect for Bangla, since the same people honour the language martyrs every 21 February. I read it as a sign of where the rewards lie.

In terms of the linguistic market (Sections~\ref{sec:strand-class} and~\ref{sec:register}), English is the currency that buys income and standing, while prescribed Bangla is a currency that even the educated spend only in public. Correction in the name of the prescribed form therefore falls hardest on those with the least power to refuse it: the child in the classroom and the regional voice in public.

Entertainment tells a similar story. My impression is that Bangla screen culture has lost young viewers to other industries, even to Tamil and Telugu films (Appendix~\ref{app:claims}), so that the screen offers them fewer occasions to hear the prescribed form. Producers have only recently turned more strongly towards colloquial Bangladeshi Bangla, and this content continues to grow online. It is too early to say whether it will win back younger audiences.

Meanwhile, children encounter two other languages early. English carries the highest prestige in education \citep{imam2005}. Hindi reaches them through satellite television, films and cartoons. In 2013, the government removed the Hindi-dubbed cartoon \emph{Doraemon} from the air because of concern that children were speaking Hindi to each other instead of Bangla \citep{afp2013}. I think it is reasonable for a child to decide where to invest their effort when Bangla reaches them mainly as a correct form that nobody around them speaks, while English and Hindi reach them as languages of entertainment.

\subsubsection{Linguistic distance: where usage parts from the norm}
\label{sec:dist-linguistic}

Where everyday Bangla and the prescribed norm part company is often easy to hear. Whether the gap in pronunciation has widened over time is a question that could be investigated by comparing recordings from different periods. Another revealing source of evidence is what people now write and publish when left to their own devices, and how closely it follows the Bangla they speak.

What the norm counts as error is telling. Among the educated Bangladeshis I know, some letters and sounds are routinely not distinguished in speech or writing: \bn{ই}{hrosso i} and \bn{য়}{ontostho o}; \bn{উ}{hrosso u} and \bn{ও}{o}; \bn{গ}{go} and \bn{ঘ}{gho}; \bn{চ}{cho} and \bn{ছ}{chho}; \bn{জ}{borgio jo}, \bn{ঝ}{jho} and \bn{য}{ontostho jo}; \bn{প}{po} and \bn{ফ}{fo}; \bn{ণ}{murdhonno no} and \bn{ন}{donto no}; and \bn{শ}{talobbo sho}, \bn{ষ}{murdhonno sho} and \bn{স}{donto sho}.

As far as I can tell, these are not random slips. They occur where the spelling preserves a distinction that no living variety consistently pronounces (Section~\ref{sec:pronunciation}), where the speaker's own variety pronounces two letters alike, as many eastern varieties do with some aspirated and unaspirated consonants, or where the vowels of that variety differ from those of the standard. These patterns persist for years, even after schooling and correction, among people who otherwise read and write fluently.

This persistence is what one would expect if the prescribed forms were learned as rules laid over a different spoken system rather than as the sounds of the speaker's own language. It suggests that correction alone does not close the distance. It also confirms where a primer should direct its educational effort: towards spelling words aloud, letter by letter, as the primer's oral spelling does (Table~\ref{tab:spellex}), rather than towards correcting how a child speaks.

The distance becomes particularly visible when people write without being corrected: many no longer write in the prescribed form at all. Online, where colloquial Bangladeshi content is growing, a great deal of Bangla is written in Latin letters. Phonetic keyboards that convert Latin keystrokes into Bangla script are widely available, yet many young people I know find Bangla in its own script slower to read than in Latin letters. They write in Latin letters so that both writer and reader can follow with ease. In either script, what they write is the Bangla they speak, not the prescribed register.

Mixed writing has also entered print. In 2019, the comedian and YouTuber Raba Khan published a book whose title, \emph{\bno{বান্ধ}{Bandh}obi}, a female friend, is spelled half in Bangla script and half in Latin letters, and whose text mixes Bangla and English in what the press calls Banglish (Section~\ref{sec:pronunciation}), much as many Bangladeshis write online \citep{khan2019bandhobi,kazi2019}. One reviewer defended the book against both English-medium readers who disliked its English and self-appointed guardians of Bangla \citep{kazi2019}; another faulted its prose but defended the author's right to write in more than one language \citep{kalamder2019}. Whatever its literary merits, the book was written for readers who already write this way.

The court order of 2012 treated the mixing of English into Bangla as a distortion to be stopped (Section~\ref{sec:pronunciation}). I read the same signs differently. People write their own Bangla wherever they are free to do so, and the distance between that Bangla and the written norm may be part of what pushes their writing out of the Bangla script.

\subsubsection{What is widening, and why}
\label{sec:dist-why}

Taken together, the four distances bring into focus what I see widening above all: the distance between the prescribed norm and the people asked to use it. A pronunciation can lose its authority without changing a sound. The centre across the border commands less admiration, differences between varieties are increasingly heard as differences of nationality and faith, fewer occasions require or reward the prescribed form, and, when no one corrects them, people write the Bangla they speak. The mechanisms differ, but in my reading they reinforce one another: a norm that is less admired and less needed is easily left to the classroom, and a norm left to the classroom reaches people mainly as correction.

I see the insistence on the prescribed pronunciation as one of several reasons why some young Bangladeshis keep their distance from Bangla. The rewards associated with English, the spread of English-medium schooling, the way Bangla is taught, Hindi entertainment and digital media all pull in the same direction. How much each contributes is a question for empirical investigation (Section~\ref{sec:limits}).

The usual response to such signs is a call for more correction. I draw the opposite conclusion. A standard that most Bangladeshis do not speak at home, and that the most economically rewarding work increasingly does without, cannot be sustained through correction alone. Correction that marks a child's home speech as wrong only adds one more reason to leave written Bangla to others. If this continues, Bangla could become for many Bangladeshis what a regional variety already is: a language for speaking rather than for reading and writing.

My claim remains modest. The way the standard is prescribed is one contributing factor among several. A primer that avoids this approach is worth building even if the contribution of that factor turns out to be small. Nor is multilingual exposure itself the problem. Children can enjoy English and Hindi and still love Bangla. The sharper concern is that a literacy experience that stigmatises home speech may make Bangla less inviting than the content children already enjoy in other languages.

\section{Bangladeshi norms in a pluricentric Bangla}
\label{sec:ownstandard}

The distance described in Section~\ref{sec:standard} raises a broader question that a primer alone cannot answer: should Bangladesh name and codify spoken norms of its own, alongside the other established centres of Bangla? I regard this as a separate question of public language policy, not a condition for the primer to be useful.

My concern is with the relationship between living linguistic usage and the authority of public norms, and with the possibility of more than one legitimate centre within a shared language.
I deliberately speak of Bangladeshi norms within a pluricentric Bangla, or of Bangladeshi Standard Bangla in the sense of \citet{khan2010}, rather than of a standard of Bangladesh's own, because in Bangladesh that phrase also carries the contest between Bengali and Bangladeshi nationalism, which this proposal does not take up.

To explore this question, I first turn to Tagore's own reasoning about how a standard comes to be chosen (Section~\ref{sec:tagore-own}). I then consider how other languages with more than one centre have handled the same question (Section~\ref{sec:precedent}), set out why the question has become pressing, as the context stood in November 2026 (Section~\ref{sec:fitsnow}), and make the case itself, including its safeguards (Section~\ref{sec:casefor}).

\subsection{The poet who built the language: Tagore's own reasoning}
\label{sec:tagore-own}

Like many Bengalis, I have a deep admiration for Rabindranath Tagore, and not only for his devotional songs. I see him as having done for Bangla something comparable to what Dante did for Italian: he raised its literature while also helping to build the language itself. Through his prose, he brought everyday Bangla further into literature. Through his songs, he placed its rhythms in the ears of generations of Bengalis. His primer \bnt{সহজ পাঠ}{Shohoj Path}{Easy reading} still teaches children its letters. Few writers have shaped both a literature and a language so deeply.

In Section~\ref{sec:poets}, I examined the meanings and authority that others attached to Tagore. Here I honour him on his own terms, by returning to what he himself wrote about the language whose standard I question in this paper.

In 1938, Tagore published \bnt{বাংলাভাষা-পরিচয়}{Bangla bhasha porichoy}{An introduction to the Bangla language}, a short book written for general readers \citep{tagore1938}. In its preface, he referred to the living speech he sought to describe as \bnt{প্রাকৃত বাংলা}{prakrito Bangla}{vernacular Bangla}. He observed that, just as there had been many Prakrits in the age of Sanskrit, colloquial Bangla ``too has many forms in different parts of Bengal''\bnorig{প্রাকৃত বাংলারও নানা রূপ আছে বাংলার ভিন্ন ভিন্ন অংশে}. One of these forms, he noted, had come to serve as the language of modern literature (\citealp[preface]{tagore1938}).

From this acknowledgement of linguistic diversity, Tagore arrived at the same question I ask in this paper (\citealp[chs.~7, 10]{tagore1938}): ``which province's language shall we accept as the literary spoken language?''\bnorig{কোন্ প্রদেশের ভাষাকে সাহিত্যিক কথ্যভাষা বলে মেনে নেব}.

His answer was direct. Just as the dialect of Tuscany, ``for a particular reason''\bnorig{বিশেষ কারণে}, came to be regarded as the language of Italy, ``the language of the country around Kolkata''\bnorig{কলকাতা শহরের নিকটবর্তী চার দিকের ভাষা} had come to be regarded as the language of all Bengal. He judged that this one common language ``should be considered a blessing for Bengal''\bnorig{বাংলাদেশের কল্যাণের বিষয় বলেই মনে করা উচিত}. He did not say that the speech itself was superior. He treated it as the result of a particular history and valued it as a bond for a land whose ``history is a history of fragmentation''\bnorig{বাংলাদেশের ইতিহাস খণ্ডতার ইতিহাস}, held together above all by language.

Tagore's comparison with Tuscany invites the parallel with Dante. In \emph{De vulgari eloquentia}, Dante surveyed the spoken vernaculars of Italy in search of an illustrious vernacular fit for literature \citep{dante_dve}, and Tuscan later became the basis of standard Italian. \bnt{বাংলাভাষা-পরিচয়}{Bangla bhasha porichoy}{An introduction to the Bangla language} asks a similar question about which province's speech should be the literary spoken language.

Tagore's own wording also deserves closer examination. He wrote that the speech of the country around Kolkata had come to count as the language of all Bengal ``naturally''\bnorig{স্বভাবতই}. A few sentences later, after remarking that ``language does not always obey reason''\bnorig{ভাষা সব সময়ে যুক্তি মানে না}, he settled the matter for his book: ``the southern Bangla that is current in people's speech and in literature is what we will count as the Bangla language''\bnorig{যে দক্ষিণী বাংলা লোকমুখে এবং সাহিত্যে চলে যাচ্ছে তাকেই আমরা বাংলা ভাষা বলে গণ্য করব} (\citealp[ch.~10]{tagore1938}; my translation).

Even Tagore described the standard's origin as natural, which is precisely how a standard language ideology passes as common sense \citep{milroy2001}. His endorsement of the centre was therefore fuller than the preceding discussion suggests, which makes the ``both sides'' reading below more credible, not less.

At the same time, Tagore was not hostile to the speech of East Bengal. He recorded eastern forms as variants rather than errors (\citealp[chs.~10, 12]{tagore1938}). He placed the eastern \bnt{ল্যাখা}{lyakha}{written} beside the standard \bnt{লেখা}{lekha}{written}. He discussed the inherent vowel \bnt{অ}{ô}{the inherent vowel}, which elsewhere drifts towards \bnt{ও}{o}{the vowel o}, but ``in the tongue of East Bengal'' suffers no such fate\bnorig{পূর্ববঙ্গের রসনায় অকারের এ বিপদ ঘটে না}. He also noted that pronunciations in the east and north differ from those of the south and west ``not only in pronunciation but as opposites''\bnorig{কেবল যে উচ্চারণের পার্থক্য আছে তা নয়, বৈপরীত্যও লক্ষিত হয়}. No general rule of the tongue, he said, could decide between them.

He also observed, quite matter-of-factly, that ``the hand of East Bengal''\bnorig{পূর্ববঙ্গেরও হাত} had begun to shape the common language. The eastern \bnt{সাথে}{shathe}{with} was displacing his own region's \bnt{সঙ্গে}{shong-ge}{with}, ``however it may sound to the ear''\bnorig{কানে যেমনি লাগুক}, although, as he noted in the same chapter, ``we southerners'' used \bno{সাথে}{shathe} only in poetry, not in prose or in conversation\bnorig{আমরা দক্ষিণের লোকেরা ‘সাথে’ শব্দটা কবিতায় ছাড়া সাহিত্যে বা মুখের আলাপে ব্যবহার করি নে}.

Tagore was particularly direct about the role of educated people (\citealp[chs.~9--10]{tagore1938}). ``We of the writing and reading party,'' he wrote, ``have long cast the current language out of caste''\bnorig{আমরা লিখিয়ে-পড়িয়ের দলে চলতি ভাষাকে অনেককাল থেকে জাতে ঠেলেছি}. Whenever the current language entered the gathering of literature, he said, the doorkeeper would rush to chase it away. Living speech had also absorbed Persian and Arabic words ``without hesitation''\bnorig{অসংকোচে}. For me, his image of caste, written in 1938, captures in one phrase much of the history I trace in Section~\ref{sec:strand-class}.

Tagore observed that Persian and Arabic words find it hard to get a ``passport''\bnorig{পাসপোর্ট্‌} into the chaste language, while colloquial Bangla had digested them without hesitation and given them such hospitality that ``we have forgotten that they do not belong to the house''\bnorig{তারা এমন আতিথ্য পেয়েছে যে তারা যে ঘরের নয় সে কথা ভুলেই গেছি} (\citealp[ch.~10]{tagore1938}; my translation). There is something poignant about this metaphor. He wrote it in 1938; fourteen years later, a real passport system divided the speakers of the language (Section~\ref{sec:strand-border}).

Tagore hoped that the Sanskritised \bnt{সাধু ভাষা}{shadhu bhasha}{the chaste language} would give up its seat and rest ``in the historical graveyard''\bnorig{ঐতিহাসিক কবরস্থানে}. Immediately after that, he added, ``the graveyard will become a place of pilgrimage, and its memorial stone will be adorned''\bnorig{সেই কবরস্থান তীর্থস্থান হবে, এবং অলংকৃত হবে তার স্মৃতিশিলাপট}. He retired the older register with honour, not contempt.

What I take from Tagore above all is his way of settling a disagreement (\citealp[preface]{tagore1938}). He wrote that colloquial Bangla had not yet been fixed by settled rules. The differences in its usage would only gradually be codified through the collective work of many people. When usage differed, he proposed settling the question ``by the method of counting, that is, by a numerical comparison of what most people do''\bnorig{রাশীকরণের প্রণালীতে অর্থাৎ অধিকাংশ লোকের সাংখ্যিক তুলনায়}. In other words, his standard was meant to follow living speech rather than command it.

Tagore was writing in the context of an undivided Bengal whose economic and cultural centre was Kolkata. His \bnt{বাংলাদেশ}{Bangladesh}{the land of Bengal} meant the whole region, not the present-day country.

Reading Tagore in that historical context, I find him on both sides of the argument in Section~\ref{sec:standard}. He helped free living speech from an artificial literary register and welcomed contributions from the east. At the same time, he endorsed a standard with a particular regional centre. I think his own method points beyond the particular conclusion he reached. If disputed usage should be settled by counting what most people say, then the count in a Bangla world whose largest community of speakers now lives in Bangladesh would not look the same as it did in 1938.

This is my extension of Tagore's method, not a claim about Tagore's own politics. His preface does not say exactly whose usage would be counted; if he meant the users of the literary colloquial rather than all speakers, my extension changes the population counted as well as the count. He was writing about disputed usage in an undivided Bengal, not about national language policy after Partition. Majority usage also cannot decide every question of register, access or the legitimacy of minority varieties.

I therefore see the reform proposed in Section~\ref{sec:casefor} as an application of Tagore's method rather than a rejection of Tagore. His book leaves one question open: who decides which living speech becomes the standard, and what happens to the voices outside it? The primer answers that question only at the smallest scale, one family at a time.

What I borrow from Tagore is his method, not his authority. The dignity of a child's home speech does not depend on whether Tagore's method can be extended to present-day Bangladesh; his book is a bridge into the question, not a warrant for my answer.

The method can also be made more precise than a simple count of regions. Counting works at the level of individual features. One can count whether educated Bangladeshi speakers keep oral and nasal vowels apart, whether they distinguish \bno{ড়}{r} from \bno{র}{r}, or whether they pronounce \bno{ফ}{ph} as ``f'', without crowning Dhaka, Rajshahi or Kushtia. Counting features avoids simply moving the centre (Section~\ref{sec:casefor}) and accords with the phonetic description by \citet{khan2010,khan2014}. It still leaves us to decide whose speech enters the count.

Whose words would lose out if we counted? Applied within Bangladesh, a count would make \bn{পানি}{pani} and \bn{নানী}{nani} the norm, and Bangladeshi Hindu families who say \bn{জল}{jol} and \bn{দিদিমা}{didima} would then stand where Bangladeshi speech now stands relative to Kolkata (see Section~\ref{sec:family-example}).

Two different claims therefore need to remain distinct. A descriptive codification of public norms should attend to actual usage, and counts, corpora and surveys can serve it. The respect owed to a home variety, however, cannot depend on counts at all: a variety does not become worthy of a child's affection only when its speakers form a majority. A national norm can follow the majority; a first reader should still follow the family. This is why the primer fixes the alphabet and leaves the words open. Any present-day codification would also need criteria beyond numbers: actual use, intelligibility, access to education, geographic diversity, the recognition of minorities, and transparent governance.

\subsection{Precedents for more than one centre}\label{sec:precedent}

Other countries have faced a similar problem. One historical example is particularly useful here. Following independence, Americans continued to follow British usage for many years. Noah Webster argued that ``a national language is a band of national union'' and urged the country to ``establish a national language, as well as a national government'' \citep{webster1789,baron2008}. His spelling books and his \emph{American Dictionary of the English Language} helped establish an American standard in spelling and usage \citep{webster1828}.

Bangladesh has not made a comparable change to its prescribed pronunciation and usage. The inherited Nadia model still carries authority \citep{morshed_nd,khan2009}. In my view, the reasons are largely political. Where Webster saw in linguistic independence an assertion of national identity, many Bengalis under Pakistan had found in the defence of an inherited cultural tradition an assertion of their own (Section~\ref{sec:pronunciation}). The irony, as I see it, is that the struggle for political independence may itself have helped consolidate the authority of the inherited linguistic norm. I believe an older cultural vanguard has been unwilling to acknowledge the problem. I know of no study that tests either interpretation.

A national standard can also create exclusions of its own, as the ideology of standard English shows \citep{milroy2001}. What I take from Webster, therefore, is the independence of norms, not a new and singular form of correctness. A Bangladeshi norm should stand as one centre among several.

Webster provides a precedent for linguistic independence, but he also changed American spelling, which is precisely the layer this paper seeks to keep shared. For a shared alphabet alongside a plural spoken language, closer precedents exist. Norway has no official spoken standard. As early as 1878 its parliament resolved that teaching should be given, as far as possible, in the children's own spoken language, and its Education Act of 1998 let pupils and teachers choose their own spoken variety while asking teachers to take the pupils' speech into account as far as possible \citep{haugen1966book,norway1998}. Norway is also a caution, because its written standard split in two, Bokmål and Nynorsk.

In German-speaking Switzerland, one of Ferguson's own cases of diglossia \citep{ferguson1959}, the dialects carry prestige in everyday life, and Standard German is learned at school as an addition.

Spanish and Portuguese each maintain a shared orthography alongside several national norms of pronunciation. Pan-Hispanic norms treat Latin American features such as \emph{seseo} as fully standard \citep{rae_dpd2005}, and Brazil, the larger community, keeps pronunciation norms of its own, even though it negotiated a largely shared spelling with Portugal in the Orthographic Agreement of 1990 \citep{goncalves2020}.

Italy illustrates the cost of a distant standard. On Tullio De Mauro's well-known estimate, only about 2.5\% of Italians spoke the Florentine-based standard at unification, and the schooling and television that later made it everyone's language also helped the dialects decline \citep{demauro1963}. That trade-off is exactly what the principle of sequence tries to manage (Section~\ref{sec:casefor}).

The cautionary cases are Hindi and Urdu, and Serbo-Croatian, where varieties bound to religion and nation drifted apart in their formal registers and even in their scripts. The Declaration on the Common Language of 2017 describes Bosnian, Croatian, Montenegrin and Serbian as one language with several centres \citep{declaration2017}. It offers a modern expression of the ideal I defend for Bangla: a shared script, a shared literature, and an explicit commitment to plural centres.

Bangladesh has had written norms of its own only since 1992, and only in a limited form. The Bangla Academy publishes its own rules for standard spelling, \bnt{প্রমিত বাংলা বানানের নিয়ম}{Promito Bangla bananer niyom}{Rules for standard Bangla spelling} \citep{banglaacademy2012}, distinct from those of the Paschimbanga Bangla Akademi in Kolkata. My main criticism is that the Academy has adopted the same approach to spelling that I criticise in relation to pronunciation in Section~\ref{sec:standard}: a norm decided from above and imposed as a correction, without research into how people actually write or how they might respond to such changes. Tagore's own method, by contrast, would have started from usage (Section~\ref{sec:tagore-own}).

The public response illustrates the cost of this approach. When the Academy's rules changed the familiar \bn{ঈদ}{Eid} to \bn{ইদ}{Id}, and its dictionary listed \bn{গরু}{goru} only as \bn{গোরু}{gōru}, the new spellings were widely debated and often mocked, particularly on social media \citep{bhattacharja2017,shekhar2020}. In 2025, the Academy returned to \bno{ঈদ}{Eid}, but this decision, too, came from above: it was announced by a government adviser \citep{jugantor2025}.

Both spellings of the word for cow coexist in my own primer. A child can earn praise for choosing \bn{গরু}{goru} in the picture-and-word game (Figure~\ref{fig:game-correct}) and encounter \bn{গোরু}{gōru} in Tagore's poem (Figure~\ref{fig:rhyme-card}).

In spelling, Bangladesh has therefore begun to follow Webster's precedent, but by decree rather than by consent. This is precisely the risk I raise in Section~\ref{sec:casefor} concerning the development of any Bangladeshi norm. What remains entirely unchanged is the norm of pronunciation.

East Bengal also has its own tradition of linguistic scholarship. Muhammad Shahidullah, the linguist most associated with the case for Bangla as a state language of Pakistan, served as chief editor of a dictionary of regional Bangla compiled in Dhaka in the 1960s \citep{azam2026}. Recording regional speech with scholarly care, rather than correcting it, is part of Bangladesh's own tradition.

\subsection{Why the question has become pressing}\label{sec:fitsnow}

This subsection describes the political and social context as it stood on 30 November 2026. Its purpose is to explain the urgency I perceive, rather than to provide evidence of measured linguistic change, and the design argument of this paper does not depend on my reading of these events or on my forecast. I try to distinguish reported facts, legal findings, public rhetoric and my own inference. The principle underlying this discussion applies equally across parties, nations and religions: no one's way of speaking should be used to question their citizenship, loyalty or faith.

Webster linked the recognition of linguistic norms to the independence of a new nation that still took its linguistic norms from an older centre. I think Bangladesh now faces a comparable question, and more sharply than at any time since 1971, because Bangla has again become a political instrument on both sides of the border (Section~\ref{sec:divides}), while relations between Bangladesh and India have deteriorated since Sheikh Hasina fled to India in August 2024. Her departure followed weeks of student-led protests. Her Awami League government sought to suppress the protests through increasingly violent means. The UN human rights office estimates that as many as 1,400 people may have been killed between 1 July and 15 August 2024, most of them shot by security forces \citep{ohchr2025}.

The gravest development concerns people, not labels. From May 2025, several right-wing Bharatiya Janata Party (BJP)-run Indian states began rounding up Bengali-speaking Muslim migrant workers as suspected illegal immigrants, and hundreds were expelled to Bangladesh without due process, including Indian citizens \citep{hrw2025}. In June 2026, Human Rights Watch reported that West Bengal's new chief minister said his government had forced nearly 5,000 people to leave, and it described a family holding Indian identity cards whom the police handed to the border force to be pushed into Bangladesh, and who were allowed back only after three days stranded at the border \citep{hrw2026}. Whatever label is put on their speech, such people retain their rights.

The dispute also extended to the name of the language itself. In August 2025, a Delhi Police officer investigating eight people suspected of living illegally in India asked West Bengal's Banga Bhavan in Delhi for ``an official translator/interpreter proficient in Bangladeshi national language'' to translate their identity documents. West Bengal's ruling party at the time denounced the wording as an insult to Bangla \citep{bhaumik2025}.

Amit Malviya, head of the BJP's information technology cell and its co-in-charge for West Bengal, defended the letter on X \citep{altnews2025}. He argued that Mamata Banerjee, then chief minister of West Bengal, should be held accountable, ``perhaps even under the National Security Act'', for inciting linguistic conflict. He justified the use of the term as follows:

\begin{quote}
``Delhi Police is absolutely right in referring to the language as Bangladeshi in the context of identifying infiltrators. The term is being used to describe a set of dialects, syntax, and speech patterns that are distinctly different from the Bangla spoken in India. The official language of Bangladesh is not only phonologically different, but also includes dialects like Sylheti that are nearly incomprehensible to Indian Bengalis. There is, in fact, no language called `Bengali' that neatly covers all these variants. `Bengali' denotes ethnicity, not linguistic uniformity. So when the Delhi Police uses `Bangladeshi language,' it is a shorthand for the linguistic markers used to profile illegal immigrants from Bangladesh, not a commentary on Bengali as spoken in West Bengal.'' \citep{ani2025}
\end{quote}

An Indian fact-checker responded to Malviya's claims point by point \citep{altnews2025}. The police letter concerned written documents, for which the Bangla script and spelling conventions are shared. The differences in pronunciation that Malviya invoked were therefore irrelevant to the translation request. Regional varieties that speakers from distant regions find difficult to understand exist in every widely spoken language, and Bangla has long formed such a continuum of regional varieties (Section~\ref{sec:divides}).

More importantly, Sylheti is not spoken exclusively in Bangladesh. It is the language of many Bengalis in Assam's Barak Valley and northern Tripura. Kanad Purkayastha, a member of Malviya's own party and the BJP's Rajya Sabha member from Silchar, reminded him that ``at least 50 Lakh [5 million] Sylheti-speaking Bengalis reside in India, with the Barak valley alone having a majority population of Sylheti speakers'' \citep{altnews2025}.

It was in Silchar that eleven people died for Bangla in 1961, among them Kamala Bhattacharya, a sixteen-year-old born in the Sylhet district (Section~\ref{sec:divides}). In my reading, Malviya's argument turns the speech of the very people who gave their blood for Bangla into a marker of foreignness. The linguistic status of Sylheti is itself contested, and I do not attempt to settle that question in this paper (Section~\ref{sec:intro}). An Indian columnist traced the label to an older elite disdain for the Bangla spoken by ordinary people, often Muslims and members of lower castes. The columnist even granted Malviya that Sylheti is not simply the same as Bengali, yet insisted that its speakers ``deserve voting and citizenship rights for being Sylheti'' \citep{gupta2025}. However Sylheti is classified, its linguistic status cannot determine who belongs.

The very linguistic differences that I argue a primer should respect had become grounds for suspicion. The dividing line in this dispute runs between pluralists and profilers, not between the two countries.

A dispute of a different order arose in Bangladesh a month after the 2024 uprising. Abdullahil Amaan Azmi demanded a new national anthem and called \bn{আমার সোনার বাংলা}{amar shonar Bangla} ``imposed on us by India in 1971'' \citep{pti2024}. His father, Ghulam Azam, once headed Jamaat-e-Islami and actively supported Pakistan in 1971 \citetext{\citealp[p.~169]{nasr1994}; \citealp{hossain2004}}. Azmi, a former army brigadier general, had himself been forcibly disappeared under Hasina's government, held in a secret prison for almost eight years and released the day after she fled to India \citep{hasan2024aynaghar}. He made the demand at a press conference where he also spoke about his captivity, which he blamed on his outspokenness against India \citep{dhakatribune2024azmi}. To him, then, replacing the anthem was also part of a break with India's influence and with the government that had held him. The demand did not become policy: the interim government's religious affairs adviser, A. F. M. Khalid Hossain, said that there was no plan to change the national anthem \citep{pti2024}. One columnist argued that the poet's religion, although rarely named openly, lay beneath such objections \citep{shanto2024}.

The political landscape changed on both sides of the border in 2026. West Bengal elected its first government led by the right-wing Bharatiya Janata Party (BJP), with 207 of 294 seats as reported in May 2026, and analysts attributed the result partly to Hindu consolidation and religious polarisation \citep{sen2026}.

In Bangladesh, the first election after the uprising, held in February 2026, gave the centre-right Bangladesh Nationalist Party a two-thirds majority, and the right-wing Jamaat-e-Islami won a record 68 seats and became the main opposition for the first time, as reported that month \citep{shamim2026,roychaudhury2026,bss2026,chowdhury2026}. The Awami League could not participate. On 12 May 2025, the interim government had banned its activities under the amended Anti-Terrorism Act, and the Election Commission had suspended the party's registration; in April 2026, Parliament gave the amended act permanent effect \citep{idea2025}.

Language and Bengali identity also became part of the election campaign of Suvendu Adhikari in West Bengal. In January 2026, while he was Leader of the Opposition, he said of the governing Trinamool Congress and its leader, Chief Minister Mamata Banerjee:

\begin{quote}
``They are speaking about Bengalis and Bengali language. [\ldots] Bengali terms have been changed in their school education. They are attempting to bring in Arabic culture. Just like it is happening in Bangladesh.'' \citep{ani2026a}
\end{quote}

It is a serious charge: it concerns what children are taught at school. In my reading, it echoes the older mockery of Nazrul's Persian and Arabic vocabulary (Section~\ref{sec:poets}), and it runs against Tagore's own acceptance of such words in living Bangla (Section~\ref{sec:tagore-own}).

On polling day, Adhikari dismissed a crowd of Trinamool supporters by saying, ``They are all Bangladeshi Muslims'' \citep{ani2026b}, and an investigation by The Wire reported that his campaign repeatedly used ``Bangladeshi'' as a slur \citep{thewire2026}. In May 2026, he became West Bengal's first BJP chief minister \citep{prothomalo2026}. Within a week, while threatening people he accused of post-election violence, he called \bnt{জয় বাংলা}{Joy Bangla}{Victory to Bengal} ``Bangladesh's slogan'', \bn{বাংলাদেশের শ্লোগান}{Bangladesher slogan} in his words \citep{jugantor2026}.

His government later made Bangla compulsory in state administration \citep{theprint2026}.

That last decision captures my argument in miniature. A government that makes Bangla compulsory in its administration while some of its leaders portray eastern speech as foreign is not choosing Bangla over another language; it is choosing which Bangla. When the order was announced, the Kolkata linguist Pabitra Sarkar raised precisely this question: which form of Bengali would be used, the formal \bn{সাধু}{shadhu} or the colloquial \bn{চলিত}{cholito}? He added that the transition could not happen quickly and that government employees would need training \citep{theweek2026}.

In schools, the same government has begun to answer the question of which Bangla. As chief minister, Adhikari returned to the charge, citing examples from textbooks under the previous government: ``Mother was referred to as `Amma' and not `Ma'. Similarly, the sky was referred to as `Asman' and not `Akash'. Bengali language was distorted in a planned manner'' \citep{ians2026syllabus}. His government's syllabus committee has since proposed replacing \bn{পানি}{pani} with \bn{জল}{jol} in school textbooks \citep{careers3602026}. Its chairman, Debashis Chatterjee, explained that ``the term `pani' is an Arabic word, and so is Abbu and Ammu'', that visionaries and reformers such as Vidyasagar, Vivekananda and Nazrul had used \bn{জল}{jol}, and that ``the torch-bearers of Bengal never used such Arabic words'' \citep{careers3602026}.

Had \bn{পানি}{pani} come from Arabic and had none of these great Bengalis ever used it, it would be no less Bangla on a child's lips and no less at home in that child's textbook.

As it happens, \bn{পানি}{pani} descends through Prakrit from the Sanskrit \emph{p\={a}n\={\i}ya}, meaning `water' \citep[no.~8082]{turner1966}. And Nazrul used both words. One of his songs opens with \bnt{এই সুন্দর ফুল সুন্দর ফল মিঠা নদীর পানি}{Ei shundor ful shundor fol mitha nodir pani}{These beautiful flowers, beautiful fruits, the sweet water of the river}. The very next song in the same collection opens with \bnt{একেলা গৌরী জলকে চলে গঙ্গাতীর}{Ekela gouri jolke chole Gongatir}{A young woman goes alone to the banks of the Ganges to fetch water} \citep[pp.~12, 14]{nazrul2019}.

In my reading, as with the ``Bangladeshi language'' of the Delhi Police letter, the label follows the speakers, not the word. Which Bangla, and whose, has now become a public question on both sides of the border.

For me, Bangla belongs equally to those who say \bn{পানি}{pani} and to those who say \bn{জল}{jol}, just as both words flow freely through the rhymes of my primer (Section~\ref{sec:recitations}).

I see these developments, taken together, as the newest form of the knot described in Section~\ref{sec:knot}. Only time will show what they mean for the two Banglas. My fear, which is a forecast rather than a finding, is that they will widen the distance between them, and make the recognition of Bangladeshi norms both more necessary and harder to discuss.

\subsection{The case for recognising Bangladeshi norms}\label{sec:casefor}

The developments discussed above do not show that Bangladeshi and Indian Bangla are different languages. They show how differences within one language can be turned against people. My answer is to name those differences at home with respect, as features of different varieties of one language, rather than leave them to be named with suspicion.

This brings the public-language question back to the child. It is why local forms in a primer matter in Bangladesh as much as they do abroad. A child who first meets the letters through the Bangla of home, through its sounds, words and voices, meets Bangla as something that already belongs to them. My argument concerns the pronunciation and register of the standard and the ways in which they are enforced. It does not concern the shared alphabet or the conventional spelling of words, which the primer's ready-made content follows (Section~\ref{sec:fixed}).

I want to say this as plainly as I can: naming a difference with respect is the opposite of using it as a test of nationality. Bangla's varieties do not stop at the border. The 1947 line itself cut the old Nadia district in two (Section~\ref{sec:standard}). Eastern linguistic features are Bengali features, spoken in India by the descendants of East Bengali refugees in Kolkata and across West Bengal, by Sylheti speakers in Assam's Barak Valley, where people died for Bangla in 1961 (Section~\ref{sec:divides}), and in Tripura.

The expulsions described in Section~\ref{sec:fitsnow} caught Indian citizens too. No feature of anyone's Bangla is evidence of their citizenship. The norm I propose would describe the educated usage of Bangladesh's speakers as one centre of the same language, the Bangladeshi Standard Bangla that \citet{khan2010} describes, not a ``Bangladeshi language'' (Section~\ref{sec:fitsnow}). It would lend no support to profiling people on the basis of how they speak. My concern is not which community owns Bangla, but whether any institution uses a particular way of speaking to diminish another person's dignity, belonging or rights.

For the standard itself, I would go further, but not by transferring its centre to another single region. One option would be to revise it towards a Bangladeshi regional variety such as Rajshahi or Kushtia. I do not think this solves the problem. It would simply move the authority that this paper questions from one place to another.

A pluricentric arrangement is more consistent with the argument of this paper. Bangladesh could have explicit norms codified from the way educated Bangladeshis actually speak, close to the Bangladeshi spoken standard already described by phoneticians \citep{khan2010}. Those norms could stand alongside the Kolkata-centred norms, while regional and family varieties remained legitimate.

The relationship between the family scale and the national scale can be understood in terms of three layers.

\begin{enumerate}
    \item A shared written infrastructure: common letters, a common order and broadly shared spelling.

    \item The public norms: explicitly recognised Bangladeshi and Indian centres, each with its own regional and genre variation.

    \item The varieties of homes and communities, legitimate starting points and lasting forms rather than temporary errors to be discarded.
\end{enumerate}

The commitment that holds these three layers together is that no layer may justify shaming the layer below it. A national codification would then widen the set of recognised public resources rather than draw a new boundary of respectability.

Five principles would make such a norm concrete and protect regional speakers:

\begin{enumerate}
    \item It would be codified by counting features of educated Bangladeshi speech, not by naming a model region (Section~\ref{sec:tagore-own}).

    \item It would accept ranges of variation rather than single correct forms.

    \item It would come with an explicit rule that teachers in the early grades do not correct children's spoken variety, as in Norway (Section~\ref{sec:precedent}).

    \item It would be described again, periodically, as usage changes.

    \item It would state that no feature of any variety is a marker of nationality.
\end{enumerate}

The scope of this proposal would also be narrower than Webster's. Bangladesh does not need to start from scratch: institutions such as the Bangla Academy already exist, and the Academy publishes its own spelling rules (Section~\ref{sec:precedent}). What I propose, however, is a different approach to codification, grounded in systematic surveys of actual usage and broad public consultation, so that norms are established by consent rather than decree. Much of the new work for the Academy would lie in pronunciation, particularly in its use in teaching, broadcasting and performance, and in how teachers respond to children's speech. The same approach should guide the recognition of vocabulary in common use and the adoption of new technical terms.

A proposal for linguistic pluralism of this kind has to apply its own principles inward. ``The way educated Bangladeshis actually speak'' is not a neutral phrase: it moves authority towards educated, largely urban and Dhaka-centred speech, which is the class axis of my own second strand. A Bangladeshi norm taught as a correction would reproduce the harm one level down, for a child in Sylhet, Chattogram, Noakhali or Rangpur whose speech may be further from Dhaka than Dhaka is from Kolkata.

That is why the norm must be descriptive, plural and non-punitive, and why the families of the third layer, not the authors of the second, decide what a child hears first. Who would describe such norms, and how regional, rural, minority and non-elite speakers would take part, are questions for a participatory process whose design lies beyond the scope of this paper.

It is equally important to recognise that neither Bengal is uniform: West Bengal has its own regional and social variation, and pluricentricity should not stop at the international border.

The same principle must extend beyond Bangla itself. Bangla was the language that Pakistan tried to subordinate between 1948 and 1952, but inside Bangladesh it is the dominant language for speakers of Chakma, Marma, Tripura, Garo, Sadri, Santali and other languages, and for Urdu-speaking Bangladeshis \citep{vanschendel2023}.

Bangladesh has a precedent of its own for putting the home language first. In 2016 the government announced pre-primary books in Chakma, Marma, Tripura, Sadri and Garo \citep{dailystar2016b}, and since 2017 children of these communities have received them, with the plan that they learn in their mother tongue up to Class II and add Bangla from Class III \citep{chiran2020}. Reporting in 2020, however, found the effort faltering for want of trained teachers \citep{chiran2020}, so it is a precedent of policy, not yet of success. International evidence points in the same direction: children learn best when they begin in a language they understand \citep{unesco_gem2016}.

Recognition for regional Bangla must not come at the expense of these languages and scripts. The principle of this paper, addition rather than correction, applies to them first of all.

Many languages already recognise more than one national centre of norms \citep{clyne1992}. English has done so since Webster. In my reading, Tagore's own method points in the same direction. He proposed settling disputed usage by counting what most people actually say (Section~\ref{sec:tagore-own}).

Without some such revision, I expect the prescribed standard to become still more remote from the people who are asked to speak it. Its core may continue to shrink while the language around it changes. These are observations and an argument, not measurements. Section~\ref{sec:limits} sets out the evidence that would be needed to test them.

I want to close this argument with hope rather than alarm. Tagore valued the common language as a bond for a land whose history was one of fragmentation, and admired the hospitality with which living Bangla had welcomed Persian and Arabic words (Section~\ref{sec:tagore-own}). I hope its standard can extend the same hospitality to its speakers, from Kolkata and Dhaka to the many communities beyond both. I believe that recognising Bangladeshi norms within a pluricentric Bangla will strengthen, rather than diminish, our shared inheritance. Above all, I hope that every child, whether saying \bn{পানি}{pani} or \bn{জল}{jol} at home or learning Bangla as an additional language, can discover its literature (Section~\ref{sec:recitations}) and culture without leaving the language of their family behind. For me, that is the promise of a shared alphabet and a plural language: drawing strength not from how alike its speakers sound, but from how much they can share while remaining themselves. The primer is my own small step in that direction.

\clearpage

\section{Design and features of the primer}
\label{sec:tool}

\begin{figure}[tbp]
  \centering
  \includegraphics[width=\textwidth]{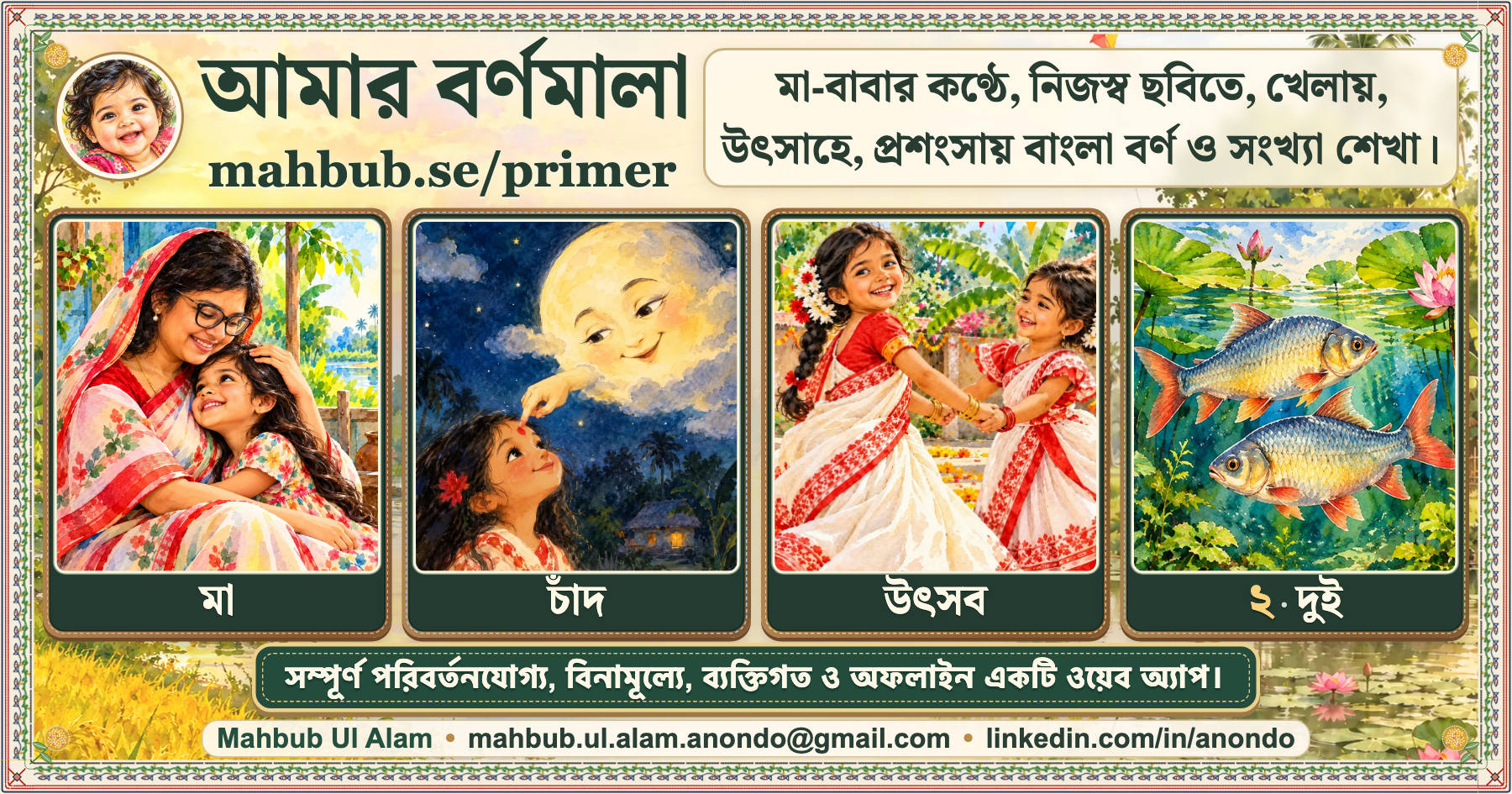}
  \caption{The card that appears when the primer's link (\href{https://mahbub.se/primer/}{https://mahbub.se/primer/}) is shared. It shows four of the ready-made cards, \bnt{মা}{ma}{mother}, \bnt{চাঁদ}{chand}{moon}, \bnt{উৎসব}{utshob}{festival} and \bnt{দুই}{dui}{two}, framed by a \bnt{নকশী কাঁথা}{nokshi katha}{an embroidered quilt of Bengal, made from layers of old saris} border. The two lines introduce the primer as a way to learn Bangla letters and numbers in the parents' voices, with one's own pictures, through play, encouragement and praise, and describe it as a fully customisable, free, private and offline web app.}
  \label{fig:ogcard}
  \end{figure}

I designed \bnt{আমার বর্ণমালা}{Amar Bornomala}{My Bangla Alphabet} around an idea that runs through the preceding discussion: we can share an alphabet while allowing each family to choose the speech and the world through which a child learns it. I offer the Bangladeshi standard as a starting point rather than a requirement.

The primer is freely available as a web app at \href{https://mahbub.se/primer/}{mahbub.se/primer} (Figure~\ref{fig:ogcard}). Table~\ref{tab:release} gives an overview of its content and features.

\begin{table}[tbp]
  \centering
  \small
  \caption{The primer in figures.}
  \label{tab:release}
  \begin{tabular}{@{}p{0.24\textwidth}p{0.7\textwidth}@{}}
    \toprule
    Letters & 50: 11 vowels and 39 consonants and signs, each with its traditional spoken name \\
    Word cards & 101 ready-made, one to three per letter, each with a painting, the spoken word, a recorded spelling and an English meaning \\
    Number cards & 101, from \bno{০}{0} (zero) to \bno{১০০}{100} (one hundred); zero never appears in a game \\
    Rhymes & 10 rhymes comprising 52 illustrated verse cards (109 lines), each with a ready-made recitation; families can add their own rhymes and customise the order of the entire collection \\
    Parts of a spelling & 10 vowel signs, the \bn{হসন্ত}{hoshonto}, 7 joined forms (\bn{ফলা}{fola}), the \bn{রেফ}{ref}, 2 optional connectors and 15 punctuation marks; the menu lists 57 conjuncts with example words \\
    Games & Five kinds: listening for a vowel or a consonant, picture and word, listening for a number, letters and numbers mixed, and counting; the consonant games have nine levels and a final level, and the two number games ten levels and a final level \\
    Ready-made phrases & 4 game prompts, 15 cheers for right answers, 15 phrases for wrong answers and 10 lines of praise. Families can reword and record all 44 \\
    Settings & Seven sections: \bnt{সাজাই}{shajai}{arrange}, \bnt{কার্ড}{kard}{cards}, \bnt{ছড়া}{chhora}{rhymes}, \bnt{কণ্ঠ}{kontho}{voice}, \bnt{খেলা}{khela}{games}, \bnt{ব্যাকআপ}{byakap}{backup}, \bnt{স্লেট}{slet}{slate} \\
    Offline copy & 859 picture, sound and font files, about 91.3 MB, downloaded once; later updates fetch only the files that changed \\
    \bottomrule
  \end{tabular}
\end{table}

\clearpage

\paragraph{Design principles.}

Seven principles guide my design:

\begin{itemize}
  \item the alphabet, its order and the rules of oral spelling remain fixed, while everything around them can change;
  \item I favour starting with the speech of home and adding the standard later, but the family chooses the order;
  \item the family's data stays on its own device;
  \item no advertising, tracking or engagement loops;
  \item AI-made defaults are placeholders, not authorities;
  \item the ability to replace content does not remove the need for varied defaults;
  \item the primer is a first reader and may also become a keepsake.
\end{itemize}

I designed the primer for young children who are not yet reading, with an adult beside them. I set the pace of the ready-made voices with a three-year-old listener in mind (Section~\ref{sec:ai-voices}). The paediatric guidance I draw on concerns children aged two to five (Section~\ref{sec:offline}).

The ready-made content draws on everyday Bangladeshi Bangla. I produced its voices and illustrations using AI tools (Section~\ref{sec:ai}). Together, they give the primer an initial linguistic and visual character from which each family can make it its own.

Other Bangla alphabet apps exist, including research prototypes such as an augmented-reality alphabet app \citep{motahar2018}. Although I have not surveyed them systematically, I know of none that gives families the same freedom to replace words, pictures and voices while retaining a shared alphabet.

Sections~\ref{sec:child} and~\ref{sec:rhymes} describe the primer as a child and an adult encounter it, while Section~\ref{sec:custom} explores the possibilities for making it their own.

\subsection{The learning interface: cards and navigation}
\label{sec:child}

\subsubsection{The welcome page and the about page}
\label{sec:welcome-and-about}

\begin{figure}[htbp]
  \centering
  \includegraphics[width=0.6\textwidth]{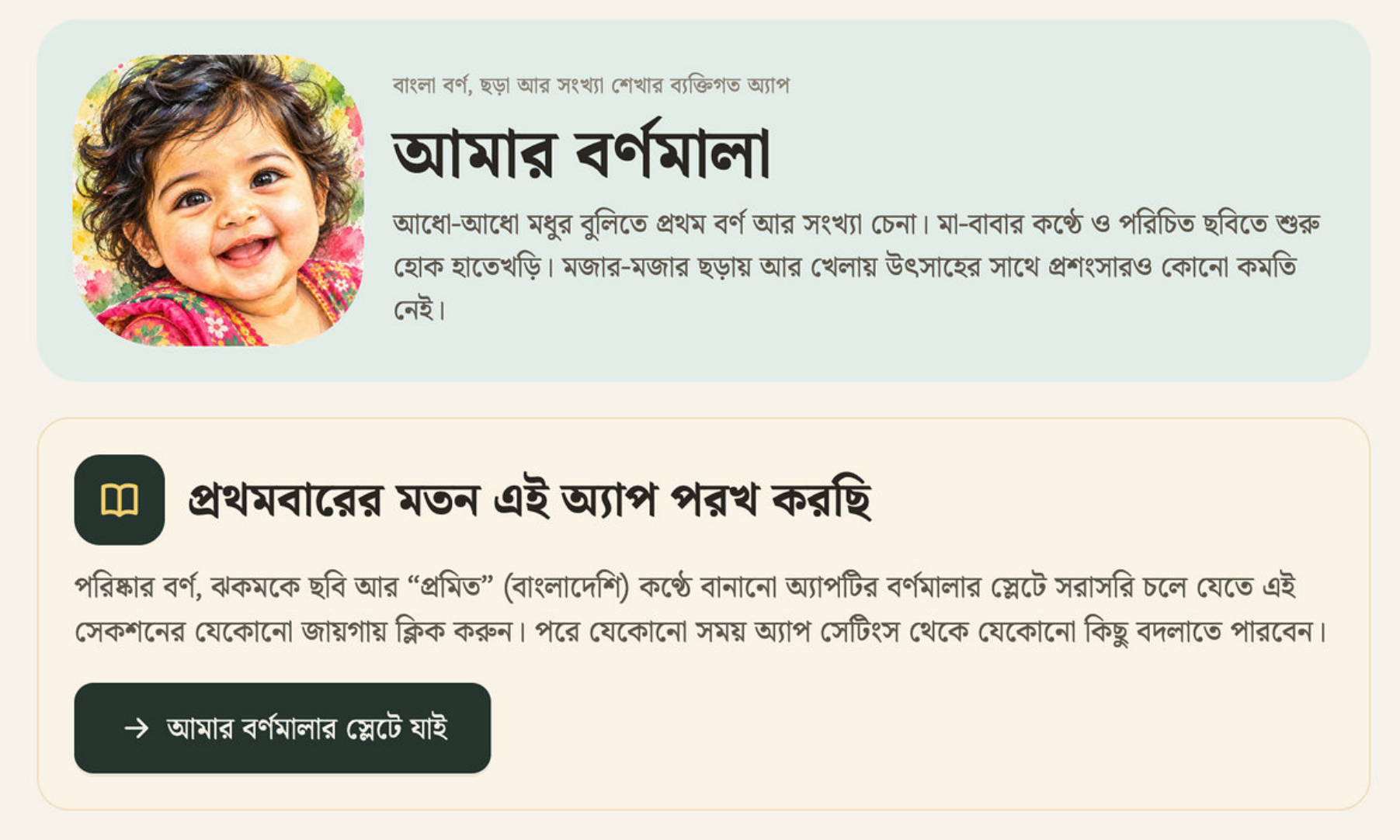}
  \caption{The welcome page as a new visitor first sees it. A watercolour portrait of a smiling child accompanies the name \bnt{আমার বর্ণমালা}{Amar Bornomala}{My Bangla Alphabet} and its description, \bnt{বাংলা বর্ণ, ছড়া আর সংখ্যা শেখার ব্যক্তিগত অ্যাপ}{Bangla borno, chhora ar shongkha shekhar byaktigoto ap}{a private app for learning Bangla letters, rhymes and numbers}. The introductory text reads: ``Getting to know the first letters and numbers in sweet baby talk. Let the `\bn{হাতেখড়ি}{hatekhori}' begin in the parents' voices and with familiar pictures. In fun rhymes and games, there is encouragement and no shortage of praise.'' \bn{হাতেখড়ি}{hatekhori}, literally `chalk in the hand', is the tradition of a child's first lesson in writing, echoed in the primer's chalk-and-slate design. The first of two choices below, \bnt{প্রথমবারের মতন এই অ্যাপ পরখ করছি}{prothombarer moton ei ap porokh korchhi}{trying this app for the first time}, invites families straight to the alphabet slate, with clear letters, bright pictures and a `standard' (Bangladeshi) voice, reassuring them that they can personalise it at any time. The quotation marks around `standard' are retained from the original. The invitation ends with the button \bnt{আমার বর্ণমালার স্লেটে যাই}{amar bornomalar slete jai}{go to the slate of My Bangla Alphabet}.}
  \label{fig:welcome}
\end{figure}

The welcome page introduces the primer through its name, main picture and a few words about what I hope it will bring to a child's first encounter with Bangla letters, rhymes and numbers (Figure~\ref{fig:welcome}). I wanted families to be able to explore the primer without having to make decisions about its content beforehand. They can go directly to the slate (Section~\ref{sec:slate}) or begin making the primer their own (Section~\ref{sec:custom}).

\begin{figure}[tbp]
  \centering
  \includegraphics[width=.96\textwidth]{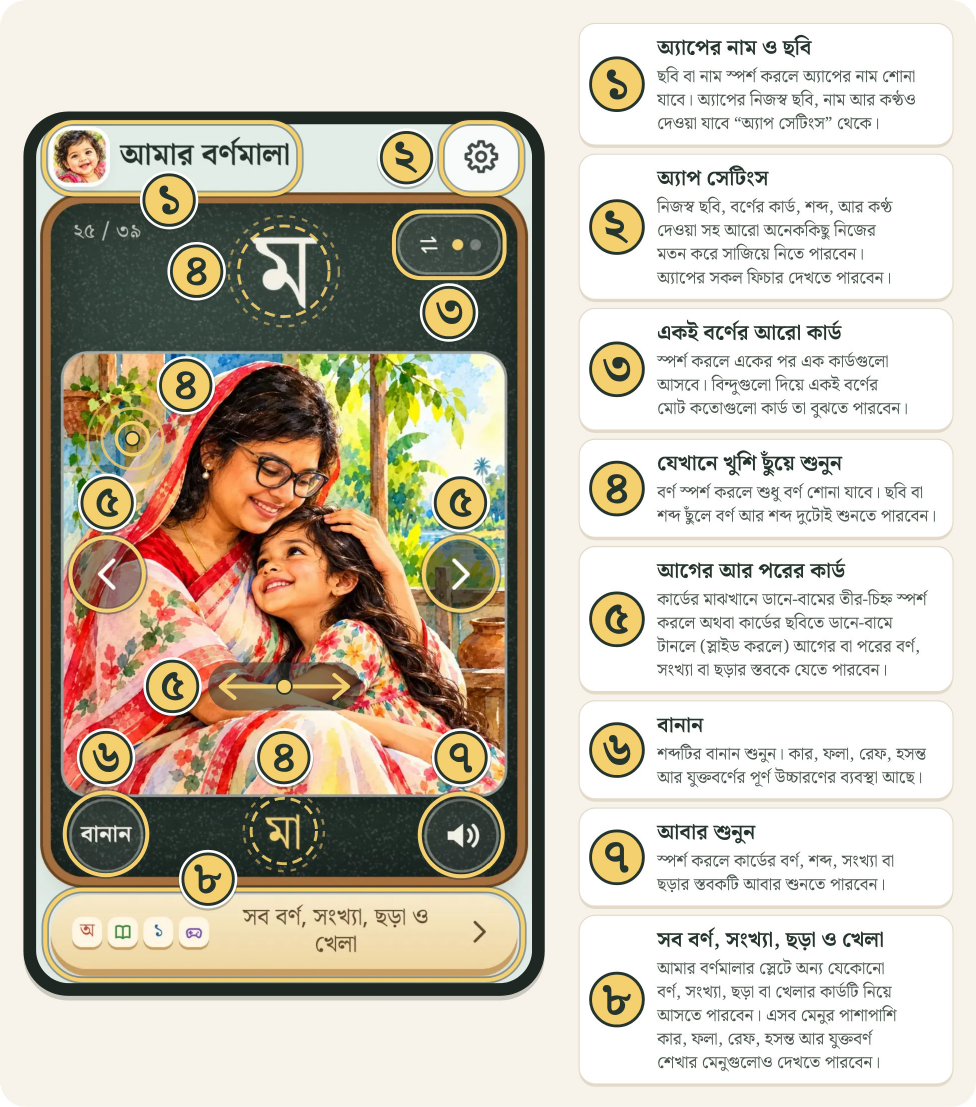}
  \caption{The slate on a phone held upright, from the welcome page's guide \bnt{এক নজরে আমার বর্ণমালার স্লেট}{ek nojore amar bornomalar slet}{the slate of My Bangla Alphabet at a glance}. The card shows \bn{ম}{mo}, the 25th of the 39 consonants and signs, with its word \bnt{মা}{ma}{mother}.}
  \label{fig:slate}
\end{figure}

An annotated picture introduces the eight main features of the slate (Figure~\ref{fig:slate}), with the annotations arranged below the picture on smaller screens for ease of reading. Visitors can open the slate directly from this picture. A banner of four illustrated cards and a short video give a further impression of the primer and its visual character. The video player loads only when a visitor presses play, so opening the page sends nothing to YouTube.

The second choice, \bnt{নিজের মতো সাজাই}{nijer moto shajai}{arrange it my own way}, invites families to begin with personalisation or to restore an earlier backup, particularly when returning on a new device or using a private browser window. Five illustrated steps introduce the possibilities for making the primer one's own, followed by a summary of what it offers. The page also invites visitors to read my letter about Bangla and the app (Appendix~\ref{app:letter}). It closes with a short note about me, contact details, another invitation to open the slate and links to the three public lists described below.

I kept the welcome page separate from the child's everyday experience of the primer. Once a visitor has made a choice, the device remembers it and opens the slate directly on subsequent visits. The introductory material remains available through the about page, \bnt{কেনো এই অ্যাপ?}{keno ei ap?}{why this app?}, accessible from the menu. It retains most of the welcome page's content, without the two initial choices or the annotated picture of the slate, which remains available in the settings. My letter is displayed in full, and both the slate and the settings remain directly accessible.

\subsubsection{The slate}
\label{sec:slate}

\begin{figure}[tbp]
  \centering
  \setlength{\fboxsep}{0pt}%
  \setlength{\fboxrule}{0.3pt}%
  \begin{subfigure}[b]{\textwidth}
    \centering
    \fbox{\includegraphics[height=7cm]{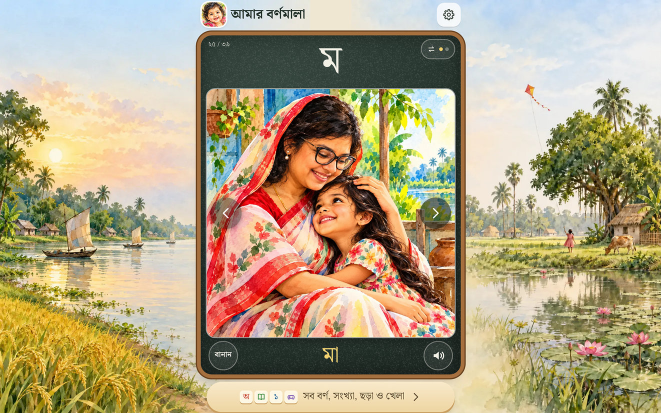}}
    \caption{Computer}
    \label{fig:layouts-computer}
  \end{subfigure}

  \vspace{\baselineskip}
  \begin{subfigure}[b]{\textwidth}
    \centering
    \fbox{\includegraphics[height=5.8cm]{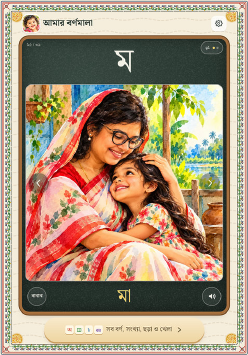}}\hspace{0.6em}%
    \fbox{\includegraphics[height=5.8cm]{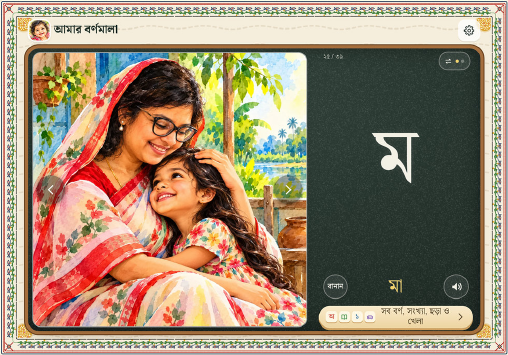}}
    \caption{Tablet, upright and sideways}
    \label{fig:layouts-tablet}
  \end{subfigure}

  \vspace{\baselineskip}
  \begin{subfigure}[b]{\textwidth}
    \centering
    \fbox{\includegraphics[height=4.6cm]{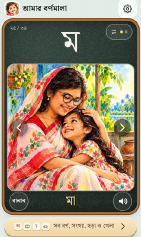}}\hspace{0.6em}%
    \fbox{\includegraphics[height=4.6cm]{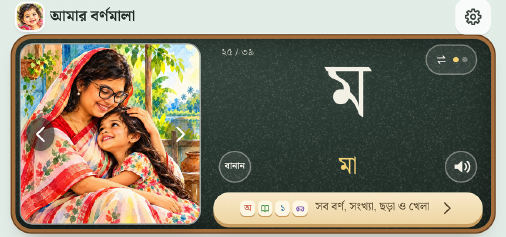}}
    \caption{Phone, upright and sideways}
    \label{fig:layouts-phone}
  \end{subfigure}
  \caption{The slate on three types of screen, showing the letter \bn{ম}{mo} and its word \bnt{মা}{ma}{mother}. On a computer, the upright letter card is framed by two watercolour landscapes. On a tablet, which is best suited to the primer, a \emph{nokshi katha} border surrounds the slate. Turning the tablet sideways moves the picture to the left. On a phone, the card follows the same layout as on a tablet, but without the decorative border.}
  \label{fig:layouts}
\end{figure}

I call the child's main screen the slate (Figures~\ref{fig:slate} and~\ref{fig:layouts}). I designed it to resemble a child's writing slate: a dark board with a chalky texture, surrounded by a wooden frame, with the letter and word written in chalk. I kept the screen simple, with one large card and a few large buttons. The other parts of the primer are gathered in a menu, so that a small child does not wander away from the card by accident.

Each card brings together a letter, a picture and a word. The child's position in the alphabet and the availability of other words for the same letter are indicated on the card. There are separate controls for hearing the spelling and listening to the word again. The app's picture and name appear above the slate, alongside access to the settings.

I wanted the child to be able to interact with almost every part of the card. When a card opens, the app reads the letter, pauses briefly and then reads the word. The letter appears in a different colour within the word and lights up as the word is spoken. The child can hear the word again by touching the picture or the word, or hear the letter on its own by touching it.

The child can move through the cards using the arrows or by swiping across the picture. Each section returns to its first card after the last, allowing the child to continue exploring. On a computer, the arrow keys also allow navigation between letters and between the different cards for a letter.

The menu brings together the vowels, consonants, numbers, rhymes, games and other components of Bangla writing (Section~\ref{sec:parts}). The letters follow their traditional order, with a different colour for each row of consonants and a shared colour for the vowels. Selecting a letter or number opens its card and plays its recording. On smaller screens, the menu presents one section at a time, keeping the tiles large enough for a child to use. The settings page (Section~\ref{sec:custom}) and the about page (Section~\ref{sec:welcome-and-about}) are also accessible from the menu.

Although I adapted the slate to computers, tablets and phones, I think the primer is best used on a tablet (Figure~\ref{fig:layouts}). A tablet comes closest to a real slate: a child can hold it or lay it flat, touch the card directly, and see the picture, letter and word at a comfortable size. A \emph{nokshi katha} frame surrounds the slate, bringing something of Bengal's textile tradition into the child's learning space.

On a tablet or phone held upright, the letter, picture and word are arranged vertically. Turning the device sideways places the picture beside the letter and word, making better use of the screen's width. The app adapts to changes in screen size and orientation, including on iPhones and iPads, checking that the whole card remains visible.

On a computer, the card retains its upright layout, with two watercolour landscapes of rural Bengal on either side. On a phone, I omitted the decorative frame to give the card as much space as possible. I discuss the artistic choices behind the tablet frame and the computer landscapes in Section~\ref{sec:ai-pictures}.

\subsubsection{Letter cards}

The primer covers 50 letters and signs, arranged in two groups: 11 vowels and 39 consonants and associated signs. Each card brings together a letter, a picture and a word (Figure~\ref{fig:layouts}). Six letters have one card, thirty-seven have two and seven have three. For most letters, a child can therefore encounter more than one word and picture without moving to another letter.

I designed the picture, spoken word and spelling to support one another. Research on multimedia storybooks suggests that features related to the story can help learning, while unrelated interactions can distract from it \citep{takacs2015}. I follow the same principle in the primer: each interaction should help the child focus on the letter, word or number being learned.

\paragraph{Oral spelling.}

The primer retains traditional letter names, such as \bn{স্বরে অ}{shore o}, \bn{হ্রস্ব ই}{hrosso i} and \bn{চন্দ্রবিন্দু}{chondro-bindu}. Its oral spelling follows the way a teacher spells a word aloud in a Bangladeshi classroom, naming the individual letters and signs, including vowel signs (\bn{কার}{kar}), joined consonant forms (\bn{ফলা}{fola}), the \bnt{রেফ}{ref}{the r-sign written above a letter}, and conjunct letters (\bn{যুক্তবর্ণ}{juktoborno}).

I included oral spelling so that children could hear not only how a word sounds but also how it is formed in writing. This is particularly important in Bangla, where the relationships between sounds, syllables and written units do not follow a simple one-letter--one-sound correspondence \citep{sircar2013,sircar2019}. The traditional names distinguish letters that may sound alike in everyday speech, such as \bn{দন্ত্য ন}{donto no} and \bn{মূর্ধন্য ণ}{murdhonno no}.

The app applies the same spelling rules to every word. I describe the individual components of spelling in Section~\ref{sec:parts}, with letter names in Table~\ref{tab:lettersnames} and worked spellings in Table~\ref{tab:spellex}.

\paragraph{Handling Bangla text.}

The spelling rules also account for the way Bangla text is represented in Unicode. The app normalises every word to Unicode NFC (Normalization Form Canonical Composition), in which letters such as \bno{য়}{y}, \bno{ড়}{r} and \bno{ঢ়}{rh} are represented by a base letter followed by a combining sign for the dot below.

In Bangla, the dot beneath a letter is called a \bnt{বিন্দু}{bindu}{dot}. Unicode calls it the \emph{nukta} (U+09BC) \citep{unicode_bengali}. This difference in terminology reflects the common encoding model for Indic scripts, based on the Indian standard ISCII-1988 and described first for Devanagari \citep{unicode_ch12}. Signs shared by these scripts have common names in Unicode. The dot below is called the \emph{nukta} in both Bangla and Devanagari, just as the \bn{হসন্ত}{hoshonto} is called the \emph{virama}, a Sanskrit word.

In the primer, I have chosen another familiar name for the dot, \bnt{শূন্য}{shunno}{zero}. The child hears \bnt{ড-য়ে শূন্য ড়}{do-ye shunno ro}{a zero beneath \bno{ড}{do} gives \bno{ড়}{do-ye shunno ro}} and \bnt{ঢ-য়ে শূন্য ঢ়}{dho-ye shunno ro}{a zero beneath \bno{ঢ}{dho} gives \bno{ঢ়}{ro}}. I find a little circle easier and more fun to draw than a dot. There is a small advantage in this choice, too. By the time we come to the number zero, a child who has learned to write either letter already knows the name of \bno{০}{0} and has had a little practice writing it.

\paragraph{The public alphabet list.}

I made the ready-made cards available through a public alphabet list so that families and teachers can view them without setting up the app \citep{primer_alphabet2026}. The list groups all 101 cards under their 50 letters, with pictures, Bangla words and English meanings. The vocabulary is also documented in Table~\ref{tab:words}.

I discuss the reasoning behind the illustrations and the choice of words in Sections~\ref{sec:ai-pictures} and~\ref{sec:ai-language}, respectively.

\subsubsection{Number cards}

The primer contains 101 number cards, from zero to one hundred. Like a letter card, each number card brings together a written symbol, a picture and its spoken name, but without a spelling button. From one onwards, each picture contains exactly the number of objects it represents, from one boat to a hundred raindrops. The menu presents zero separately, followed by the numbers up to thirty, with the remaining numbers grouped by tens.

\begin{figure}[tbp]
  \centering
  \setlength{\fboxsep}{0pt}%
  \setlength{\fboxrule}{0.3pt}%
  \begin{subfigure}[t]{0.49\textwidth}
    \centering
    \fbox{\includegraphics[width=\dimexpr\linewidth-0.6pt\relax]{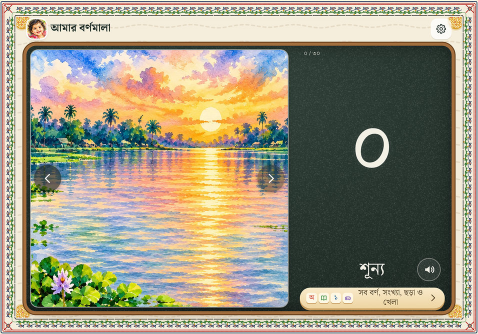}}
    \caption{\bnt{শূন্য}{shunno}{zero}}
    \label{fig:number-zero}
  \end{subfigure}\hfill
  \begin{subfigure}[t]{0.49\textwidth}
    \centering
    \fbox{\includegraphics[width=\dimexpr\linewidth-0.6pt\relax]{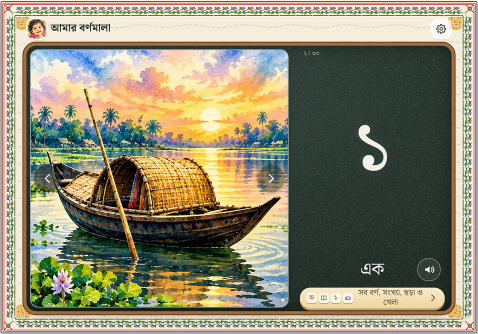}}
    \caption{\bnt{এক}{ek}{one}}
    \label{fig:number-one}
  \end{subfigure}
  \caption{Number cards for zero and one on a tablet in landscape orientation, showing the same river without and with a boat.}
  \label{fig:numbers-zero-one}
\end{figure}

Zero required a different approach. I used the same river as in the picture for one, but without the boat, so that an adult can explain the difference simply: no boat is zero, and one boat is one (Figure~\ref{fig:numbers-zero-one}). The two cards offer an opportunity to explore the relationship between the absence of objects, the written symbol for zero and its spoken name. Whether children make these connections through the pictures remains to be evaluated.

I kept zero out of the games because I think asking a small child to look for nothing among pictures of things would cause more confusion than understanding.

\begin{figure}[tbp]
  \centering
  \setlength{\fboxsep}{0pt}%
  \setlength{\fboxrule}{0.3pt}%
  \begin{subfigure}[t]{0.325\textwidth}
    \centering
    \fbox{\includegraphics[width=\dimexpr\linewidth-0.6pt\relax]{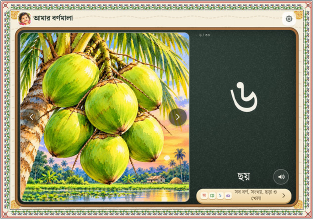}}
    \caption{\bnt{ছয়}{chhoy}{six}}
    \label{fig:number-six}
  \end{subfigure}\hfill
  \begin{subfigure}[t]{0.325\textwidth}
    \centering
    \fbox{\includegraphics[width=\dimexpr\linewidth-0.6pt\relax]{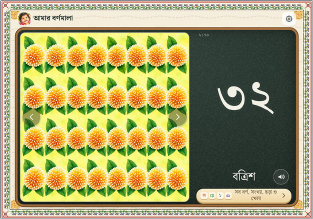}}
    \caption{\bnt{বত্রিশ}{botrish}{thirty-two}}
    \label{fig:number-thirty-two}
  \end{subfigure}\hfill
  \begin{subfigure}[t]{0.325\textwidth}
    \centering
    \fbox{\includegraphics[width=\dimexpr\linewidth-0.6pt\relax]{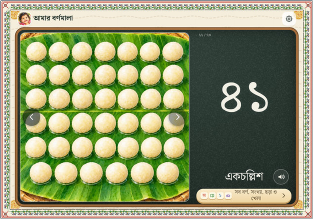}}
    \caption{\bnt{একচল্লিশ}{ekchollish}{forty-one}}
    \label{fig:number-forty-one}
  \end{subfigure}
  \caption{Number cards for six, thirty-two and forty-one on a tablet in landscape orientation: six \bnt{ডাব}{dab}{green coconuts} hanging from a palm tree, thirty-two \bnt{কদম ফুল}{kodom ful}{burflower heads}, and forty-one \bnt{রসগোল্লা}{roshogolla}{white syrup-soaked sweets} on a banana leaf.}
  \label{fig:numbers-more}
\end{figure}

Figure~\ref{fig:numbers-more} shows further examples of the number cards.

\paragraph{The public number list.}

I made the ready-made number cards available through a public number list so that families and teachers can view them without setting up the app \citep{primer_numbers2026}. The list presents all 101 numbers with their Bangla digits, names and pictures, alongside their Arabic numerals. The number words are also documented in Table~\ref{tab:numbers}.

I discuss the reasoning behind the illustrations and the choice of number names in Sections~\ref{sec:ai-pictures} and~\ref{sec:ai-language}, respectively.

\subsubsection{Letter parts and punctuation}
\label{sec:parts}

Alongside the individual letters, I wanted the primer to introduce the other components through which Bangla words and sentences are formed. I included these primarily for older children and for adults exploring the writing system with a child.

The menu groups these components into four sections: \bnt{কার}{kar}{vowel signs}, \bnt{ফলা}{fola}{joined consonant forms, together with the \bn{হসন্ত}{hoshonto} and \bn{রেফ}{ref}}, \bnt{যুক্তবর্ণ}{juktoborno}{conjunct letters} and \bnt{বিরামচিহ্ন}{biram-chinho}{punctuation marks}. Together, they introduce ten vowel signs, seven joined consonant forms, fifty-seven common conjuncts and fifteen punctuation marks, in addition to the \bn{হসন্ত}{hoshonto} and \bn{রেফ}{ref}.

For the conjuncts I took the second part of Vidyasagar's \bnt{বর্ণপরিচয়}{Bornoporichoy}{Introduction to the alphabet} (Section~\ref{sec:divides}) as my starting point \citep{vidyasagar1876}. I changed the selection and, in a few cases, the grouping. I explain why in Appendix~\ref{app:content-conjuncts}.

Each sign or conjunct is presented with its name and an example word in which the relevant part is highlighted in colour. Punctuation marks are presented with their names alone. Touching a tile plays its spoken name or, in the case of a conjunct, its oral spelling. Unlike the letter and number tiles, these tiles remain in the menu, allowing a child and an adult to explore several forms together.

I have given more attention here to hearing a word spelled aloud than to taking its conjuncts apart on the screen. In some conjuncts the shapes of the letters are almost lost \citep{sircar2019}. A child who knows \bn{ক}{ko} and \bn{ষ}{murdhonno sho} may still see little of either in \bn{ক্ষ}{ko+murdhonno sho, pronounced kho or kkho depending on its position in the word}. Vidyasagar printed the two letters beside the conjunct \citep[p.~21]{vidyasagar1876}. My tile names them aloud while the child sees \bno{ক্ষ}{ko+sho, pronounced kho or k-kho given the position in word} in \bnt{শিক্ষক}{shikkhok}{teacher} \bnorig{শিক্‌খক্‌}.

A parent sitting beside the child can go further, writing the letters separately, joining them and letting the child try. I would like to test whether it helps to let the child do the same on the screen (Section~\ref{sec:limits}).

\paragraph{Naming the components of a word.}

In oral spelling, the name of a vowel sign follows the name of its letter. I retain traditional distinctions such as \bn{হ্রস্ব ই-কার}{hrosso i-kar} and \bn{দীর্ঘ ঈ-কার}{dirgho i-kar}, even where the corresponding vowels are no longer distinguished by their duration in everyday speech.

For joined consonant forms, the app connects the name of the letter to the name of its joined form using \bn{-য়ে}{-ye}, as in the \bn{য-ফলা}{jo-fola} of \bnt{ব্যাঙ}{byang}{frog}. The same connector is used for a visible \bn{হসন্ত}{hoshonto} and for the \bn{রেফ}{ref}, wherever the latter occurs in a word. A \bn{হসন্ত}{hoshonto} within a conjunct is not named.

When spelling a conjunct, the app names its constituent letters individually and then says \bn{যুক্ত}{jukto}. For example, \bn{ক্ত}{ko+to} is spelled \bn{ক, ত, যুক্ত}{ko, to, jukto}. Doubled consonants are treated as conjuncts rather than joined forms. Families can also choose to omit the two connectors, reflecting differences in conventions of oral spelling (Appendix~\ref{sec:set-voices}).

The punctuation marks are likewise named when encountered in oral spelling, using their familiar Bangla names, such as \bnt{দাঁড়ি}{dari}{the vertical stroke that ends a Bangla sentence}.

The complete collection of signs, conjuncts and punctuation marks, together with their names, example words and examples of oral spelling with and without the connectors, is documented in Tables~\ref{tab:signs}--\ref{tab:spellex}.

\begin{figure}[tbp]
  \centering
  \begin{subfigure}[t]{0.5\textwidth}
    \centering
    \includegraphics[height=5.3cm,width=\linewidth,keepaspectratio]{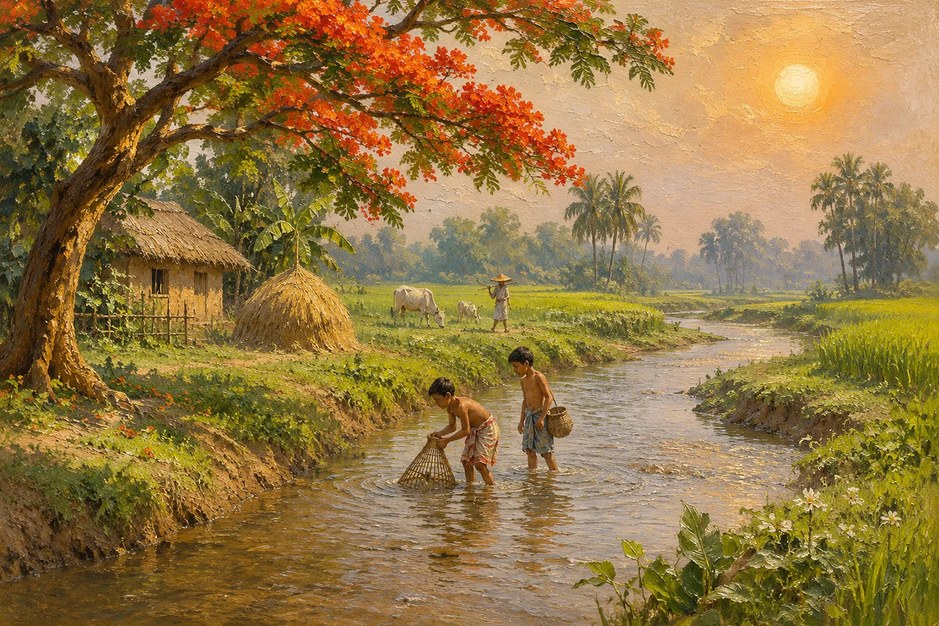}
    \caption{\bn{আমাদের ছোটো নদী চলে বাঁকে বাঁকে / বৈশাখ মাসে তার হাঁটুজল থাকে।}{Our little river winds from bend to bend; in the month of Boishakh, its waters are knee-deep.}}
    \label{fig:rhyme-nodi}
  \end{subfigure}\hfill
  \begin{subfigure}[t]{0.46\textwidth}
    \centering
    \includegraphics[height=5.3cm,width=\linewidth,keepaspectratio]{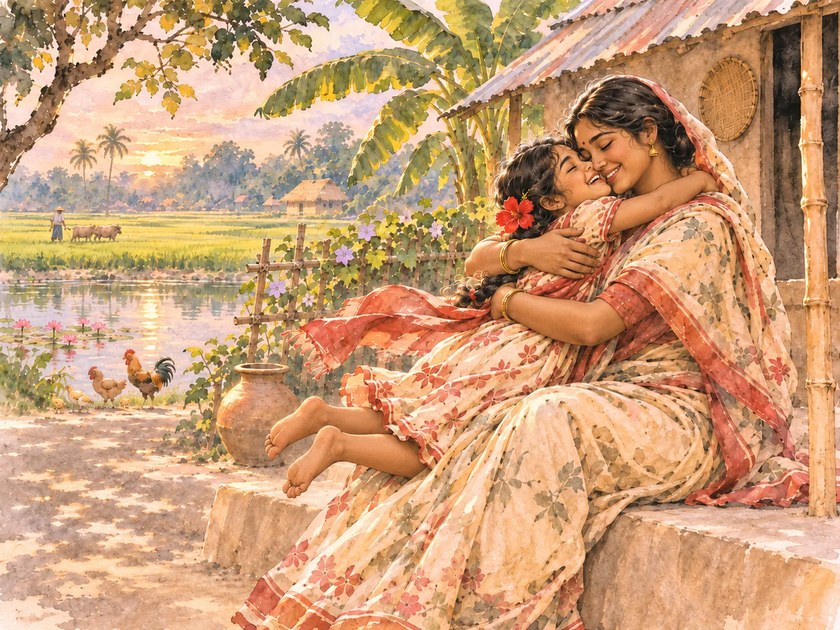}
    \caption{\bn{তখন কোলে ঝাঁপিয়ে পড়ে / আমি বলতেম গলা ধরে— / ‘আমায় তোমার চিনতে হবেই, / আমি তোমার অবু।’}{Then I would leap into your lap, put my arms around your neck and say---``You simply must recognise me; I am your Obu.''}}
    \label{fig:rhyme-onno-ma}
  \end{subfigure}
  \caption{Two rhymes by Rabindranath Tagore: \bnt{আমাদের ছোটো নদী}{Amader chhoto nodi}{Our little river}, illustrated in the style of an oil landscape, capturing the quiet beauty and everyday life of rural Bengal; and \bnt{অন্য মা}{Onno ma}{Another mother}, rendered in soft, warm colours to convey the tenderness of a child's relationship with its mother.}
  \label{fig:rhyme-tagore}
\end{figure}

\subsection{Rhymes: a first encounter with Bangla literature}
\label{sec:rhymes}

I included \bnt{ছড়া}{chhora}{rhymes} because I wanted the primer to give children a first encounter with Bangla literature alongside letters, words and numbers. Rhymes allow children to hear Bangla in connected speech, with rhythm, repetition, humour and sometimes a small story. The collection draws on the common literary heritage discussed in Section~\ref{sec:shared}.

I discussed Tagore and Nazrul in a different context in Section~\ref{sec:poets}, but they have another place in this paper. Beyond their stature as literary giants, they are among the most influential writers of Bengali children's literature, particularly its poetry. Alongside Sukumar Ray, they have filled generations of Bengali childhoods with tenderness, humour, mischief and imagination. I wanted the primer to introduce children to the very best of this literary inheritance, even before they could read independently (Figures~\ref{fig:rhyme-tagore},~\ref{fig:rhyme-nazrul}, and~\ref{fig:rhyme-sukumar}). As I wrote on the app's welcome and about pages (Section~\ref{sec:welcome-and-about} and Appendix~\ref{app:letter}), ``So let it be here, too, that your child first encounters literary giants such as Rabindranath, Nazrul and Sukumar, through new rhymes, rhythms and wondrously beautiful pictures fashioned by your own hands.''\bnorig{রবীন্দ্রনাথ, নজরুল আর সুকুমার এর মতো দিকপালদের সাথে প্রথম পরিচয়টাও তাই হয়ে যাক এখানেই আপনার নিজের হাতের নতুন ছড়ায়, ছন্দে আর অপূর্ব সুন্দর ছবিতে।} \citep{alam2026a}.

\subsubsection{The rhyme collection}

The collection comprises ten rhymes presented across 52 illustrated verse cards, with 109 lines in total. I divided each rhyme into short passages rather than assigning a fixed number of lines to each card. As a result, some cards contain a single line and others several. Not all rhymes are presented in their entirety.

The collection consists of the following rhymes:

\begin{itemize}
  \item Folk rhymes: \bnt{খোকা ঘুমালো পাড়া জুড়ালো}{Khoka ghumalo para juralo}{The little boy is asleep, the neighbourhood is at peace} (five verse cards) and \bnt{হাট্টিমা টিম্ টিম্}{Hattima tim tim}{a nonsense refrain} (four);

  \item Rabindranath Tagore: \bnt{আমাদের ছোটো নদী}{Amader chhoto nodi}{Our little river} (three) and \bnt{অন্য মা}{Onno ma}{Another mother} (five);

  \item Sukumar Ray: \bnt{বাবুরাম সাপুড়ে}{Baburam shapure}{Baburam the snake charmer} (four) and \bnt{বোম্বাগড়ের রাজা}{Bombagorer raja}{The king of Bombagor} (fifteen);

  \item Kazi Nazrul Islam: \bnt{লিচু চোর}{Lichu chor}{The lychee thief} (four) and \bnt{খুকি ও কাঠবেড়ালি}{Khuki o kathberali}{The little girl and the squirrel} (three);

  \item Hosne Ara: \bnt{সফদার ডাক্তার}{Shofdar daktar}{Doctor Shofdar} (four);

  \item Kazi Abul Kasem: \bnt{ক্রিং ক্রিং টেলিফোন}{Kring kring telifon}{Ring ring telephone} (five).
\end{itemize}

Families can add their own rhymes, which appear alongside these ten in the same menu (Appendix~\ref{sec:set-rhymes}).

\paragraph{The public rhyme list.}

I made the ready-made rhymes available through a public rhyme list so that families and teachers can view them without setting up the app \citep{primer_rhymes2026}. The list groups all 52 illustrated verse cards under their ten titles, together with the Bangla texts and credited authors or folk origins. The texts and their English translations are also documented in Appendix~\ref{app:content-rhymes}.

\subsubsection{Ready-made recitations}
\label{sec:recitations}

I produced a recitation of each rhyme using a voice designed to reflect the pronunciation of Bangladeshi Bangla. I gave the same instructions for each rhyme: recite in a soothing, smiling voice, maintain the rhyme's rhythm, speak slowly and clearly, and pause briefly at the end of each line (Section~\ref{sec:ai-voices}).

The works of Tagore, Nazrul and Sukumar Ray are therefore recited in the same Bangladeshi Bangla pronunciation used in the folk rhymes and the letter and number cards. I do not think that sharing a literary tradition requires us to hear it in a single authorised voice. We can recite the same text in our own accent, at our own pace and with our own expression.

This does not mean treating literary language as interchangeable with everyday speech or rewriting a poet's work. I want children to encounter literature through a familiar voice while also hearing the variety of Bangla found in the texts themselves.

The two words for water at the centre of the textbook dispute discussed in Section~\ref{sec:fitsnow} already live side by side in these rhymes. In Tagore's river, the \bn{জল}{jol} is knee-deep (Figure~\ref{fig:rhyme-nodi}), while Hosne Ara's hungry doctor chews his \bn{পানি}{pani} (Figure~\ref{fig:rhyme-shofdar}).

\subsubsection{Rhymes, language and literature}

Bangla folk rhymes are an important literary and oral tradition. \citet{shahed1993} discusses their shared authorship, changing forms and social purposes. \citet{sircar1997chhara} describes how Bengali nursery rhymes portray sleep, motherhood, childhood and rural life.

An adult and a child might talk about the landscape and seasons in Tagore's river or the adventure of Nazrul's lychee thief. They might act out the telephone dialogue or laugh together at the absurd situations in Sukumar Ray's verse. A child might repeat a line, anticipate a rhyme or describe a picture.

I see this as a different kind of learning from naming letters. Rhymes give families something to listen to, recite and discuss together before the child can read a poem independently. I included them to give children different ways of experiencing Bangla, rather than simply introducing more vocabulary. These are examples of how families might use the rhymes, not observations of children using the app.

There is also a linguistic reason for including rhymes. In a longitudinal study of English-speaking children, \citet{bryant1989rhymes} found a relationship between early knowledge of nursery rhymes and later phonological skills, reading and spelling. This is one reason I pay attention to rhyme and sound patterns. The study does not, however, establish the effectiveness of this primer or show that findings from English transfer unchanged to Bangla.

In research on Bangla, \citet{sinha2015rhymes} developed a Bengali rhyme-judgement task and compared children with and without specific learning disability. Their participants were aged eight to eleven. The study provides a way of investigating rhyming ability in Bangla, but it does not establish that a preschool rhyme app improves reading.

My aim is more modest: to give children and adults familiar spoken rhymes, with pictures and visible text, through which they can explore rhythm, word endings and meaning together.

\begin{figure}[tbp]
  \centering
  \setlength{\fboxsep}{0pt}%
  \setlength{\fboxrule}{0.3pt}%
  \fbox{\includegraphics[width=0.8\textwidth]{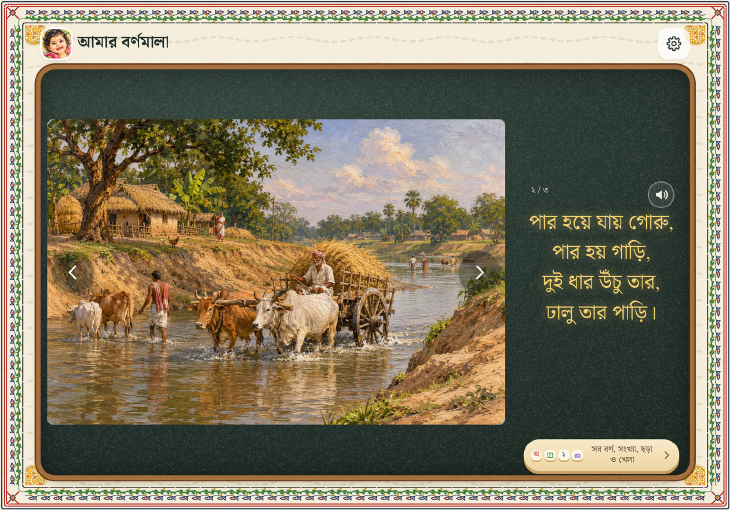}}
  \caption{A verse card on a tablet in landscape orientation, showing a verse from Tagore's \bnt{আমাদের ছোটো নদী}{Amader chhoto nodi}{Our little river}: \bnorig{পার হয়ে যায় গোরু, পার হয় গাড়ি, দুই ধার উঁচু তার, ঢালু তার পাড়ি।} (Cattle make their way across, and so do carts; high on either side are its sloping banks.) The painting is displayed in full on the left, while the verse, its number and the speaker button appear on the right.}
  \label{fig:rhyme-card}
\end{figure}

\subsubsection{Rhyme cards}

A child who cannot yet read the title of a familiar rhyme may still recognise it by its first picture. I used that picture for the cover of each rhyme, alongside its title and the author's name. The covers of all the rhymes, both ready-made and family-added, appear together in the menu in the order chosen by the family (Appendix~\ref{sec:set-rhymes}). Above them are small, numbered pictures of the verse cards of the current rhyme.

A tap on a cover brings the child to the first verse card on the slate, where the title and credited author appear again. The rhyme unfolds one verse card at a time (Figure~\ref{fig:rhyme-card}), each with its own text and illustration and an indication of how far along the child is in the rhyme, such as \bn{২ / ৫}{2 / 5}.

As each card opens, the app reads the verse aloud and the words light up as the recording plays. If the child wants to hear a favourite verse again, a tap on the words, the picture or the speaker is enough. The child can move back and forth through the rhyme by swiping or tapping the arrows. After the last verse, the rhyme begins again.

I wanted the child to see each painting whole, so I let the painting determine the shape of the card. Whether upright, square or wide, it occupies as much of the screen as possible without being cropped. The words appear above the painting when the screen is upright and beside it when the screen is turned sideways (Figure~\ref{fig:rhyme-card}).

For the size of the lettering, I took the longest verse as my guide. I chose the largest size at which that verse would still fit and kept it throughout the rhyme.

I chose the ten rhymes with care. Together, they bring into the primer nature, history, folk imagination, a primordial Bengal, absurdity, mischief, play with sounds and the love of a mother. I felt that each deserved a world of its own. I also wanted the collection to belong to both Bengals. It includes folk rhymes known on both sides of the border; the works of Tagore and Sukumar Ray, both born in Kolkata; those of Nazrul, born in Churulia, in what is now West Bengal, and later honoured as Bangladesh's national poet; and two rhymes familiar from Bangladeshi childhoods, by Kazi Abul Kasem and Hosne Ara. The collection reflects the shared literary inheritance I discuss in Section~\ref{sec:shared}.

\begin{figure}[tbp]
  \centering
  \begin{subfigure}[t]{0.56\textwidth}
    \centering
\includegraphics[height=6cm,width=\linewidth,keepaspectratio]{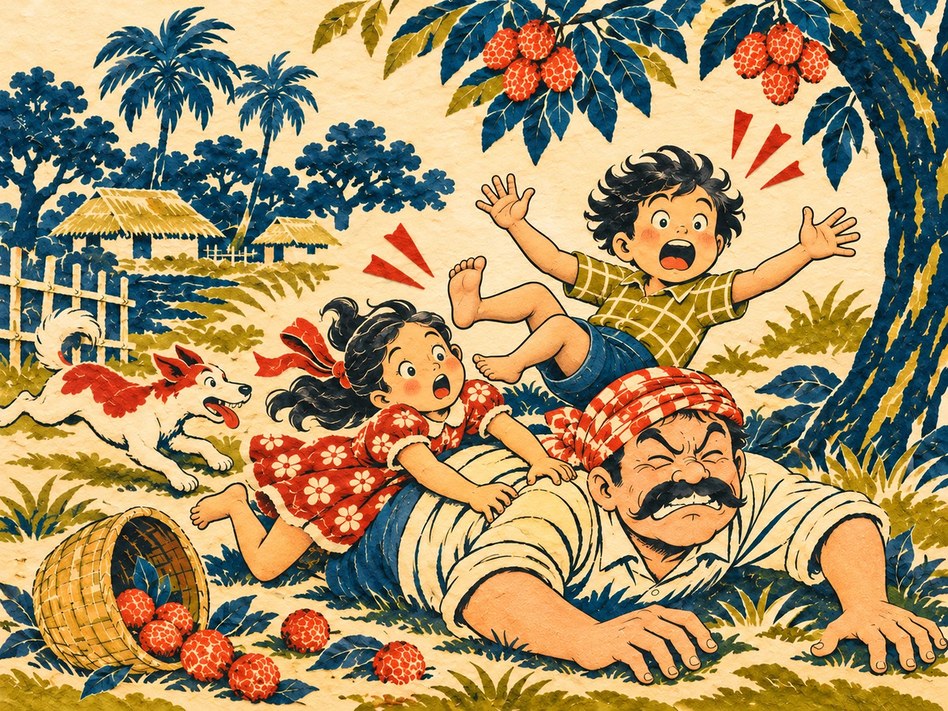}
    \caption{\bn{ও বাবা মড়াত করে / পড়েছি সরাত জোরে। / পড়বি পড় মালীর ঘাড়েই, / সে ছিল গাছের আড়েই।}{Oh dear!---there came a mighty crack, And down I went with a tremendous crash. Of all places to fall, I landed on the gardener's neck, For he was standing just behind the tree.}}
    \label{fig:rhyme-lichu-chor}
  \end{subfigure}\hfill
  \begin{subfigure}[t]{0.4\textwidth}
    \centering
    \includegraphics[height=6cm,width=\linewidth,keepaspectratio]{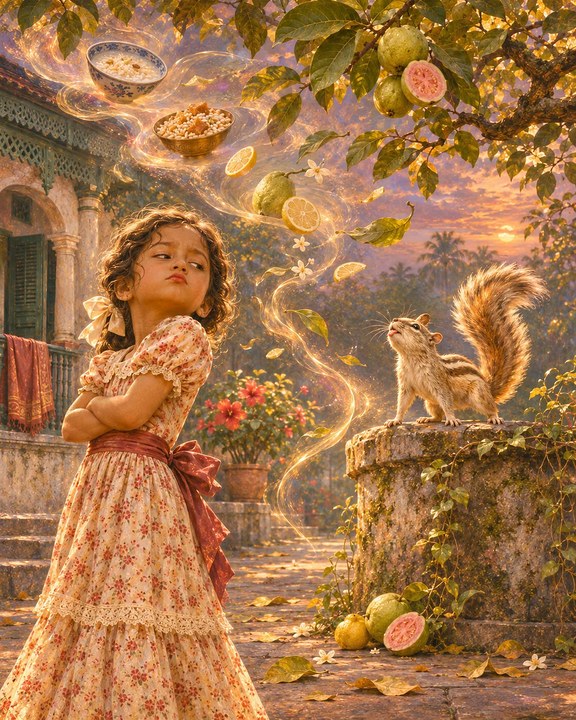}
    \caption{\bn{তবে যে ভারি ল্যাজ উঁচিয়ে পুটুস পাটুস চাও? / ছোঁচা তুমি! তোমার সঙ্গে আড়ি আমার! যাও!}{Why, then, with that big tail held high, do you keep darting those little glances? You greedy thing! I'm not your friend any more! Go away!}}
    \label{fig:rhyme-khuki}
  \end{subfigure}
  \caption{Two rhymes by Kazi Nazrul Islam: \bnt{লিচু চোর}{Lichu chor}{The lychee thief}, illustrated in a Japanese woodblock-inspired style, with bold colours and exaggerated movement; and \bnt{খুকি ও কাঠবেড়ালি}{Khuki o kathberali}{The little girl and the squirrel}, a playful, surreal world in which the familiar surroundings of a Bengali child merge with her imagination.}
  \label{fig:rhyme-nazrul}
\end{figure}

\subsubsection{A world for each rhyme}
\label{sec:rhyme-worlds}

\begin{figure}[tbp]
  \centering
  \begin{subfigure}[t]{0.45\textwidth}
    \centering
    \includegraphics[height=6.8cm,width=\linewidth,keepaspectratio]{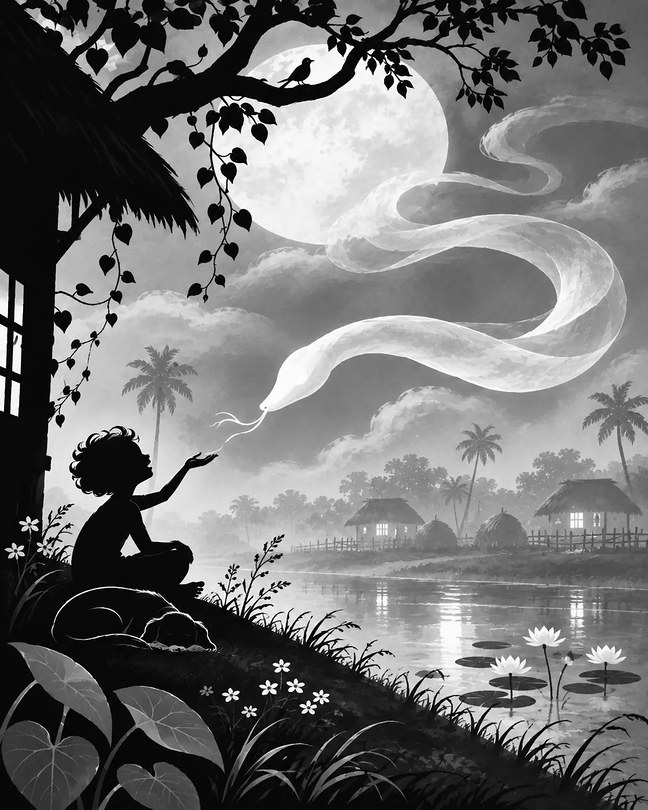}
    \caption{\bn{যে সাপের চোখ্‌ নেই, শিং নেই, নোখ্‌ নেই, / ছোটে না কি হাঁটে না, কাউকে যে কাটে না,}{Snakes that have no eyes, no horns, no claws, That neither run nor walk, and never bite anyone,}}
    \label{fig:rhyme-baburam}
  \end{subfigure}\hfill
  \begin{subfigure}[t]{0.45\textwidth}
    \centering
    \includegraphics[height=6.8cm,width=\linewidth,keepaspectratio]{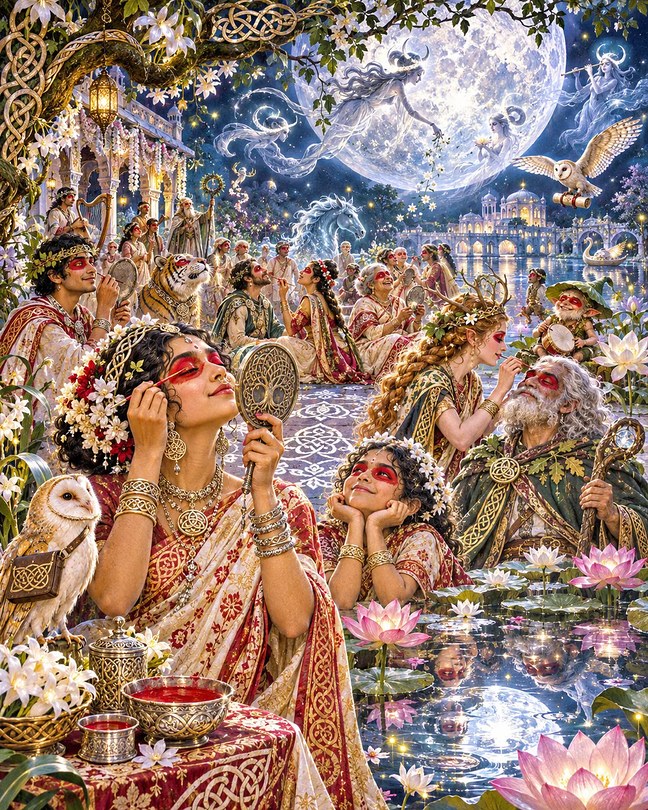}
    \caption{\bn{জোছনা রাতে সবাই কেন আলতা মাখায় চোখে?}{Why, on moonlit nights, does everyone paint their eyes with red alta?}}
    \label{fig:rhyme-bombagor}
  \end{subfigure}
  \caption{Two contrasting worlds of nonsense by Sukumar Ray: \bnt{বাবুরাম সাপুড়ে}{Baburam shapure}{Baburam the snake charmer}, illustrated in dreamlike black-and-white silhouettes that keep the darker undertones of the rhyme at a distance; and \bnt{বোম্বাগড়ের রাজা}{Bombagorer raja}{The king of Bombagor}, a maximalist kingdom combining Bengali cultural details with imagery inspired by Celtic mythology. Here, even the familiar Bengali custom of wearing \emph{alta}, a red dye usually applied to the feet, becomes absurd: the inhabitants paint their eyes with it on moonlit nights.}
  \label{fig:rhyme-sukumar}
\end{figure}

\begin{figure}[htbp]
  \centering
  \begin{subfigure}[t]{0.4\textwidth}
    \centering
     \includegraphics[height=6cm,width=\linewidth,keepaspectratio]{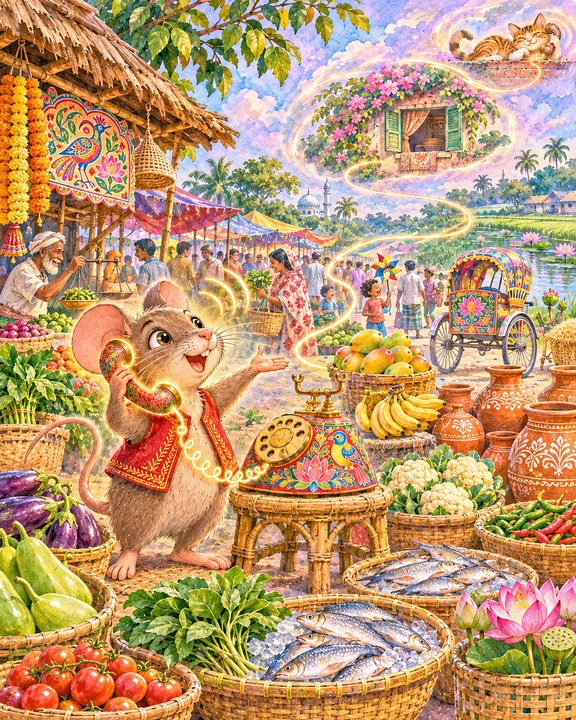}
    \caption{\bn{আমিই ইঁদুর তবে / কথা হলো এই / আমি গেছি মার্কেটে / বাড়ীতেই নেই।}{Well, I'm the mouse myself, But here's the thing: I've gone off to the market, I'm not at home at all.}}
    \label{fig:rhyme-kring-kring}
  \end{subfigure}\hfill
  \begin{subfigure}[t]{0.56\textwidth}
    \centering
    \includegraphics[height=6cm,width=\linewidth,keepaspectratio]{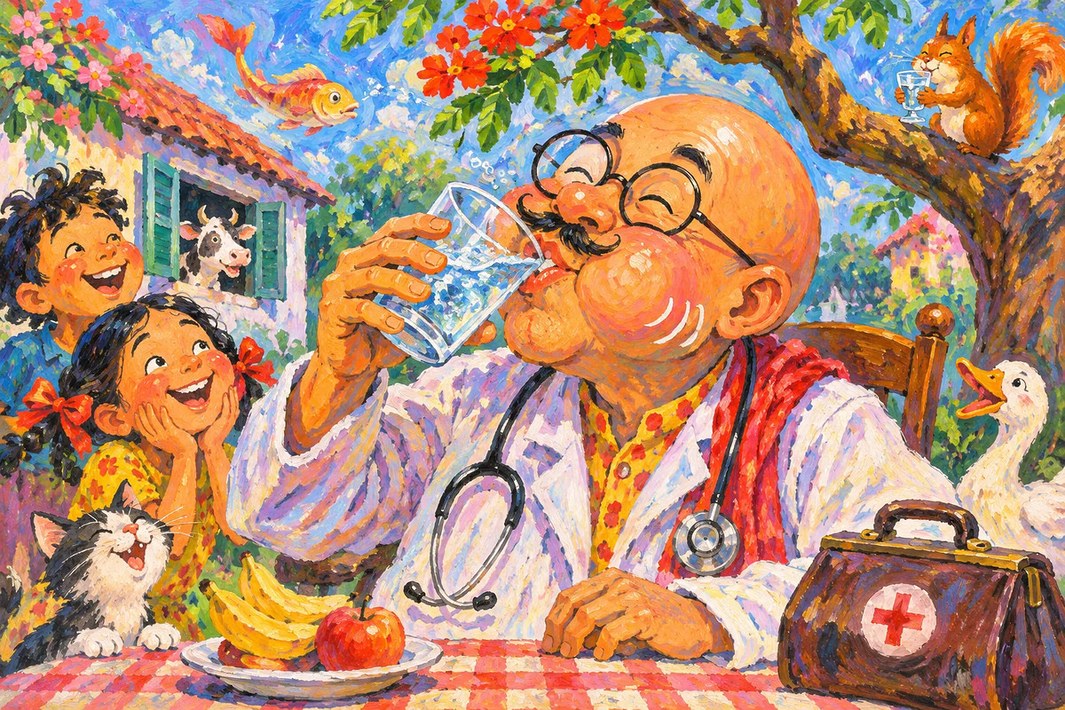}
    \caption{\bn{সফদার ডাক্তার মাথাভরা টাক তার / খিদে পেলে পানি খায় চিবিয়ে,}{Doctor Shofdar, with a head full of baldness, Whenever he gets hungry, he chews his water.}}
    \label{fig:rhyme-shofdar}
  \end{subfigure}
  \caption{Two rhymes familiar from Bangladeshi childhoods: \bnt{ক্রিং ক্রিং টেলিফোন}{Kring kring telifon}{Ring ring telephone} by Kazi Abul Kasem, bringing sound play and innocent mischief into the lively world of a Bengali bazaar; and \bnt{সফদার ডাক্তার}{Shofdar daktar}{Doctor Shofdar} by Hosne Ara, where expressive characters, bright colours and thickly painted comic imagery celebrate the humour of everyday absurdity.}
  \label{fig:rhyme-kasem-ara}
\end{figure}

\begin{figure}[tbp]
  \centering
  \begin{subfigure}[t]{0.46\textwidth}
    \centering
    \includegraphics[height=6.8cm,width=\linewidth,keepaspectratio]{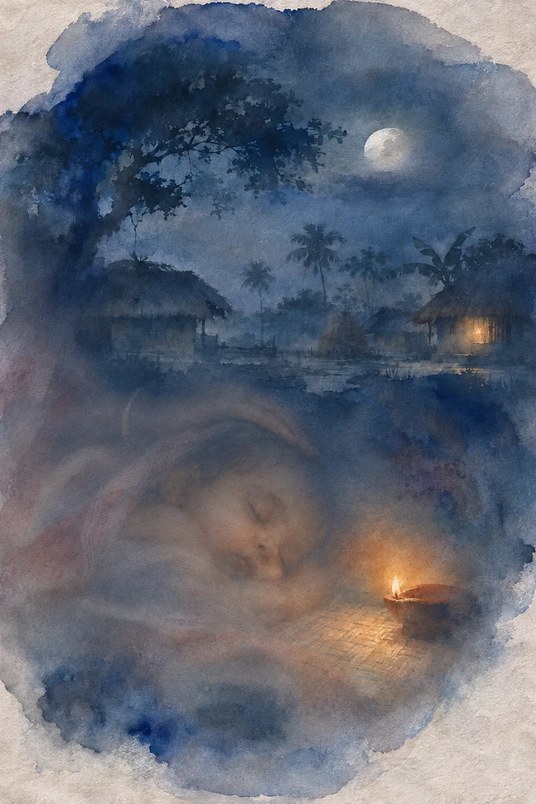}
    \caption{\bn{খোকা ঘুমালো পাড়া জুড়ালো}{The little boy is asleep, the neighbourhood is at peace,}}
    \label{fig:rhyme-khoka}
  \end{subfigure}\hfill
  \begin{subfigure}[t]{0.5\textwidth}
    \centering
    \includegraphics[height=6.8cm,width=\linewidth,keepaspectratio]{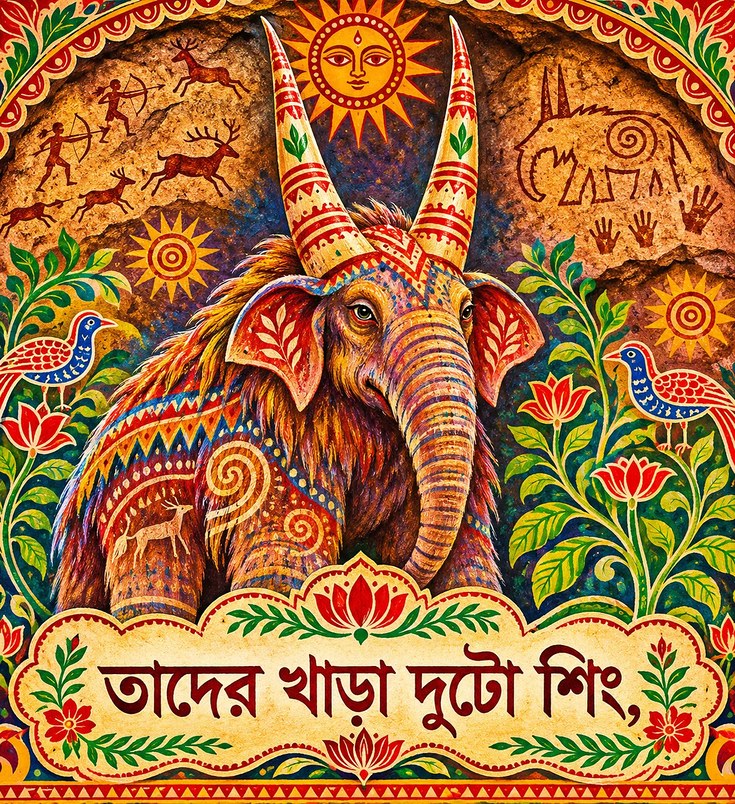}
    \caption{\bn{তাদের খাড়া দুটো শিং,}{Their two horns stand straight up,}}
    \label{fig:rhyme-hattima}
  \end{subfigure}
  \caption{Two contrasting worlds of Bengali folk imagination: \bnt{খোকা ঘুমালো পাড়া জুড়ালো}{Khoka ghumalo para juralo}{The little boy is asleep, the neighbourhood is at peace}, a lullaby associated with the \bnt{বর্গী}{borgi}{Maratha raiders}, rendered in atmospheric watercolours that convey melancholy, historical memory and quiet hope; and \bnt{হাট্টিমা টিম্ টিম্}{Hattima tim tim}{a nonsense refrain}, which imagines a primordial Bengal through prehistoric rock-art motifs, colourful folk imagery and decorative Bangla lettering. Each verse of the latter rhyme presents a different mythical creature.}
  \label{fig:rhyme-folk}
\end{figure}

The letter and number cards share a common visual style, the dream Bengal I describe in Section~\ref{sec:ai-pictures}. For the rhymes, I made the opposite choice. I gave each rhyme its own theme, visual style and atmosphere, guided by its words and the world they evoke. In most rhymes, the same characters and settings return from one verse card to the next, allowing the illustrations to tell a continuous story. Within each rhyme there is continuity, but across the ten rhymes there is considerable variety (Figures~\ref{fig:rhyme-tagore} to~\ref{fig:rhyme-folk}).

For Tagore's \bnt{আমাদের ছোটো নদী}{Amader chhoto nodi}{Our little river}, I wanted to portray rural Bengal as a lived landscape. The river is not simply a beautiful object in the distance; it is part of everyday village life. Children wade through its shallow waters, people work in the fields, and trees and thatched houses stand along its banks. Rather than the soft watercolours of the letter cards, I chose a style closer to traditional oil landscape painting, with textured brushwork, rich greens and golden sunlight. I hoped the child would come to know the river as a familiar, living place, shaped by the seasons and the people along its banks (Figure~\ref{fig:rhyme-nodi}).

In \bnt{অন্য মা}{Onno ma}{Another mother}, the rural landscape remains, but the emphasis shifts from nature to the intimate world of a child and its mother. I used soft colours, warm light and gentle expressions to convey affection and the longing to be recognised and held. Here, the landscape provides a quiet setting for the emotional world of the rhyme (Figure~\ref{fig:rhyme-onno-ma}).

Nazrul's \bnt{লিচু চোর}{Lichu chor}{The lychee thief} called for a different visual language. I drew inspiration from Japanese woodblock prints, using bold outlines, flat areas of indigo, red and cream, patterned foliage and exaggerated gestures. The village, the lychee tree and the characters remain Bengali, but the artistic language comes from elsewhere. I wanted the pictures to capture the pace of the rhyme: the excitement of stealing lychees, the sudden fall, the fear of being caught and the comedy of the whole adventure. Even without understanding every word, a child can follow much of the action through the expressions and movement of the characters (Figure~\ref{fig:rhyme-lichu-chor}).

For \bnt{খুকি ও কাঠবেড়ালি}{Khuki o kathberali}{The little girl and the squirrel}, I chose a more surrealist approach. The setting is a traditional Bengali courtyard of a bygone era, with its \bnt{কুয়াতলা}{kuyatola}{area around a well}. The girl's thoughts and wishes become part of the landscape. Fruits and food float in the air, trails of golden light connect objects, and the squirrel becomes an almost magical companion. The distinction between what is physically present and what the child imagines is deliberately blurred. To the girl, talking to a squirrel, bargaining with it and eventually falling out with it are perfectly natural. I wanted the illustrations to follow that childhood logic rather than the logic of the adult world (Figure~\ref{fig:rhyme-khuki}).

I took two very different approaches to Sukumar Ray's nonsense rhymes. \bnt{বাবুরাম সাপুড়ে}{Baburam shapure}{Baburam the snake charmer} is dark, quiet and dreamlike. I used black-and-white silhouettes, moonlit landscapes and mist rather than the bright colours found elsewhere in the primer. The speaker asks for a snake so harmless that it could hardly exist. Yet behind this impossible wish lies a darker intention: to beat the snake with a stick, \bnt{তেড়ে মেরে ডাণ্ডা}{tere mere danda}{charge and strike with a stick}. I wanted to retain this unsettling aspect of the rhyme without depicting its violence explicitly. The snake becomes an almost translucent creature, somewhere between a living animal and something imagined in a dream. The absence of colour and the use of silhouettes give the rhyme a quiet strangeness of its own (Figure~\ref{fig:rhyme-baburam}).

For \bnt{বোম্বাগড়ের রাজা}{Bombagorer raja}{The king of Bombagor}, I went in the opposite direction. I imagined a maximalist kingdom, crowded with ornate buildings, elaborate costumes, strange creatures, intricate patterns and people engaged in inexplicable activities. Across its fifteen verses, one absurdity follows another, and I wanted the visual abundance to match the absurdity of the words. The sheer number of characters may seem overwhelming, but this abundance serves another purpose: part of the fun lies in searching for a particular character, discovering what they are wearing or doing, and wondering why they are doing it (Figure~\ref{fig:rhyme-bombagor}).

I deliberately wove imagery from Celtic mythology into the recognisably Bengali world of this kingdom. Intricate interlacing ornaments, enchanted landscapes and mythical creatures coexist with Bengali clothing, lotus flowers and customs such as wearing \emph{alta}. Bombagor is an imaginary kingdom whose inhabitants already disregard the ordinary rules of life. I saw no reason to confine its imagination to the boundaries of one cultural tradition (Figure~\ref{fig:rhyme-bombagor}).

This choice also reflects the experience of children growing up in the diaspora. A child can inherit the nonsense of Sukumar Ray while discovering the mythology and artistic traditions of other cultures. I want that encounter to be a positive one, in which the child's Bangla literary world can grow through contact with other traditions without losing its own character. The mixture of Bengali and Celtic imagery in Bombagor was a playful way of expressing this possibility (Figure~\ref{fig:rhyme-bombagor}).

Kazi Abul Kasem's \bnt{ক্রিং ক্রিং টেলিফোন}{Kring kring telifon}{Ring ring telephone} plays with sounds, conversation and innocent mischief. A tomcat telephones to speak to the mouse, who answers the call himself, claiming that he has gone to the market and is not at home. I placed this conversation in a colourful Bengal, setting this particular card, for example, in a bustling bazaar, with baskets of fish, vegetables and fruit, decorated rickshaws, shops and animals dressed in clothes. The everyday details of the market make the imaginary world of the animals feel familiar (Figure~\ref{fig:rhyme-kring-kring}).

The telephone also has a particular place in the life of a child growing up in the diaspora, for whom grandparents and relatives in Bangladesh are often a phone call away. Although the rhyme is primarily playful, I liked the possibility of connecting its imaginary telephone conversation with something already familiar to the child.

For Hosne Ara's \bnt{সফদার ডাক্তার}{Shofdar daktar}{Doctor Shofdar}, I wanted the illustrations themselves to be funny. The rhyme describes a bald doctor who chews his water when he is hungry. I chose a thickly painted comic style, with bright colours, exaggerated facial expressions and small visual absurdities. The doctor's round face, swollen cheeks and earnest expression make his ridiculous behaviour all the more amusing. Laughing children and animals surround him, adding to the sense of shared enjoyment. Sometimes the joy of laughing at the pictures as well as the words is all I ask of an illustration in a primer (Figure~\ref{fig:rhyme-shofdar}).

The two folk rhymes allowed me to explore very different aspects of Bengal's collective imagination. For the lullaby \bnt{খোকা ঘুমালো পাড়া জুড়ালো}{Khoka ghumalo para juralo}{The little boy is asleep, the neighbourhood is at peace}, I chose a subdued, atmospheric watercolour style. The rhyme is commonly associated with the \bnt{বর্গী}{borgi}{Maratha raiders} who raided Bengal in the 1740s \citep{shah2012maratha,daniyal2015maratha}. Beneath the familiar words of a lullaby lies a memory of fear, loss and hardship (Figure~\ref{fig:rhyme-khoka}).

I wanted the illustrations to hold both the tenderness of the lullaby and the sadness of its history. The sleeping child, the misty village, the moon and the small glow of an oil lamp create a world somewhere between a dream and a distant memory. The quiet is not entirely peaceful, and the darkness is not entirely without hope. Rather than illustrating historical violence directly, I tried to convey something of the melancholy that remains in its memory. The warmth that appears amid the darkness also reflects the hope and affection with which a child is put to sleep, even in difficult times (Figure~\ref{fig:rhyme-khoka}).

With \bnt{হাট্টিমা টিম্ টিম্}{Hattima tim tim}{a nonsense refrain}, I deliberately broke the visual continuity that I maintained in most of the other rhymes. The rhyme never tells us what a \emph{Hattima tim tim} is, only that these creatures lay eggs in the field and have two upright horns. I saw this as an invitation to imagine a creature without a fixed form or even a fixed place in time. I gave it a different appearance in each of the four verses: a horned bird beside a patterned egg, a winged elephant, a mammoth and a shaggy beast running with village children. By showing four different creatures, I wanted to leave room for a fifth, imagined by the child (Figure~\ref{fig:rhyme-hattima}). All four illustrations can be seen in the public rhyme list \citep{primer_rhymes2026}.

I imagined a primordial Bengal in which mythical creatures and traces of prehistoric life coexist with the rural landscape familiar to us today. Hunters, deer, mammoths and handprints resembling prehistoric rock art appear alongside paddy fields, a farmer ploughing with a buffalo, thatched huts and a pond of water lilies. I was not trying to reconstruct a particular historical period. I wanted to create an imaginary world in which a child could encounter the very old and the familiar together (Figure~\ref{fig:rhyme-hattima}).

I also drew inspiration from the colourful visual culture of Bangladesh, particularly the painted decoration and lettering found on rickshaws and shop signs. The pictures are deliberately loud, with rich colours, ornate borders, decorative motifs and the words of each verse incorporated into the painting. Here, Bangla letters are not simply words to be read; they are also part of the visual composition. I see no reason why the pictures in a Bangla primer should not be this colourful, this local and this full of painted words (Figure~\ref{fig:rhyme-hattima}).

The public rhyme list provides the complete collection of verse card illustrations \citep{primer_rhymes2026}.

\subsubsection{Visual variety and imagination}
\label{sec:rhyme-imagination}

I see each rhyme as a small world with its own logic. Tagore's tenderness, Nazrul's mischief, Sukumar Ray's nonsense and the historical memory within a folk lullaby need not be expressed through a single artistic style. I wanted the illustrations to carry the mood of the words, so that a child might begin to feel a rhyme as funny, strange, calm, affectionate or sad before understanding every word.

I also wanted children to see how differently the same Bengal can be imagined: as a watercolour dream, an oil landscape, a Japanese-inspired woodblock print, a surrealist painting, a black-and-white silhouette, an elaborate mythical kingdom, a comic or a colourful folk poster. Some of these visual languages are familiar within Bengali culture, while others draw inspiration from elsewhere. I do not see a contradiction in bringing them together in a Bangla primer.

For a child growing up between languages and cultures, I want Bangla to be a means of exploring the wider world, rather than a world that must be kept separate from everything else the child encounters. Japanese artistic influences and Celtic mythical imagery can coexist with Bengali literature, just as different cultural experiences can coexist in the life of the child.

I believe that imagination is best encouraged by showing what imagination can do. This is why visual variety was important to me. A river does not always have to be drawn in the same way, a mythical creature need not have a fixed appearance, and an imaginary kingdom need not belong to a single cultural tradition. A child who encounters these different possibilities may feel freer to imagine the next rhyme in a way of their own, and perhaps to draw it.

Parents can also take part in this imaginative work. In the rhyme settings, a family can create a rhyme of its own, one verse card at a time (Appendix~\ref{sec:set-rhymes}): a rhyme remembered by a grandparent, a local version of a familiar one, or a rhyme the family makes up together. Each card holds the family's lines, a recording and, if they wish, a picture, which might be a photograph, a parent's sketch or the child's own drawing of the verse. The world a child imagines for a rhyme can then take shape on the slate alongside the ready-made worlds, accompanied by the rhyme in a familiar voice. A family can likewise give a ready-made rhyme a world of its own by replacing its verse illustrations. Whether and how families make use of these possibilities remains a question for evaluation (Section~\ref{sec:limits}).

The rhymes also widen the primer's world beyond the rural, green and peaceful dream Bengal of the letter and number cards (Section~\ref{sec:ai-pictures}). They make room for melancholy and joy, fear and hope, history and myth, tenderness, nonsense and the bustle of everyday life. I wanted the primer to contain not only beautiful pictures of Bengal but also some of the emotional and imaginative richness of its literature.

In a small way, this visual diversity reflects the wider argument of the paper: a shared alphabet can open onto many voices, many ways of seeing and many worlds. Whether the illustrations encourage children's imagination in the way I hope remains to be tested. For now, this is a belief that guides my design rather than a finding of this work (Section~\ref{sec:limits}).
 
\subsection{Games}
\label{sec:games}

I added short games so that children can return to the letters, words, numbers and pictures they already know from the letter and number cards. The games offer five ways of exploring this familiar content: listening for a vowel or a consonant, matching a picture to its word, listening for a number, listening for letters and numbers in a mixed game, and counting objects in a picture.

\begin{figure}[tbp]
  \centering
  \setlength{\fboxsep}{0pt}%
  \setlength{\fboxrule}{0.3pt}%

  \begin{subfigure}[b]{\textwidth}
    \centering
    \fbox{\includegraphics[width=0.75\linewidth]{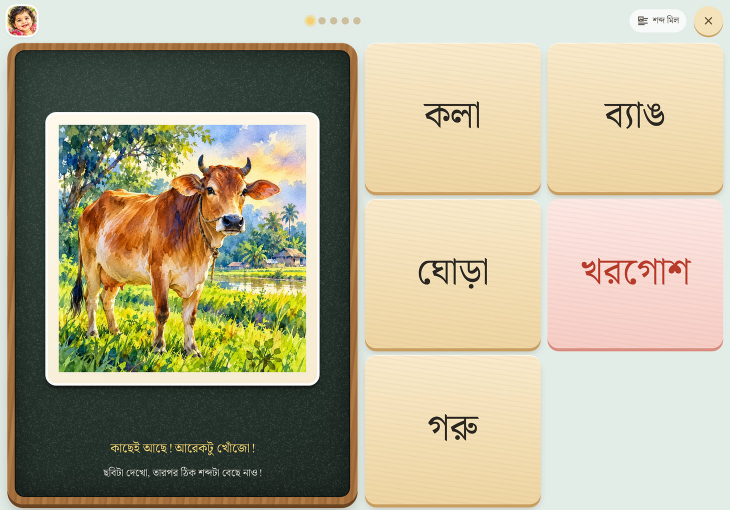}}
    \caption{A wrong answer: \bnt{খরগোশ}{khorgosh}{rabbit} turns pink, and the slate shows \bnt{কাছেই আছে! আরেকটু খোঁজো!}{kachhei achhe! arektu khojo!}{it's close! look a little more!}}
    \label{fig:game-wrong}
  \end{subfigure}

  \vspace{\baselineskip}

  \begin{subfigure}[b]{\textwidth}
    \centering
    \fbox{\includegraphics[width=0.75\linewidth]{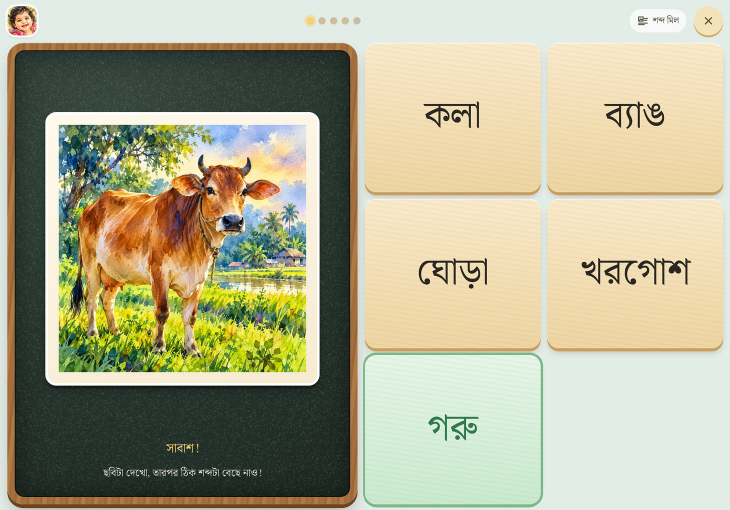}}
    \caption{A correct answer: \bnt{গরু}{goru}{cow} turns green and is outlined by a ring, accompanied by \bnt{সাবাশ!}{shabash}{well done!}}
    \label{fig:game-correct}
  \end{subfigure}

  \caption{The picture-and-word matching game, \bno{ছবি দেখে শব্দ বেছে নিই}{chhobi dekhe shobdo bechhe nii}, on a tablet in landscape orientation. The child is asked to find the word matching the picture of a cow: \bnt{ছবিটা দেখো, তারপর ঠিক শব্দটা বেছে নাও!}{chhobita dekho, tarpor thik shobdota bechhe nao!}{look at the picture, then choose the right word!}. The two responses illustrate how colour, text and spoken feedback work together. This example uses the first consonant level, \bn{ক খ গ ঘ ঙ}{ko kho go gho ungo}, with five answer tiles rather than the default of three.}
  \label{fig:game-picture-word}
\end{figure}

\subsubsection{Exploring different levels}

I arranged the games so that children can begin with small groups of familiar letters or numbers before encountering a wider selection. The vowel games have two levels of difficulty, the consonant games have nine levels and a final level, and the two number games have ten levels and a final level. The mixed game begins without a choice of level.

In the easy vowel game, the child chooses between pairs of vowels, including letters whose pronunciations may be identical, such as \bn{ই}{hrosso i} and \bn{ঈ}{dirgho i}, and \bn{উ}{hrosso u} and \bn{ঊ}{dirgho u}. The vowel \bn{ঋ}{ri} is paired with another vowel. The harder version draws questions from two groups of five and six vowels, offering three choices by default.

The nine consonant levels follow the traditional rows of the Bangla alphabet, allowing children to become familiar with one group at a time. Each question offers three choices by default, while the final level draws five consonants from the whole alphabet. Families can adjust the number of answer tiles in the settings (Appendix~\ref{sec:set-games}).

In the final level of the consonant listening game, I avoid presenting letters with similar pronunciations as alternative answers by default, such as \bn{ন}{donto no} and \bn{ণ}{murdhonno no}. Within the individual levels, however, these letters can appear together. The level containing {talobbo sho, murdhonno sho, donto sho, ho}, for example, encourages the child to distinguish the letters by their traditional names. Families can also choose to bring letters with similar pronunciations together in the final level (Section~\ref{sec:pronunciation}).

The number listening and counting games follow the same progression, with ten levels of ten numbers and a final level covering all one hundred numbers. In the easy version, the child chooses between two neighbouring numbers presented in ascending order. The harder version offers five numbers from the selected level in a random order. In one game, the child listens for the number; in the other, the child finds it by counting the objects in the picture.

\subsubsection{Playing a round}

As with the learning slate, I wanted the games to keep the child's attention on the task itself. Each game fits on the screen without scrolling, with a simple indication of progress and the option to stop at any time. An adult can also reach the other games or adjust their settings without first returning to the learning slate.

The games use the familiar slate design, with the question and its possible answers arranged according to the screen's orientation. In the listening games, the child can hear the letter or number again whenever needed. In the picture-and-word game, the familiar illustrations provide the basis for recognising the written words (Figure~\ref{fig:game-picture-word}).

For the counting game, I give the picture as much space as possible so that every object remains visible. The instruction and feedback appear only briefly at the bottom of the picture, rather than covering the objects the child is trying to count.

By default, a round contains ten questions, or five in the picture-and-word game. The app draws questions as if from a shuffled deck: none is repeated until all have been asked, and the same question never appears twice in a row.

\subsubsection{Encouragement rather than punishment}

I wanted the games to encourage children to try again rather than make them feel that they had failed. A correct answer turns green and receives a ring, while a wrong answer turns pink. The feedback does not depend on colour alone: each answer is accompanied by a spoken response (Figure~\ref{fig:game-picture-word}).

The games also offer help as the child continues. A wrong tile remains pink, the correct tile glows after two wrong attempts, and a wrong answer in a listening game brings up the picture associated with the correct answer. Families can adjust or disable these forms of help in the settings if they wish to make the games more challenging (Appendix~\ref{sec:set-games}).

I kept the spoken feedback short, warm and varied. There are fifteen expressions for correct answers, such as \bnt{সাবাশ!}{shabash}{well done!}, and fifteen encouraging phrases for incorrect ones, such as \bnt{কাছেই আছে! আরেকটু খোঁজো!}{kachhei achhe! arektu khojo!}{it's close! look a little more!}. The app shuffles these expressions so that each is heard before any is repeated.

A round ends with confetti and one of ten lines of praise. The shuffled order of these lines is retained across visits, allowing the child to hear all ten before any is repeated. The child can then choose to play again or return to the learning slate.

Appendix~\ref{app:content-phrases} lists the game prompts, responses and lines of praise. Families can reword and record the phrases so that children hear encouragement in familiar words and voices (Appendix~\ref{sec:set-voices}).

\subsection{What a family can change}
\label{sec:custom}

At the centre of my design is a distinction between what families share and what remains theirs to choose. All families share the same alphabet, letter order and rules for spelling words aloud. Around this shared foundation, families can change the words, pictures, voices and game sentences, as well as add rhymes of their own. Their additions and changes remain on their own devices.

I wanted families to be able to bring something of their own lives into the primer. This approach shares the goal of end-user development: people who use an application should be able to adapt it to their own purposes \citep{lieberman2006}. In the primer, this begins with the content. A grandmother does not need to know how to program for her voice to become the voice the child hears.

\subsubsection{The design of the settings}

Families can enter the settings from the welcome page, the slate, the menu or the about page (Sections~\ref{sec:welcome-and-about} and~\ref{sec:slate}). Changes are saved on the device as they are made and are reflected immediately on the slate if it is open in another tab. This allows an adult to move between making changes and seeing how the child will encounter them.

The seven sections of the settings cover both the content of the primer and the way a family uses it. Families can give the primer its own identity, personalise its letter and number cards, create and arrange rhymes, and make recordings through the voice studio. They can also adapt the games and see how often each has been played. The remaining settings deal with backups, device storage, the removal of personal changes, the appearance of the slate and the locking of its controls.

I use a consistent set of controls throughout the settings. Families can take or select photographs, record their own voices or use existing audio files, and return to the ready-made pictures and voices whenever they wish. Labels such as \bnt{নিজের ছবি}{nijer chhobi}{own picture} and \bnt{নিজের কণ্ঠ}{nijer kontho}{own voice} distinguish the family's contributions from the ready-made content.

The processing of pictures and recordings takes place entirely on the device. For the letter and number cards, the app crops photographs to a square from their centre, reduces their size and saves them again. This also removes their metadata, including the location information that phone photographs often contain. Recordings are trimmed of silence at the beginning and end, adjusted in volume and saved in a widely supported audio format. A recording made on one device can therefore travel with the family's backup and be played on another.

Whenever a family has made its own recording, the app gives it precedence over the ready-made voice. Oral spelling is the exception, for which families have a separate option under \bn{কণ্ঠ}{kontho} (Appendix~\ref{sec:set-voices}).

\begin{figure}[tbp]
  \centering
    \includegraphics[height=0.93\textheight,width=\textwidth,keepaspectratio]{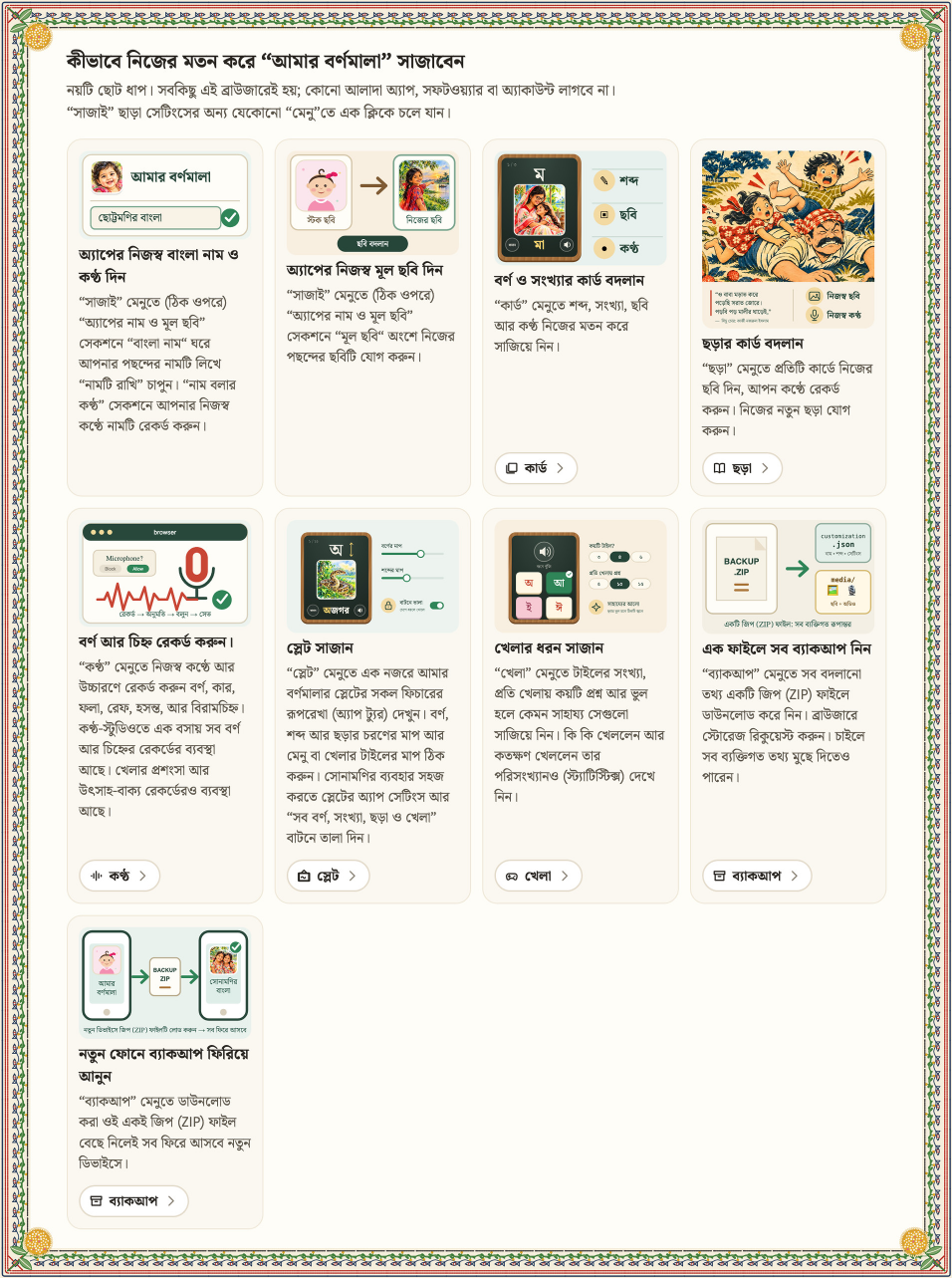}%}
  \caption{The settings guide: nine steps to make the primer a family's own. Each step links directly to the corresponding settings in the \href{https://mahbub.se/primer/}{app}; these links are not active in the figure itself. A detailed guide to the settings and customisation options is provided in Appendix~\ref{app:settings-details}.}
  \label{fig:settings-guide}
\end{figure}

I included an illustrated guide within the settings to help families discover the possibilities for personalisation. It presents nine steps for making the primer their own, each linked to the corresponding settings (Figure~\ref{fig:settings-guide}). Appendix~\ref{app:settings-details} describes these possibilities and the customisation steps in detail.

\subsubsection{What stays fixed}
\label{sec:fixed}

The freedom to personalise the primer has deliberate limits. Table~\ref{tab:matrix} distinguishes what is ready-made, what families can change through the settings, and what remains fixed or can be changed only by editing the app's files. Four aspects of the alphabet and its use are particularly important to this distinction.

The first is the alphabet itself. Its letters and their order remain fixed, regardless of the words, pictures or voices a family chooses to introduce them through.

The second concerns oral spelling. The traditional names of the letters and signs, and the rules through which they are combined in oral spelling, remain fixed. Families can, however, record each name in their own voices and choose whether to use the spelling connectors.

The third concerns the written words a family introduces. Families choose how to write their own words in Bangla. The only requirement is that the word must contain the card's letter in its full form, either on its own or within a conjunct, rather than only as a vowel sign, joined form or \bn{রেফ}{ref}. Beyond this requirement, the app does not prescribe which word or spelling a family should use.

Finally, the written and spoken forms do not have to correspond exactly. A family can retain the standard spelling of a word while recording it in the pronunciation of home. This is one way of addressing the difficulty of representing a Sylheti word under a standard spelling, raised in Section~\ref{sec:limits}.

There is also a further possibility for teachers and technically confident families who wish to adapt the language of the interface itself. Its remaining 699 texts are stored in a single plain-text file, \texttt{text/texts.json}, separate from the app's code. The wording can therefore be adapted, for example to a regional variety, without changing the code, although this requires editing the file and hosting a separate copy of the app.

\begin{table}[tbp]
  \centering
  \small
  \caption{What is ready-made, what a family can change in the app's settings, and what is fixed.}
  \label{tab:matrix}
  \begin{tabular}{@{}p{0.2\textwidth}p{0.22\textwidth}p{0.3\textwidth}p{0.2\textwidth}@{}}
    \toprule
    Element & Ready-made & Changed by the family in the app & Fixed, or changed only in the files \\
    \midrule
    Letters and their order & 50 letters & No & Fixed \\
    Names of letters and signs & App's voice & Own recording of every name & The names themselves \\
    Rules of oral spelling & With connectors & Connectors on or off; own recordings in spelling on or off & The rules \\
    Word cards & 101 cards & Add, edit, reorder, delete; choose the first card; own word must contain the letter & No \\
    Pictures & AI-generated paintings & Own photograph or chosen picture & No \\
    Meanings & English & Any language, up to 60 characters & No \\
    Voices for words and numbers & AI-generated & Own recording; the device's Bangla voice for unrecorded words on or off & No \\
    Number cards & 101, from 0 to 100 & Own word, picture and voice & The numbers \\
    Rhymes & 10 rhymes, 52 verse cards & Pictures and voices for each verse; addition, editing and deletion of family rhymes; ordering of the entire collection & The ready-made rhymes and their texts; new ready-made rhymes added only through the maker's script \\
    Game sentences and praise & 44 phrases listed in Table~\ref{tab:phrases} & Reword and record each & Ready-made set in \texttt{data/ui.json} and \texttt{text/texts.json} \\
    Game rules & Three tiles in most letter games, four in the mixed game, ten questions (five in picture-and-word) and help enabled & Number of tiles and questions, help and inclusion of similar-sounding letters & The levels \\
    Name and main picture & \bno{আমার বর্ণমালা}{Amar Bornomala} and its logo & Own name, picture and recorded name & No \\
    Other interface wording & 699 texts & No & \texttt{text/texts.json} \\
    Sizes and display & Automatic, by the screen & Letter, word, verse-line and tile sizes; other cards and English digits on or off & No \\
    Locks & Off & Settings and menu locks & No \\
    Backup & None & Full ZIP; restore by merging or replacing & No \\
    \bottomrule
  \end{tabular}
\end{table}

\subsubsection{A family's own primer}
\label{sec:family-example}

Perhaps the simplest way to illustrate these possibilities is to imagine how a family might begin making the primer its own. The following example describes what the app allows, not what I have observed a family doing.

A parent might want the child's first encounter with the letter \bn{ন}{donto no} to be through the word \bn{নানী}{nani}. In the card settings, the parent can create a card with a photograph of the child's grandmother, add a meaning in another language, such as \emph{mormor} in Swedish, and make it the first card for that letter. The grandmother can then record the word herself and, if she wishes, its spelling.

When the child encounters the letter \bn{ন}{donto no} on the slate, it is now the grandmother's face that appears and her voice that the child hears. The family can take this card to another device through a backup, either merging it with the content already there or replacing that content. None of this requires editing a file or knowing how to program.

A rhyme remembered by the grandmother can find its way into the primer just as easily. The family can write down the lines as she remembers them and ask her to recite them, one verse card at a time. She can be credited as the writer if she composed the rhyme herself, or the rhyme can be identified as \bno{লোকছড়া}{lokchhora} if it belongs to the oral tradition and its writer is unknown. It then finds a place of its own alongside the ready-made rhymes and travels with the rest of the family's primer in its backups.

Nor does a family have to settle on a single form of a word. Both \bn{নানী}{nani} and \bn{দিদিমা}{didima}, for example, can find a place in the same primer under their respective letters. Where a word used at home and one used at school contain the same letter, they can appear on separate cards for that letter. The same word can also appear on two cards, each carrying the voice of a different family member.

I wanted making the primer one's own to be something a family could do gradually. A family might begin with a single favourite card, record a few words in the voice studio and return to it another day, or keep the ready-made content alongside its own contributions. The primer need not be fully personalised before a child begins to use it. It can become the family's own over time.

\subsection{Privacy and ownership}
\label{sec:privacy}

The app requires no account and contains no advertising or tracking. Photographs and recordings remain on the device. A family can transfer its version of the primer to another device through a single backup file. The app does not transmit that file, and the family decides where to store or share it. This design follows the local-first concern with offline use and continued ownership of personal data \citep{kleppmann2019}. For me, privacy and personalisation are part of the same argument. A family should control both how it is represented and the material through which it represents itself.

Appendix~\ref{app:data} sets out what leaves the device and what remains on it. On the first visit, the browser downloads the app's pages and files from the website that hosts it. The host, like any web server, sees ordinary requests, including the visitor's IP address. In the background, the app then stores an offline copy of its pictures, sounds and fonts, about 91.3 MB in 859 files. Later updates download only the files that have changed.

A family's names, words, own rhymes, photographs, recordings and settings are stored in the browser's IndexedDB database on that device, and one small mark in local storage lets a returning visitor skip the welcome page (Section~\ref{sec:welcome-and-about}).

The pages declare a strict content security policy: scripts, styles, pictures, sounds and fonts may come only from the app's own site, and the app may connect only to its own site. There are no third-party scripts, fonts or analytics. The one exception is a short introductory video on the welcome, about and settings pages, which loads from YouTube's privacy-enhanced domain only when someone presses play; the page with the child's card allows no embedded content from other sites. The pages also ask browsers not to send a referrer.

The backup is a ZIP file (a compressed archive file format) containing \texttt{customization.json} (the family's names, sizes, words, own rhymes and settings, with a list of the media files), a copy of the same data as \texttt{manifest.json} for older versions of the app, a \texttt{README.txt} that explains what the file is and how to restore it, and a \texttt{media} folder with the photographs (WebP, JPEG or PNG) and the recordings (WAV). It is not encrypted, so anyone who has the file can open it. The family decides where it goes. A backup can be restored when the app is opened on a new device or in a private browser, and the restoration process can either merge the backup with what is on the device or replace it (Appendix~\ref{sec:set-backup}). When a backup is restored, the app checks every entry and skips anything it does not recognise, and a test confirms that a deliberately hostile backup runs no code.

A backup is not the same as automatic synchronisation: a relative can prepare a version and pass the file to the family, but the family must take responsibility for storing and transferring it, which matters more as the family's recordings, pictures and own rhymes accumulate.

Local storage, however, is not permanent storage. Browsers can remove site data, depending on storage policies and available space, and usually discard private-session data when that session ends \citep{mdn_storage2026}. A button in Settings → \bnt{ব্যাকআপ}{byakap}{backup} asks the browser for persistent storage and shows how much space the app uses, and the same section explains that browsers sometimes delete the data of old sites and suggests adding the app to the home screen on an iPhone or iPad. That advice matters because since 2020 Safari has deleted the script-writable storage of a website after seven days of browser use without interaction with that site, while web apps added to the home screen keep their own count of days of use \citep{webkit2020}.

Another button erases every personal change on the device, after a warning that the action cannot be undone. For each game, the app counts rounds, questions and requests for help. These counts never leave the device. The public lists of letters, numbers and rhymes contain only the ready-made content, never a family's own.

I would like to emphasise that these are facts about the design, not findings from a security audit. Even when the app sends no usage data, a device can be shared, lost or backed up elsewhere, and a ZIP file can be copied.

\subsection{Offline by design: a primer without tracking, ads or engagement loops}
\label{sec:offline}

I chose to keep the primer on the family's device for reasons that go beyond privacy. I also wanted children to meet their first letters in a setting different from that offered by much of the commercial app market. Three concerns shaped this decision: features that keep children playing, advertising that competes for their attention, and the data collected about them.

A study of the apps most frequently used by 160 children aged three to five found that most contained features that pushed children to keep playing or spending money. Some used characters that tried to make children feel guilty for leaving. Other features created false urgency, led children through confusing menus, offered enticing distractions or pressed them to watch advertisements. Only one app in five had none of these features, and children from lower-income households encountered them more often \citep{radesky2022}.

Developers can refine such designs by measuring what holds a child's attention. The primer sends me no usage data, so I cannot tune it to an individual child's behaviour. I do not suggest that offline software is automatically safe. An offline app can still use the same tricks. Instead, I chose to make the primer's responses predictable. Tapping a letter plays its sound, and a correct answer brings one of a fixed set of encouraging phrases, not a series of escalating rewards (Figure~\ref{fig:game-picture-word}).

A second concern is advertising. Children younger than four or five do not reliably distinguish advertisements from other content. Those younger than seven or eight generally do not recognise that advertisements are meant to persuade them \citep{apa2004}.

The primer contains no advertisements, connects to no advertising networks and offers nothing for sale. The page with the child's card allows no embedded content from other sites (Section~\ref{sec:privacy}). I wanted the child's attention to stay with the letters.

My third concern was the information an app might collect. In a study of 451 apps used by preschool-aged children, two-thirds sent persistent identifiers to between 1 and 33 third-party companies. Such identifiers can be used for profiling and marketing. Only 8\% of the children used apps that sent nothing \citep{zhao2020}.

In this primer, no account is needed and nothing about the child's use is sent elsewhere. After the first visit, the app works offline (Section~\ref{sec:privacy}). Closing it does not erase the family's photographs, recordings or words.

The difference between this primer and much commercial software can also be understood in terms of personalisation itself. Many systems personalise by observing a child and optimising what to show next, which is an extractive form of personalisation. This primer is personalised by the family, which chooses what the child sees and hears and gives the app nothing to learn about the child; that is an expressive, editorial form of personalisation.

``Free'' has two meanings here. The primer costs nothing and carries no advertising. It also tries to free the first encounter with letters from a single imposed way of speaking.

Where commercial children's software often measures immediate attention and the length of a session, the idea of the primer as a family keepsake (Section~\ref{sec:memory}) asks a different question about time: what will a child later want to remember about being taught? That question favours restraint over engagement. A first reader should not be an engagement loop.

A further reason for these choices concerns relationships rather than technology. Paediatric guidance for children aged two to five recommends limited use of high-quality media, preferably watched or played with a parent. It stresses that young children learn best through warm relationships with the adults who care for them \citep{aap2016}.

A primer that parents fill with family photographs and recordings gives them something to share with their child. A child can hear a parent's or grandparent's voice speaking the family's own Bangla instead of the default synthetic voice (Sections~\ref{sec:personal} and~\ref{sec:memory}). This is the kind of experience I designed the app to encourage. Whether it has that effect remains an open question. These are reasons for my design choices, not measured outcomes, and Section~\ref{sec:limits} sets out the questions that an evaluation should ask.

\section{Making the primer with AI: one maker, many hats}
\label{sec:ai}

I now turn to the third theme of this paper: how I made the primer with AI, what this made possible for me, and what the experience taught me about the relationship between human effort and machine-generated work. I used three kinds of generative AI: one for the software, one for the pictures and one for the voices. I work professionally with AI systems, but which tools I used matters less to the argument here than how I used them. In making the primer, I found myself taking on roles that would normally belong to different professionals: software architect, project manager and tester, illustrator or art director, and voice director. Before the availability of such tools, it would have been difficult for one person to produce a primer of this scope in their spare time. What changed was not only how much I could produce, but also the nature of the work I had to do.

The experience raised questions that went beyond the practicalities of making software, pictures and voices. How does one verify work that can be produced faster than it can be examined? What does it mean to direct the creation of an illustration without having the skill to draw it, and how should one acknowledge the work of the artists on whose images the technology depends? Whose Bengal does an image generator portray, and whose Bangla does a speech model speak by default? These last questions bring the use of AI back to the wider concerns of this paper: linguistic authority, cultural representation and the legitimacy of different ways of speaking and living. I also had to question my own choices, since my knowledge of Bangla, my memories of Bengal and my understanding of childhood do not make me representative of every Bengali family.

In the following subsections, I describe the three kinds of work in turn, including the creative intentions behind them, the failures I encountered, the ways I checked and revised the output, and the limitations that remain. I then consider which decisions I kept for myself and reflect on what this experience suggests about the division of labour between people and AI, the distinction between making production accessible and acquiring the expertise to judge its results, and what meaningful human oversight requires. AI was central to making the primer. The child can use it without ever interacting with the systems I used to build it. The tools took over much of the production, but the intentions, cultural and educational judgements, and responsibility for the resulting primer remained with me.

\subsection{The software: from writing code to directing it}
\label{sec:ai-software}

Claude, Anthropic's AI assistant, wrote most of the code. Of the models and settings I tried, Claude Opus 5.5 at max effort worked best for this project. My approach followed what is now called spec-driven development, in which a written specification of what the software should do, rather than the code itself, becomes the primary artefact \citep{piskala2026}. For each feature, I described what the app should do, and Claude produced the code, tests and documentation. I then tried each new version on real phones, tablets and computers, reported what did not work as intended, and decided what to keep or change. I also supplied the knowledge of Bangla that the work required: which words sound natural in Bangladesh, how a teacher spells a conjunct aloud, and what a child should hear first. These were as much a part of the specification as the technical requirements.

In practice, I wore several hats that would traditionally belong to different people. As architect, I decided that the app should work offline, store family data locally and never send it off the device on its own (Sections~\ref{sec:privacy} and~\ref{sec:offline}). As project manager, I decided what to build next, what to leave out and when a release was ready. As tester, I used the app as a family would. What I rarely did was write code.

Recent software engineering research describes a similar change in the role of the developer. \citet{hassan2024se3} envision an AI-native form of software engineering, which they call SE~3.0, built around intent-centric, conversational development between people and AI teammates. \citet{hassan2025agentic} describe a role in which people orchestrate, mentor and oversee teams of coding agents. \citet{karpathy2025} refers to programming in natural language as Software~3.0. \citet{cao2026} takes this further: a person specifies the intent and constraints, an agent plans, implements and checks the work, and the person audits the outcome. In this view, the human role shifts from authoring code to defining its intent and auditing its results. Earlier studies of programmers working with code-generating models had already identified the need to direct the work, inspect suggestions and decide whether to accept or revise them \citep{barke2023}.

The method has problems of its own. Claude sometimes changed the code without updating the corresponding specification or documentation, and I became aware of the discrepancies only later. By October, the project's runbook had to state explicitly that, wherever an older document disagreed with it, the runbook took precedence. Studies of spec-driven development report the same two problems: implementation drift, where an agent departs from the specification during implementation, and spec decay, where the code evolves but the specification is not kept up to date \citep{agarwal2026}. If the specification is to become the primary artefact, maintaining it becomes as important as maintaining the code.

The largest change for me was in how I checked the work. I could no longer review the code line by line on my own while keeping pace with its development. Release 8.12.0 has about 6,900 lines of JavaScript in 35 modules, about 1,500 lines of style sheets and about 6,000 lines of Python scripts. Much of this code evolved across dozens of releases. I therefore specified what the app had to do and relied on tests to check its behaviour: 62 unit tests, 42 browser checks on simulated phones, tablets and computers, and separate checks of the pictures, rhymes, spelling, offline functionality and voice pipeline. My attention shifted from reviewing individual lines of code to reviewing the behaviour of the software.

Practitioners describe a similar shift. In one study, nearly all participants verified an agent's code through tests written by the agent itself, and only some continued to read the code \citep{agarwal2026}. In another, a developer described the volume of a week's changes growing from a few hundred lines of code to ten or twenty thousand \citep{lyu2026}.

Is this a good idea? It is a trade-off, and the risks are real. Tests check only what someone has thought to test, and an agent may too easily satisfy tests that it has written itself. This is why some practitioners insist on end-to-end checks against real-world behaviour \citep{roy2026}. Code that works before anyone can explain how it works creates what \citet{lyu2026} call comprehension debt. In a survey of 116 developers, only a quarter reported reading every line of AI-generated code before running it, and nearly all reported that AI had solved a problem for them in a way they subsequently did not understand \citep{latif2026}.

Two failures in my own project illustrate what can escape such checks. Chrome on an iPad continued to lay out the page in the orientation in which it had first been opened, a browser fault that required a workaround. Until release 8.12.0, switching off the family's voice for spelling worked only on the original cards. It failed on the very cards that give this primer its point, the ones families make themselves. The tests missed both faults. I found them on real devices. Claude wrote the tests alongside the code, but deciding what the tests should require, including which form of spelling a Bangla teacher would accept, remained my responsibility.

Whether this represents a new philosophy of software engineering or an established one under new pressures remains an open question. Specifications, acceptance tests and behaviour-driven development all predate generative AI. What is new is the volume of code that one person can direct, and with it the temptation to stop understanding that code. Some teams respond by retaining the specifications, tests and constraints from which the software can be regenerated and checked, rather than treating any particular version of the code as the primary artefact \citep{lyu2026}.

My experience supports part of the argument that the human role is moving from author to architect and auditor. Responsibility, however, has not moved: a bug in a children's app is my bug, whoever or whatever wrote the line of code. For a small offline app that sends no usage data and handles no money, I considered testing its behaviour without reading every line of code an acceptable trade-off. For software whose failures could have serious consequences for people, it would not be sufficient.

Was it efficient? For me, it plainly was. The first working version took about eight days, and without these tools the primer would not exist in its present form. Self-reported gains in efficiency, however, are unreliable. In a randomised trial, experienced open-source developers expected AI tools to speed up their work and still believed afterwards that the tools had made them faster, when in fact they had been 19\% slower \citep{becker2025}. I cannot infer a general productivity gain from my own experience. My gain came from a particular division of labour: I brought my knowledge of the language, of young children and of what I wanted to build, while the tool produced code that I could not have written as quickly.

\subsection{The pictures: becoming an art director}
\label{sec:ai-pictures}

For the pictures, I used GPT-Image-2.6, OpenAI's image model, through ChatGPT. Writing a prompt is perhaps the easiest part of generating an image. The more demanding part was taking on a role that would previously have been beyond my abilities: that of an illustrator, or more precisely, an art director. I decided on the visual style, the scenes and the details of each picture, compared different versions and kept those that came closest to the Bengal I remembered and wanted to portray. For the tablet frame and the desktop landscapes, the project's art briefs also specify a palette of traditional colours, including madder red, indigo and turmeric, a shared horizon for the two landscapes, and constraints such as the absence of text and close-up faces.

This subsection concerns primarily the pictures of the letter and number cards, which share a common visual world. My motivation for illustrating the rhymes was somewhat different and artistically more ambitious. I gave each rhyme its own theme, style and atmosphere, as discussed in Section~\ref{sec:rhyme-worlds}.

On the app's welcome and about pages (Section~\ref{sec:welcome-and-about} and Appendix~\ref{app:letter}), I wrote that I wanted the primer to resemble a magic-realist dream of Bengal \citep{alam2026a}. What I had in mind was the \bnt{রূপসী বাংলা}{Ruposhi Bangla}{Beautiful Bengal} of Jibanananda Das's poems, the Bengal of the embroidered \bn{নকশী কাঁথা}{nokshi katha} quilt in Jasimuddin's verse, and the green, river-fed Bengal of memory. I wanted a child to become curious about that land of \bn{মায়া}{maya}, a word that carries something of both affection and enchantment.

\begin{figure}[tbp]
  \centering
  \captionsetup[subfigure]{justification=centering}
  \begin{subfigure}[t]{0.155\textwidth}
    \centering
    \includegraphics[width=\textwidth]{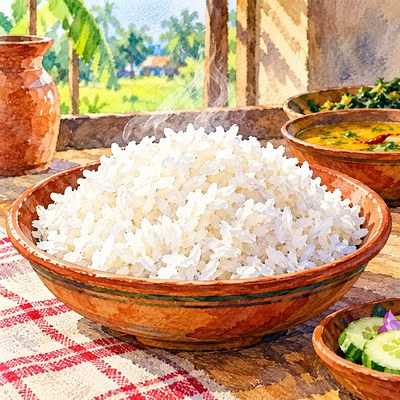}
    \caption{\bn{ভাত}{bhat}, rice.}
  \end{subfigure}\hfill
  \begin{subfigure}[t]{0.155\textwidth}
    \centering
    \includegraphics[width=\textwidth]{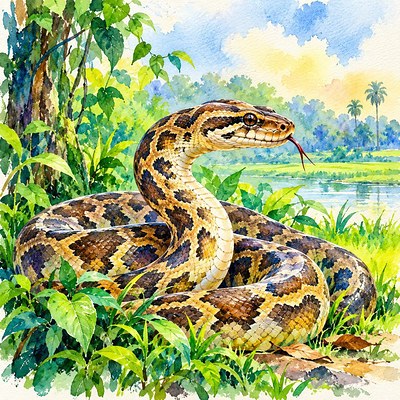}
    \caption{\bn{অজগর}{ojogor}, python.}
  \end{subfigure}\hfill
  \begin{subfigure}[t]{0.155\textwidth}
    \centering
    \includegraphics[width=\textwidth]{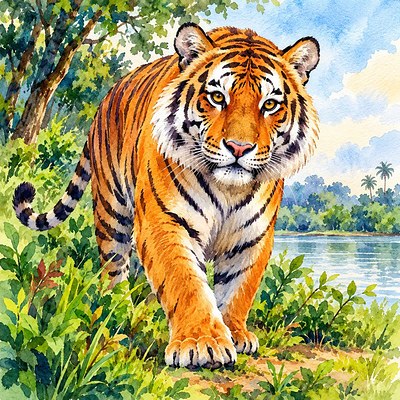}
    \caption{\bn{বাঘ}{bagh}, tiger.}
  \end{subfigure}\hfill
  \begin{subfigure}[t]{0.155\textwidth}
    \centering
    \includegraphics[width=\textwidth]{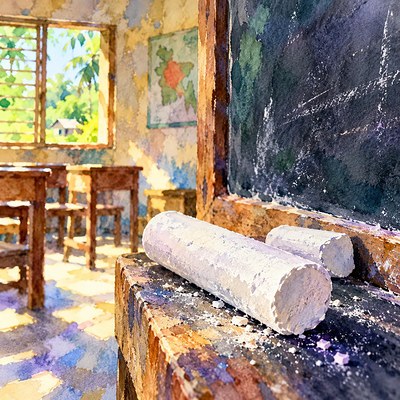}
    \caption{\bn{চক}{chok}, chalk.}
  \end{subfigure}\hfill
  \begin{subfigure}[t]{0.155\textwidth}
    \centering
    \includegraphics[width=\textwidth]{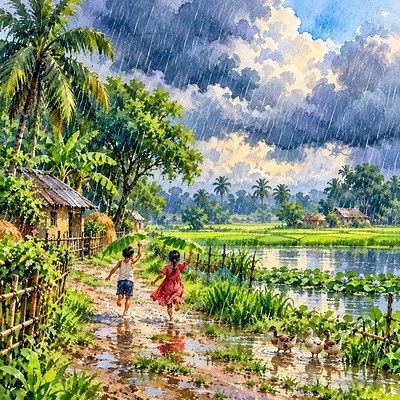}
    \caption{\bn{আষাঢ়}{ashar}, the first rainy month.}
  \end{subfigure}\hfill
  \begin{subfigure}[t]{0.155\textwidth}
    \centering
    \includegraphics[width=\textwidth]{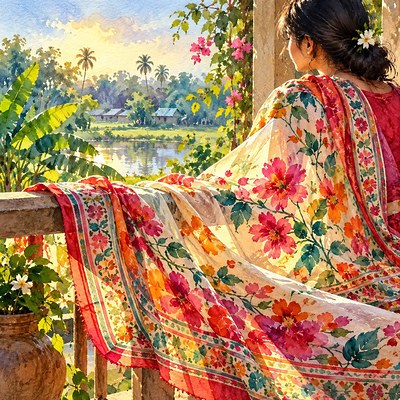}
    \caption{\bn{ওড়না}{orna}, scarf.}
  \end{subfigure}
  \caption{Six of the primer's ready-made illustrations, generated in a nostalgic, magic-realist style that draws on the landscape, everyday life and visual culture of Bengal. A family can replace any of these illustrations with its own photographs.}
  \label{fig:pictures}
\end{figure}

The illustrations in Figure~\ref{fig:pictures} depict rice in a clay bowl, a python and a tiger beside the water, chalk in a classroom, children running in the monsoon rain and a flowered scarf. I wanted the pictures to do more than illustrate individual words; I wanted them to evoke something of the culture, landscape and emotional world of Bengal. The four cards in the banner (Figure~\ref{fig:ogcard}) illustrate this intention particularly well. In the picture for \bnt{মা}{ma}{mother}, a mother in a floral sari embraces her daughter, capturing the affection and intimacy associated with the word. The picture for \bnt{চাঁদ}{chand}{moon} brings a Bengali folk rhyme to life: the moon has a face and reaches down to touch a girl's forehead, echoing the familiar rhyme in which a child asks Uncle Moon for a \bn{টিপ}{tip}, a decorative dot on the forehead. For \bnt{উৎসব}{utshob}{festival}, two girls in traditional red-and-white saris dance together in a courtyard decorated with flowers, conveying the joy of a Bengali celebration. Even the number card for \bnt{দুই}{dui}{two} places its two fish in a richly coloured aquatic landscape, recalling the rivers and ponds of Bengal.

The number pictures belong to the same dream Bengal, but they serve another purpose as well: they connect Bengal with the places where many of its children now grow up (Figures~\ref{fig:numbers-zero-one} and~\ref{fig:numbers-more}). Alongside boats, a palm tree, paddy and birds such as kingfishers, egrets and the \bn{দোয়েল}{doyel}, the oriental magpie-robin and national bird of Bangladesh, the cards feature \bnt{কদম ফুল}{kodom ful}{burflower heads}, \bn{শাপলা}{shapla} water lilies and blue \bn{অপরাজিতা}{oporajita} flowers; traditional sweets such as \bn{রসগোল্লা}{roshogolla}, \bn{কালোজাম}{kalojam}, \bn{সন্দেশ}{shondesh} and \bn{লাড্ডু}{laddu}; and \bn{চরকি}{chorki} pinwheels, marbles, bangles, clay lamps and the national flag of Bangladesh. Other cards feature things that may be more familiar to a child growing up abroad, such as tulips, strawberries, blueberries and footballs. Familiar objects can make counting easier, while I hoped that the less familiar ones would arouse the child's curiosity, prompting questions and giving an adult a story to tell. Even zero is illustrated as a scene rather than an empty frame: the same river depicted on the card for one, glowing in the low sunlight, with water hyacinth along its banks, but without its boat. The complete collection of illustrations is available in the public number list \citep{primer_numbers2026}.

The same artistic intention extends beyond the individual pictures to the frame surrounding the slate on a tablet (Figure~\ref{fig:layouts-tablet}), which follows the composition of a traditional \emph{nokshi katha}. The card occupies the centre, taking the place of the central lotus in the quilt. A band of red and indigo running stitches, interspersed with fish, waves and a green creeper with turmeric-yellow buds, runs along the edges. \bnt{কদম ফুল}{kodom ful}{burflower heads}, associated with the arrival of the monsoon, adorn the corners, while subtle quilting lines ripple across the cream ground. I kept the frame flat and the stitching slightly uneven to evoke the warmth of a handmade quilt, while allowing the illustration itself to remain the most colourful element on the screen.

On a computer, the wider screen allowed me to extend the visual world of the cards into two watercolour landscapes in place of the embroidered frame (Figure~\ref{fig:layouts-computer}). On the left, wooden sailing boats cross a wide, calm river bordered by fields of golden paddy. On the right, a thatched hut stands beneath a large tree beside a pond of pink \bnt{শাপলা}{shapla}{water lilies}, with palms, a grazing cow and a child flying a kite completing the scene. The two landscapes share a common horizon and gradually fade into a pale wash towards the centre of the screen. I wanted the card to appear as though it were floating within a single, continuous landscape, while remaining the focus of the child's attention.

\begin{figure}[tbp]
  \centering
  \begin{subfigure}[t]{0.48\textwidth}
    \centering
    \includegraphics[width=\linewidth]{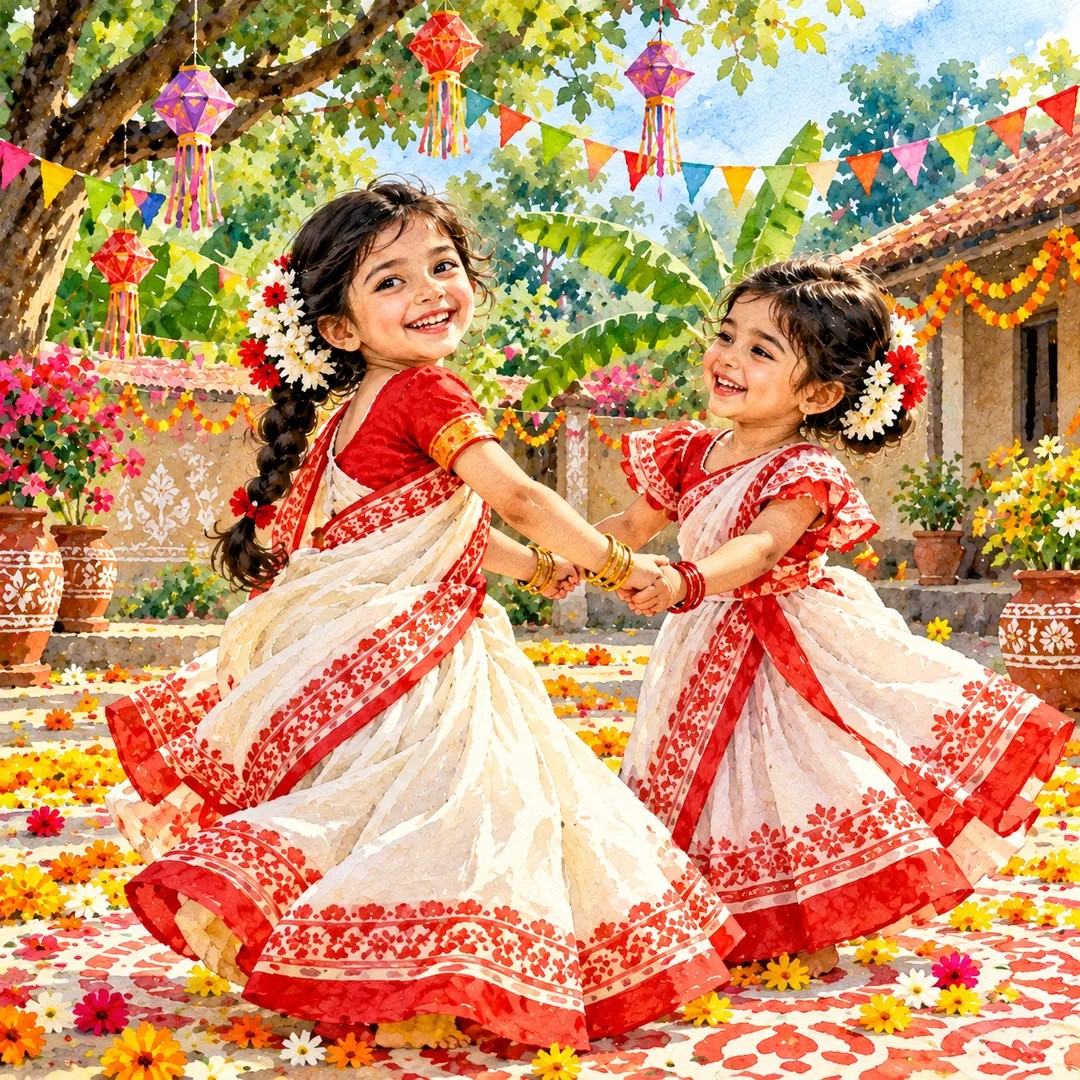}
    \caption{Initial version, with much lighter skin tones.}
    \label{fig:ai-gaze-old}
  \end{subfigure}\hfill
  \begin{subfigure}[t]{0.48\textwidth}
    \centering
    \includegraphics[width=\linewidth]{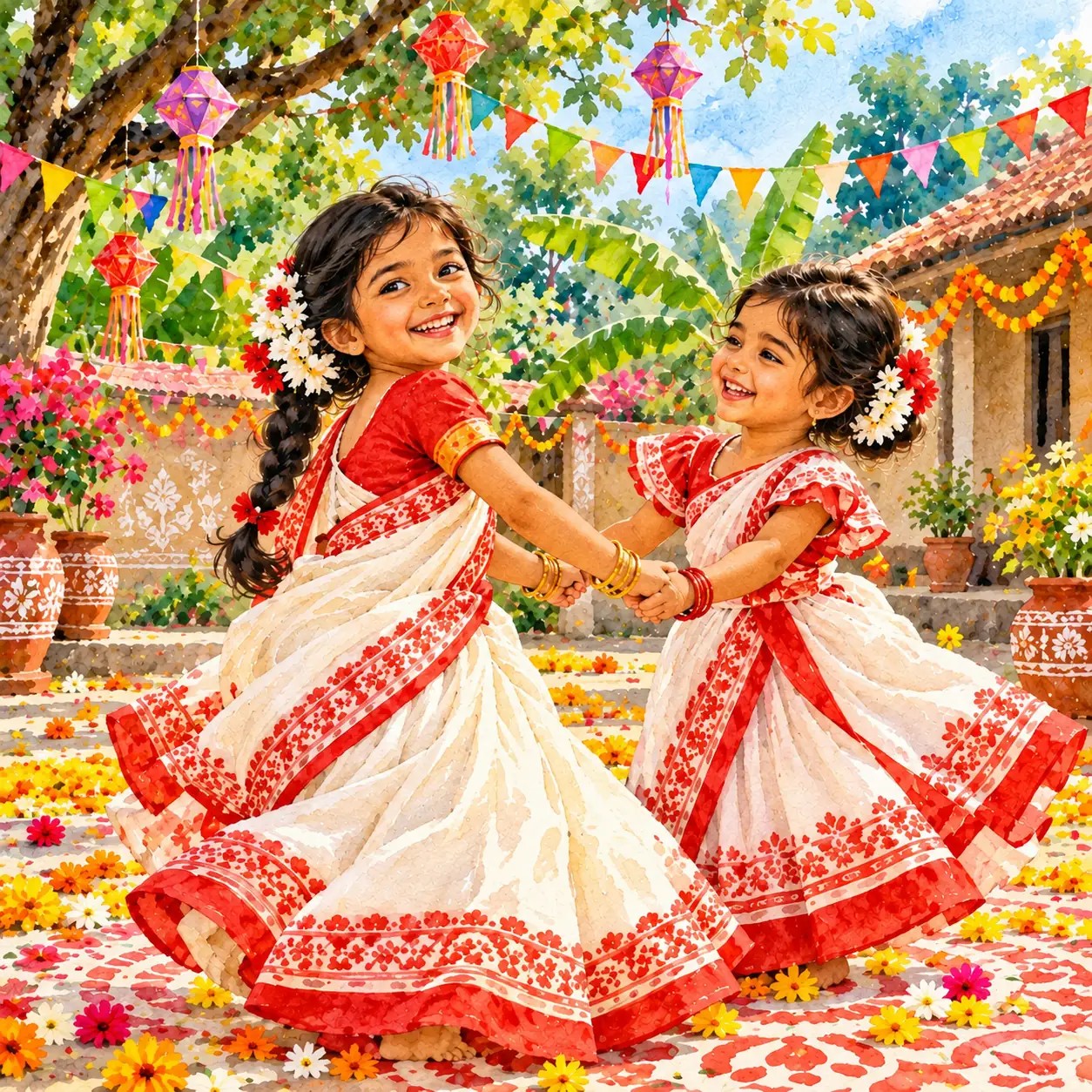}
    \caption{Revised version, used in the primer.}
    \label{fig:ai-gaze-new}
  \end{subfigure}
  \caption{The AI gaze in an illustration generated for \bnt{উৎসব}{utshob}{festival}. The image generator initially depicted the two girls with much lighter skin (a). I revised the illustration to bring their appearance closer to that of the South Asian children I had in mind (b). The revised version appears in both the primer and the banner on the first page of this paper.}
  \label{fig:ai-gaze}
\end{figure}

Through these choices, I wanted the child to encounter something of Bengal not only in the words, numbers and pictures but also in the visual surroundings in which learning takes place. The embroidered frame draws on Bengal's tradition of handmade textiles, while the watercolour landscapes evoke the quiet beauty of its countryside. Both belong to the same dream Bengal that I imagined for the cards. As a parent making a primer in my spare time, I could neither have painted nor commissioned this many illustrations.

There is a distinction here between knowing how to draw a picture and knowing what picture one wants to draw. Although I lacked the former skill, I had a fairly clear idea of the visual world I wanted to create. The image generator allowed me to give form to that idea, to compare different interpretations of it and, in the process, sometimes to develop it further. Many of the artistic decisions emerged through this process of generating, looking, rejecting and revising. The ability to produce a picture was new to me; the memories, associations and aesthetic preferences that guided its production were not.

This new role is both ambitious and risky. It is ambitious because a parent without formal training in drawing can now give a primer a coherent visual world. It is risky because the generator can produce that world only because it has learned from images made by other people, including artists whose consent was never sought \citep{jiang2023}. The primer's illustrations therefore depend on the work of others through a process fundamentally different from that of drawing the pictures myself. I have not resolved this ethical dilemma. I made a free, non-commercial primer in which families can replace every illustration with their own photographs, and I acknowledge that debt here. The non-commercial nature of the project does not, in itself, settle the question of consent.

The pictures also carry a gaze. A community study of image generators found that these systems can reproduce an outsider's gaze on South Asian cultures, shaped by both global and regional inequalities \citep{qadri2023}. I encountered this gaze in my own illustrations. For \bnt{উৎসব}{utshob}{festival}, the image generator initially depicted the two girls with much lighter skin (Figure~\ref{fig:ai-gaze-old}). I had to revise the illustration to bring their appearance closer to that of the South Asian children I had in mind (Figure~\ref{fig:ai-gaze-new}), and I revised every other illustration in which I encountered a similar bias.

This experience matters because the illustrations are intended for children who are discovering their own cultural inheritance. The repeated preference for lighter skin is not merely an aesthetic issue in this context. It also concerns whose appearance is presented to the child as familiar, beautiful and worthy of representation. Bengal has a wide range of skin tones, and I do not want the primer to replace one narrow representation with another. My concern is with the preference that repeatedly emerges from the generator's choices, rather than with the presence of any particular skin tone.

The illustrations also require a more ordinary but no less important kind of scrutiny. Image generators do not always depict bodies correctly \citep{lu2024}. A human hand may have six fingers or four, a figure may have an extra hand or a missing leg, and a hand can even appear where a leg should be. Such anatomical errors are easy to overlook because the rest of the picture may be visually convincing. I had to correct several of them in my own illustrations. Correcting one error could also introduce another, even when I explicitly asked the generator to leave the rest of the picture unchanged. Revising a generated illustration therefore requires looking again at the whole picture, rather than assuming that the revision has affected only the detail in question.

Image generators also struggle to depict an exact number of objects, particularly as the number increases, and they handle the concept of zero poorly \citep{kajic2024}. For a child who is learning to count, often using their own fingers, a human hand with six fingers or a picture for seven that contains eight objects is not a minor mistake. Each number card must show precisely the number of objects it represents, from one boat to a hundred raindrops. I counted the objects on every number card myself.

Anyone using generated illustrations to teach young children should check every picture carefully. Count the fingers, hands, legs and objects, however convincing the picture looks. The artistic quality of a picture offers no assurance of its educational accuracy. Indeed, the more visually convincing a generated picture is, the easier it may be to overlook a small but consequential error.

My own dream Bengal is partial as well, even after I corrected the faces. It is predominantly rural, green and peaceful. It leaves out the streets of Dhaka and the city flats in which many Bangladeshi families live. I chose this nostalgic setting deliberately, but I do not think it should be the only Bangladesh a child encounters. This is another reason why every illustration can be replaced with a family's own photographs.

AI saved me work in making the pictures. Making them replaceable leaves it to families to correct or broaden my picture of Bengal. There is also a difference between the Bengal I remember as an adult living abroad and the Bangladesh that a child growing up there experiences today. The landscape of my childhood and imagination is one legitimate representation, but it is not a comprehensive account of the country or of the lives of its children.

A responsible roadmap for the primer would therefore treat the dream Bengal as one collection among several, each developed with the same artistic care. Other collections could depict urban life and city flats, different regions and landscapes, a wider range of skin tones and occupations, different family structures, children with disabilities, and religious and cultural diversity without reducing people to markers of identity.

Many families will never change a card, and others will change only a few. For these children, the default collection remains, in practice, the visual world of the primer. Even a few pictures that broaden the current representation would help: a street in Dhaka, a city flat, a busy household or a child with a phone on a bus. I would like these aspects of contemporary Bangladesh to receive the same artistic attention that I have given to the rural Bengal of memory.

\subsection{The voices: directing a Bangladeshi voice}
\label{sec:ai-voices}

For the voices, I used Gemini 3.8 Flash TTS (\texttt{gemini-3.8-flash-tts}), Google's text-to-speech model, which can design a voice from a description in ordinary language and is documented as supporting regional accents \citep{google2026tts}. Here, the new role I took on was that of a voice director. I described the voice I wanted, its accent, pace and manner of delivery, listened to every clip, and regenerated those that did not sound right.

Language technology serves only a small proportion of the world's languages well \citep{joshi2020}. Before this project, I had found very few online Bangla voices that sounded like everyday Bangladeshi speech. Of the voices I tried, Gemini came closest to what I wanted. I could ask for a soft, slow female voice speaking everyday Bangladeshi Bangla and receive something remarkably close to that description.

Readers can judge the result for themselves. The same model produced the two synthetic readings of Sheikh Mujibur Rahman's speech of 7 March 1971 that I compare in Section~\ref{sec:mujib-speech}. Both readings received identical instructions except for the requested pronunciation, that of Dhaka or that of Kolkata. Appendix~\ref{app:speech} provides links to both readings alongside the original recording. Listening to them side by side is perhaps the simplest way to appreciate what impressed me: changing the written description of an accent was enough to make the same synthetic voice move, to my ear, from one spoken standard to the other.

The ready-made voices in the primer are synthetic, either designed from a written description or selected from Gemini's prebuilt studio voices. None is a clone of a real person's voice. The voice script specifies three voice designs: a young preschool teacher, a mother and an elder sister (\bn{আপু}{apu}), each speaking softly, slowly and clearly, with a ``natural standard Dhaka Bangla accent''. A short instruction for each kind of clip then specifies the desired delivery, for example ``calm, soft and very clear, speaking very slowly'' for spellings and ``very happy, excited and proud'' for praise. The rhymes have their own readers, some with a woman's voice and some with a man's, with the same reading instructions maintained throughout the verses of each rhyme.

Directing a voice required more than a single instruction. The generated speech sometimes drifted towards a Kolkata accent, and the build instructions therefore specified that such clips should be regenerated in Bangladeshi Bangla, with a Dhaka accent. I also slowed the recordings to suit a three-year-old listener.

Reading a rhyme places greater demands on the voice than pronouncing a single word. The pronunciation may be correct while the reading still sounds unnatural. Phrasing, pauses, rhythm, intonation and emotional expression all affect how a child experiences a verse. Just as I wanted the illustrations to convey the mood of each rhyme, I wanted the readings to convey something of its humour, tenderness, excitement or melancholy. A fuller technical evaluation should therefore examine both the linguistic accuracy and the expressiveness of the readings.

All the voices were generated during development, between September and November 2026. Working within the free tier's daily request limit meant batching several clips into a single request and separating them afterwards. The app ships only the resulting audio files. It runs no speech model of its own and sends nothing to Gemini or any other AI service.

Because the models are probabilistic, proprietary and subject to change over time, the same instructions cannot guarantee an exact reproduction of these voices. This is another reason to retain the generated audio files themselves, alongside the voice descriptions and reading instructions kept in the app's source. Publishing these instructions as supplementary material would provide a starting point for a Sylheti or Chittagonian family wishing to generate voices for its own variety, once text-to-speech models become capable of speaking it adequately.

I also see an irony in this process. To address a gap in the online record of Bangladeshi Bangla, I used a machine to create another standard voice, another default of the kind I question in Section~\ref{sec:standard}. Although the new voice sounds closer to the Bangla I wanted the primer to speak, it cannot represent all Bangladeshi speakers. It is still a selection from the diversity of the language.

My response to this problem is the same one that guides the rest of the primer: the machine-generated voice is a replaceable starting point. A mother, father, grandparent or another member of the family can record over it. I would rather a child hear the imperfect recording of a familiar and loving voice than be required to listen to a technically polished synthetic one.

There is also a gendered dimension to the defaults. The ready-made voices for the letters, numbers and spoken prompts are women's voices; only the rhymes include both women's and men's voices. Many of the illustrations also centre mothers, while in many families much of the daily work of early literacy already falls on mothers. A primer intended to support families should be careful not to reinforce the expectation that this work belongs to women alone.

The response I have designed so far is the possibility of using the family's own recordings, which can be made by anyone. A later version should also offer a choice of ready-made voices for the cards, including a man's voice and an older voice. The voice studio should invite fathers and grandfathers to participate as explicitly as it invites mothers and grandmothers.

A listen-and-repeat mode would also include some of the very people whose Bangla this paper seeks to honour: the studio could play a word, and an elder who reads little Bangla could repeat it in their own speech. Their ability to read the written language should not determine whether their spoken language can become part of a child's primer.

\subsection{What stayed with me: which Bangla a child hears first}
\label{sec:ai-language}

Some decisions I was unwilling to delegate to a tool: which word a letter is introduced through, which form of a number a child hears, which voice speaks first, which picture is retained, and what the app may and may not record. Generating these materials has become relatively inexpensive; making the linguistic, cultural and educational judgements that determine their suitability remains consequential.

Choices between linguistic forms appear throughout the primer's content. For \bnt{থ}{tho}{the letter tho}, the second word is \bnt{থলি}{tholi}{bag}, rather than the West Bengal form \bnt{থলে}{thole}{bag}. The number cards make similar choices: \bno{২০}{}~(20) is \bn{বিশ}{bish} rather than \bn{কুড়ি}{kuri}, and \bno{৪৪}{}~(44) is \bn{চুয়াল্লিশ}{chuyallish} rather than \bn{চৌচল্লিশ}{chouchollish}, although a family can change either (Appendix~\ref{sec:set-cards}). The tools could generate any of these forms. Deciding which Bangla a child should hear first in the ready-made primer was my task.

Three aspects of the development illustrate where these choices arise: the synthetic voice that drifted towards a Kolkata accent (Section~\ref{sec:ai-voices}), the faces that initially appeared with much lighter skin than those of the children I had in mind (Figure~\ref{fig:ai-gaze}), and the choices of words and number forms described above. In the first two cases, the tools' defaults leaned towards the very linguistic standard, or the very cultural gaze, that this paper questions. In the third, I made the choice myself.

These are observations from practice rather than the results of a systematic benchmark, but they are consistent with concerns raised elsewhere in research on language technology. Language models have been shown to carry hidden prejudices against speakers of a stigmatised dialect \citep{hofmann2024}, and speech recognition systems make considerably more errors for some groups of speakers than for others \citep{koenecke2020}. Generative AI may therefore become another channel through which standard language ideology operates. A variety that is less well represented in training data may be pulled towards a better-represented neighbour, even when the user explicitly requests otherwise.

When a model supports Bangla, whose Bangla does it support? Which varieties can it reproduce reliably, and which one do I hear if I ask only for Bangla? A model can support the language and still leave many of its speakers unable to hear their own speech adequately represented.

The same applies to the visual representation of a culture. A model may be capable of generating a recognisably Bengali scene, while still reproducing a narrow set of assumptions about the appearance of Bengali people, their surroundings and their lives. Producing something recognisable is only the beginning of the representational task.

The tools generated much of the code, imagery and speech, and their capabilities and defaults shaped the choices available to me. I selected, rejected, revised and ultimately released the results. I remained responsible for the primer's linguistic and cultural decisions.

I must, however, ask the same question of myself. Whose Bangla did I choose for the primer? I made those choices as one member of the Bangla-speaking community (Section~\ref{sec:intro}). My experience of Bangla, my memories of Bengal and my understanding of childhood are necessarily partial. That is why I have made these choices visible and, wherever possible, left them open to revision by the families themselves.

\subsection{Cautiously optimistic: using AI the right way}
\label{sec:ai-outlook}

My overall impression is cautiously optimistic. In my spare time, I made a primer whose software, illustrations and voices would otherwise have required the work of a programmer, an illustrator and a voice artist, as well as a budget that a personal family project does not have. Yet every hat I put on brought with it a new way to fail: code I had not read, pictures containing errors in anatomy or counting, and voices that drifted towards a neighbouring spoken standard.

The use of such tools also seems increasingly inevitable. In the 2025 Stack Overflow survey, 84\% of developers reported using or planning to use AI tools, while 46\% did not trust the accuracy of their output \citep{stackoverflow2025}. The question is therefore less whether to use these tools than how to use them well. The evidence points in both directions.

In a field experiment with management consultants, AI improved performance on tasks within its capabilities but worsened it on tasks just beyond them, a boundary the authors describe as a jagged technological frontier \citep{dellacqua2026}. Story ideas supplied by a language model made individual stories more creative, but also made the stories collectively more similar \citep{doshi2024}. Knowledge workers who placed greater trust in AI reported engaging less in critical thinking \citep{lee2025}, while a study of writers who relied on a language model found weaker brain connectivity and difficulties recalling and quoting their own essays \citep{kosmyna2025}. In scientific research, AI tools may also create illusions of understanding, leading researchers to believe that they understand more about the world than they actually do \citep{messeri2024}.

In my own research on how people use AI, I distinguish between help that supports a person's own effort and help that replaces effort the person wishes to retain. I explored this distinction in PAUSE, an earlier tool I built to help adults reflect on their own use of AI \citep{alam2026b}. Like the primer, PAUSE runs entirely in the browser and collects no data.

For me, this distinction is central to using these tools well, in creative work and analytical research alike. The important question is which parts of an activity a person is willing to delegate and which are integral to what they want to achieve through that activity.

In this project, I delegated much of the programming, drawing and recording. Performing these tasks myself was not essential to what I wanted to achieve by making the primer. I retained the judgements about language, childhood, culture and the educational experience I wanted to create. These were the parts of the work that mattered to me personally and that made the primer mine.

I do not mean by this that programming, drawing and recording are inherently less valuable forms of human effort. For a person who wishes to learn programming, develop as an artist or cultivate their own voice, delegating these activities could defeat the very purpose of the work. The distinction depends on the person's intention. What I was willing to delegate in making this primer may be precisely what another person wishes to retain in making theirs.

In practice, my approach involved several habits: deciding which effort I wanted to retain; checking the output against reality rather than relying on the tool's own account of its work, whether by testing on real devices, counting fingers or listening to every clip; identifying the defaults and correcting those I considered inappropriate; retaining the generated files, specifications and tests because the models will change; and being open, as I have tried to be throughout this section, about how the work was made.

A tool can produce pictures, audio clips and hundreds of lines of code far faster than I can check them. As the cost falls, the temptation to add more grows. Each new feature, picture and recording is one more thing I have to answer for.

Much of the effort I saved went into choosing, checking and revising. I had to find a fault peculiar to one device, look for an extra finger in a crowded picture and ask why the girls' skin was so light. I listened to hundreds of clips for pronunciation, rhythm and suitability for a young child. Was the Dhaka voice drifting towards Kolkata again?

The difficulty is that the expertise needed to evaluate a generated artefact is not necessarily the same as the expertise needed to produce it. I could recognise an inappropriate Bangla pronunciation without knowing how to build a text-to-speech model. I could identify a cultural or anatomical error in an illustration without being able to draw the illustration myself. In the case of the software, my engineering background helped me define its architecture and assess its behaviour, although I did not examine every line of the resulting code.

This distinction also has implications for what it means to make creative and technical work more accessible through AI. These tools have made it possible for people to undertake work that previously required skills or resources they did not possess. They have not necessarily given those people the knowledge required to recognise every failure in that work. My account reflects the experience of one person who works professionally in AI engineering and has an academic background in both AI and linguistics. A parent without that background may find the tools considerably harder to direct or their output harder to assess for a project of this kind (Section~\ref{sec:limits}).

Nor does my own background make me equally qualified to judge every aspect of the primer. My knowledge of Bangla does not substitute for a thorough review of the software, just as my knowledge of software engineering does not establish the educational effectiveness of the primer or make my cultural judgements representative of every Bengali family. There are limits to what one person can responsibly assess, even when that person can direct the production of a substantial body of work.

A human in the loop must do more than give instructions and approve the result. It takes knowledge to recognise a failure, time to look for it and authority to reject or revise the work. One person can now work across several disciplines. Each still calls for its own judgement, and larger projects with graver consequences may need several people whose skills complement one another.

I used AI extensively to make the primer. The child needs none of those tools. The software, pictures and recordings are already on the device. For a word without a recording, the family can use the device's own local Bangla voice where available, or switch it off. The child need never interact with a model, and no model decides which Bangla the child should hear.

Indeed, much of the design allows the family to replace what the AI produced. A generated illustration can give way to a family photograph, a synthetic voice to that of a grandmother, and a ready-made word to one that the child already knows from home. In this sense, I have used AI to create a starting point for an experience that can become increasingly personal and human. The more of the family's own language, voices, pictures and memories enter the primer, the less central the AI-generated materials become.

I find this a particularly meaningful use of these tools. They enabled me to make something that I hope will encourage conversations between children and their parents and grandparents, without requiring the tools themselves to become part of those conversations. For this project, the value of AI lies partly in what it has made possible beyond the use of AI itself.

The tools took over much of the production. My intentions, memories, skills, decisions and judgements still shaped the primer. I am more optimistic about what one person can make with AI and more conscious of the responsibility that comes with it.

I believe human knowledge and judgement will remain essential wherever AI is used. As these tools grow more capable and autonomous, they can produce more than any one person can examine. How to preserve meaningful human oversight at that scale remains an open question. For me, the person in the loop must still be able to understand, question and take responsibility for the work.

\section{Personalisation beyond a single standard}
\label{sec:personal}

Earlier in the paper, I made the case for recognising more than one centre of norms within Bangla (Section~\ref{sec:ownstandard}). I now return to the question of linguistic plurality at the scale of the family. Table~\ref{tab:matrix} shows what a family can change in the primer, while Section~\ref{sec:ai} examined how I produced and selected its ready-made materials. Drawing on all three themes, I develop my second argument: personalisation as a response to standardisation. I consider why the choices available to families matter for learning, for the family's own Bangla and for the place of the standard in a child's first encounter with literacy.

\subsection{Learning through the familiar}
\label{sec:familiar}

Research suggests that children learn more readily when teaching builds on the knowledge already present in the home. \citet{moll1992} called this a household's funds of knowledge and showed how teachers could bring it into the classroom. In \bn{আমার বর্ণমালা}{Amar Bornomala}, this household knowledge enters the primer directly through words, objects, faces and voices. There is also evidence that young children remember things more readily when those things are marked as their own. In one study, children remembered pictures of toys assigned to them better than pictures of toys assigned to another child \citep{cunningham2013}. A card for \bnt{মা}{ma}{mother} that shows the child's own mother draws on the same tendency.

Research on personalised books offers evidence closer to the act of reading. In a small preschool study, children learned new words better from personalised sections of a picture book \citep{kucirkova2014}. A larger study with Chilean families found that personalised books encouraged several forms of verbal and emotional engagement during shared reading \citep{mendive2023}. Familiarity can therefore give an adult and a child more to recognise, talk about and remember together.

This evidence provides a plausible rationale for the design, not an established effect. The memory advantage for toys assigned to a child is an analogy for a personalised alphabet card, not evidence about literacy. Similarly, studies of personalised books concern engagement and word learning in particular settings; their findings cannot be assumed to extend to recognising Bangla letters, oral spelling or the later learning of a standard.

Saying a letter's name, hearing a word and reading that word independently are different skills, and teacher-style oral spelling is not the same as teaching a child to segment and decode. For me, the question that matters most is transfer: whether a child who learns a letter on a family card can later recognise it without the familiar picture (see the \hyperref[focus:learning]{proposed test of letter recognition}).

Research on the relationship between dialect and early reading points in more than one direction. In Arabic, where children learn to read in a standard that nobody speaks at home, sounds that exist only in the standard are harder for young children to isolate and decode \citep{saieghhaddad2003}. This supports beginning with familiar speech, but also argues for teaching the sounds of the standard explicitly later.

Among African American children, familiarity with the school variety of English was related to early reading achievement \citep{charity2004}. Teaching the standard by contrast rather than by correction, as \citet{wheeler2006} and \citet{siegel2010} describe, is closer to the additive sequence I propose than either immersion in the standard or avoidance of it.

The letter on the app's welcome and about pages (Section~\ref{sec:welcome-and-about} and Appendix~\ref{app:letter}) imagines this experience from the child's point of view. It describes a child hearing \bn{অ-তে অজগর}{o for ojogor}, o for python, which is also the primer's ready-made card for \bno{অ}{o}, in the voices of a mother, father, grandmothers and aunts. It then asks what link between a letter and a word could be more natural than \bnt{ন-তে নানী}{no for nani}{no for maternal grandmother} when the grandmother's own photograph appears on the card \citep{alam2026a}. This is a card that I imagine a family making: the ready-made words for \bn{ন}{donto no} are \bnt{নদী}{nodi}{river} and \bnt{নৌকা}{nouka}{boat} (Table~\ref{tab:words}). My hope is that learning in this way will be more effective, more joyful and, eventually, a happy memory.

\subsection{Keeping the family's Bangla}
\label{sec:familybangla}

In whose Bangla does a child first meet the letters? Heritage speakers grow up with a home language and later shift towards the dominant language of the country, often before they have fully acquired the home language \citep{polinsky2007}. In the case of Bangla, that home language is often a regional variety. Materials that offer only the standard can ask a child to learn letters through words that the family itself may never use. Research on family language policy describes both the explicit and the unspoken choices families make about language at home \citep{king2008}.

In the app, those choices take a concrete form: which word to use for water, what to call a grandmother, and whose voice should say the letters. Since the ready-made alphabet cards include no word for water and none for a grandparent (Table~\ref{tab:words}), the first two choices are entirely the family's. A Sylheti-speaking grandmother can record her own word for a picture. Families on either side of the word pairs in Section~\ref{sec:strand-culture} can each use their own form, and the app does not decide which one is correct. Research in complementary schools also shows that decisions about what counts as a heritage language are decisions about identity \citep{blackledge2008}.

Nor does a family have a single voice. Families contain differences in generation, gender, region, class and language preference, and one adult's control of the settings can reproduce a hierarchy of its own. A grandparent may speak one variety and a parent prefer another; a child may prefer a mixed form; a family with two heritages may have more than one home language. The primer can already accommodate some of this variation, because a letter can carry several cards with different words and voices, although it does not yet allow several voices to share one card.

Belonging, moreover, is not a compulsory feeling. A child may love a parent's language, refuse it for a time, mix it with Swedish or English, or have a complicated relationship with a familiar voice. A respectful primer should allow for these differences in how a child engages with the language.

The rhyme module extends the question of variation within a family from the choice of words to the performance of a text. For a folk rhyme, the version a grandparent remembers may differ from the one in a printed collection. Such variation is part of the history of Bangla folk rhyme \citep{shahed1993,sircar1997chhara}. For an authored poem, by contrast, members of a family may read the same written lines with quite different accents, rhythms and expressive choices. The distinction between the two cases is important: preserving an authored text and recognising the family's pronunciation are compatible aims, while documenting a variant of a folk rhyme may itself be a contribution to the record of that tradition.

The rhyme settings retain the printed text of the ready-made rhymes while giving families control over their pictures and recordings. Families can also add rhymes of their own, each with its own text, voices and pictures (Appendix~\ref{sec:set-rhymes}). A family can therefore preserve the version of a folk rhyme that a grandparent remembers, in the grandparent's own words and voice, alongside the printed version in the same menu. It can also add a regional rhyme that has not entered the ready-made collection. The texts of the authored poems remain unchanged, while the family's variants have a place of their own.

In this sense, the primer turns family language policy from an analytic concept into a set of small, visible acts: choosing, recording and repeating. It lets a family ask not only ``What is correct?'' but also ``What do we say, who says it, and what do we want the child to hear first?''

The app's welcome and about pages express this idea of linguistic plurality through the image of a river (Section~\ref{sec:welcome-and-about} and Appendix~\ref{app:letter}). Bangla flows like the Buriganga for some people, and like the Surma, Karnafuli or Padma for others, with each river beautiful in its own way. The full letter follows Bangla through eight rivers: the Buriganga of Dhaka, the Surma of Sylhet, the Karnafuli of Chattogram, the Karatoya of Rangpur, the Dhansiri of Barisal, the Madhumati of Kushtia, the Padma of Rajshahi and the Ganga of Kolkata. The Dhansiri is also the river of Jibanananda Das's best-known poem of return, \bnt{আবার আসিব ফিরে ধানসিড়িটির তীরে}{abar ashibo fire dhanshiritir tire}{I shall come back to the banks of the Dhansiri}.

The letter locates the beauty of Bangla in the variation in its pronunciation, spelling, words, sentence patterns, idioms, songs, rhymes, stories, folk customs, culture and meaning \citep{alam2026a}. I designed the app with this idea in mind, so that each family can shape pronunciation, spelling, words and pictures in its own way and make the primer feel like home. Spelling here means the written form of the family's own words; the alphabet and the rules of oral spelling stay shared (Section~\ref{sec:fixed}).

Keeping the family's Bangla does not mean keeping it separate from the other languages a child speaks. \citet{paris2012} argues that teaching should sustain the languages and practices of communities rather than use them only as a bridge to the dominant norm. \citet{creese2010} show how bilingual children learn when their languages are used side by side. The meaning field on each card serves the same purpose in my design. A card can place \bnt{মা}{ma}{mother} next to \emph{mamma} in Swedish or \emph{mum} in English, allowing the child's two linguistic worlds to meet on one card.

Skills and concepts learned in one language can carry over to another, as \citet{cummins1979} proposed in the developmental interdependence hypothesis. Time spent learning Bangla therefore need not come at the expense of learning the school language.

In immigrant families, adolescents who spoke their parents' language with them reported the closest relationships \citep{tseng2000}. Greater proficiency in the heritage language was also associated with better parent--adolescent relationships and a stronger ethnic identity \citep{oh2010}. Both studies are correlational. In the first, the quality of the relationship predicted later language use rather than the reverse.

My case for keeping the family's Bangla rests on the possibility of bringing a child closer to the family and its world.

\subsection{A shared alphabet, a plural language}
\label{sec:shared}

\citet{milroy2001} defines standardisation as the imposition of uniformity. Literacy does, of course, require some uniformity. A child who learns \bnt{ক}{ko}{the first consonant} needs to learn the same written letter that other readers use. I therefore keep the alphabet, its order and the rules of oral spelling fixed, and write the ready-made words in conventional spelling. What I leave flexible is what can reasonably vary: the words used to illustrate each letter, how they are written and pronounced, and the voice that says them.

I am not arguing against standard Bangla. Children may need it later for school, work and literature. My argument concerns the order in which children encounter the speech of home and the standard. A child can first meet the letters through speech that is already known and loved, and later add the standard as another variety, rather than first encounter it as a correction.

A primer cannot change the linguistic market described by \citet{bourdieu1977}. It can, however, avoid teaching a child at the first stage of literacy that the family's way of speaking has less value. I think this order matters even more in Bangladesh, where the prescribed pronunciation and register remain far from much everyday speech (Section~\ref{sec:standard}).

I would like to give this design principle a name that allows it to travel beyond Bangla. I call it a shared alphabet with a plural language, or, in more general terms, shared infrastructure with plural realisation: a fixed layer of script, letter order and the rules of oral spelling, and a variable layer of words, pictures, voices and sentences that the family controls. Seen in this way, the primer is a small theory of linguistic governance. In public life, institutions decide what is correct; on this screen, within a shared framework, the household decides what belongs beside a letter.

The pattern applies to any language whose children learn their letters through a variety they do not speak at home, such as Arabic, Tamil, Sinhala, Swiss German, Greek in Cyprus or Norwegian. It could also serve a Sylheti family that wants its children to learn Syloti Nagri, by changing the fixed layer while retaining the principle.

The strongest scholarly objection to the additive sequence is that it can still treat home varieties as appropriate only for the home, and so preserve the hierarchy it claims to soften \citep{floresrosa2015}. I take the objection seriously. My answer is that the primer does not ask a family to leave its words behind at any stage; the standard is meant to be added beside them, not to replace them.

The design can do more to make this distinction visible. At present, a family recording replaces the app's voice on a card, which can support substitution as easily as addition. A later version could keep both: a home recording and a standard recording of the same word, neither marked as wrong, with the family choosing which the child hears first. A card could also show a home word and a school word side by side. The several cards that a letter can already hold are a first step in that direction (Section~\ref{sec:family-example}). Alternative content packs would be another step: sets of words, pictures and voices contributed by communities, for example one with \bn{জল}{jol} and \bn{দিদিমা}{didima}, a Sylheti set, a Chittagonian set or a West Bengal set, which a family could load instead of the defaults.

\section{A primer as memory and heritage}
\label{sec:memory}

What becomes of a family card once the child knows the letter? I hope the child will one day recognise \bn{ন}{donto no} without the grandmother's photograph. I hope the child will still want the photograph long afterwards. In Section~\ref{sec:personal}, I considered personalisation as a response to standardisation. My third argument returns to cultural inheritance (Sections~\ref{sec:divides} and~\ref{sec:shared}), this time within the family. Families can replace AI-generated material with their own (Section~\ref{sec:ai}) and keep it on their device long after the lesson (Section~\ref{sec:privacy}).

The app's welcome and about pages end with a hope (Section~\ref{sec:welcome-and-about} and Appendix~\ref{app:letter}). They ask that a child's sweetest early moments remain in the app as a digital diary: the words of grandparents, the child's first babble, and the encouragement of parents, all of which may later become memories, dreams and stories \citep{alam2026a}.

My primer calls a child's first lessons \bn{হাতেখড়ি}{hatekhori} (Figure~\ref{fig:welcome}), the name of the ceremony in which a child first writes letters. The word thus connects learning to read with a family ritual. The backup file (Appendix~\ref{sec:set-backup}) gives this hope a practical form, allowing a familiar voice to travel from a distant country to the child. This brings me to a question that extends beyond literacy: can a primer also become a place in which memory and heritage are preserved?

Jan Assmann distinguishes communicative memory, which lives in everyday talk and reaches back about three generations, from cultural memory, which a group fixes in texts, images and rites so that it can last \citep{assmann1995}. A grandmother saying \bnt{ন-তে নানী}{no for nani}{no for maternal grandmother} on a card is communicative memory given a durable form. At the scale of a family, I think the primer can help move memory from the first kind towards the second when families return to those recordings and pass them on.

\citet{nora1989} argued that societies create sites of memory, \emph{lieux de mémoire}, when the living settings in which memory once passed on by itself have disappeared. Migration can do something similar at the smaller scale of the family. A child in Stockholm does not absorb Bangla, its rhymes and its festivals from the street. A primer filled with family voices and pictures of a remembered Bengal can become a small, private place in which that memory is kept. In Bangladesh, the alphabet already carries this kind of memory because, since 1952, its letters have also carried the memory of those who died for them.

These concepts operate at different scales, and I want to keep them distinct. Family memory is what relatives preserve: recordings, photographs, names, dates and stories. Community memory is what a community passes on through shared practices and materials. Collective or national memory concerns public histories such as those of 1952 and 1971.

A backup file can plainly take part in family memory; its relationship to collective memory is far more mediated. At the scale of a family, the primer can hold both a lesson and a relationship, and its recordings may become part of family memory when relatives preserve, describe, revisit and choose to pass them on. They do not become collective heritage by themselves.

The letter on the welcome and about pages describes the difficulty of passing on this inheritance from within the diaspora (Section~\ref{sec:welcome-and-about} and Appendix~\ref{app:letter}). For those of us scattered around the world with Bangla in our hearts, it says, teaching the language to our children becomes difficult. Customs, history and culture that once passed from one generation to the next can fail to reach them. Bangla is therefore taught not only for reading and writing, but also to open another world, a world of \bn{মায়া}{maya}, of affection and enchantment \citep{alam2026a}.

The letter expresses the hope that a child's first encounter with this dream Bengal will create a wish to know more about a country ``surrounded by memories''\bnorig{স্মৃতি দিয়ে ঘেরা}. The phrase comes from Dwijendralal Ray's 1905 song \bnt{ধনধান্য পুষ্প ভরা}{Dhono dhanno pushpo bhora}{filled with grain and flowers}, which calls that country one made of dreams\bnorig{স্বপ্ন দিয়ে তৈরি} and surrounded by memories.

\citet{smith2006} argues that heritage is a cultural practice through which people make meaning and identity. She also argues that an authorised heritage discourse tends to privilege monuments, experts and the nation. I see a close parallel with standard language ideology (Sections~\ref{sec:divides} and~\ref{sec:standard}), because in both cases an authority decides what counts. Visva-Bharati's Music Board guarding the ``correct versions'' of Tagore's songs is one example (Section~\ref{sec:poets}).

The heritage in this primer is of a different kind: a grandmother's word for water, a father's way of spelling a conjunct, or a family photograph. Research on domestic archives helps explain how ordinary objects acquire value through the relationships and experiences they carry \citep{kirk2010}. Work on digital mementos and technology heirlooms extends the same concern to material that families can revisit and inherit \citep{petrelli2010,odom2012}. The primer keeps such material in use, rather than merely storing it. A voice that teaches a letter also becomes part of the memory of learning that letter.

With the addition of rhymes, the family can preserve something more than a collection of familiar words. A recording of a grandmother reciting a rhyme retains something of her performance: her cadence, her pauses, her way of making a child laugh. UNESCO treats oral expressions, including nursery rhymes, as forms of intangible cultural heritage through which knowledge and shared memories pass between people. It also stresses that variations in performance and transmission between generations are central to their vitality \citep{unesco_oral_nd}.

The purpose of recording a rhyme is therefore not to freeze it into a single correct version, but to give the child a way to hear a particular person's version again. The app can offer a meeting place between a published literary collection and the living practice of recitation within a family. A family can also preserve what no published collection holds: a rhyme in the words a grandmother remembers and in her own voice, or one the family has made up together. Either can be added to the primer as a rhyme of the family's own (Appendix~\ref{sec:set-rhymes}). The app cannot, however, replace the practice of recitation itself.

The app's welcome and about pages describe the rhymes in this spirit (Section~\ref{sec:welcome-and-about} and Appendix~\ref{app:letter}). Its guide to the rhyme settings asks a parent to give each card a picture and a voice, and to ``carry your own first encounter with Bangla literature into the future''\bnorig{বাংলা সাহিত্যের সাথে আপনার প্রথম পরিচয়কে পৌঁছে দিন ভবিষ্যতে} \citep{alam2026a}. A recording made to teach a verse may one day be kept because it holds a voice that is no longer present.

Seen in this way, the backup file can become a small digital heirloom. It stores pictures, voices and words in common formats, so it may still be usable many years from now. Digital memory, however, is fragile. A family should keep more than one copy, together with names, dates and descriptions that will help a later listener understand what was preserved \citep{loc_nd}.

The primer already provides some of what a digital heirloom needs. The ZIP backup contains a plain-text README and a readable JSON index. It stores recordings as WAV files and pictures as WebP, JPEG or PNG files (Section~\ref{sec:privacy}). The app still restores backups made by much older versions, and a browser check confirms this for one of them. It asks the browser for persistent storage when a family presses a button, and it advises iPhone and iPad users to add it to the home screen.

The archive takes on a different meaning when it contains the child's own voice or the voices of several generations. For a family that chooses to pass such material on, it would be useful to document who made each recording, when it was made, whether it follows the published text and what significance it holds for that person. A rhyme added by the family retains its title and writer's name, or \bno{লোকছড়া}{lokchhora} for a folk rhyme, but not the identity of the person who recited it or the date of the recording. Such contextual information is a recommendation for the family archive, not a claim that the current app provides fields for all of it.

I would extend the voice studio's backup reminder to every recording session. I would add an archive export with a small web page that plays everything without the app, fields for who made each recording and when, and an optional password for backups containing children's photographs. I would also commit publicly to keeping old backups readable in future versions. I would therefore distinguish between a possible digital heirloom, for which the primer lays the groundwork, an archive with documented preservation practices, which it only sketches, and evidence of actual inheritance, which only time could provide.

The possibility of preserving and passing on such personal material also calls for ethical care. There is a difference between private family use and making a child's photographs or a relative's voice publicly available. The family's decision to share a ZIP file should take into account the wishes of the people recorded in it. As the size and personal value of the collection grow, protecting copies from loss and unintended disclosure becomes as important as making them in the first place (Section~\ref{sec:privacy}).

Preserving, sharing or inheriting an identifiable person's voice is a choice for that person and for the family, not something the app or its maker is entitled to by default. A grandparent should know that a recording may outlive its lesson, and a child whose voice and photographs fill the archive may later feel differently about them than the adults who kept them (see also Section~\ref{sec:limits}).

The person who teaches the language may also become part of what the child later remembers about learning it. That is the deepest reason I see for restraint in the design: a primer can be judged not only by what it teaches now, but by what a child may later want to remember about being taught.
 
\section{Limits and open questions}
\label{sec:limits}

This is a descriptive paper written by the developer of the tool, and its limits begin with that position. I do not yet have data on how children learn with the primer. My observations in Sections~\ref{sec:divides} to~\ref{sec:ownstandard} draw on lived experience rather than systematic fieldwork. What sounds like home to me may not sound like home to another Bangla-speaking family. I made the primer with AI tools whose output I checked myself. In this section, I set out the limits of the evidence, the national proposal, the primer and the process through which I made it. I then consider what would change my mind and how a consent-based evaluation could begin.

\paragraph{The evidence for the first theme.}

The argument in Section~\ref{sec:standard} rests on my own observations as a speaker and writer of Bangladeshi Bangla, supported by phonetic descriptions and press reports. These sources can establish that an attitude exists, but not how widespread it is. That would require survey or corpus work. Surveys of how young Bangladeshis view the standard, together with studies of how children respond to standard and local pronunciation in early literacy, would help test my argument. The four kinds of distance I distinguish in Section~\ref{sec:distance} provide a framework for empirical investigation. Measuring their extent and weighing the influence of the prescribed norm against the rewards of English, the spread of English-medium schooling, the way Bangla is taught, Hindi entertainment and digital media would constitute a substantial research programme in its own right. My argument that the distance between the prescribed norm and its users is widening (Section~\ref{sec:dist-why}) lends itself to a particularly revealing test. Comparisons of recordings over time could establish how far everyday pronunciation has changed, while surveys of language attitudes across generations and over time could establish how far the standing of the prescribed pronunciation has changed.

The observations in Section~\ref{sec:distance} concerning schooling, work and the spelling of educated adults would require assessments of how pupils in different kinds of schools understand, read aloud and write Bangla, studies of language use in the workplace, and an analysis of adults' spelling across regions. The three recordings of the speech of 7 March 1971 illustrate the distance in pronunciation but do not measure it: they compare an orator's own voice with two synthetic readings in trained pronunciations, rather than the everyday speech of Dhaka and Kolkata (Section~\ref{sec:mujib-speech}).

My historical account in Section~\ref{sec:divides} draws largely on secondary sources within a contested historiography. Historians attach different weight to class, religion and region, and a fuller treatment would engage more directly with these debates. The knot of class, culture and border is an interpretive framework, and a long historical sequence does not constitute a single causal chain (Section~\ref{sec:lines}).

\paragraph{The limits of the national proposal.}

The account of the years 2024 to 2026 that frames the proposal (Section~\ref{sec:fitsnow}) describes events as reported up to 30 November 2026. It explains the urgency I perceive rather than providing evidence of linguistic change, and my fear that these events will widen the distance between the two Banglas is a forecast, not a finding. Later events may change that picture; the design argument does not depend on it.

The proposal itself borrows Tagore's method, not his authority, and its extension to present-day Bangladesh is mine. Tagore was writing about an undivided Bengal, and his preface does not specify whose usage would be counted. In any case, majority usage alone cannot settle questions of register, access or the legitimacy of minority varieties (Section~\ref{sec:tagore-own}). A national codification of Bangladeshi norms could also create new exclusions of its own. A count of usage within Bangladesh would likely favour \bn{পানি}{pani} and \bn{নানী}{nani} as the norm. A norm drawn from the speech of educated Bangladeshis would shift authority towards educated, urban and Dhaka-centred speech and, if taught as a correction, would reproduce the same harm one level down for a child in Sylhet, Chattogram, Noakhali or Rangpur. The five principles in Section~\ref{sec:casefor} are safeguards on paper. Who would describe such norms, how regional, rural, minority and non-elite speakers would take part, and whether these principles would hold in classrooms are questions for a participatory process whose design lies beyond the scope of this paper. Schooling, broadcasting, recitation and song also have distinct pronunciation norms, and my argument requires different evidence in each of these domains (Table~\ref{tab:domains}).

\paragraph{What the primer represents.}

The ready-made content represents one variety, one landscape and one kind of family more than others, and replaceability alone does not address this imbalance (Section~\ref{sec:ai}). Its pictures depict the rural, green and peaceful dream Bengal of an adult living abroad, rather than the streets of Dhaka or the city flats in which many Bangladeshi families live. The voices used for the letters, numbers and prompts are women's voices, and many of the pictures centre on mothers. The synthetic voice, designed to sound like everyday Bangladeshi Bangla, is itself a new default, selected from the diversity of the language (Sections~\ref{sec:ai-pictures} and~\ref{sec:ai-voices}). Many families will never change a card, and for their children the defaults are the primer.

A further question concerns what the rhyme collection leaves out. Ten selected rhymes cannot represent the oral and literary traditions of every district, community or generation. I would ask families which rhymes they recognise, which they find missing, and whether the texts and pictures are familiar to them. A later collection could make space for regional material alongside the work of established authors, while documenting the sources, credited authors, published or oral variants, any abridgements and permissions for the use of texts and recordings. The texts of the ready-made rhymes remain fixed. A family can add an oral variant of an existing rhyme or a regional rhyme, with its own text and recitation (Appendix~\ref{sec:set-rhymes}). These additions remain on the family's device and in its backups. Extending the shared collection would require a separate means for families to contribute rhymes, along with the documentation and permissions described above.

Standard spelling and regional speech will sometimes pull in different directions, for example when a family records a Sylheti word under its standard spelling. Writing a word in standard spelling and recording it in the family's own pronunciation is only a partial answer (Section~\ref{sec:fixed}). The settings can also reproduce a hierarchy of their own. One adult may control them, several voices cannot yet share one card, and a family recording replaces the app's voice rather than sitting alongside it, which can support substitution as easily as addition (Sections~\ref{sec:familybangla} and~\ref{sec:shared}). The wording of the rest of the interface can be adapted to another variety only by editing a file and hosting a separate copy of the app (Section~\ref{sec:fixed}).

\paragraph{Who can use it.}

Personalisation asks a great deal of parents in terms of time, confidence and the ability to read and write Bangla. Families without these resources will depend on the ready-made content, which follows one variety, and an elder who reads little Bangla cannot yet take part through a listen-and-repeat mode (Section~\ref{sec:ai-voices}). The primer itself teaches only Bangla. For a child whose mother tongue is Chakma, Garo, Santali or another language of Bangladesh, it can at most support a later stage of learning. Serving such children first would require a fixed layer of their own, which the design pattern allows for but the current release does not provide (Sections~\ref{sec:casefor} and~\ref{sec:shared}).

I designed the app for short sessions shared with a parent. It does not replace conversation, books or play. The initial download is large for a family relying on paid mobile data. I have yet to test the app on the least expensive phones or with children or adults who use screen readers, who have difficulty distinguishing green from pink, or who have different hearing, motor or attention needs. The pages do, however, declare their language. A browser check confirms that every visible control has a name for screen readers. The app reduces motion when the device requests it, and families can change the size of letters, words, rhyme lines and tiles (Appendix~\ref{sec:set-slate}).

\paragraph{Data, durability and maintenance.}

Keeping all data on the device protects privacy, but families can move their content between devices only through the backup file. When a backup is merged with the content already on a device, the family's own cards and rhymes from both are retained. However, the app keeps no record of deletions, so a card or rhyme deleted on one device may reappear when an older backup is merged.

The backup file is unencrypted, browsers can delete a site's data, and my recommendations concerning consent for recordings remain recommendations rather than features of the app. What I say about privacy describes the design, not the findings of a security audit (Section~\ref{sec:privacy}). For a family archive, the primer lays the groundwork for a possible digital heirloom but only sketches the practices that long-term preservation would require: reminders to make a backup, an export that can be played without the app, fields documenting who made a recording and when, and an optional password for backups containing children's photographs (Section~\ref{sec:memory}). Finally, the app depends on a single maintainer. If it were no longer maintained, the offline copy on a device would continue to work for as long as the browser retained it, and the backup files would remain readable without the app, but new problems would go unaddressed.

\paragraph{How the primer was made.}

My account of making the primer in Section~\ref{sec:ai} reflects the experience of one developer. I work professionally with AI systems, and a parent without that background may find the same tools harder to direct and their output harder to assess. Even with that background, several checks rested on the judgement of one person. I did not read every line of the code; the tests were written alongside it by the same tool and may share its blind spots; two faults became apparent only on real devices; and there has been no independent review of the code or its security (Section~\ref{sec:ai-software}). I counted the objects, fingers and limbs in the pictures and listened to every clip myself (Sections~\ref{sec:ai-pictures} and~\ref{sec:ai-voices}). My impression that the tools made the work faster is a self-reported assessment, and self-reported gains of this kind are unreliable \citep{becker2025}.

I made the ready-made pictures and voices using commercial services whose data and terms I do not control, and whose probabilistic and changing models cannot reproduce exactly the same voices. The terms under which the pictures and voices were generated should be documented with each release. The question of the work of artists and speakers whose material may have been used to train such models also remains open, and the free and non-commercial character of the primer does not settle it.

\paragraph{What would change my mind.}

If families with limited time, low literacy or little confidence in using digital tools cannot personalise the primer even in part, the argument for personalisation weakens for precisely the families I most want to reach, and better defaults would matter more than better editing options. If children learn the letters better from standard-only cards while retaining their affection for home speech, the argument for the proposed sequence would need revision. If family recordings are rarely kept or revisited, the argument about memory would remain a hope rather than a description.

Four further findings would count against my arguments. If surveys show that younger Bangladeshis hold the prescribed pronunciation in as much regard as older generations did, my account of a widening social and affective distance would fail. If listeners from different regions of Bangladesh hear the ready-made voices as no closer to their own speech than the prescribed norm, the defaults would not be doing what I claim for them. If families who personalise the primer mostly replace home forms with standard ones, or if one contributor's variety becomes the family's new standard, personalisation would not pluralise the primer in the way I argue. Finally, if a participatory process of codification could produce only a single Dhaka-centred norm, enforced in the early grades, the proposal in Section~\ref{sec:casefor} would fail its own test, and the case for leaving pronunciation uncodified would be the stronger one.

\paragraph{A consent-based programme of evaluation.}

I would begin an evaluation with four questions. Does personalisation support short, meaningful sessions shared with an adult and encourage conversation away from the screen? Do children recognise letters sooner on family cards than on ready-made cards, and can they later recognise the same letters without the familiar pictures? What do parents and children say about regional varieties and the standard when they choose words together? Do families begin to treat their recordings as material worth keeping?

Because the app collects no usage data for research or analytics, answering these questions would require consent-based methods such as family diaries, interviews, observation or a separate opt-in research build. A small study with families in Sweden and Britain could begin to address the questions concerning the diaspora. The claims I make about Bangladesh require research in Bangladesh itself, in homes and classrooms across more than one region. The questions could be organised into four complementary programmes.

The first programme would use descriptive audits without involving children. Which customisations can relatives without technical expertise manage? Could an elder who reads little Bangla record a word with the help available today? I would also ask how speakers from several regions perceive the ready-made voices, which forms existing Bangla primers and apps present as correct, and whose images, regions, occupations and families dominate the defaults. I would check the number of objects on every counting card, test display and spelling options across devices, and check how browser storage and backups hold up in ordinary family use. Can a family reliably restore a backup after recording many rhymes? The same programme could include independent reviews of the code, its security and accessibility, as well as a systematic investigation of whether image and speech models tend to pull less-represented varieties and appearances towards better-represented ones, as I observed while making the primer (Section~\ref{sec:ai-language}).

The second programme would be sociolinguistic. It would examine how children, parents and teachers in different regions of Bangladesh respond to home and prescribed pronunciations, when correction is experienced as a useful addition and when it is experienced as a source of shame, and whether there is evidence of the generational change in contact with West Bengal that I describe. Listeners could rate recordings of the same sentence in different accents (Section~\ref{sec:register}), readers from different generations could interpret the same respellings (Section~\ref{sec:dist-affective}), and an analysis of textbooks and teachers' guides could establish how far the norm is enforced in classrooms (Section~\ref{sec:pronunciation}). For example, for \bnt{আহ্বান}{ahban}{a call}, I would compare how often the same speakers use the dictionary pronunciation \bn{আওভান্}{aobhan} \citep{ypsa_nd} in conversation and when reading aloud.

\phantomsection\label{focus:learning} The third programme would concern learning. In a within-child comparison, I could present half the letters on family cards and half on ready-made cards, counterbalanced across children, then test recognition of all the letters without pictures. This would test the family card as a whole, leaving open which element helped, if any. Testing whether home or standard should come first would require a separate comparison over time. I would also ask whether children retain their affection for and use of home speech while adding a standard. That matters more to my thesis than speed alone.

I would also try Vidyasagar's arrangement on the screen (Section~\ref{sec:parts}). All the children would see \bn{শিক্ষক}{shikkhok} and hear \bn{ক্ষ}{ko+murdhonno sho, pronounced kho or kkho depending on its position in the word} spelled aloud. One group would use the present tile. A second would also see \bno{ক}{ko} and \bno{ষ}{sho} beside \bno{ক্ষ}{ko+sho, pronounced kho}. A third would see the same three forms and could take the conjunct apart and put it back together. Later, I would see how many children in each group could identify both letters unaided in a word they had not practised, such as \bnt{অক্ষর}{okkhor}{letter}.

The rhymes call for a further component. I would compare how children respond to the ready-made rhyme recordings and to recordings by someone they know, keeping the written passage and pictures the same across the two conditions where possible. I would look for voluntary recitation, anticipation of the next word or line, participation in turn-taking, comprehension of the passage and interest in returning to it. Rhyme recall should be distinguished from recognition of the written words and from the ability to recognise a similar sound pattern in unfamiliar words. Any such comparison should take account of the child's age, prior knowledge of the rhyme, familiarity with the speaker and the variety of Bangla used at home. The studies of rhyme knowledge in English and Bangla cited in Section~\ref{sec:rhymes} motivate these questions but provide no estimate of the effect of the app itself. The same sessions could also help establish whether the visual variety of the rhymes encourages children to imagine, describe or draw versions of their own, and whether creating their own rhymes allows families to extend this imaginative experience (Section~\ref{sec:rhyme-imagination}).

The fourth programme would concern the family archive. It would examine whether families revisit recordings after the period of learning, who adds names, dates and stories, how children later feel about what was kept for them, what happens to a recording after a relative dies, and whether the presence of several voices preserves a family's plurality or one contributor's variety becomes its new standard.

An opt-in research build would be a separate version of the app, installed only by participating families, and would record only the information required for a study, such as which cards were opened and changed. It would collect neither audio nor photographs unless a family explicitly chose to share them. The ordinary primer would continue to collect no usage data for research or analytics, so the evaluation would not introduce routine tracking into a tool designed to avoid it. Recruitment, family diaries, interviews, observation of shared use, and simple measures of letter recognition before and after a period of use could all be designed within these limits. Any evaluation of this kind would require ethical review, the informed consent of parents and the relatives whose voices or photographs are recorded, the assent of children in a form appropriate to their age, the right to withdraw, and clear rules governing data retention.
 
\section{Conclusion}
\label{sec:conclusion}

Bangla is a language people died for, in Dhaka in 1952 and in Silchar in 1961. It is also a language through which people still read one another's community, class and origin. The history of its standard is bound up with these social distinctions. It was modelled on the educated speech of Kolkata and the old Nadia district and shaped by an authority separated from much of East Bengal by class, culture and, eventually, a national border. Its prescribed pronunciation and register remain far removed from much everyday Bangladeshi speech, a fourth division growing out of the knot of class, cultural differences associated with religion, and the border. Within Bangladesh, this norm is maintained by Bangladeshi institutions and people, so the inherited asymmetry is not merely a question of nationality but also one of class within Bangladesh (Section~\ref{sec:standard}). What I see widening is not so much the distance between the varieties themselves as the distance between the norm and the people asked to use it (Section~\ref{sec:dist-why}). When the standard is taught as a correction rather than as an addition, it can keep people at a distance from their own language, in Bangladesh as well as abroad. It is against this background that I built \bnt{আমার বর্ণমালা}{Amar Bornomala}{My Bangla Alphabet}, the free and customisable primer that constitutes the primary contribution of this paper.

Tagore, the writer most closely associated with that standard, proposed settling disputed usage by counting what most people actually say. In my reading, applying that method today would, for some disputed forms, favour usage in Bangladesh. What I borrow from Tagore is his method, not his authority (Section~\ref{sec:tagore-own}). I see this as a way of paying homage to him by carrying his reasoning forward under different historical circumstances. I have argued that Bangladesh could recognise explicitly codified norms of its own within a pluricentric Bangla, as one centre of a shared language rather than as the basis of a separate language. Such norms should emerge from surveys of actual usage and broad public consultation, by consent rather than decree. The proposal rests on three layers: a shared written infrastructure, recognised public norms, and the varieties of homes and communities, with no layer justifying the shaming of the layer below it (Section~\ref{sec:casefor}). This principle must also apply inward. A Dhaka-centred norm taught as a correction would only move the harm one level down, and the respect owed to a home variety cannot depend on whether its speakers form a majority. The principle of addition applies first of all to the languages that Bangla itself dominates in Bangladesh. The disputes over cultural belonging on both sides of the border and, more gravely, the use of linguistic differences to question citizenship in India (Section~\ref{sec:fitsnow}, up to 30 November 2026) make one safeguard indispensable. No feature of anyone's Bangla may be treated as evidence of nationality.

The primer does not depend on the adoption of this proposal. Primers have long helped shape the language they teach, from Vidyasagar's \bnt{বর্ণপরিচয়}{Bornoporichoy}{Introduction to the alphabet} (Section~\ref{sec:divides}) to Tagore's \bnt{সহজ পাঠ}{Shohoj Path}{Easy reading} (Sections~\ref{sec:divides} and~\ref{sec:poets}). A primer cannot resolve this history, but it can give families a choice about what comes first. Through an approach grounded in research through design, I have explored this possibility by keeping the alphabet, its order and the rules of oral spelling shared, while leaving the words, pictures, pronunciation, voices and sentences open to the family's choices and allowing families to add rhymes of their own. I have called this principle a shared alphabet with a plural language, or shared infrastructure with plural realisation (Section~\ref{sec:shared}). A child can first encounter the letters through the Bangla of home and later add the standard as another variety. This is the sequence I favour, but the choice remains the family's. The illustrated rhymes bring this first encounter with the alphabet closer to the experience of spoken language as literature and play. They belong to the shared inheritance of both Bengals: a child can hear Tagore, Nazrul and Sukumar Ray alongside Hosne Ara, Kazi Abul Kasem and the folk rhymes shaped by unnamed voices over generations (Section~\ref{sec:rhymes}). The public lists make the ready-made repertoire available for inspection, while personalisation and backups give the family's own performances a place within it and its own rhymes a place beside it.

AI tools allowed me, as one parent, to build this primer. They supplied code, pictures and a soft Bangladeshi voice that I could not otherwise have afforded, and led me to take on the work of a software architect, a project manager, a tester, an art director and a voice director (Section~\ref{sec:ai}). Each of these roles brought a new way to fail. The effort saved in production shifted towards selection, verification and revision, and more than once the tools' defaults leaned towards the very linguistic standard and cultural gaze that this paper questions. They did not decide what the primer should be. Responsibility and final judgement remained mine, including responsibility for the partial vision of a dream Bengal depicted in its pictures. Meaningful oversight required the knowledge to recognise a failure, the time to look for it and the authority to reject it. The ability to produce work across several disciplines does not make the judgement of those disciplines unnecessary (Section~\ref{sec:ai-outlook}).

Neither the accessibility of these tools nor the non-commercial character of the primer settles the ethical questions concerning the work of artists and speakers whose material may have been used to train their models. My professional and academic background helped me direct the tools and assess their output, although it did not make me equally qualified to judge every aspect of the primer. I used generative AI to make an educational resource, not to make interaction with a generative AI system part of a child's learning experience. The primer does not depend on these systems during use, and every generated picture and voice can give way to the family's own. The same tools could enable other families, teachers and small communities to make primers for their own varieties, although the challenges of verification and judgement would remain.

For children in Bangladesh and abroad, the primer may become both a first reader and a small archive of the people who taught them to read. Its backup lays the groundwork for a possible digital heirloom, but only families and time can show whether it becomes one (Section~\ref{sec:memory}). Whether such material is preserved, shared or passed on must remain a choice for the people whose voices and photographs it contains, as well as for the family. The cultural purpose of the primer is not to preserve Bangla as a single, unchanging object, but to keep the practices through which Bangla is spoken, read, remembered and enjoyed available to another generation. This remains a possibility rather than an outcome established through evaluation.

Across these themes and arguments, three commitments have guided this work. The first is that the problem is not the standard itself, but the standard taught as a correction rather than as an addition. No child should have to learn that the speech of home is shameful in order to enter literacy.

The second is that privacy and personalisation are one argument. A family should control both how it is represented and the material through which it represents itself. Local storage, the backup file and replaceable defaults give this commitment practical form. The family personalises the primer rather than the app observing the child, although this requires time and confidence from the family. For the same reason, I designed the primer without advertising, tracking or mechanisms intended to prolong a child's engagement (Section~\ref{sec:offline}).

The third concerns the method of the paper. I have tried to distinguish what is documented, what I have observed, what I interpret and what I propose (Appendix~\ref{app:claims}), to address the objections I could anticipate (Appendix~\ref{app:objections}), and to narrow my claims where the evidence was thin. The research on personalisation and rhymes provides a rationale for the design rather than evidence of its effectiveness. My account of a widening distance is not a measurement, and the political context explains the urgency I feel without carrying the design argument. Whether the primer helps children learn, and which families it serves best, remain questions for the evaluation outlined in Section~\ref{sec:limits}.

I hope that readers in both Bengals and beyond will recognise in this work a defence of their own Bangla, whatever it may be, rather than an attack on anyone else's.

A child's first lesson in letters is also an encounter with an authority that says which voices count. The primer tries to make that encounter one of recognition rather than correction. The image I would like to end with is the one with which the app's welcome and about pages begin: a child's \bn{হাতেখড়ি}{hatekhori} (Figure~\ref{fig:welcome}), the first letters, in the voices of the people who love the child. A machine voice can start the primer. When a mother, a father or a grandmother records over it, the primer becomes the family's own.

\section*{Availability}

\bnt{আমার বর্ণমালা}{Amar Bornomala}{My Bangla Alphabet} is freely available at \href{https://mahbub.se/primer/}{mahbub.se/primer}. It requires no account and keeps each family's photographs, recordings and customisations on its own device.

The source code is available under the MIT licence at \href{https://github.com/anondo1969/amar-bornomala}{github.com/anondo1969/amar-bornomala}.

A video introducing the primer is available on YouTube at \href{https://youtu.be/WV4XYiqXjTU}{youtu.be/WV4XYiqXjTU}.

This paper describes release 8.12.0 of 13 December 2026 and was checked against its source code, data and changelog \citep{primer_code2026}. The descriptions of the primer's features, content, offline operation, data storage and backups refer to that release.

The public lists of ready-made content are available as the \href{https://mahbub.se/primer/bangla-alphabet-list/}{Bangla alphabet list}, \href{https://mahbub.se/primer/bangla-number-list/}{Bangla number list} and \href{https://mahbub.se/primer/bangla-rhyme-list/}{Bangla rhyme list} \citep{primer_alphabet2026,primer_numbers2026,primer_rhymes2026}.

Some of the news reports and posts on X cited in this paper may change or become unavailable. I have therefore compiled an archive of PDFs and screenshots of these pages, available for download as a ZIP file from \screenshotarchive.

I welcome feedback, questions, suggestions and opportunities for further research. Readers are welcome to contact me at \href{mailto:mahbub.ul.alam@igp.uu.se}{mahbub.ul.alam@igp.uu.se} or \href{mailto:mahbub.ul.alam.anondo@gmail.com}{mahbub.ul.alam.anondo@gmail.com}.

\section*{Declarations}

I designed and built the primer as a personal, non-commercial project. This work received no funding.

In making the primer, I used three generative AI tools: Claude Opus 5.5 at max effort (Anthropic) for software development, GPT-Image-2.6 through ChatGPT (OpenAI) for the ready-made illustrations, and Gemini 3.8 Flash TTS (Google) for the ready-made voices. The nature and extent of their contributions, together with my role in directing, examining and revising their output, are discussed in Section~\ref{sec:ai}.

During the preparation of this paper, I used Claude Opus 5.5 at max effort (Anthropic) and GPT-6.2 (Extra High) through ChatGPT (OpenAI) to assist in revising the manuscript.

The intentions behind the primer, its design decisions, and the arguments and interpretations presented in this paper are my own. I take full responsibility for the published work and any errors or shortcomings that remain.

\setlength{\bibsep}{2.5pt plus 1pt}   % references a little closer together
\renewcommand{\bibfont}{\raggedright}   % ragged right, so that long addresses leave no wide gaps
\renewcommand{\bibpreamble}{{\small PDFs and screenshots of the news reports and posts on X cited in this paper are available as a ZIP archive from \screenshotarchive{}.\par}\medskip}
\bibliographystyle{apalike-url}   % apalike that also prints each DOI or URL
\bibliography{references}

\clearpage
\appendix
 
\section{Claims and their evidence}\label{app:claims}
 
Table~\ref{tab:claims} brings together the main claims of the paper, grouped according to the parts in which they are made. It follows the distinctions introduced in Section~\ref{sec:intro}: documented (supported by the cited sources), observed (based on my own observations), interpreted (my reading of sources or observations) and proposed (a design or policy proposal). Some of these labels carry further qualifications. \emph{Documented (design)} identifies statements about release 8.12.0 that can be checked against its source code and data \citep{primer_code2026}; \emph{documented (checked by me)} identifies a statement about the release that I checked by hand against its data; and \emph{documented in instances} identifies claims supported by individual examples rather than systematic investigation. One row is marked \emph{not claimed}: it records a claim that readers might expect but that the paper deliberately does not make. The final column indicates what further evidence or investigation could test or strengthen each claim.

To preserve a record of the news reports and posts on X cited in this paper, some of which may change or become unavailable, I have saved PDFs and screenshots of these pages. The archive can be downloaded as a ZIP file from \screenshotarchive.

\begin{longtable}{@{}p{0.3\textwidth}p{0.12\textwidth}p{0.24\textwidth}p{0.26\textwidth}@{}}
\caption{The main claims of the paper, their status and their evidence.}\label{tab:claims}\\
\toprule
Claim & Status & Basis in this paper & What would test it \\
\midrule
\endfirsthead
\toprule
Claim & Status & Basis in this paper & What would test it \\
\midrule
\endhead
\multicolumn{4}{@{}l}{\textit{The standard and its distance from everyday speech (Sections~\ref{sec:divides} and~\ref{sec:standard})}} \\*[2pt]
The standard was modelled on the educated speech of Kolkata and the old Nadia district & Documented & \citet{chatterji1926}; \citet{britannica_nda}; \citet{morshed_nd} & Nothing essential \\
\addlinespace[5pt]
Class, religion-associated culture and the border are knotted together. None alone explains the stigma attached to eastern speech & Interpreted & Historical accounts \citep{chatterji1994,eaton1993,bandyopadhyay1997,ghosh2006,bhattacharya2014,chakrabarty1996}, read together in Sections~\ref{sec:strand-class} and~\ref{sec:knot} & Comparison of historians' accounts with records of which varieties schools taught, publishers printed and examiners rewarded \\
\addlinespace[5pt]
The same devotional Bangla is judged by different rules depending on the poet, and often the line tracks prestige rather than faith & Interpreted & \citet{azad1997}; \citet{lal2023}; the Pakistan-era sorting of the two poets \citep{anisuzzaman2008,mohaiemen2012} & Parallel passages from both poets compared on the same criteria; readers' ratings of the passages with and without the poets' names \\
\addlinespace[5pt]
Bangla inverts the usual asymmetry of a pluricentric language: the prescribed model for its largest community rests on a variety centred beyond that community's border & Documented (numbers); interpreted & \citet{clyne1992}; \citet{dhakatribune2023}; \citet{censusindia2011} & A comparison with other languages whose larger community took its norms from a smaller one \\
\addlinespace[5pt]
The prescribed pronunciation differs from the Bangladeshi spoken standard in specific features & Documented & \citet{khan2010,khan2014} & Descriptions of regional sound systems \\
\addlinespace[5pt]
Inside Bangladesh, the prescribed norm is upheld by Bangladeshi institutions and individuals. The asymmetry is as much a matter of class as of nationality & Documented in instances and interpreted & The pronouncing dictionary \citep{biswas1999}, accounts of accent, recitation and song \citep{rahman2009,showtimedesk2019,geetabitan_ndb} and studies linking judgements about speech to class \citep{hasan2014,sultana2013,sultana2024} (Section~\ref{sec:strand-class}) & Larger studies of who teaches, examines and broadcasts the norm, and how judgements about accent relate to class \\
\addlinespace[5pt]
The norm is enforced from above & Documented in instances & The 2012 court order \citep{afp2012}, the pronouncing dictionary \citep{biswas1999}, guides for singers \citep{geetabitan_ndb} & Analysis of textbooks, teachers' guides and classroom practice \\
\addlinespace[5pt]
In Bangladesh, the trained pronunciation of Tagore's songs also carries a history of resistance & Documented; interpreted & \citet{banglapedia_chhayanaut}; \citet{dhakatribune2014ramna}; \citet{anisuzzaman2008} & Oral histories of cultural activists \\
\addlinespace[5pt]
The full prescribed norm is rarely anyone's everyday speech in Bangladesh & Observed & My experience as a speaker and writer & Surveys and corpus work \\
\addlinespace[5pt]
Learning materials almost always present one form of Bangla as correct & Observed & The materials available to me & A bounded audit of primers and apps \\
\addlinespace[5pt]
Taught as a correction, the standard can keep people at a distance from their own language & Interpreted & Argument, with \citet{bourdieu1977}, \citet{milroy2001} and \citet{lippigreen2012} & Measures of linguistic insecurity, attitude tests, interviews \\
\addlinespace[5pt]
Kolkata's screen culture once stood for refinement in Bangladesh, and its prestige fell as its reach grew & Observed & My observation for the older reverence; \citet{dailystar2016} for reach; \citet{dhakatribune2014pakhi} and \citet{rayhana2014} for the ridicule & A content analysis of how the Bangladeshi press wrote about Kolkata films and fashion across decades; attitude surveys by generation \\
\addlinespace[5pt]
\bn{আনন্দবাজার পত্রিকা}{Anondobazar Patrika}'s respellings of Bangladeshi names, an unchanged practice, were often read as affection by older readers and are read as \bn{দাদাগিরি}{dadagiri}, or bossiness, by many younger ones & Observed & \citet{risingbd2024,anandabazar2026} for the practice; my observation for its readings & Readers of different generations shown the same respellings and asked how they read them \\
\addlinespace[5pt]
Mockery of Kolkata Bangla is the old prestige hierarchy reversed, not its end & Interpreted & Argument, with \citet{bourdieu1977}; Section~\ref{sec:strand-class} & Listeners of different generations rating the same sentence in Kolkata, Dhaka and regional accents. A reversed hierarchy predicts a new top variety, not equal ratings. \\
\addlinespace[5pt]
Young audiences have turned to other film industries & Observed & No source & Viewing data \\
\addlinespace[5pt]
Outside the Bangla-medium schools of the national curriculum and the Alia madrasas, many pupils leave school with an uncertain command of formal Bangla & Observed & My experience & Tests of listening, reading aloud and writing by kind of school \\
\addlinespace[5pt]
English, not formal Bangla, dominates much of working life, the professions and public signs & Observed & My experience & Studies of language use at work and in public space \\
\addlinespace[5pt]
Educated adults' departures from the norm are systematic and outlast correction & Observed & My experience; the orthography (Section~\ref{sec:pronunciation}) & An analysis of adults' spelling and pronunciation by region \\
\addlinespace[5pt]
What has widened is the distance between the norm and its users rather than between the varieties themselves & Interpreted & The four kinds of distance (Section~\ref{sec:distance}) & Recordings compared over time; attitude surveys by generation; studies of the occasions that require the norm \\
\addlinespace[10pt]
\multicolumn{4}{@{}l}{\textit{Bangladeshi norms in a pluricentric Bangla (Section~\ref{sec:ownstandard})}} \\*[2pt]
Tagore's method, applied today, would point towards the speech of Bangladesh & Interpreted (my extension, not Tagore's politics) & \citet{tagore1938} & Feature-by-feature counts; a reading of the preface in a printed edition \\
\addlinespace[5pt]
Differences within Bangla have been used to question belonging and loyalty on both sides of the border, and citizenship in India & Documented (reports to 30 November 2026) & \citet{hrw2025,hrw2026}; \citet{altnews2025}; \citet{thewire2026}; \citet{careers3602026}; \citet{pti2024} & Not a claim about linguistic change; later events may alter the picture \\
\addlinespace[5pt]
The label ``Arabic'' attached to \bn{পানি}{pani} follows its speakers, not its history & Documented (etymology); interpreted & \citet[no.~8082]{turner1966}; \citet{careers3602026} & Nothing essential for the etymology \\
\addlinespace[5pt]
Bangladesh could recognise explicitly codified Bangladeshi norms within a pluricentric Bangla, as one centre of the same language, under five safeguards & Proposed & \citet{clyne1992}; \citet{khan2010}; the precedents in Section~\ref{sec:precedent} & Public deliberation; participatory surveys of usage across regions, classes and communities; codification studies \\
\addlinespace[5pt]
A norm codified from educated Bangladeshi speech and taught as a correction would reproduce the harm for speakers further from Dhaka & Interpreted (a risk to the proposal) & Argument (Sections~\ref{sec:tagore-own} and~\ref{sec:casefor}) & Studies of how children in different regions and communities experience correction \\
\addlinespace[5pt]
Starting from Bangladeshi pronunciation costs children little in spelling & Interpreted & \citet{khan2010}; the orthography & Analysis of spelling errors by children taught with local pronunciation (Section~\ref{sec:pronunciation})\\
\addlinespace[10pt]
\multicolumn{4}{@{}l}{\textit{The primer and its making (Sections~\ref{sec:tool} and~\ref{sec:ai})}} \\*[2pt]
Families can personalise the primer without programming & Documented (design) & Release 8.12.0 (Table~\ref{tab:matrix}) & A usability study with non-technical relatives \\
\addlinespace[5pt]
Game counts stay on the device. The app sends nothing about the child elsewhere & Documented (design) & Source code, security policy and tests (Section~\ref{sec:privacy}) & An independent network and security audit \\
\addlinespace[5pt]
The primer runs without the AI systems used to build it & Documented (design) & The app ships code, pictures and audio files only (Sections~\ref{sec:ai-voices} and~\ref{sec:ai-outlook}); the device's own Bangla voice speaks only family words that have no recording, and can be switched off (Appendix~\ref{sec:set-voices}) & Inspection of the source code and network traffic \\
\addlinespace[5pt]
Every counting picture shows the right number of objects & Documented (checked by me) & Each picture counted by hand (Section~\ref{sec:ai-pictures}) & An independent count \\
\addlinespace[5pt]
The primer is accessible to children and adults with different visual, motor and literacy needs & Not claimed & Design features only (Appendix~\ref{sec:set-slate}) & An accessibility evaluation with users \\
\addlinespace[5pt]
The visual variety of the rhymes encourages children's imagination & Proposed (a design belief) & Section~\ref{sec:rhyme-imagination} & Observation of how children talk about, imagine and draw the rhymes \\
\addlinespace[5pt]
Making rhymes of their own lets parents take part in this imaginative work & Proposed (a design belief) & Section~\ref{sec:rhyme-imagination} & Observation of what families make, and of how their children respond \\
\addlinespace[5pt]
For this app, checking behaviour with tests and real devices was an acceptable substitute for reading every line of code & Interpreted (a trade-off) & 62 unit tests, 42 browser checks and two faults found only on real devices (Section~\ref{sec:ai-software}) & An independent code review \\
\addlinespace[5pt]
AI defaults lean towards the dominant variety and gaze & Observed & Two moments of the build: the voice's drift towards a Kolkata accent and the lighter faces (Section~\ref{sec:ai-language}); consistent with \citet{qadri2023}, \citet{hofmann2024} and \citet{koenecke2020} & Systematic prompting across varieties; listening tests by speakers from several regions \\
\addlinespace[10pt]
\multicolumn{4}{@{}l}{\textit{Personalisation and memory (Sections~\ref{sec:personal} and~\ref{sec:memory})}} \\*[2pt]
Home-first personalisation helps children learn letters & Proposed, with a rationale & Indirect evidence (Section~\ref{sec:familiar}) & A comparison within each child, and recognition without pictures \\
\addlinespace[5pt]
Keeping the family's Bangla can support closer family relationships & Proposed & Correlational studies \citep{tseng2000,oh2010} & Longitudinal studies of families (Section~\ref{sec:familybangla}) \\
\addlinespace[5pt]
A shared alphabet with a plural language can serve other languages whose children learn their letters through a variety they do not speak at home & Proposed & Section~\ref{sec:shared} & Adaptations for other languages and scripts \\
\addlinespace[5pt]
Family recordings can become heirlooms & Proposed & Memory studies (Section~\ref{sec:memory}) & Long-term follow-up of families \\
\addlinespace[5pt]
\bottomrule
\end{longtable}

\clearpage

\section{Objections from different readers}
\label{app:objections}

A paper that brings together history, politics, pedagogy, software and AI is likely to meet objections from several directions. Some readers may suspect it of nationalism, others may find it too lenient towards the standard, and still others may think I have placed too much trust in the tools with which I made the primer. Table~\ref{tab:objections} brings together the objections I anticipate, grouped by subject, alongside my brief responses and references to the sections in which I develop them. Several are objections I raise against my own arguments in the paper itself.

\begin{longtable}{@{}p{0.4\textwidth}p{0.54\textwidth}@{}}
\caption{Objections from different readers, and the answers the paper gives.}\label{tab:objections}\\
\toprule
Reader and objection & Answer \\
\midrule
\endfirsthead
\toprule
Reader and objection & Answer \\
\midrule
\endhead

\multicolumn{2}{@{}l}{\textit{History, nation and religion}} \\*[2pt]

A historian: ``You compress centuries of class, caste and religion into one story.'' &
The knot is a framework for interpreting these histories, not an attempt to write a new historiography. I try to identify the mechanisms through which these divisions have shaped the language, rather than treating centuries of events as a single chain of cause and effect (Section~\ref{sec:lines}). A fuller historical account would need to engage directly with the historiographical debates (Section~\ref{sec:limits}). \\
\addlinespace[5pt]

A reader wary of nationalism: ``This is Bangladeshi nationalism in linguistic dress.'' &
I locate the asymmetry as much in class divisions within Bangladesh as in the division across the border, since Bangladeshi institutions themselves maintain the norm (Section~\ref{sec:standard}). I propose the recognition of one centre of the same language, not a separate ``Bangladeshi language''. I deliberately avoid the phrase ``a standard of Bangladesh's own'' because of the contest between Bengali and Bangladeshi nationalism (Section~\ref{sec:ownstandard}). Rejecting any linguistic test of nationality is one of the principles of the proposal (Section~\ref{sec:casefor}). \\
\addlinespace[5pt]

A reader in West Bengal: ``This sounds like a rejection of Kolkata Bangla.'' &
It is not. The problem is a monopoly over correctness, not the speech of any particular place. Features of eastern Bangla are also found among Bengali speakers in India (Section~\ref{sec:casefor}). Six of the primer's ten ready-made rhymes are by poets born in Kolkata or elsewhere in what is now West Bengal (Section~\ref{sec:rhymes}). In my letter on the welcome and about pages, the Ganga of Kolkata is among the rivers through which the Bangla language flows (Section~\ref{sec:welcome-and-about} and Appendix~\ref{app:letter}). \\
\addlinespace[5pt]

A reader who sees partisanship: ``Your account of 2024 to 2026 singles out one side.'' &
The account includes events on both sides of the border, including the demand in Bangladesh to replace the national anthem and the ban on the Awami League. I distinguish reported facts, legal findings, political rhetoric and my own inferences, and date the account to 30 November 2026 (Section~\ref{sec:fitsnow}). The principle I defend applies across parties, nations and religions. The design argument of the paper does not depend on this account. \\
\addlinespace[5pt]

A reader hurt by communal categories: ``These histories turn ordinary people into communal types.'' &
I attribute claims and actions to the actors and institutions concerned. I treat the use of particular word pairs as tendencies, not as ways of classifying people, and explicitly reject the idea that any feature of a person's Bangla tells us what their faith or nationality is (Section~\ref{sec:strand-culture}). \\
\addlinespace[5pt]

A Bangladeshi Hindu reader: ``A norm counted from the majority would make my \bno{জল}{jol} and \bno{দিদিমা}{didima} the new deviation.'' &
I raise this objection in the paper itself. A national norm may follow majority usage, but a first reader should follow the family. The respect owed to the language of one's home cannot depend on how many people speak that way (Section~\ref{sec:tagore-own}). The proposed norms would also accept ranges of variation rather than prescribe a single form in every case (Section~\ref{sec:casefor}). \\
\addlinespace[5pt]

A defender of national memory: ``Questioning the standard dishonours 1952.'' &
The language movement defended the right to speak one's own language. Extending that respect to every variety of Bangla, and to the other mother tongues of Bangladesh, is a way of honouring it. Respect for that history should not turn disagreement about the standard into a sign of disloyalty (Section~\ref{sec:divides}). \\

\addlinespace[10pt]
\multicolumn{2}{@{}l}{\textit{Language and norms}} \\*[2pt]

A teacher of standard Bangla: ``Children need a consistent norm for school and reading.'' &
I agree. The alphabet, its order and the rules of oral spelling remain fixed, and the ready-made words use conventional spelling. My argument is that a child's first encounter with the written language can begin with the Bangla of home, with the standard added later rather than imposed through correction. Starting with Bangladeshi pronunciation also has relatively little cost in terms of spelling (Section~\ref{sec:pronunciation}). \\
\addlinespace[5pt]

A teacher in Bangladesh: ``If I may not correct a child's speech in the early grades, how will the child learn the standard?'' &
The principle concerns the correction of a child's spoken variety, not whether the standard should be taught. The standard can be taught explicitly, including by showing how it differs from the child's home speech, as an addition to what the child already knows (Sections~\ref{sec:familiar} and~\ref{sec:casefor}). \\
\addlinespace[5pt]

A defender of correct Bangla: ``Bangladeshis simply do not learn their language properly, and the answer is stricter correction.'' &
The departures from the prescribed norm are systematic, follow the sound patterns of people's own Bangla and persist despite years of correction. Meanwhile, English continues to dominate the domains in which language proficiency brings rewards (Section~\ref{sec:distance}). More correction has not closed the distance. A first encounter with written Bangla through the speech of home may at least help children remain connected to it. \\
\addlinespace[5pt]

A Bangladeshi linguist: ``Bangladesh already has a spoken standard; it does not simply copy India.'' &
I agree, and Section~\ref{sec:standard} draws on Khan's description of that standard. My concern is with the ideal of correctness prescribed and expected in formal speech, and with the way that ideal is taught, not with an alleged absence of linguistic norms in Bangladesh. \\
\addlinespace[5pt]

A speaker from Chattogram, Noakhali or Rangpur: ``A Dhaka-centred norm would correct me as the Kolkata norm corrected you.'' &
Agreed, and I explicitly recognise this risk (Section~\ref{sec:casefor}). The proposed norms would be based on the prevalence of individual linguistic features rather than on elevating the speech of one region above others. They would accept ranges of variation and would not be used to correct children's speech in the early grades. Families, not those who codify the norms, decide what a child hears first. \\
\addlinespace[5pt]

A specialist in pluricentric languages: ``Two codified centres could split Bangla, as Hindi and Urdu or Serbo-Croatian split.'' &
The shared written language is precisely what the proposal seeks to retain. I discuss those cases as cautions and take the Declaration on the Common Language as my model (Section~\ref{sec:precedent}). The proposal distinguishes a shared written infrastructure from plural spoken norms (Section~\ref{sec:casefor}). \\
\addlinespace[5pt]

A Tagore scholar: ``You use Tagore's authority against Tagore's own standard.'' &
I borrow his method, not his authority. Tagore was writing about an undivided Bengal, and the extension of his method to the present circumstances is mine. His book provides a way into the question, not an endorsement of my answer (Section~\ref{sec:tagore-own}). \\
\addlinespace[5pt]

A sociolinguist: ``The widening distance rests on anecdote.'' &
It rests largely on my own observations. I distinguish four kinds of distance and identify the evidential status of each claim (Appendix~\ref{app:claims}). My observations do not measure the distance I describe in Section~\ref{sec:dist-why}. In Section~\ref{sec:limits}, I set out what evidence would be needed to test them. \\
\addlinespace[5pt]

A Sylheti speaker: ``You call my language a dialect and assume the Bangla script.'' &
I follow speakers' own ways of identifying their language and do not attempt to settle the linguistic status of Sylheti (Section~\ref{sec:intro}). However it is classified, that classification cannot determine who belongs (Section~\ref{sec:fitsnow}). The same design approach could also be used to make a primer in Syloti Nagri (Section~\ref{sec:shared}). \\
\addlinespace[5pt]

A speaker of an Indigenous language in Bangladesh: ``Your linguistic dignity does not include my mother tongue.'' &
It should, and Section~\ref{sec:casefor} explicitly says so. The principle of addition rather than correction applies first of all to the speakers of languages that Bangla itself dominates. Bangladesh's provision of mother-tongue books for five communities establishes a precedent in policy, but does not yet establish the success of that policy. \\
\addlinespace[5pt]

A critic of additive approaches: ``Addition still confines home varieties to the home and preserves the hierarchy.'' &
I regard this as the strongest scholarly objection to the additive approach \citep{floresrosa2015}. The primer never asks families to leave their own words behind. Later versions should keep recordings in the pronunciation of home alongside those in the standard, present home and school words side by side, and offer collections of content developed by different communities (Section~\ref{sec:shared}). \\

\addlinespace[10pt]
\multicolumn{2}{@{}l}{\textit{Learning and families}} \\*[2pt]

An early-literacy specialist: ``Familiar pictures may distract from learning the letters.'' &
Whether children can transfer what they learn from familiar pictures to recognising letters in other contexts remains an open question, and one that an evaluation should address (Section~\ref{sec:limits}). Naming a letter is not the same as decoding a written word, and I make no claim about the primer's effectiveness in developing these abilities (Section~\ref{sec:familiar}). \\
\addlinespace[5pt]

A specialist in young children and media: ``This is another screen for a small child.'' &
I designed the primer for short sessions shared with an adult, without advertising, tracking or mechanisms intended to prolong engagement, drawing on paediatric guidance for children aged two to five. I do not see it as a replacement for conversation, books or play (Section~\ref{sec:offline}). \\
\addlinespace[5pt]

A parent in the diaspora: ``Recording and rewriting everything is too much work.'' &
A family does not have to personalise everything: it can begin with one beloved card, make a few recordings and let the rest follow gradually (Section~\ref{sec:custom}). Fairer and more representative defaults are important precisely because the freedom to personalise should not become a burden for families. \\
\addlinespace[5pt]

A reader attentive to gender: ``The defaults centre mothers and women's voices.'' &
I acknowledge this imbalance (Section~\ref{sec:ai-voices}). Anyone in a family can record their voice, but a later version should also offer a man's voice and the voice of an older person, and invite fathers and grandfathers to contribute as explicitly as mothers and grandmothers. \\

\addlinespace[10pt]
\multicolumn{2}{@{}l}{\textit{Method, design, privacy and AI}} \\*[2pt]

A methodologist: ``The maker of a tool cannot evaluate it.'' &
I can test the primer I built. An independent evaluation must come from others. Here I report on its design. Its efficacy remains to be studied (Section~\ref{sec:intro}). I set out the evidence for each claim (Appendix~\ref{app:claims}), publish the source code and propose an independent, consent-based evaluation (Section~\ref{sec:limits}). \\
\addlinespace[5pt]

A privacy researcher: ``Local storage and a backup file do not make an app safe.'' &
Agreed. The absence of tracking is not the same as security. I describe how data moves through the app and the risks that remain, including the fact that backups are unencrypted (Appendix~\ref{app:data}). I also propose optional password protection for backups containing children's photographs (Section~\ref{sec:memory}). \\
\addlinespace[5pt]

A software engineer: ``Code that nobody has read has no place in a children's app.'' &
I examined the behaviour of the software through tests and use on real devices, rather than reading every line of its code. I judged this trade-off acceptable only for a small offline app that sends no usage data and handles no money. An independent review of the code would strengthen the work (Section~\ref{sec:ai-software}). \\
\addlinespace[5pt]

A critic of AI-generated culture: ``The pictures reproduce stereotypes and rest on training data used without consent.'' &
I discuss the cultural gaze reflected in the generated pictures, their anatomical and counting errors, and the unresolved question of consent in the use of training data (Sections~\ref{sec:ai-pictures} and~\ref{sec:limits}). I keep every picture replaceable and set out plans for more varied collections of ready-made content. \\
\addlinespace[5pt]

A critic of AI in education: ``You have put AI between a child and their family.'' &
The child can use the primer without interacting with any of the AI systems I used to make it. I used AI to create a starting point, and every AI-generated picture and voice can give way to a picture or voice of the family's own (Section~\ref{sec:ai-outlook}). \\
\addlinespace[5pt]

A heritage scholar: ``A backup file is not an heirloom.'' &
In part, I agree. I distinguish the possibility of becoming an heirloom from an archive maintained through documented preservation practices, and from evidence that something has actually been passed down from one generation to another. I also distinguish the preservation of family memory from that of collective memory (Section~\ref{sec:memory}). \\
\addlinespace[5pt]

\bottomrule
\end{longtable}

\clearpage

\section{The speech of 7 March 1971 in three voices}\label{app:speech}

Section~\ref{sec:mujib-speech} compares three recordings of the opening of Sheikh Mujibur Rahman's speech of 7 March 1971, which UNESCO inscribed in its Memory of the World Register in 2017 \citep{unesco_mow2017}. They can be heard at these addresses:

\begin{itemize}
  \item the opening of the original recording: \url{https://mahbub.se/media/speech-original.wav}
  \item a synthetic reading in the standard pronunciation of Dhaka: \url{https://mahbub.se/media/speech-recitation-bd.wav}
  \item a synthetic reading in the standard pronunciation of Kolkata: \url{https://mahbub.se/media/speech-recitation-wb.wav}
\end{itemize}

The transliteration and English translation below are my own. I have used a simple transliteration in Latin letters to help readers unfamiliar with Bangla follow the speech as they listen (Section~\ref{sec:mujib-speech}). This is by no means a phonetic transcription. Transcribing each of the three recordings separately using the International Phonetic Alphabet (IPA) would form part of the systematic analysis outlined below and lies beyond the scope of this listening exercise.

In one respect, however, the transliteration departs from the rest of the paper to follow the speaker. Elsewhere, including Section~\ref{sec:mujib-speech}, I write \bn{জ}{borgio jo} as \emph{j} and \bn{ঝ}{jho} as \emph{jh}. Here I write \bn{জ}{borgio jo} as \emph{z}, and its breathy-voiced counterpart \bn{ঝ}{jho} as \emph{zh}, because Sheikh Mujibur Rahman pronounces \bn{জ}{borgio jo} as a fricative close to English \emph{z} rather than as an affricate, as Bangladeshi speech often does. Thus \bn{আজ}{aj} appears as \emph{az}, \bn{হাজির}{hajir} as \emph{hazir} and \bn{বোঝেন}{bojhen} as \emph{bozhen}. For the same reason, the transliteration gives the city of \bno{চট্টগ্রাম}{Chottogram} as \emph{Chottogram}, the name as he says it, while the translation uses \emph{Chattogram}, the official English spelling that I use elsewhere in the paper.

\subsection*{Original Bangla text}

\ifPDFTeX
\noindent\emph{The Bangla text needs XeLaTeX or LuaLaTeX.}
\else
\medskip
\noindent{\bengalifont
ভায়েরা আমার, আজ দুঃখ ভারাক্রান্ত মন নিয়ে আপনাদের সামনে হাজির হয়েছি। আপনারা সবই জানেন এবং বোঝেন। আমরা আমাদের জীবন দিয়ে চেষ্টা করেছি। কিন্তু দুঃখের বিষয়, আজ ঢাকা, চট্টগ্রাম, খুলনা, রাজশাহী, রংপুরে আমার ভাইয়ের রক্তে রাজপথ রঞ্জিত হয়েছে। আজ বাংলার মানুষ মুক্তি চায়, বাংলার মানুষ বাঁচতে চায়, বাংলার মানুষ তার অধিকার চায়। কী অন্যায় করেছিলাম? নির্বাচনের পরে বাংলাদেশের মানুষ সম্পূর্ণভাবে আমাকে, আওয়ামী লীগকে ভোট দেন। আমাদের ন্যাশনাল এসেম্বলি বসবে, আমরা সেখানে শাসনতন্ত্র তৈয়ার করবো এবং এই দেশকে আমরা গড়ে তুলবো। এদেশের মানুষ অর্থনৈতিক, রাজনৈতিক, সাংস্কৃতিক মুক্তি পাবে। কিন্তু দুঃখের বিষয়, আজ দুঃখের সঙ্গে বলতে হয়, তেইশ বৎসরের করুণ ইতিহাস, বাংলার অত্যাচারের, বাংলার মানুষের রক্তের ইতিহাস। তেইশ বৎসরের ইতিহাস মুমূর্ষু নর-নারীর আর্তনাদের ইতিহাস। বাংলার ইতিহাস-এদেশের মানুষের রক্ত দিয়ে রাজপথ রঞ্জিত করার ইতিহাস।\par}
\fi

\subsection*{Transliteration}

Bhayera amar, az dukkho bharakranto mon niye apnader shamne hazir hoyechhi. Apnara shobi zanen ebong bozhen. Amra amader zibon diye cheshta korechhi. Kintu dukkher bishoy, az Dhaka, Chottogram, Khulna, Razshahi, Rongpure amar bhaiyer rokte razpoth ronzito hoyechhe. Az Banglar manush mukti chay, Banglar manush bachte chay, Banglar manush tar odhikar chay. Ki onnay korechhilam? Nirbachoner pore Bangladesher manush shompurnobhabe amake, Awoami League-ke bhot den. Amader National Assembly boshbe, amra shekhane shashontontro toiyar korbo ebong ei deshke amra gore tulbo. E-desher manush orthonoitik, raznoitik, shangskritik mukti pabe. Kintu dukkher bishoy, az dukkher shong-ge bolte hoy, teish botsorer korun itihash, Banglar ottacharer, Banglar manusher rokkter itihash. Teish botsorer itihash mumurshu noro-narir artonader itihash. Banglar itihash, e-desher manusher rokkto diye razpoth ronzito korar itihash.

\subsection*{English translation}

My brothers, today I have appeared before you with a heart heavy with sorrow. You know and understand everything. We have tried with our very lives. But sadly, today, in Dhaka, Chattogram, Khulna, Rajshahi and Rangpur, the streets have been stained with the blood of my brothers. Today, the people of Bengal want freedom, the people of Bengal want to live, the people of Bengal want their rights. What wrong had we done? After the election, the people of Bangladesh gave their votes entirely to me, to the Awami League. Our National Assembly will convene, we will frame the constitution there, and we will build this country. The people of this country will attain economic, political and cultural freedom. But sadly, today I have to say with sorrow: the tragic history of twenty-three years, the history of the oppression of Bengal, the history of the blood of the people of Bengal. The history of twenty-three years is the history of the cries of dying men and women. The history of Bengal is the history of staining the streets with the blood of the people of this country.

\subsection*{Systematic phonetic analysis}

A researcher could extend this listening exercise into a systematic phonetic analysis. Using a forced aligner to align the transcription with each recording, one could examine the following:

\begin{itemize}
  \item stops and affricates: voice onset time and closure duration to compare the unaspirated \bn{ক}{ko} with the aspirated \bn{খ}{kho} and measure the lengthened \bn{খ}{kho} in \bn{দুঃখ}{dukkho}; the breathiness of the following vowel to examine how clearly each reading distinguishes the breathy-voiced \bn{ঢ}{dho}, \bn{ভ}{bho} and \bn{ঝ}{jho} from their plain counterparts \bn{ড}{do}, \bn{ব}{bo} and \bn{জ}{borgio jo}; and whether \bn{জ}{borgio jo} begins with a closure, as an affricate does, or with friction alone;
  \item fricatives and rhotics: the spectral centre of gravity of the sibilants to establish whether \bn{স}{donto sho}, \bn{শ}{talobbo sho} and \bn{ষ}{murdhonno sho} are realised as a single sound; and the acoustic differences between \bn{র}{ro} and \bn{ড়}{do-ye shunno ro}, in the lowered third formant associated with a retroflex flap;
  \item vowels: the degree of vowel nasalisation in \bn{বাঁচতে}{bachte}; the duration of the short and long \emph{u} in \bn{মুমূর্ষু}{mumurshu} to establish whether any of the readings preserves a vowel length contrast; and the first two formants of each vowel to map the vowel space of each reading;
  \item prosody: the placement and realisation of stress, measured through the relative duration, loudness and pitch of syllables; pitch contour and range, the timing of pitch peaks, speaking rate and pauses; and whether pitch and loudness rise across the three clauses beginning with \bn{বাংলার মানুষ}{Banglar manush}. These observations could be compared with the intonation patterns described by \citet{khan2014} for the Bangladeshi standard;
  \item listeners and machines: which reading listeners from Dhaka and Kolkata recognise as their own, how they evaluate each reading in the study proposed in Section~\ref{sec:register}, and how accurately speech recognition systems trained on each variety transcribe the three recordings.
\end{itemize}

Such a study would require care. The original is an open-air recording from 1971, and crowd noise, echo and the recording equipment of the time affect measurements of pitch, formants and breathiness. Any loss of high frequencies in the original recording or its subsequent copies also affects the spectral measurements of sibilants. A tape copied at a slightly incorrect speed would alter both pitch and timing. Where multiple transfers of the original recording survive, comparing them could help establish how much variation the copying process itself has introduced. The synthetic readings would need to pass through a comparable acoustic channel, or the analysis would need to focus on measures less affected by it, such as durations.

A text-to-speech model also varies from one reading to the next. Several takes of each accent are therefore needed, with the variation between takes providing a baseline against which differences between pronunciations can be assessed. These recordings should be retained, since later versions of the model may not reproduce them. Prosodic measurements require particular caution because the synthetic readings followed written instructions for delivery, while the original speech did not.

Finally, a synthetic accent is a model's rendering of a pronunciation, not the speech of an actual speaker. Listeners from both cities should therefore first confirm that each reading represents the pronunciation it claims to reproduce. The same measurements should also be taken from recordings of human speakers of both standards.

\section{The flow of family data}
\label{app:data}

Table~\ref{tab:dataflow} describes how each kind of data is handled in release 8.12.0: where it is stored, who can access it and what happens to it when it is no longer needed (Section~\ref{sec:privacy}). When no recording is available for a word, the app can use a Bangla voice on the device. It uses only voices that the browser identifies as local, so the word is not sent to an online speech service.

\begin{longtable}{@{}p{0.24\textwidth}p{0.24\textwidth}p{0.2\textwidth}p{0.24\textwidth}@{}}
\caption{What is stored where in release 8.12.0, who can see it, and how it ends.}\label{tab:dataflow}\\
\toprule
What & Where & Who can see it & How it ends \\
\midrule
\endfirsthead
\toprule
What & Where & Who can see it & How it ends \\
\midrule
\endhead
The app's pages and files & Downloaded from the host on the first visit and on updates & The host sees ordinary requests, such as the IP address and time & Replaced by updates \\
Offline copy of the ready-made pictures, sounds and fonts (859 files, about 91.3 MB) & The browser's cache on the device & Anyone using the device & Cleared with the site's data, or by the browser when space runs low \\
The family's names, words, own rhymes, photographs, recordings and settings & The browser's IndexedDB database on the device & Anyone using the device & Erased in Settings → \bnt{ব্যাকআপ}{byakap}{backup}, by clearing the site's data, or by the browser; on Safari after seven days of use without visiting the app, unless it was added to the home screen \\
A mark for returning visitors & The browser's local storage & Anyone using the device & Cleared with the site's data \\
Counts of how often each game was played & On the device & Anyone using the device & Erased with the family's data; never sent \\
The backup (a ZIP with \texttt{customization.json}, \texttt{manifest.json}, \texttt{README.txt} and the media) & Wherever the family saves or sends it & Anyone who has the file; it is not encrypted & When the family deletes every copy \\
The introductory video & YouTube's privacy-enhanced domain, only after pressing play on the welcome, about or settings page & YouTube, once played & Not stored by the app \\
Microphone and camera & Used only while recording or taking a photograph in the settings & The family & The result is stored with the family's data \\
\bottomrule
\end{longtable}

\clearpage

\section{A detailed guide to customising the primer}
\label{app:settings-details}

The settings guide in Figure~\ref{fig:settings-guide} provides an overview of the nine steps through which a family can make the primer its own. In this appendix, I describe each part of the settings in detail, explaining the available options, how families can use them, and which elements remain fixed.

Families can open the settings, \bnt{সেটিংস}{setings}{settings}, from the slate, games, the main menu or the about page. On the first visit, the second choice on the welcome page (Section~\ref{sec:welcome-and-about}), \bnt{নিজের মতো সাজাই}{nijer moto shajai}{arrange it my own way}, leads directly to the settings.

The settings menu, \bnt{সেটিংসের মেনু}{setingser menu}{the settings menu}, contains seven sections, listed below in the order in which they appear in the app:

\begin{itemize}
  \item \bnt{সাজাই}{shajai}{arrange}: the app's name, main picture and recorded name, and the nine-step guide (Appendix~\ref{sec:set-identity});
  \item \bnt{কার্ড}{kard}{cards}: the letter and number cards (Appendix~\ref{sec:set-cards});
  \item \bnt{ছড়া}{chhora}{rhymes}: verse pictures and recitations, the addition of family rhymes and the ordering of the entire collection (Appendix~\ref{sec:set-rhymes});
  \item \bnt{কণ্ঠ}{kontho}{voice}: the recorded names of letters and signs, the voice studio, spelling options and game sentences (Appendix~\ref{sec:set-voices});
  \item \bnt{খেলা}{khela}{games}: the rules of the games and a record of how often each has been played (Appendix~\ref{sec:set-games});
  \item \bnt{ব্যাকআপ}{byakap}{backup}: saving and restoring content, managing device storage and deleting personal changes (Appendix~\ref{sec:set-backup});
  \item \bnt{স্লেট}{slet}{slate}: the appearance of the child's screen, button locks and display sizes (Appendix~\ref{sec:set-slate}).
\end{itemize}

The following sections follow the same order as the settings menu.

\subsection{\bnt{সাজাই}{shajai}{arrange}: the app's name and picture}
\label{sec:set-identity}

The first section has two panels:

\begin{itemize}
  \item \bnt{অ্যাপের নাম ও মূল ছবি}{aper nam o mul chhobi}{the app's name and main picture}: three fields appear beside a preview, \bnt{বর্ণমালার স্লেটে এমন দেখাবে}{bornomalar slete emon dekhabe}{this is how it will look on the slate}. The first, \bnt{বাংলা নাম}{Bangla nam}{Bangla name}, accepts up to forty Bangla letters. The button \bnt{নামটি রাখি}{namti rakhi}{keep the name} saves the name, while a button marked \bno{আমার বর্ণমালা}{Amar Bornomala} restores the original. A warning appears if the name is too long to fit in the top bar of a small phone. The second field, \bnt{নাম বলার কণ্ঠ}{nam bolar kontho}{the voice that says the name}, holds the recording that the child hears when touching the app's name or picture. The help text suggests naming the app after the child. In the third field, \bnt{মূল ছবি}{mul chhobi}{main picture}, families can choose an existing picture or take a new photograph. The camera opens in selfie mode, and the guide suggests using a photograph of the child or the family.

  \item \bnt{কীভাবে নিজের মতন করে “আমার বর্ণমালা” সাজাবেন}{kibhabe nijer moton kore ``Amar Bornomala'' shajaben}{how to make Amar Bornomala your own}: nine illustrated steps explain how to personalise the app, from giving it a name and a voice to restoring a backup on a new phone. Each step that requires another section of the settings includes a link to that section. The guide explains that everything takes place in the browser, without another app, additional software or an account (Figure~\ref{fig:settings-guide}).
\end{itemize}

Once a family adds its own main picture, that picture appears on every card without a picture and at the end of every game.

\subsection{\bnt{কার্ড}{kard}{cards}: letters and numbers}
\label{sec:set-cards}

This section opens with \bnt{কার্ড বদলান}{kard bodlan}{change the cards}. It shows every letter and number as a tile, arranged in four groups: vowels, consonants, \bno{০–৩০}{0--30} and \bno{৩১–১০০}{31--100}. Labels indicate whether a tile has been changed, \bnt{বদলানো}{bodlano}{changed}, or still needs a voice, \bnt{কণ্ঠ বাকি}{kontho baki}{voice missing}, or a picture, \bnt{ছবি বাকি}{chhobi baki}{picture missing}. Notes also show how many cards still lack a recording or picture of the family's own.

For any letter, families can add their own words, take photographs or choose pictures, and provide meanings in the language of the country where they live. Each letter has a page with the following parts:

\begin{itemize}
  \item \bnt{বর্ণের কণ্ঠ}{borner kontho}{the letter's voice}: a recording of the letter's name.

  \item \bnt{কার্ডগুলো}{kardgulo}{the cards}: the cards for the letter appear in order, with labels indicating the default card, \bnt{ডিফল্ট}{difolt}{default}, the family's own cards, \bnt{নিজের কার্ড}{nijer kard}{own card}, and the ready-made cards, \bnt{স্টক}{stok}{ready-made}. A further label, \bnt{লেখা বদলানো}{lekha bodlano}{text changed}, marks a ready-made card whose word the family has changed. Families can make a card the default, \bnt{ডিফল্ট করি}{difolt kori}{make default}, move it \bnt{ওপরে}{opore}{up} or \bnt{নিচে}{niche}{down}, or delete it, \bnt{কার্ড মুছি}{kard muchhi}{delete the card}. The default card appears first on the slate and is the one used in the games. A letter's only card cannot be deleted. The default card can be deleted only after another card has taken its place.

  \item The fields of each card. The \bnt{লেখা (শব্দ)}{lekha (shobdo)}{text, the word} accepts up to twenty-four Bangla letters and must contain the letter to which the card belongs. When a family changes a ready-made word, its original recording no longer plays, and the editor reminds the family to record the new word. The \bnt{শব্দের কণ্ঠ}{shobder kontho}{the word's voice} holds a recording of the word. The \bnt{অর্থ (বড়দের জন্য)}{ortho (boroder jonno)}{meaning, for grown-ups} accepts up to sixty characters in any language. The \bnt{ছবি}{chhobi}{picture} can be replaced, deleted, \bnt{ছবি মুছি}{chhobi muchhi}{delete the picture}, or restored. The \bnt{বানানের কণ্ঠ}{bananer kontho}{the spelling's voice} holds a recording of the entire spelling. If the family has not recorded it, the editor explains what will play instead: either the ready-made spelling recording or a spelling assembled from the names of the letters and signs, using the family's recordings wherever available.

  \item \bnt{নতুন কার্ড}{notun kard}{new card}: families can add a new card with a word containing the letter and, optionally, a meaning, picture and recording. They can also make it the default card, \bnt{এটিকে ডিফল্ট করি}{etike difolt kori}{make this the default}, before adding it, \bnt{কার্ড যোগ করি}{kard jog kori}{add the card}.

  \item \bnt{মুছে ফেলা স্টক কার্ড}{muchhe fela stok kard}{deleted ready-made cards}: this lists the ready-made cards that the family has deleted. The button \bnt{ফিরিয়ে আনি}{firiye ani}{bring back} restores a card to the end of the list. A family's own card, however, cannot be restored once deleted, nor can its pictures and recordings. The app warns the family before deleting it.
\end{itemize}

The page for each number offers similar options for changing its word, \bnt{সংখ্যার শব্দ}{shongkhar shobdo}{the number's word}, picture and voice, \bnt{সংখ্যার কণ্ঠ}{shongkhar kontho}{the number's voice}. Families can save their chosen word, \bnt{শব্দ রাখি}{shobdo rakhi}{keep the word}, or restore the original, \bnt{মূল শব্দে ফিরি}{mul shobde firi}{back to the original word}. The numbers themselves remain fixed.

The help text gives examples of why families may prefer different number names. Many people say \bno{কুড়ি}{kuri} or \bno{বিশ}{bish} for 20, \bno{চৌচল্লিশ}{chouchollish} or \bno{চুয়াল্লিশ}{chuyallish} for 44, \bno{তেপ্পান্ন}{teppanno} or \bno{তিপ্পান্ন}{tippanno} for 53, \bno{অষ্ট-আশি}{oshto-ashi} or \bno{আটাশি}{atashi} for 88, and \bno{একশত}{ekshoto} or \bno{একশো}{eksho} for 100. As with every other number card, families can give zero their own word, picture and voice.

\subsection{\bnt{ছড়া}{chhora}{rhymes}: verse pictures, readings and family-added rhymes}
\label{sec:set-rhymes}

The rhyme section, \bnt{ছড়াগুলো নিজের মতন করে সাজান}{chhoragulo nijer moton kore shajan}{arrange the rhymes your own way}, lists all the rhymes in menu order, showing the number of verse cards in each. For the ready-made rhymes, it also shows how many verse cards the family has already recorded \bnt{নিজের কণ্ঠে}{nijer konthe}{in one's own voice} or illustrated with its own pictures. Rhymes added by the family carry the label \bnt{নিজের ছড়া}{nijer chhora}{own rhyme}. Two buttons at the top allow families to create a new rhyme, \bnt{নিজের ছড়া তৈরি করি}{nijer chhora toiri kori}{make a rhyme of one's own}, or rearrange the collection, \bnt{ছড়ার ক্রম পাল্টাই}{chhorar krom paltai}{change the order of the rhymes}.

Selecting a ready-made rhyme and then one of its verse cards opens a page with three parts:

\begin{itemize}
  \item \bnt{চরণ}{choron}{lines}: the text of the verse card, with a button, \bnt{কার্ডটি শুনি}{kardti shuni}{listen to the card}, to hear its reading. The text cannot be changed.

  \item \bnt{ছবি}{chhobi}{picture}: the family's own picture. Like the ready-made paintings, it is resized but never cropped.

  \item \bnt{কণ্ঠ}{kontho}{voice}: the family's recording of the text, up to five minutes long. The help text suggests reading slowly while keeping the rhythm of the rhyme.
\end{itemize}

The buttons \bnt{আগের কার্ড}{ager kard}{previous card} and \bnt{পরের কার্ড}{porer kard}{next card} allow families to move between verse cards and record an entire rhyme in one sitting or over several sessions. One adult might recite a verse while another recites the next. A child might thus first encounter Tagore or Nazrul in a grandparent's voice.

A note on the page of each ready-made rhyme explains that it comes with the app: its text cannot be changed, and the rhyme cannot be deleted. Its pictures, voices and place in the menu remain the family's to choose. I add new ready-made rhymes through a command-line script.

A family can create a rhyme of its own on a single page. The first panel, \bnt{ছড়ার আর লেখকের নাম}{chhorar ar lekhoker nam}{the names of the rhyme and its writer}, asks for both, as they appear on the first verse card, just as in the ready-made rhymes. For a rhyme whose writer is unknown, such as one passed on by word of mouth, a button below the field enters \bnt{লোকছড়া}{lokchhora}{folk rhyme}, following the way the app credits its two ready-made folk rhymes. Each verse card has its own panel, labelled \bnt{ছড়ার কার্ড-১}{chhorar kard-ek}{rhyme card 1} and onwards, with three fields alongside a small preview of the slate:

\begin{itemize}
  \item \bnt{চরণ}{choron}{lines}: the text of the verse card, with each line of the rhyme entered separately, allowing up to six lines of sixty characters each.

  \item \bnt{কণ্ঠ}{kontho}{voice}: the family's recording of the lines, made directly in the browser or loaded from a file, with a maximum duration of five minutes. A recording is required for every card.

  \item \bnt{ছবি (ইচ্ছে হলে বা অপশনাল)}{chhobi (ichchhe hole ba opshonal)}{picture, if you like, or optional}: a photograph or a picture of the family's choice, resized but never cropped. A card without a picture of its own displays a default image.
\end{itemize}

Families can add verse cards using \bnt{নতুন কার্ড যোগ করি}{notun kard jog kori}{add a new card}, up to thirty per rhyme, and move them up or down or remove them. The rhyme is saved only when the family presses \bnt{ছড়াটি রাখি বা সেভ করি}{chhorati rakhi ba sebh kori}{keep or save the rhyme}, provided that its name and writer have been entered and every card contains both text and a recording. Otherwise, the page lists the missing entries under \bnt{ছড়াটি রাখতে বা সেভ করতে চাইলে নিচের সবকিছু ঠিক করে নিন}{chhorati rakhte ba sebh korte chaile nicher shobkichhu thik kore nin}{to keep or save the rhyme, put right everything below} and marks the corresponding fields. The button \bnt{বাতিল বা ক্যানসেল করি}{batil ba kyansel kori}{cancel} discards the changes after asking for confirmation.

A family can edit its own rhymes on the same page or delete them using \bnt{ছড়াটি মুছে ফেলি বা ডিলিট করি}{chhorati muchhe feli ba dilit kori}{delete the rhyme}. The app then warns that the rhyme's cards, lines, voices and pictures will be permanently removed from the device and can be recovered only from a backup. The delete button is enabled only after the family has ticked \bnt{আমি বুঝেছি: ছড়াটি চিরতরে মুছে যাবে}{ami bujhechhi: chhorati chirotore muchhe jabe}{I understand: the rhyme will be deleted for ever}. By default, the button that retains the rhyme, \bnt{না, রেখে দিই}{na, rekhe dii}{no, keep it}, is selected. No option to delete a ready-made rhyme is provided anywhere in the app.

The page \bnt{ছড়ার ক্রম}{chhorar krom}{the order of the rhymes} lists every rhyme, both ready-made and family-added, with two arrows beside each. Moving a rhyme up or down immediately changes the position of its cover in the menu, while \bnt{অ্যাপের ডিফল্ট ছড়ার ক্রমে ফিরি}{aper difolt chhorar krome firi}{back to the app's default order of the rhymes} restores the original order, placing the family's own rhymes after the ready-made collection.

A family that knows a different version of a ready-made rhyme, or a regional rhyme absent from the collection, can therefore add it as a rhyme of its own and give it a place alongside the ready-made rhymes in the menu (Section~\ref{sec:familybangla}).

\subsection{\bnt{কণ্ঠ}{kontho}{voice}: voices, spelling and game sentences}
\label{sec:set-voices}

The voice section begins with a reminder that everything has a ready-made voice, but once a family makes its own recording, that is the voice the child hears. The section contains the following groups:

\begin{itemize}
  \item \bnt{বর্ণের কণ্ঠ}{borner kontho}{the letters' voices}: the names of the fifty letters. These are the recordings the child hears when touching a letter and the ones the app uses to build spellings. A button, \bnt{বর্ণের কণ্ঠ-স্টুডিও খুলি}{borner kontho-studio khuli}{open the letters' voice studio}, opens the voice studio.

  \item \bnt{শব্দ আর সংখ্যার কণ্ঠ}{shobdo ar shongkhar kontho}{the voices of words and numbers}: a count of the existing recordings and a link, \bnt{কার্ড মেনুতে যাই}{kard menute jai}{go to the cards section}. Families record words and numbers on their respective cards, where they can see the picture and letter.

  \item \bnt{বানান}{banan}{spelling}: an explanation of why words do not need separate spelling recordings. The app builds spellings from the recorded names of letters and signs. Families who have recorded these can therefore hear spellings in their own voices. They can try six example words through \bnt{শুনে দেখি}{shune dekhi}{listen and see}, including \bnt{কলা}{kola}{banana}, \bnt{নদী}{nodi}{river} and \bnt{ক্লান্ত}{klanto}{tired}.

  \item \bnt{বানানের চিহ্ন}{bananer chinho}{the signs of spelling}: the names of the vowel signs, the \bn{হসন্ত}{hoshonto}, the joined forms, the \bn{রেফ}{ref}, the two connectors and the punctuation marks. The app plays these recordings when the corresponding tiles in the menu are touched (Section~\ref{sec:parts}).

  \item \bnt{ঠিক উত্তরের শব্দ}{thik uttorer shobdo}{words for a right answer}, \bnt{ভুল উত্তরের কথা}{bhul uttorer kotha}{words for a wrong answer} and \bnt{খেলা শেষের কথা}{khela shesher kotha}{words for the end of a game}: the fifteen cheers for right answers, fifteen phrases for wrong answers and ten lines of praise.

  \item \bnt{খেলার অন্য কথা}{khelar onno kotha}{other game sentences} groups four sentences for the family to reword and record. Three open the listening, picture-and-word and counting games. The fourth plays when the child presses \bn{আবার শুনি}{abar shuni}.

  \item \bnt{অ্যাপের নাম}{aper nam}{the app's name}: the recording of the app's name, also available in the first section of the settings.
\end{itemize}

Families can change both the wording and the voice of the sentences spoken in the games. Each phrase can be rewritten as a Bangla sentence of up to eighty characters and recorded. When a phrase is rewritten, its ready-made recording no longer plays until the family makes a new recording. The button \bnt{মূল লেখা}{mul lekha}{original text} restores the original. The rest of the app's interface wording cannot be changed here (Section~\ref{sec:fixed}).

\paragraph{The voice studio.}

I designed the voice studio, \bnt{বর্ণের কণ্ঠ-স্টুডিও}{borner kontho-studio}{the letters' voice studio}, to guide a parent or grandparent through recording the names of the fifty letters and, optionally, the signs used in spelling. These appear under \bnt{বর্ণের নাম}{borner nam}{letter names} and \bnt{বানানের চিহ্ন}{bananer chinho}{signs of spelling}.

The studio presents one item at a time. A tap starts the recording. When the speaker stops speaking, the studio automatically ends the recording, saves it and moves to the next item. Families can turn off this automatic progression through the switch \bnt{রেকর্ডের পর নিজে থেকেই পরেরটা চলে আসবে}{rekorder por nije thekei porerta chole ashbe}{after a recording, the next comes by itself}.

A second switch, \bnt{কণ্ঠ-স্টুডিওতে যেগুলো এখনও নিজের কণ্ঠে নেই শুধু সেগুলো দেখি}{kontho-studiote jegulo ekhono nijer konthe nei shudhu shegulo dekhi}{show only what is not yet in my own voice}, is on by default. Turning it off allows families to record everything again.

The studio also provides buttons to skip an item, \bnt{রেকর্ড না করে পরেরটায় যাই}{rekord na kore porertay jai}{go to the next without recording}, return to the previous item, \bnt{আগেরটায় যাই}{agertay jai}{go to the previous}, or end the session, \bnt{শেষ করি}{shesh kori}{finish}. On a computer, the space bar starts and stops recordings, while the arrow keys move between items.

Families can stop at any point and resume later where they left off. At the end of a session, the studio reports how many items are now in the family's own voice and offers \bnt{ব্যাকআপ নিই}{byakap nii}{take a backup}.

Under \bnt{ভালো রেকর্ডিংয়ের জন্য}{bhalo rekordinger jonno}{for a good recording}, I provide some practical advice. I suggest recording in a quiet room with the fan and television switched off, preferably where soft furnishings reduce echoes. The speaker should keep the device at a consistent distance from the mouth and speak slowly, clearly and with a smile, as if speaking to the child. I also suggest making a backup at the end so that the recordings can be used on another phone.

\paragraph{Spelling and the device's voice.}

The spelling section contains two switches, and the section for words and numbers contains a third:

\begin{itemize}
  \item \bnt{বানানে আমার রেকর্ড করা কণ্ঠ ব্যবহার করি}{banane amar rekord kora kontho byabohar kori}{use my recorded voice in spelling}, on by default. If a family has recorded the entire spelling of a word on its card, that recording plays first. Otherwise, the app builds the spelling from the family's recordings of letters and signs, using its own voice for anything the family has not recorded. Turning the switch off makes all spellings use the app's voice, without deleting the family's recordings. A family may prefer its own voice for the words but the app's even pace for the spelling, or the reverse.

  \item \bnt{বানানে সংযোগ ব্যবহার করি}{banane shongjog byabohar kori}{use connectors in spelling}, on by default. Classroom practices differ in the use of the two spelling connectors, \bn{-য়ে}{-ye} and \bn{যুক্ত}{jukto}, so I made them optional. The help text explains how the connectors help children with conjuncts, joined forms, the \bn{রেফ}{ref} and the \bn{হসন্ত}{hoshonto}. It also plays the spelling of \bno{ক্লান্ত}{klanto} with and without the connectors. Without them, the word is spelled \bno{ক, ল-ফলা, আ-কার, দন্ত্য ন, ত}{ko, lo-fola, a-kar, donto no, to}.

  \item \bnt{কণ্ঠ ছাড়া শব্দে ডিভাইসের বাংলা কণ্ঠ}{kontho chhara shobde dibhaiser Bangla kontho}{the device's Bangla voice for words without a voice}, on by default. When a word has no recording, the app can use the operating system's default Bangla text-to-speech voice, if available locally. The settings page shows whether such a voice is available and identifies it by name. If the device has no Bangla voice, words without recordings remain silent, and the page suggests recording them.
\end{itemize}

\subsection{\bnt{খেলা}{khela}{games}: rules and help}
\label{sec:set-games}

The games section, \bnt{খেলার নিয়ম}{khelar niyom}{rules of the games}, explains which games ask for easy or hard and which for a level. Families can adjust the following options:

\begin{itemize}
  \item \bnt{বর্ণের খেলায় প্রত্যেকবার কয়টি করে অপশন থাকবে?}{borner khelay prottekbar koyti kore opshon thakbe?}{how many options each time in the letter games?}: three, four, five or six answer tiles in the hard vowel games and the first nine consonant levels, three by default. A group never offers more tiles than it has letters, and the final consonant level always offers five.

  \item \bnt{বর্ণ–সংখ্যার খেলায় প্রত্যেকবার কয়টি করে অপশন থাকবে?}{borno-shongkhar khelay prottekbar koyti kore opshon thakbe?}{how many options each time in the letters-and-numbers game?}: three, four or six answer tiles in the mixed game, four by default. The two number games take their tiles from the level: two in the easy version and five in the hard one.

  \item \bnt{প্রতি খেলায় প্রশ্ন}{proti khelay proshno}{questions per game}: five, ten or fifteen questions, and \bnt{ছবি–শব্দ খেলায় প্রশ্ন}{chhobi-shobdo khelay proshno}{questions in the picture-and-word game}: three, five or eight questions.

  \item \bnt{খেলায় অন্য কার্ডগুলোও}{khelay onno kardgulo-o}{the other cards in games too}: off by default, so the games use only the default card for each letter. Turning this option on allows the picture-and-word game to include the letter's other cards.

  \item Three forms of help, all on by default. The help texts explain that these make the games easier for small children: \bnt{ভুল টাইল বেছে নিলে সেটার রঙ পাল্টে গোলাপি হয়ে যায়}{bhul tail bechhe nile shetar rong palte golapi hoye jay}{a wrong tile turns pink}, which keeps an incorrectly selected tile pink; \bnt{দুবার ভুল হলে ঠিক টাইল জ্বলে ওঠে}{dubar bhul hole thik tail jwole othe}{after two mistakes the right tile lights up}; and \bnt{ভুল টাইল বেছে নিলে ছবি দিয়ে সাহায্য করা হয়}{bhul tail bechhe nile chhobi diye shahajjo kora hoy}{a wrong answer brings help with a picture}. Families can turn each of these off separately.

  \item \bnt{ব্যঞ্জনবর্ণের চূড়ান্ত স্তরে কাছাকাছি শব্দের বর্ণ}{byonjonborner churanto store kachhakachhi shobder borno}{letters of similar sound in the final consonant level}: off by default. When this setting is enabled, similar-sounding letters may appear in the same question of the final consonant level: \bn{জ}{borgio jo} and \bn{য}{ontostho jo}, \bn{ন}{donto no} and \bn{ণ}{murdhonno no}, and \bn{শ}{talobbo sho}, \bn{ষ}{murdhonno sho} and \bn{স}{donto sho}.

  \item \bnt{কতবার খেলা হলো}{kotobar khela holo}{how often the games were played}: a table showing each game, the number of rounds played, the number of questions and the number of times help was used, under the headings \bnt{খেলা}{khela}{game}, \bnt{বার}{bar}{count}, \bnt{প্রশ্ন}{proshno}{question} and \bnt{সাহায্য}{shahajjo}{help}. These counts remain on the device and are never sent anywhere.
\end{itemize}

\subsection{\bnt{ব্যাকআপ}{byakap}{backup}: keeping and moving a family's primer}
\label{sec:set-backup}

The backup section has four parts:

\begin{itemize}
  \item \bnt{পূর্ণ ব্যাকআপ}{purno byakap}{full backup}: the button \bnt{পূর্ণ ব্যাকআপ বানাই}{purno byakap banai}{make a full backup} saves the family's chosen name, pictures, words, own rhymes, recordings and settings in a single ZIP file. Families can then share or save the file through \bnt{শেয়ার বা সেভ করি}{sheyar ba sebh kori}{share or save}. The ZIP contains a short note explaining how to restore the backup, a file with the app's name, display sizes, words and settings, and a folder containing the family's pictures and recordings. The family's own rhymes, along with its pictures and recordings for the ready-made rhymes, are included alongside the rest of the content.

  \item \bnt{ব্যাকআপ থেকে ফিরিয়ে আনি}{byakap theke firiye ani}{restore from a backup}: families can choose \bnt{সব বদলে দিই}{shob bodle dii}{replace everything}, which replaces all personal content on the device with the backup, or \bnt{মিশিয়ে নিই}{mishiye nii}{merge}, which combines the two. Merging preserves the family's own cards and rhymes from both the device and the backup, assigning a new identifier to an incoming card or rhyme if its existing identifier is already in use. Where both contain other changes to the same letter, number or verse, the more recent version is retained. Families can also restore a backup from the welcome page (Section~\ref{sec:welcome-and-about}) on their first visit.

  \item \bnt{এই ডিভাইসে জায়গা}{ei dibhaise jayga}{space on this device}: this shows how much storage space the app uses and offers \bnt{স্থায়ী সংরক্ষণ চাই}{sthayi shongrokkhon chai}{request persistent storage}. Browsers sometimes delete data belonging to websites that have not been visited for a while. Persistent storage reduces this risk. On an iPhone or iPad, adding the app to the home screen also helps.

  \item \bnt{সব মুছে ফেলা}{shob muchhe fela}{deleting everything}: the button \bnt{সব ব্যক্তিগত বদল মুছে ফেলি}{shob byaktigoto bodol muchhe feli}{delete all personal changes} removes the family's name, pictures, words, own rhymes, recordings, settings and game counts from the device. Before deleting them, the app gives two warnings and recommends making a backup.
\end{itemize}

I also see backups as a way for a familiar voice to reach a child across distances. As I explain in the backup step on the welcome and about pages (Section~\ref{sec:welcome-and-about}), someone living in another country can make recordings on their own device and send them to the child in a backup file. The voice studio similarly explains that sharing a backup with relatives allows them to use the family's recordings on their own devices.

\subsection{\bnt{স্লেট}{slet}{slate}: the child's screen}
\label{sec:set-slate}

The last section begins with the same picture of the slate and its eight numbered notes that appear on the welcome page (Figure~\ref{fig:slate}). It contains the following options:

\begin{itemize}
  \item \bnt{বর্ণমালার স্লেট}{bornomalar slet}{the alphabet slate}: four switches control what appears on the slate and how the child can interact with it. The first, \bnt{বর্ণমালার স্লেটে একই বর্ণের অন্য কার্ডগুলোও দেখি}{bornomalar slete ekoi borner onno kardgulo-o dekhi}{show the letter's other cards on the slate too}, is on by default. Turning it off means that only the default card for each letter appears on the slate. The second, \bnt{বাংলা সংখ্যার নিচে ইংরেজি সংখ্যাও দেখি}{Bangla shongkhar niche ingreji shongkha-o dekhi}{show English digits under the Bangla ones}, is off by default. When enabled, it shows, for example, 14 beneath \bno{১৪}{14}. The remaining two switches, \bnt{সেটিংস বাটনে তালা দেই}{setings batone tala dei}{lock the settings button} and \bnt{“সব বর্ণ, সংখ্যা, ছড়া ও খেলা” বাটনে তালা দেই}{``shob borno, shongkha, chhora o khela'' batone tala dei}{lock the menu button}, help keep a small child on the card and out of the settings. They also apply to the menu and settings buttons below the games. A locked button must be held down for two and a half seconds, during which a ring around it gradually fills.

  \item \bnt{কার্ডের বর্ণ আর শব্দের মাপ}{karder borno ar shobder map}{the size of the card's letter and word}: two sliders, \bnt{বর্ণের মাপ}{borner map}{letter size} and \bnt{শব্দের মাপ}{shobder map}{word size}, allow families to change the sizes of the letter and word. They appear beside a preview, \bnt{পরখ করুন}{porokh korun}{try it}, and a button to restore the earlier sizes, \bnt{আগের মাপে ফিরি}{ager mape firi}{back to the earlier size}. The picture uses as much of the remaining space as possible, according to the card's width on a phone and the screen's height on tablets and computers. Increasing the size of the letter or word therefore reduces the size of the picture. A warning appears if a long word may not fit on a small phone.

  \item \bnt{ছড়ার চরণের মাপ}{chhorar choroner map}{the size of a rhyme's lines}: a slider adjusts the text size of the verses. The picture remains whole, although very large text may require scrolling.

  \item \bnt{টাইলের মাপ}{tailer map}{tile size}: families can choose between \bnt{অটো: ডিভাইসের স্ক্রিন অনুযায়ী}{oto: dibhaiser skrin onujayi}{automatic, by the device's screen} and \bnt{নিজের মাপ}{nijer map}{own size}. The latter provides a slider to adjust the size of the tiles in the menu and games.
\end{itemize}

These options allow families to adjust the sizes of the letters, words, rhyme texts and tiles, while the pictures adapt to the available space. I do not present these design features as evidence of compliance with accessibility standards. An evaluation should examine whether children and adults with different visual, motor and literacy needs can use them in practice.

\clearpage

\section{The complete ready-made content of the primer}
\label{app:content}
\label{app:spelling}

\ifPDFTeX
This appendix lists Bangla script and needs XeLaTeX or LuaLaTeX.
\else

The ready-made content is what a family encounters before making any changes. For families that never change anything, it is the whole primer. The choices embodied in this content are therefore part of the argument of this paper.

This appendix documents the content as it stands in the data files of release 8.12.0, together with the conventions and examples of oral spelling used by the primer. It brings the material together in four parts:

\begin{itemize}
    \item Appendix~\ref{app:content-words}: the alphabet and its words, the names used in oral spelling, vowel signs, joined forms, conjunct letters, punctuation marks and examples of oral spelling.
    \item Appendix~\ref{app:content-numbers}: the number words from zero to one hundred.
    \item Appendix~\ref{app:content-phrases}: the ready-made phrases used in the games, with English glosses.
    \item Appendix~\ref{app:content-rhymes}: the ten rhymes, their authors, their Bangla texts and English translations.
\end{itemize}

\subsection{The alphabet, its words and the components of writing}
\label{app:content-words}

\subsubsection{The letters and their words}
\label{app:content-vocabulary}

Table~\ref{tab:words} lists the 101 ready-made word entries associated with the 50 letters and signs, in the order in which they appear in the primer. There are 98 distinct words, three of which appear twice. \bnt{ঘোড়া}{ghora}{horse} appears under both \bn{ঘ}{gho} and \bn{ড়}{do-ye shunno ro}, \bnt{সিংহ}{shingho}{lion} under \bn{স}{donto sho} and \bn{ং}{onush-shar}, and \bnt{হাঁস}{hash}{duck} under \bn{হ}{ho} and \bn{ঁ}{chondro-bindu}. The default word is the one initially shown on the letter card. The additional words can be reached from the same card. The English meanings are those provided in the app.

The complete collection of ready-made words, together with their illustrations, can also be viewed on a single page in the public \href{https://mahbub.se/primer/bangla-alphabet-list/}{Bangla alphabet list} \citep{primer_alphabet2026}.

As noted in Section~\ref{sec:strand-culture}, the ready-made vocabulary includes no word for water and none for a grandparent. Section~\ref{sec:ai-language} explains how I chose between competing forms, such as \bn{থলি}{tholi} rather than \bn{থলে}{thole}.

\begin{longtable}{@{}p{0.07\textwidth}p{0.30\textwidth}p{0.55\textwidth}@{}}
\caption{The ready-made vocabulary, distinguishing the default word from the additional words for each letter. A dash indicates that no additional word is provided.}
\label{tab:words}\\
\toprule
Letter & Default word (meaning) & Additional words (meanings) \\
\midrule
\endfirsthead
\multicolumn{3}{@{}l}{\small\itshape Table~\ref{tab:words} continued}\\
\toprule
Letter & Default word (meaning) & Additional words (meanings) \\
\midrule
\endhead
\midrule
\multicolumn{3}{r@{}}{\small\itshape Continued on the next page}\\
\endfoot
\bottomrule
\endlastfoot
\addlinespace[5pt]
\multicolumn{3}{@{}l}{\textbf{\bn{স্বরবর্ণ}{shoroborno}: vowels}}\\*
\addlinespace[2pt]
\bno{অ}{} & \bno{অজগর}{} (python) & --- \\
\bno{আ}{} & \bno{আম}{} (mango) & --- \\
\bno{ই}{} & \bno{ইঁদুর}{} (mouse) & \bno{ইট}{} (brick) \\
\bno{ঈ}{} & \bno{ঈগল}{} (eagle) & --- \\
\bno{উ}{} & \bno{উট}{} (camel) & --- \\
\bno{ঊ}{} & \bno{ঊষা}{} (dawn) & --- \\
\bno{ঋ}{} & \bno{ঋতু}{} (season) & \bno{ঋষি}{} (sage) \\
\bno{এ}{} & \bno{এক}{} (one) & \bno{একতারা}{} (one-string lute) \\
\bno{ঐ}{} & \bno{ঐ}{} (that one (pointing)) & \bno{ঐরাবত}{} (the great elephant of legend) \\
\bno{ও}{} & \bno{ওড়না}{} (scarf) & \bno{ওল}{} (elephant-foot yam) \\
\bno{ঔ}{} & \bno{ঔষধ}{} (medicine) & --- \\
\midrule
\addlinespace[5pt]
\multicolumn{3}{@{}l}{\textbf{\bn{ব্যঞ্জনবর্ণ}{byonjonborno}: consonants and associated signs}}\\*
\addlinespace[2pt]
\bno{ক}{} & \bno{কলা}{} (banana) & \bno{কলম}{} (pen) \\
\bno{খ}{} & \bno{খরগোশ}{} (rabbit) & \bno{খাট}{} (bed); \bno{খই}{} (puffed rice) \\
\bno{গ}{} & \bno{গরু}{} (cow) & \bno{গাছ}{} (tree); \bno{গাড়ি}{} (car) \\
\bno{ঘ}{} & \bno{ঘোড়া}{} (horse) & \bno{ঘড়ি}{} (clock); \bno{ঘর}{} (house) \\
\bno{ঙ}{} & \bno{ব্যাঙ}{} (frog) & \bno{আঙুল}{} (finger) \\
\bno{চ}{} & \bno{চামচ}{} (spoon) & \bno{চশমা}{} (glasses); \bno{চক}{} (chalk) \\
\bno{ছ}{} & \bno{ছাগল}{} (goat) & \bno{ছাতা}{} (umbrella) \\
\bno{জ}{} & \bno{জাহাজ}{} (ship) & \bno{জবা}{} (hibiscus) \\
\bno{ঝ}{} & \bno{ঝুড়ি}{} (basket) & \bno{ঝড়}{} (storm) \\
\bno{ঞ}{} & \bno{মিঞা}{} (man (older spelling), loving senior) & \bno{ইঞ্জিন}{} (engine) \\
\bno{ট}{} & \bno{টমেটো}{} (tomato) & \bno{টব}{} (flower pot) \\
\bno{ঠ}{} & \bno{ঠোঁট}{} (lips) & \bno{ঠোঙা}{} (paper cone (snack bag)); \bno{ঠেলাগাড়ি}{} (handcart) \\
\bno{ড}{} & \bno{ডিম}{} (egg) & \bno{ডাব}{} (green coconut) \\
\bno{ঢ}{} & \bno{ঢেউ}{} (wave) & \bno{ঢোল}{} (drum) \\
\bno{ণ}{} & \bno{হরিণ}{} (deer) & \bno{বাণ}{} (arrow) \\
\bno{ত}{} & \bno{তরমুজ}{} (watermelon) & \bno{তারা}{} (star) \\
\bno{থ}{} & \bno{থালা}{} (plate) & \bno{থলি}{} (bag) \\
\bno{দ}{} & \bno{দরজা}{} (door) & \bno{দই}{} (yogurt) \\
\bno{ধ}{} & \bno{ধান}{} (paddy) & \bno{ধনুক}{} (bow) \\
\bno{ন}{} & \bno{নদী}{} (river) & \bno{নৌকা}{} (boat) \\
\bno{প}{} & \bno{পাতা}{} (leaf) & \bno{পাখি}{} (bird) \\
\bno{ফ}{} & \bno{ফুল}{} (flower) & \bno{ফল}{} (fruit) \\
\bno{ব}{} & \bno{বাঘ}{} (tiger) & \bno{বই}{} (book) \\
\bno{ভ}{} & \bno{ভাত}{} (rice) & \bno{ভাল্লুক}{} (bear) \\
\bno{ম}{} & \bno{মা}{} (mother) & \bno{মাছ}{} (fish) \\
\bno{য}{} & \bno{যমজ}{} (twins) & \bno{যব}{} (barley) \\
\bno{র}{} & \bno{রানী}{} (queen) & \bno{রাজা}{} (king); \bno{রকেট}{} (rocket) \\
\bno{ল}{} & \bno{লেবু}{} (lemon) & \bno{লাটিম}{} (spinning top) \\
\bno{শ}{} & \bno{শিয়াল}{} (jackal) & \bno{শামুক}{} (snail); \bno{শাপলা}{} (water lily) \\
\bno{ষ}{} & \bno{ষাঁড়}{} (bull) & \bno{ষোলো}{} (sixteen) \\
\bno{স}{} & \bno{সিংহ}{} (lion) & \bno{সাপ}{} (snake) \\
\bno{হ}{} & \bno{হাতি}{} (elephant) & \bno{হাঁস}{} (duck) \\
\bno{ড়}{} & \bno{পাহাড়}{} (hill) & \bno{ঘোড়া}{} (horse) \\
\bno{ঢ়}{} & \bno{আষাঢ়}{} (first month of the rains) & \bno{গাঢ়}{} (deep (colour)) \\
\bno{য়}{} & \bno{ময়ূর}{} (peacock) & \bno{টিয়া}{} (parrot) \\
\bno{ৎ}{} & \bno{উৎসব}{} (festival) & \bno{শরৎ}{} (autumn) \\
\bno{ং}{} & \bno{রং}{} (colour) & \bno{সিংহ}{} (lion) \\
\bno{ঃ}{} & \bno{দুঃখ}{} (sadness) & \bno{উঃ}{} (ouch) \\
\bno{ঁ}{} & \bno{চাঁদ}{} (moon) & \bno{হাঁস}{} (duck) \\
\end{longtable}

\subsubsection{The names of the letters in oral spelling}
\label{app:content-letter-names}

The primer uses the names of the letters when spelling words aloud. These names follow the conventions of Bangladeshi classrooms as I know them. Several letters that sound alike in ordinary speech are distinguished by their traditional names, such as \bn{দন্ত্য ন}{donto no} and \bn{মূর্ধন্য ণ}{murdhonno no}. The distinction is important both in oral spelling and in the listening games described in Section~\ref{sec:games}.

Table~\ref{tab:lettersnames} lists the names used for all 50 letters and signs in the primer. Regional teaching conventions differ, and documenting these differences would be a useful contribution in its own right.

\begin{longtable}{@{}p{0.10\textwidth}p{0.35\textwidth}p{0.10\textwidth}p{0.35\textwidth}@{}}
\caption{The 50 letters and signs and the names used when the primer spells them aloud.}
\label{tab:lettersnames}\\
\toprule
Letter & Spoken name & Letter & Spoken name \\
\midrule
\endfirsthead
\multicolumn{4}{@{}l}{\small\itshape Table~\ref{tab:lettersnames} continued}\\
\toprule
Letter & Spoken name & Letter & Spoken name \\
\midrule
\endhead
\midrule
\multicolumn{4}{r@{}}{\small\itshape Continued on the next page}\\
\endfoot
\bottomrule
\endlastfoot
\addlinespace[5pt]
\multicolumn{4}{@{}l}{\textbf{\bn{স্বরবর্ণ}{shoroborno}: vowels}}\\*
\addlinespace[2pt]
\bno{অ}{} & \bno{স্বরে অ}{} & \bno{আ}{} & \bno{স্বরে আ}{} \\
\bno{ই}{} & \bno{হ্রস্ব ই}{} & \bno{ঈ}{} & \bno{দীর্ঘ ঈ}{} \\
\bno{উ}{} & \bno{হ্রস্ব উ}{} & \bno{ঊ}{} & \bno{দীর্ঘ ঊ}{} \\
\bno{ঋ}{} & \bno{ঋ}{} & \bno{এ}{} & \bno{এ}{} \\
\bno{ঐ}{} & \bno{ঐ}{} & \bno{ও}{} & \bno{ও}{} \\
\bno{ঔ}{} & \bno{ঔ}{} &  &  \\
\midrule
\addlinespace[5pt]
\multicolumn{4}{@{}l}{\textbf{\bn{ব্যঞ্জনবর্ণ}{byonjonborno}: consonants and associated signs}}\\*
\addlinespace[2pt]
\bno{ক}{} & \bno{ক}{} & \bno{খ}{} & \bno{খ}{} \\
\bno{গ}{} & \bno{গ}{} & \bno{ঘ}{} & \bno{ঘ}{} \\
\bno{ঙ}{} & \bno{উঙ}{} & \bno{চ}{} & \bno{চ}{} \\
\bno{ছ}{} & \bno{ছ}{} & \bno{জ}{} & \bno{বর্গীয় জ}{} \\
\bno{ঝ}{} & \bno{ঝ}{} & \bno{ঞ}{} & \bno{ইঞ}{} \\
\bno{ট}{} & \bno{ট}{} & \bno{ঠ}{} & \bno{ঠ}{} \\
\bno{ড}{} & \bno{ড}{} & \bno{ঢ}{} & \bno{ঢ}{} \\
\bno{ণ}{} & \bno{মূর্ধন্য ণ}{} & \bno{ত}{} & \bno{ত}{} \\
\bno{থ}{} & \bno{থ}{} & \bno{দ}{} & \bno{দ}{} \\
\bno{ধ}{} & \bno{ধ}{} & \bno{ন}{} & \bno{দন্ত্য ন}{} \\
\bno{প}{} & \bno{প}{} & \bno{ফ}{} & \bno{ফ}{} \\
\bno{ব}{} & \bno{ব}{} & \bno{ভ}{} & \bno{ভ}{} \\
\bno{ম}{} & \bno{ম}{} & \bno{য}{} & \bno{অন্তঃস্থ য}{} \\
\bno{র}{} & \bno{র}{} & \bno{ল}{} & \bno{ল}{} \\
\bno{শ}{} & \bno{তালব্য শ}{} & \bno{ষ}{} & \bno{মূর্ধন্য ষ}{} \\
\bno{স}{} & \bno{দন্ত্য স}{} & \bno{হ}{} & \bno{হ}{} \\
\bno{ড়}{} & \bno{ড-য়ে শূন্য ড়}{} & \bno{ঢ়}{} & \bno{ঢ-য়ে শূন্য ঢ়}{} \\
\bno{য়}{} & \bno{অন্তঃস্থ অ}{} & \bno{ৎ}{} & \bno{খণ্ড ত}{} \\
\bno{ং}{} & \bno{অনুস্বার}{} & \bno{ঃ}{} & \bno{বিসর্গ}{} \\
\bno{ঁ}{} & \bno{চন্দ্রবিন্দু}{} &  &  \\
\end{longtable}

\subsubsection{Vowel signs, joined forms and other spelling signs}
\label{app:content-signs}

Beyond the individual letters, the primer introduces the components through which Bangla words are formed: ten vowel signs (\bn{কার}{kar}), seven joined consonant forms (\bn{ফলা}{fola}), the \bn{হসন্ত}{hoshonto} and the \bn{রেফ}{ref}. It also uses two optional connectors when spelling words aloud.

Table~\ref{tab:signs} lists their names and the example words presented in the menu. In the app, the relevant part of each example word is highlighted in colour, and tapping the corresponding tile plays its spoken name. The distinction between the short labels and the spoken names reflects the conventions of oral spelling described in Section~\ref{sec:parts}.

The app spells \bn{হ্ম}{ho+mo-fola} and \bn{হ্ন}{ho+donto no-fola} aloud, though neither has a tile of its own. For \bno{হ্ন}{ho+donto no-fola}, an adult need look no further than the menu heading \bnt{বিরামচিহ্ন}{biram-chinho}{punctuation marks}. The word \bnt{চিহ্ন}{chinho}{sign} \bnorig{চিন্‌হো} was one of Vidyasagar's own examples \citep[p.~11]{vidyasagar1876}.

\begin{longtable}{@{}p{0.22\textwidth}p{0.30\textwidth}p{0.40\textwidth}@{}}
\caption{The vowel signs, joined consonant forms, other spelling signs and optional connectors used in the primer.}
\label{tab:signs}\\
\toprule
Label & Spoken name & Example word or use \\
\midrule
\endfirsthead
\multicolumn{3}{@{}l}{\small\itshape Table~\ref{tab:signs} continued}\\
\toprule
Label & Spoken name & Example word or use \\
\midrule
\endhead
\midrule
\multicolumn{3}{r@{}}{\small\itshape Continued on the next page}\\
\endfoot
\bottomrule
\endlastfoot
\addlinespace[5pt]
\multicolumn{3}{@{}l}{\textbf{\bn{কার}{kar}: vowel signs}}\\*
\addlinespace[2pt]
\bno{আ-কার}{} & \bno{আ-কার}{} & \bno{মা}{} \\
\bno{ই-কার}{} & \bno{হ্রস্ব ই-কার}{} & \bno{চিনি}{} \\
\bno{ঈ-কার}{} & \bno{দীর্ঘ ঈ-কার}{} & \bno{নদী}{} \\
\bno{উ-কার}{} & \bno{হ্রস্ব উ-কার}{} & \bno{গরু}{} \\
\bno{ঊ-কার}{} & \bno{দীর্ঘ ঊ-কার}{} & \bno{ভূত}{} \\
\bno{ঋ-কার}{} & \bno{ঋ-কার}{} & \bno{বৃষ্টি}{} \\
\bno{এ-কার}{} & \bno{এ-কার}{} & \bno{মেঘ}{} \\
\bno{ঐ-কার}{} & \bno{ঐ-কার}{} & \bno{বৈশাখ}{} \\
\bno{ও-কার}{} & \bno{ও-কার}{} & \bno{বোন}{} \\
\bno{ঔ-কার}{} & \bno{ঔ-কার}{} & \bno{নৌকা}{} \\
\midrule
\addlinespace[5pt]
\multicolumn{3}{@{}l}{\textbf{\bn{ফলা}{fola}: joined consonant forms}}\\*
\addlinespace[2pt]
\bno{য-ফলা}{} & \bno{য-ফলা}{} & \bno{ব্যাঙ}{} \\
\bno{র-ফলা}{} & \bno{র-ফলা}{} & \bno{প্রজাপতি}{} \\
\bno{ব-ফলা}{} & \bno{ব-ফলা}{} & \bno{দ্বীপ}{} \\
\bno{ম-ফলা}{} & \bno{ম-ফলা}{} & \bno{পদ্ম}{} \\
\bno{ল-ফলা}{} & \bno{ল-ফলা}{} & \bno{ক্লান্ত}{} \\
\bno{ন-ফলা}{} & \bno{দন্ত্য ন-ফলা}{} & \bno{যত্ন}{} \\
\bno{ণ-ফলা}{} & \bno{মূর্ধন্য ণ-ফলা}{} & \bno{উষ্ণ}{} \\
\midrule
\addlinespace[5pt]
\multicolumn{3}{@{}l}{\textbf{Other spelling signs}}\\*
\addlinespace[2pt]
\bno{হসন্ত}{} & \bno{হসন্ত}{} & \bno{উদ্‌বিড়াল}{} \\
\bno{রেফ}{} & \bno{রেফ}{} & \bno{সূর্য}{} \\
\midrule
\addlinespace[5pt]
\multicolumn{3}{@{}l}{\textbf{Optional connectors in oral spelling}}\\*
\addlinespace[2pt]
\bno{-য়ে}{} & \bno{য়ে}{} & joins a joined form, ref or visible hoshonto to its letter \\
\bno{যুক্ত}{} & \bno{যুক্ত}{} & said after the letters of a conjunct \\
\end{longtable}

\subsubsection{Conjunct letters}
\label{app:content-conjuncts}

The primer's menu includes 57 common conjunct letters (\bn{যুক্তবর্ণ}{juktoborno}), each accompanied by an example word. This is not intended as an exhaustive inventory of Bangla conjuncts, but as an introduction to some of the forms a child may encounter when learning to read.

As with the vowel signs and joined forms, the relevant part of each example word is highlighted in colour. Tapping the corresponding tile plays the oral spelling of the conjunct, naming its constituent letters individually.

\paragraph{Which conjuncts I chose.}

I had more latitude in choosing the conjuncts than in choosing the vowels and consonants. \citet[p.~210]{lambert1953} distinguishes conjuncts used only in writing Sanskrit in Bangla script from those used in Bangla itself, including in words borrowed from Sanskrit and other languages. I may need a particular conjunct to write a foreign name in Bangla and have little occasion to use it otherwise.

I left out \bn{জ্ঝ}{borgio jo+jho}, for which Vidyasagar gave \bnt{কুজ্ঝটিকা}{kujjhotika}{fog} \bnorig{কুজ্-ঝো-টি-কা}. In his preface he cautioned that teaching the meanings of the example words while taking them apart would be hard on teacher and pupil alike \citep[preface and p.~21]{vidyasagar1876}. For my primer, I wanted to start wherever possible with words familiar to a child today. It matters little to me that \bnt{শিক্ষক}{shikkhok}{teacher} came to us from Sanskrit and \bnt{স্টেশন}{steshon}{station} from English \citep{ypsa_nd}. Both are Bangla words a child may know long before learning to read them.

Of the 57 conjuncts in my menu, 44 come from Vidyasagar's list of two-letter conjuncts. I moved three others, \bno{ন্ন}{donto no+donto no}, \bno{ম্ম}{mo+mo} and \bno{ল্ল}{lo+lo}, from his \bn{ফলা}{fola} lists \citep[pp.~7, 11--12, 21--24]{vidyasagar1876}. Among the ten I added are \bno{ক্স}{ko+donto sho} in \bnt{বাক্স}{baksho}{box}, \bno{ড্ড}{do+do} in \bnt{আড্ডা}{adda}{a chat among friends} and \bno{স্ট}{donto sho+to} in \bno{স্টেশন}{steshon}.

\paragraph{Why I name a doubled consonant twice.}

If I teach my child to spell \bno{ক্ক}{ko+ko} in \bnt{ছক্কা}{chhokka}{a six in cricket} as \bn{ক, ক, যুক্ত}{ko, ko, jukto}, why should I change the rule for \bno{ন্ন}{donto no+donto no} in \bnt{কান্না}{kanna}{crying}? In both words we hear a doubled consonant and write the same letter twice. Whether the letter also has a \bno{ফলা}{fola} form elsewhere need not enter into it. With the connectors on, the child hears \bn{দন্ত্য ন, দন্ত্য ন, যুক্ত}{donto no, donto no, jukto}.

Vidyasagar's own examples show why I made this choice. He placed both \bnt{পদ্ম}{poddo}{lotus} and \bnt{সম্মান}{shomman}{respect} under \bn{ম-ফলা}{mo-fola} \citep[p.~12]{vidyasagar1876}. I hear a doubled \emph{d} in the first and a doubled \emph{m} in the second. I retain \bno{ম-ফলা}{mo-fola} for the first and name \bno{ম}{mo} twice in the second.

Knowing when to write a consonant twice is another matter. On two of my number cards, \bnt{শূন্য}{shunno}{zero} and \bnt{বায়ান্ন}{bayanno}{fifty-two}, we hear the same doubled \emph{no} \citep{ypsa_nd}. We write \bn{ন্য}{donto no+jo-fola} in the first and \bn{ন্ন}{donto no+donto no} in the second. \citet{sircar2019} point out that when the pronunciation gives no clue to the choice of \bn{ম}{mo}, \bn{য}{ontostho jo} or \bn{ব}{bo} as the second letter, the spelling has to be learned by rote. In their study, children sometimes doubled a consonant where the word called for \bn{য-ফলা}{jo-fola}. It is precisely here that I want a child to hear the spelling as well as the word.

\paragraph{The exception for \bno{ম্ব}{mo+bo}.}

When two different consonants are joined and the second is \bno{ব}{bo}, the speller normally calls it \bn{ব-ফলা}{bo-fola}. In \bn{ম্ব}{mo+bo} I make an exception. Here I follow Vidyasagar, who placed \bnt{বিশ্বাস}{bishshash}{belief} under \bno{ব-ফলা}{bo-fola} and \bnt{কম্বল}{kombol}{blanket} among his two-letter conjuncts \citep[pp.~8, 23]{vidyasagar1876}.

The second \bno{ব}{bo} in \bno{বিশ্বাস}{bishshash} represents the old semivowel \bn{অন্তঃস্থ ব}{ontostho bo}. I hear a doubled \emph{sh} and no second \emph{b}. In \bno{কম্বল}{kombol} the \bno{ব}{bo} is \bn{বর্গীয় ব}{borgio bo}, the stop \emph{bo}, plainly heard after the \emph{mo} \citep{shamim_nd}. With the connectors on, the app therefore spells the word \bn{ক, ম, ব, যুক্ত, ল}{ko, mo, bo, jukto, lo} (Table~\ref{tab:spellex}).

Table~\ref{tab:conjuncts} reproduces the complete collection in the order in which the conjuncts appear in the menu, reading from left to right across each row.

\begin{longtable}{@{}p{0.30\textwidth}p{0.30\textwidth}p{0.30\textwidth}@{}}
\caption{The 57 conjunct letters included in the primer, each followed by its example word.}
\label{tab:conjuncts}\\
\toprule
Conjunct and word & Conjunct and word & Conjunct and word \\
\midrule
\endfirsthead
\multicolumn{3}{@{}l}{\small\itshape Table~\ref{tab:conjuncts} continued}\\
\toprule
Conjunct and word & Conjunct and word & Conjunct and word \\
\midrule
\endhead
\midrule
\multicolumn{3}{r@{}}{\small\itshape Continued on the next page}\\
\endfoot
\bottomrule
\endlastfoot
\textbf{\bno{ক্ক}{}} --- \bno{ছক্কা}{} & \textbf{\bno{ক্ট}{}} --- \bno{অক্টোপাস}{} & \textbf{\bno{ক্ত}{}} --- \bno{ডাক্তার}{} \\
\textbf{\bno{ক্ষ}{}} --- \bno{শিক্ষক}{} & \textbf{\bno{ক্স}{}} --- \bno{বাক্স}{} & \textbf{\bno{গ্ধ}{}} --- \bno{দুগ্ধ}{} \\
\textbf{\bno{ঙ্ক}{}} --- \bno{অঙ্ক}{} & \textbf{\bno{ঙ্গ}{}} --- \bno{সঙ্গী}{} & \textbf{\bno{চ্চ}{}} --- \bno{বাচ্চা}{} \\
\textbf{\bno{চ্ছ}{}} --- \bno{ইচ্ছা}{} & \textbf{\bno{জ্জ}{}} --- \bno{লজ্জা}{} & \textbf{\bno{জ্ঞ}{}} --- \bno{বিজ্ঞান}{} \\
\textbf{\bno{ঞ্চ}{}} --- \bno{মঞ্চ}{} & \textbf{\bno{ঞ্জ}{}} --- \bno{ইঞ্জিন}{} & \textbf{\bno{ট্ট}{}} --- \bno{ঠাট্টা}{} \\
\textbf{\bno{ড্ড}{}} --- \bno{আড্ডা}{} & \textbf{\bno{ণ্ট}{}} --- \bno{ঘণ্টা}{} & \textbf{\bno{ণ্ঠ}{}} --- \bno{কণ্ঠ}{} \\
\textbf{\bno{ণ্ড}{}} --- \bno{খণ্ড}{} & \textbf{\bno{ত্ত}{}} --- \bno{উত্তর}{} & \textbf{\bno{ত্থ}{}} --- \bno{উত্থান}{} \\
\textbf{\bno{দ্দ}{}} --- \bno{উদ্দেশ্য}{} & \textbf{\bno{দ্ধ}{}} --- \bno{বুদ্ধি}{} & \textbf{\bno{দ্ভ}{}} --- \bno{অদ্ভুত}{} \\
\textbf{\bno{ন্ট}{}} --- \bno{প্যান্ট}{} & \textbf{\bno{ন্ড}{}} --- \bno{ঠান্ডা}{} & \textbf{\bno{ন্ত}{}} --- \bno{শান্ত}{} \\
\textbf{\bno{ন্থ}{}} --- \bno{পন্থা}{} & \textbf{\bno{ন্দ}{}} --- \bno{সুন্দর}{} & \textbf{\bno{ন্ধ}{}} --- \bno{গন্ধ}{} \\
\textbf{\bno{ন্ন}{}} --- \bno{কান্না}{} & \textbf{\bno{প্ট}{}} --- \bno{হেলিকপ্টার}{} & \textbf{\bno{প্ত}{}} --- \bno{সপ্তাহ}{} \\
\textbf{\bno{প্প}{}} --- \bno{চপ্পল}{} & \textbf{\bno{ব্দ}{}} --- \bno{শব্দ}{} & \textbf{\bno{ব্ধ}{}} --- \bno{স্তব্ধ}{} \\
\textbf{\bno{ম্প}{}} --- \bno{কম্পিউটার}{} & \textbf{\bno{ম্ব}{}} --- \bno{কম্বল}{} & \textbf{\bno{ম্ভ}{}} --- \bno{আরম্ভ}{} \\
\textbf{\bno{ম্ম}{}} --- \bno{সম্মান}{} & \textbf{\bno{ল্ক}{}} --- \bno{উল্কা}{} & \textbf{\bno{ল্গ}{}} --- \bno{ফাল্গুন}{} \\
\textbf{\bno{ল্ট}{}} --- \bno{বেল্ট}{} & \textbf{\bno{ল্ড}{}} --- \bno{ফিল্ডার}{} & \textbf{\bno{ল্প}{}} --- \bno{গল্প}{} \\
\textbf{\bno{ল্ল}{}} --- \bno{পল্লী}{} & \textbf{\bno{শ্চ}{}} --- \bno{পশ্চিম}{} & \textbf{\bno{ষ্ক}{}} --- \bno{পরিষ্কার}{} \\
\textbf{\bno{ষ্ট}{}} --- \bno{মিষ্টি}{} & \textbf{\bno{ষ্ঠ}{}} --- \bno{ষষ্ঠ}{} & \textbf{\bno{ষ্প}{}} --- \bno{পুষ্প}{} \\
\textbf{\bno{স্ক}{}} --- \bno{স্কুল}{} & \textbf{\bno{স্ট}{}} --- \bno{স্টেশন}{} & \textbf{\bno{স্ত}{}} --- \bno{রাস্তা}{} \\
\textbf{\bno{স্থ}{}} --- \bno{সুস্থ}{} & \textbf{\bno{স্প}{}} --- \bno{স্পর্শ}{} & \textbf{\bno{স্ফ}{}} --- \bno{স্ফটিক}{} \\
\end{longtable}

\subsubsection{Punctuation marks}
\label{app:content-punctuation}

The primer also introduces fifteen punctuation marks (\bn{বিরামচিহ্ন}{biram-chinho}). Each has its own tile in the menu, showing the mark and its Bangla name, together with a recording of that name. These names are also used when the primer spells a text aloud. Table~\ref{tab:punct} lists the marks with their Bangla names and English equivalents.

\begin{longtable}{@{}p{0.10\textwidth}p{0.40\textwidth}p{0.42\textwidth}@{}}
\caption{The fifteen punctuation marks and their names in the primer. The first column shows conventional representations of the marks.}
\label{tab:punct}\\
\toprule
Mark & Bangla name & English equivalent \\
\midrule
\endfirsthead
\multicolumn{3}{@{}l}{\small\itshape Table~\ref{tab:punct} continued}\\
\toprule
Mark & Bangla name & English equivalent \\
\midrule
\endhead
\midrule
\multicolumn{3}{r@{}}{\small\itshape Continued on the next page}\\
\endfoot
\bottomrule
\endlastfoot
\bno{।}{} & \bno{দাঁড়ি}{} & Full stop \\
, & \bno{কমা}{} & Comma \\
; & \bno{সেমিকোলন}{} & Semicolon \\
: & \bno{কোলন}{} & Colon \\
? & \bno{প্রশ্নবোধক চিহ্ন}{} & Question mark \\
! & \bno{বিস্ময়সূচক চিহ্ন}{} & Exclamation mark \\
- & \bno{হাইফেন}{} & Hyphen \\
--- & \bno{ড্যাশ}{} & Dash \\
``\,'' & \bno{উদ্ধৃতি চিহ্ন}{} & Quotation marks \\
' & \bno{ইলেক}{} & Apostrophe \\
( ) & \bno{প্রথম বন্ধনী}{} & Round brackets \\
\{ \} & \bno{দ্বিতীয় বন্ধনী}{} & Curly brackets \\
{[ ]} & \bno{তৃতীয় বন্ধনী}{} & Square brackets \\
\ldots & \bno{ত্রিবিন্দু}{} & Ellipsis \\
/ & \bno{বিকল্প চিহ্ন}{} & Slash \\
\end{longtable}

\subsubsection{Oral spelling in practice: with and without connectors}
\label{app:content-spelling-examples}

The preceding tables list the individual elements of oral spelling. Table~\ref{tab:spellex} brings these elements together, showing how the primer spells twelve example words aloud. The examples include simple words, vowel signs, joined consonant forms, the \bn{রেফ}{ref}, the visible \bn{হসন্ত}{hoshonto} and conjuncts, as well as letters distinguished by their traditional names.

Where classroom practice differs, one important difference concerns the connectors \bn{-য়ে}{-ye} and \bn{যুক্ত}{jukto}. The primer uses them by default, but a family can switch them off (Appendix~\ref{sec:set-voices}). The two columns of Table~\ref{tab:spellex} show the resulting oral spellings side by side, as produced by the app's rules.

\begin{longtable}{@{}p{0.14\textwidth}p{0.41\textwidth}p{0.38\textwidth}@{}}
\caption{Oral spellings produced by the primer's rules, with the connectors (the default) and without them.}
\label{tab:spellex}\\
\toprule
Word & With connectors & Without connectors \\
\midrule
\endfirsthead
\multicolumn{3}{@{}l}{\small\itshape Table~\ref{tab:spellex} continued}\\
\toprule
Word & With connectors & Without connectors \\
\midrule
\endhead
\midrule
\multicolumn{3}{r@{}}{\small\itshape Continued on the next page}\\
\endfoot
\bottomrule
\endlastfoot
\bno{কলম}{} & \bno{ক, ল, ম}{} & \bno{ক, ল, ম}{} \\
\bno{ক্লান্ত}{} & \bno{ক-য়ে ল-ফলা, আ-কার, দন্ত্য ন, ত, যুক্ত}{} & \bno{ক, ল-ফলা, আ-কার, দন্ত্য ন, ত}{} \\
\bno{ব্যাঙ}{} & \bno{ব-য়ে য-ফলা, আ-কার, উঙ}{} & \bno{ব, য-ফলা, আ-কার, উঙ}{} \\
\bno{প্রজাপতি}{} & \bno{প-য়ে র-ফলা, বর্গীয় জ, আ-কার, প, ত, হ্রস্ব ই-কার}{} & \bno{প, র-ফলা, বর্গীয় জ, আ-কার, প, ত, হ্রস্ব ই-কার}{} \\
\bno{সূর্য}{} & \bno{দন্ত্য স, দীর্ঘ ঊ-কার, অন্তঃস্থ য-য়ে রেফ}{} & \bno{দন্ত্য স, দীর্ঘ ঊ-কার, অন্তঃস্থ য, রেফ}{} \\
\bno{বর্ণমালা}{} & \bno{ব, মূর্ধন্য ণ-য়ে রেফ, ম, আ-কার, ল, আ-কার}{} & \bno{ব, মূর্ধন্য ণ, রেফ, ম, আ-কার, ল, আ-কার}{} \\
\bno{শিক্ষক}{} & \bno{তালব্য শ, হ্রস্ব ই-কার, ক, মূর্ধন্য ষ, যুক্ত, ক}{} & \bno{তালব্য শ, হ্রস্ব ই-কার, ক, মূর্ধন্য ষ, ক}{} \\
\bno{কম্বল}{} & \bno{ক, ম, ব, যুক্ত, ল}{} & \bno{ক, ম, ব, ল}{} \\
\bno{উদ্‌বিড়াল}{} & \bno{হ্রস্ব উ, দ-য়ে হসন্ত, ব, হ্রস্ব ই-কার, ড-য়ে শূন্য ড়, আ-কার, ল}{} & \bno{হ্রস্ব উ, দ, হসন্ত, ব, হ্রস্ব ই-কার, ড-য়ে শূন্য ড়, আ-কার, ল}{} \\
\bno{ইঞ্জিন}{} & \bno{হ্রস্ব ই, ইঞ, বর্গীয় জ, যুক্ত, হ্রস্ব ই-কার, দন্ত্য ন}{} & \bno{হ্রস্ব ই, ইঞ, বর্গীয় জ, হ্রস্ব ই-কার, দন্ত্য ন}{} \\
\bno{শরৎ}{} & \bno{তালব্য শ, র, খণ্ড ত}{} & \bno{তালব্য শ, র, খণ্ড ত}{} \\
\bno{ষাঁড়}{} & \bno{মূর্ধন্য ষ, আ-কার, চন্দ্রবিন্দু, ড-য়ে শূন্য ড়}{} & \bno{মূর্ধন্য ষ, আ-কার, চন্দ্রবিন্দু, ড-য়ে শূন্য ড়}{} \\
\end{longtable}

\subsection{Numbers from zero to one hundred}
\label{app:content-numbers}

Table~\ref{tab:numbers} lists the 101 number words used in the primer, alongside their Bangla and Arabic numerals. Bangla number names are largely irregular below one hundred and must therefore be learned individually. Where more than one form exists, the table retains the form used in the primer, such as \bn{বিশ}{bish} rather than \bn{কুড়ি}{kuri} (Section~\ref{sec:ai-language}).

All 101 numbers, together with their names and ready-made illustrations, can also be viewed on a single page in the public \href{https://mahbub.se/primer/bangla-number-list/}{Bangla number list} \citep{primer_numbers2026}.

\begin{longtable}{@{}llll@{}}
\caption{The ready-made number words, arranged in four consecutive ranges for ease of reference.}
\label{tab:numbers}\\
\toprule
\textbf{0--25} & \textbf{26--51} & \textbf{52--77} & \textbf{78--100} \\
\midrule
\endfirsthead
\multicolumn{4}{@{}l}{\small\itshape Table~\ref{tab:numbers} continued}\\
\toprule
\textbf{0--25} & \textbf{26--51} & \textbf{52--77} & \textbf{78--100} \\
\midrule
\endhead
\midrule
\multicolumn{4}{r@{}}{\small\itshape Continued on the next page}\\
\endfoot
\bottomrule
\endlastfoot
\bno{০}{}~(0)~\bno{শূন্য}{} & \bno{২৬}{}~(26)~\bno{ছাব্বিশ}{} & \bno{৫২}{}~(52)~\bno{বায়ান্ন}{} & \bno{৭৮}{}~(78)~\bno{আটাত্তর}{} \\
\bno{১}{}~(1)~\bno{এক}{} & \bno{২৭}{}~(27)~\bno{সাতাশ}{} & \bno{৫৩}{}~(53)~\bno{তিপ্পান্ন}{} & \bno{৭৯}{}~(79)~\bno{ঊনআশি}{} \\
\bno{২}{}~(2)~\bno{দুই}{} & \bno{২৮}{}~(28)~\bno{আটাশ}{} & \bno{৫৪}{}~(54)~\bno{চুয়ান্ন}{} & \bno{৮০}{}~(80)~\bno{আশি}{} \\
\bno{৩}{}~(3)~\bno{তিন}{} & \bno{২৯}{}~(29)~\bno{ঊনত্রিশ}{} & \bno{৫৫}{}~(55)~\bno{পঞ্চান্ন}{} & \bno{৮১}{}~(81)~\bno{একাশি}{} \\
\bno{৪}{}~(4)~\bno{চার}{} & \bno{৩০}{}~(30)~\bno{ত্রিশ}{} & \bno{৫৬}{}~(56)~\bno{ছাপ্পান্ন}{} & \bno{৮২}{}~(82)~\bno{বিরাশি}{} \\
\bno{৫}{}~(5)~\bno{পাঁচ}{} & \bno{৩১}{}~(31)~\bno{একত্রিশ}{} & \bno{৫৭}{}~(57)~\bno{সাতান্ন}{} & \bno{৮৩}{}~(83)~\bno{তিরাশি}{} \\
\bno{৬}{}~(6)~\bno{ছয়}{} & \bno{৩২}{}~(32)~\bno{বত্রিশ}{} & \bno{৫৮}{}~(58)~\bno{আটান্ন}{} & \bno{৮৪}{}~(84)~\bno{চুরাশি}{} \\
\bno{৭}{}~(7)~\bno{সাত}{} & \bno{৩৩}{}~(33)~\bno{তেত্রিশ}{} & \bno{৫৯}{}~(59)~\bno{ঊনষাট}{} & \bno{৮৫}{}~(85)~\bno{পঁচাশি}{} \\
\bno{৮}{}~(8)~\bno{আট}{} & \bno{৩৪}{}~(34)~\bno{চৌত্রিশ}{} & \bno{৬০}{}~(60)~\bno{ষাট}{} & \bno{৮৬}{}~(86)~\bno{ছিয়াশি}{} \\
\bno{৯}{}~(9)~\bno{নয়}{} & \bno{৩৫}{}~(35)~\bno{পঁয়ত্রিশ}{} & \bno{৬১}{}~(61)~\bno{একষট্টি}{} & \bno{৮৭}{}~(87)~\bno{সাতাশি}{} \\
\bno{১০}{}~(10)~\bno{দশ}{} & \bno{৩৬}{}~(36)~\bno{ছত্রিশ}{} & \bno{৬২}{}~(62)~\bno{বাষট্টি}{} & \bno{৮৮}{}~(88)~\bno{আটাশি}{} \\
\bno{১১}{}~(11)~\bno{এগারো}{} & \bno{৩৭}{}~(37)~\bno{সাঁইত্রিশ}{} & \bno{৬৩}{}~(63)~\bno{তেষট্টি}{} & \bno{৮৯}{}~(89)~\bno{ঊননব্বই}{} \\
\bno{১২}{}~(12)~\bno{বারো}{} & \bno{৩৮}{}~(38)~\bno{আটত্রিশ}{} & \bno{৬৪}{}~(64)~\bno{চৌষট্টি}{} & \bno{৯০}{}~(90)~\bno{নব্বই}{} \\
\bno{১৩}{}~(13)~\bno{তেরো}{} & \bno{৩৯}{}~(39)~\bno{ঊনচল্লিশ}{} & \bno{৬৫}{}~(65)~\bno{পঁয়ষট্টি}{} & \bno{৯১}{}~(91)~\bno{একানব্বই}{} \\
\bno{১৪}{}~(14)~\bno{চৌদ্দ}{} & \bno{৪০}{}~(40)~\bno{চল্লিশ}{} & \bno{৬৬}{}~(66)~\bno{ছেষট্টি}{} & \bno{৯২}{}~(92)~\bno{বিরানব্বই}{} \\
\bno{১৫}{}~(15)~\bno{পনেরো}{} & \bno{৪১}{}~(41)~\bno{একচল্লিশ}{} & \bno{৬৭}{}~(67)~\bno{সাতষট্টি}{} & \bno{৯৩}{}~(93)~\bno{তিরানব্বই}{} \\
\bno{১৬}{}~(16)~\bno{ষোলো}{} & \bno{৪২}{}~(42)~\bno{বিয়াল্লিশ}{} & \bno{৬৮}{}~(68)~\bno{আটষট্টি}{} & \bno{৯৪}{}~(94)~\bno{চুরানব্বই}{} \\
\bno{১৭}{}~(17)~\bno{সতেরো}{} & \bno{৪৩}{}~(43)~\bno{তেতাল্লিশ}{} & \bno{৬৯}{}~(69)~\bno{ঊনসত্তর}{} & \bno{৯৫}{}~(95)~\bno{পঁচানব্বই}{} \\
\bno{১৮}{}~(18)~\bno{আঠারো}{} & \bno{৪৪}{}~(44)~\bno{চুয়াল্লিশ}{} & \bno{৭০}{}~(70)~\bno{সত্তর}{} & \bno{৯৬}{}~(96)~\bno{ছিয়ানব্বই}{} \\
\bno{১৯}{}~(19)~\bno{উনিশ}{} & \bno{৪৫}{}~(45)~\bno{পঁয়তাল্লিশ}{} & \bno{৭১}{}~(71)~\bno{একাত্তর}{} & \bno{৯৭}{}~(97)~\bno{সাতানব্বই}{} \\
\bno{২০}{}~(20)~\bno{বিশ}{} & \bno{৪৬}{}~(46)~\bno{ছেচল্লিশ}{} & \bno{৭২}{}~(72)~\bno{বাহাত্তর}{} & \bno{৯৮}{}~(98)~\bno{আটানব্বই}{} \\
\bno{২১}{}~(21)~\bno{একুশ}{} & \bno{৪৭}{}~(47)~\bno{সাতচল্লিশ}{} & \bno{৭৩}{}~(73)~\bno{তিয়াত্তর}{} & \bno{৯৯}{}~(99)~\bno{নিরানব্বই}{} \\
\bno{২২}{}~(22)~\bno{বাইশ}{} & \bno{৪৮}{}~(48)~\bno{আটচল্লিশ}{} & \bno{৭৪}{}~(74)~\bno{চুয়াত্তর}{} & \bno{১০০}{}~(100)~\bno{একশো}{} \\
\bno{২৩}{}~(23)~\bno{তেইশ}{} & \bno{৪৯}{}~(49)~\bno{ঊনপঞ্চাশ}{} & \bno{৭৫}{}~(75)~\bno{পঁচাত্তর}{} &  \\
\bno{২৪}{}~(24)~\bno{চব্বিশ}{} & \bno{৫০}{}~(50)~\bno{পঞ্চাশ}{} & \bno{৭৬}{}~(76)~\bno{ছিয়াত্তর}{} &  \\
\bno{২৫}{}~(25)~\bno{পঁচিশ}{} & \bno{৫১}{}~(51)~\bno{একান্ন}{} & \bno{৭৭}{}~(77)~\bno{সাতাত্তর}{} &  \\
\end{longtable}

\subsection{The language of the games}
\label{app:content-phrases}

The language a child hears while playing is also part of the primer's ready-made content. It includes instructions, expressions of encouragement, responses to correct and incorrect answers, and phrases heard at the end of a game.

Table~\ref{tab:phrases} groups these phrases according to their function. The Bangla text is retained as it appears in the data file, \texttt{data/ui.json}, and the English glosses are mine. The file holds 45 entries: five prompts, fifteen cheers for right answers, fifteen phrases for wrong answers and ten lines of praise. The opening prompt of the counting game is kept in \texttt{text/texts.json} and is listed with the other prompts. Families can reword and record 44 of these sentences as they would speak to their child: all 40 responses and lines of praise, and four prompts, namely the openings of the listening, picture-and-word and counting games and the invitation to listen again (Appendix~\ref{sec:set-voices}). The settings do not offer the other two prompts in the file: the app says \textit{Great! Very well done!} only when a line of praise cannot be played, and release 8.12.0 does not use \textit{Almost there! Try once more!}

\begin{longtable}{@{}p{0.47\textwidth}p{0.47\textwidth}@{}}
\caption{The ready-made phrases of the games, grouped according to when they are used.}
\label{tab:phrases}\\
\toprule
Bangla phrase & English gloss \\
\midrule
\endfirsthead
\multicolumn{2}{@{}l}{\small\itshape Table~\ref{tab:phrases} continued}\\
\toprule
Bangla phrase & English gloss \\
\midrule
\endhead
\midrule
\multicolumn{2}{r@{}}{\small\itshape Continued on the next page}\\
\endfoot
\bottomrule
\endlastfoot
\addlinespace[5pt]
\multicolumn{2}{@{}l}{\textbf{Game prompts}}\\*
\addlinespace[2pt]
\bno{মন দিয়ে শোনো, তারপর ঠিকটা বেছে নাও!}{} & Listen carefully, then choose the right one! \\
\bno{ছবিটা দেখো, তারপর ঠিক শব্দটা বেছে নাও!}{} & Look at the picture, then choose the right word! \\
\bno{দারুণ! খুব ভালো হয়েছে!}{} & Great! Very well done! (only when a line of praise cannot be played) \\
\bno{ছবিতে মন দিয়ে গুনে দেখো, তারপর ঠিক সংখ্যাটা বেছে নাও!}{} & Count carefully in the picture, then choose the right number! \\
\bno{আরেকবার শোনো!}{} & Listen once more! \\
\midrule
\addlinespace[5pt]
\multicolumn{2}{@{}l}{\textbf{Responses to a right answer}}\\*
\addlinespace[2pt]
\bno{সাবাশ!}{} & Well done! \\
\bno{দারুণ!}{} & Great! \\
\bno{বাহ!}{} & Bravo! \\
\bno{চমৎকার!}{} & Wonderful! \\
\bno{ওয়াও!}{} & Wow! \\
\bno{খুব ভালো!}{} & Very good! \\
\bno{অসাধারণ!}{} & Amazing! \\
\bno{ইয়েয়েয়ে!}{} & Yay! \\
\bno{দুর্দান্ত!}{} & Terrific! \\
\bno{খুব সুন্দর!}{} & Very nice! \\
\bno{হাত তালিইই!}{} & Let us clap! \\
\bno{উম্মাহ!}{} & A kiss for you! \\
\bno{সব পারো!}{} & You can do it all! \\
\bno{একদম ঠিক!}{} & Exactly right! \\
\bno{হুররে!}{} & Hooray! \\
\midrule
\addlinespace[5pt]
\multicolumn{2}{@{}l}{\textbf{Encouragement after a wrong answer}}\\*
\addlinespace[2pt]
\bno{আরেকবার চেষ্টা করো তো!}{} & Try once more! \\
\bno{কাছেই আছে! আরেকটু খোঁজো!}{} & It is close! Look a little more! \\
\bno{প্রায় হয়ে গেছে, আবার দেখো!}{} & Almost there, look again! \\
\bno{আর একটু ভেবে দেখো তো!}{} & Think a little more! \\
\bno{অল্পের জন্য হলো না! আবার!}{} & Just missed! Again! \\
\bno{আশেপাশেই আছে! অল্প দূরে!}{} & It is nearby! Not far! \\
\bno{তুমি সব পারো! আরেকবার!}{} & You can do it all! Once more! \\
\bno{প্রায় হয়েছে! আর একটু!}{} & Nearly! A little more! \\
\bno{আস্তে ধীরে, আরেকটাবার!}{} & Slowly, one more time! \\
\bno{আর একটু! আমি জানি তুমি পারবে!}{} & A little more! I know you can! \\
\bno{পরেরবারই হবে! চলো তো দেখি!}{} & Next time it will work! Let us see! \\
\bno{আবার! তুমি পারবে সোনা!}{} & Again! You can do it, darling! \\
\bno{চলো তো আরেকবার দেখি!}{} & Let us look once more! \\
\bno{ধীরে ধীরে, আবার দেখো!}{} & Slowly, look again! \\
\bno{এই আরেকবার! আমার বাবুটা পারবেই!}{} & Once more! My little one will surely do it! \\
\midrule
\addlinespace[5pt]
\multicolumn{2}{@{}l}{\textbf{Celebrating the completion of a game}}\\*
\addlinespace[2pt]
\bno{দারুণ হয়েছে! কী বুদ্ধি তোমার!}{} & Great job! How clever you are! \\
\bno{চমৎকার! তুমি সবগুলো পেরেছো!}{} & Wonderful! You got them all! \\
\bno{অসাধারণ! একদম ঠিক!}{} & Amazing! Exactly right! \\
\bno{খুবই ভালো হয়েছে! উম্মাহ!}{} & Very well done! A kiss for you! \\
\bno{সাবাশ! তুমি অনেক মন দিয়ে খেলেছো!}{} & Well done! You played with real attention! \\
\bno{সব ঠিক হয়েছে! দুর্দান্ত!}{} & All right! Terrific! \\
\bno{বাহ! খুব সুন্দর খেলেছো!}{} & Wow! You played beautifully! \\
\bno{কী মজা করে করে খেললে! হাত তালিইই!}{} & What fun you had playing! Let us clap! \\
\bno{আমার বাবুটা সব পারে! ইয়েয়েয়ে!}{} & My little one can do everything! Yay! \\
\bno{ওয়াও! পুরো খেলা শেষ! হুররে!}{} & Wow! The whole game is done! Hooray! \\
\end{longtable}

\subsection{The rhymes: Bangla texts and English translations}
\label{app:content-rhymes}

The ten ready-made rhymes bring together two folk rhymes and the works of five named writers. In the primer, they are presented across 52 illustrated verse cards, containing a total of 109 lines, with a reading accompanying each card. Their selection, illustration and presentation, including the distinct imaginative world created for each rhyme, are discussed in Section~\ref{sec:rhymes}.

The complete collection, including all 52 illustrated verse cards and their accompanying Bangla texts, can also be viewed on a single page in the public \href{https://mahbub.se/primer/bangla-rhyme-list/}{Bangla rhyme list} \citep{primer_rhymes2026}. Readers interested in the visual interpretation of the rhymes may find it useful to consult that page alongside the texts and translations presented here.

I reproduce the rhymes in their default menu order, which families can rearrange as they wish, retaining the text, spelling and line breaks of the versions included in the primer. Some of these are excerpts from longer poems rather than the complete literary works. Each entry identifies the writer as credited in the app and gives the number of verse cards and lines.

The English translations aim to preserve the meaning, imagery, humour and poetic character of the Bangla texts. I have generally retained their line structure but have not attempted to reproduce their metre or rhyme schemes. Where a literal translation would obscure a playful expression or the voice of a child, I have favoured a more natural English rendering. Culturally distinctive elements, including food, plants, objects and forms of address, have been retained wherever possible rather than replaced with more familiar English equivalents.

\paragraph{The collection at a glance.}

The following list gives the Bangla titles, English titles and authors in the default order of the rhyme menu. Each Bangla title links to the corresponding text and translation in this appendix.

\begin{enumerate}
    \setlength{\itemsep}{4pt}

    \item \hyperref[app:rhyme-khoka]{\bno{খোকা ঘুমালো পাড়া জুড়ালো}{}} --- \textit{The little boy is asleep, the neighbourhood is at peace}; \bno{লোকছড়া}{} (folk rhyme).
    \item \hyperref[app:rhyme-hattima]{\bno{হাট্টিমা টিম্ টিম্}{}} --- \textit{Hattima tim tim}; \bno{লোকছড়া}{} (folk rhyme).
    \item \hyperref[app:rhyme-nodi]{\bno{আমাদের ছোটো নদী}{}} --- \textit{Our little river}; \bno{রবীন্দ্রনাথ ঠাকুর}{} (Rabindranath Tagore).
    \item \hyperref[app:rhyme-baburam]{\bno{বাবুরাম সাপুড়ে}{}} --- \textit{Baburam the snake charmer}; \bno{সুকুমার রায়}{} (Sukumar Ray).
    \item \hyperref[app:rhyme-shofdar]{\bno{সফদার ডাক্তার}{}} --- \textit{Doctor Shofdar}; \bno{হোসনে আরা}{} (Hosne Ara).
    \item \hyperref[app:rhyme-lichu]{\bno{লিচু চোর}{}} --- \textit{The lychee thief}; \bno{কাজী নজরুল ইসলাম}{} (Kazi Nazrul Islam).
    \item \hyperref[app:rhyme-khuki]{\bno{খুকি ও কাঠবেড়ালি}{}} --- \textit{The little girl and the squirrel}; \bno{কাজী নজরুল ইসলাম}{} (Kazi Nazrul Islam).
    \item \hyperref[app:rhyme-telephone]{\bno{ক্রিং ক্রিং টেলিফোন}{}} --- \textit{Ring ring telephone}; \bno{কাজী আবুল কাসেম}{} (Kazi Abul Kasem).
    \item \hyperref[app:rhyme-bombagor]{\bno{বোম্বাগড়ের রাজা}{}} --- \textit{The king of Bombagor}; \bno{সুকুমার রায়}{} (Sukumar Ray).
    \item \hyperref[app:rhyme-onno-ma]{\bno{অন্য মা}{}} --- \textit{Another mother}; \bno{রবীন্দ্রনাথ ঠাকুর}{} (Rabindranath Tagore).
\end{enumerate}

\subsubsection{\texorpdfstring{\bno{খোকা ঘুমালো পাড়া জুড়ালো}{}}{Khoka ghumalo para juralo}}
\label{app:rhyme-khoka}

\noindent\bno{লোকছড়া}{} (folk rhyme)

\noindent{\small\textit{5 verse cards; 8 lines}}

\begin{verse}
\bno{খোকা ঘুমালো পাড়া জুড়ালো}{}\\
\bno{বর্গী এলো দেশে।}{}\\
\bno{বুলবুলিতে ধান খেয়েছে}{}\\
\bno{খাজনা দেবো কিসে?}{}\\
\bno{ধান ফুরুল, পান ফুরুল}{}\\
\bno{খাজনার উপায় কী?}{}\\
\bno{আর কটা দিন সবুর কর}{}\\
\bno{রসুন বুনেছি।}{}
\end{verse}

\noindent\textbf{English translation:} \textit{The little boy is asleep, the neighbourhood is at peace}

\begin{verse}
The little boy is asleep, the neighbourhood is at peace,\\
The Borgi raiders have come to our land.\\
The bulbuls have eaten the paddy,\\
How shall we pay the land rent?\\
The paddy is gone, the betel leaves are gone,\\
How are we to pay what is due?\\
Have patience for a few more days,\\
We have sown garlic.
\end{verse}

\subsubsection{\texorpdfstring{\bno{হাট্টিমা টিম্ টিম্}{}}{Hattima tim tim}}
\label{app:rhyme-hattima}

\noindent\bno{লোকছড়া}{} (folk rhyme)

\noindent{\small\textit{4 verse cards; 4 lines}}

\begin{verse}
\bno{হাট্টিমা টিম্ টিম্}{}\\
\bno{তারা মাঠে পাড়ে ডিম্!}{}\\
\bno{তাদের খাড়া দুটো শিং,}{}\\
\bno{তারা হাট্টিমা টিম্ টিম্।}{}
\end{verse}

\noindent\textbf{English translation:} \textit{Hattima tim tim}

\begin{verse}
Hattima tim tim,\\
They lay their eggs out in the field!\\
Their two horns stand straight up,\\
They are the Hattima tim tim.
\end{verse}

\subsubsection{\texorpdfstring{\bno{আমাদের ছোটো নদী}{}}{Amader chhoto nodi}}
\label{app:rhyme-nodi}

\noindent\bno{রবীন্দ্রনাথ ঠাকুর}{} (Rabindranath Tagore)

\noindent{\small\textit{3 verse cards; 6 lines}}

\begin{verse}
\bno{আমাদের ছোটো নদী চলে বাঁকে বাঁকে}{}\\
\bno{বৈশাখ মাসে তার হাঁটুজল থাকে।}{}\\
\bno{পার হয়ে যায় গোরু, পার হয় গাড়ি,}{}\\
\bno{দুই ধার উঁচু তার, ঢালু তার পাড়ি।}{}\\
\bno{চিক্ চিক্ করে বালি, কোথা নাই কাদা,}{}\\
\bno{একধারে কাশবন ফুলে ফুলে সাদা।}{}
\end{verse}

\noindent\textbf{English translation:} \textit{Our little river}

\begin{verse}
Our little river winds from bend to bend,\\
In the month of Boishakh, its waters are knee-deep.\\
Cattle make their way across, and so do carts,\\
High on either side are its sloping banks.\\
The sand shimmers and gleams, with not a trace of mud,\\
Along one bank, the kash grasses are white with flowers.
\end{verse}

\subsubsection{\texorpdfstring{\bno{বাবুরাম সাপুড়ে}{}}{Baburam shapure}}
\label{app:rhyme-baburam}

\noindent\bno{সুকুমার রায়}{} (Sukumar Ray)

\noindent{\small\textit{4 verse cards; 8 lines}}

\begin{verse}
\bno{বাবুরাম সাপুড়ে, কোথা যাস্‌ বাপুরে?}{}\\
\bno{আয় বাবা দেখে যা, দুটো সাপ রেখে যা—}{}\\
\bno{যে সাপের চোখ্‌ নেই, শিং নেই, নোখ্‌ নেই,}{}\\
\bno{ছোটে না কি হাঁটে না, কাউকে যে কাটে না,}{}\\
\bno{করে নাকো ফোঁস্‌ফাঁস্‌, মারে নাকো ঢুঁশ্‌ঢাঁশ,}{}\\
\bno{নেই কোন উৎপাত, খায় শুধু দুধ ভাত—}{}\\
\bno{সেই সাপ জ্যান্ত গোটা দুই আন্‌ তো!}{}\\
\bno{তেড়ে মেরে ডাণ্ডা ক’রে দেই ঠাণ্ডা।}{}
\end{verse}

\noindent\textbf{English translation:} \textit{Baburam the snake charmer}

\begin{verse}
Baburam, snake charmer, where are you off to, my dear?\\
Come, good fellow, take a look, leave me a pair of snakes---\\
Snakes that have no eyes, no horns, no claws,\\
That neither run nor walk, and never bite anyone,\\
That never hiss or puff, never butt or strike,\\
That cause no trouble and eat only milk and rice---\\
Bring me a couple of those snakes, alive!\\
I'll rush at them, whack them with a stick and quieten them down.
\end{verse}

\subsubsection{\texorpdfstring{\bno{সফদার ডাক্তার}{}}{Shofdar daktar}}
\label{app:rhyme-shofdar}

\noindent\bno{হোসনে আরা}{} (Hosne Ara)

\noindent{\small\textit{4 verse cards; 8 lines}}

\begin{verse}
\bno{সফদার ডাক্তার মাথাভরা টাক তার}{}\\
\bno{খিদে পেলে পানি খায় চিবিয়ে,}{}\\
\bno{চেয়ারেতে রাতদিন বসে গোণে দুই-তিন}{}\\
\bno{পড়ে বই আলোটারে নিভিয়ে।}{}\\
\bno{ইয়া বড় গোঁফ তার, নাই যার জুড়িদার}{}\\
\bno{শুলে তার ভুঁড়ি ঠেকে আকাশে,}{}\\
\bno{নুন দিয়ে খায় পান, সারাক্ষণ গায় গান}{}\\
\bno{বুদ্ধিতে অতি বড় পাকা সে।}{}
\end{verse}

\noindent\textbf{English translation:} \textit{Doctor Shofdar}

\begin{verse}
Doctor Shofdar, with a head full of baldness,\\
Whenever he gets hungry, he chews his water.\\
Night and day he sits in his chair, counting two, three,\\
And turns out the light to read his books.\\
His moustache is enormous, with none to match it,\\
When he lies down, his belly touches the sky.\\
He chews betel leaves with salt and sings all day long,\\
Oh, he is as clever as clever can be!
\end{verse}

\subsubsection{\texorpdfstring{\bno{লিচু চোর}{}}{Lichu chor}}
\label{app:rhyme-lichu}

\noindent\bno{কাজী নজরুল ইসলাম}{} (Kazi Nazrul Islam)

\noindent{\small\textit{4 verse cards; 14 lines}}

\begin{verse}
\bno{বাবুদের তাল-পুকুরে}{}\\
\bno{হাবুদের ডাল-কুকুরে}{}\\
\bno{সে কি বাস করলে তাড়া,}{}\\
\bno{বলি থাম একটু দাড়া।}{}\\
\bno{পুকুরের ঐ কাছে না}{}\\
\bno{লিচুর এক গাছ আছে না}{}\\
\bno{হোথা না আস্তে গিয়ে}{}\\
\bno{য়্যাব্বড় কাস্তে নিয়ে}{}\\
\bno{গাছে গো যেই চড়েছি}{}\\
\bno{ছোট এক ডাল ধরেছি,}{}\\
\bno{ও বাবা মড়াত করে}{}\\
\bno{পড়েছি সরাত জোরে।}{}\\
\bno{পড়বি পড় মালীর ঘাড়েই,}{}\\
\bno{সে ছিল গাছের আড়েই।}{}
\end{verse}

\noindent\textbf{English translation:} \textit{The lychee thief}

\begin{verse}
By the Babus' palm-lined pond,\\
Habu's hunting hound came after me---\\
Good heavens, how it chased me!\\
I said, stop, wait a moment!\\
You know, just there beside the pond,\\
There's a lychee tree, isn't there?\\
I crept over there ever so quietly,\\
With a sickle this big in my hand.\\
No sooner had I climbed the tree\\
And grabbed hold of a little branch,\\
Than---oh dear!---there came a mighty crack,\\
And down I went with a tremendous crash.\\
Of all places to fall, I landed on the gardener's neck,\\
For he was standing just behind the tree.
\end{verse}

\subsubsection{\texorpdfstring{\bno{খুকি ও কাঠবেড়ালি}{}}{Khuki o kathberali}}
\label{app:rhyme-khuki}

\noindent\bno{কাজী নজরুল ইসলাম}{} (Kazi Nazrul Islam)

\noindent{\small\textit{3 verse cards; 9 lines}}

\begin{verse}
\bno{কাঠবেড়ালি! কাঠবেড়ালি! পেয়ারা তুমি খাও?}{}\\
\bno{গুড়-মুড়ি খাও? দুধ-ভাত খাও? বাতাবি-নেবু? লাউ?}{}\\
\bno{বেড়াল-বাচ্চা? কুকুর-ছানা? তাও-}{}\\
\bno{ডাইনি তুমি হোঁৎকা পেটুক,}{}\\
\bno{খাও একা পাও যেথায় যেটুক!}{}\\
\bno{বাতাবি-নেবু সকলগুলো}{}\\
\bno{একলা খেলে ডুবিয়ে নুলো!}{}\\
\bno{তবে যে ভারি ল্যাজ উঁচিয়ে পুটুস পাটুস চাও?}{}\\
\bno{ছোঁচা তুমি! তোমার সঙ্গে আড়ি আমার! যাও!}{}
\end{verse}

\noindent\textbf{English translation:} \textit{The little girl and the squirrel}

\begin{verse}
Squirrel! Squirrel! Do you eat guavas?\\
Puffed rice with jaggery? Milk and rice? Pomelos? Bottle gourds?\\
Kittens? Puppies? Those too?\\
You wicked witch, you great big glutton,\\
Whatever you find, you eat all by yourself!\\
Every one of those pomelos,\\
You ate all alone, plunging your little paw right in!\\
Why, then, with that big tail held high, do you keep darting those little glances?\\
You greedy thing! I'm not your friend any more! Go away!
\end{verse}

\subsubsection{\texorpdfstring{\bno{ক্রিং ক্রিং টেলিফোন}{}}{Kring kring telifon}}
\label{app:rhyme-telephone}

\noindent\bno{কাজী আবুল কাসেম}{} (Kazi Abul Kasem)

\noindent{\small\textit{5 verse cards; 16 lines}}

\begin{verse}
\bno{ক্রিং ক্রিং টেলিফোন}{}\\
\bno{হ্যালো হ্যালো হ্যালো}{}\\
\bno{কে তুমি কাকে চাই}{}\\
\bno{বলো বলো বলো?}{}\\
\bno{আমি ম্যাও হুলো ক্যাট}{}\\
\bno{ইঁদুরকে চাই}{}\\
\bno{জরুরী আলাপ আছে}{}\\
\bno{তুমি কে হে ভাই?}{}\\
\bno{আমিই ইঁদুর তবে}{}\\
\bno{কথা হলো এই}{}\\
\bno{আমি গেছি মার্কেটে}{}\\
\bno{বাড়ীতেই নেই।}{}\\
\bno{ক্রিং ক্রিং টেলিফোন}{}\\
\bno{শোনো হে ইঁদুর}{}\\
\bno{শুনবোনা শুনবোনা}{}\\
\bno{দূর দূর দূর।}{}
\end{verse}

\noindent\textbf{English translation:} \textit{Ring ring telephone}

\begin{verse}
Ring, ring, telephone,\\
Hello, hello, hello!\\
Who are you? Who do you want?\\
Tell me, tell me, tell me!\\
I'm Meow, the tomcat,\\
I want to speak to the mouse.\\
I've something urgent to discuss,\\
And who might you be, my friend?\\
Well, I'm the mouse myself,\\
But here's the thing:\\
I've gone off to the market,\\
I'm not at home at all.\\
Ring, ring, telephone,\\
Listen here, little mouse!\\
I won't listen, I won't listen!\\
Shoo, shoo, shoo!
\end{verse}

\subsubsection{\texorpdfstring{\bno{বোম্বাগড়ের রাজা}{}}{Bombagorer raja}}
\label{app:rhyme-bombagor}

\noindent\bno{সুকুমার রায়}{} (Sukumar Ray)

\noindent{\small\textit{15 verse cards; 16 lines}}

\begin{verse}
\bno{কেউ কি জান সদাই কেন বোম্বাগড়ের রাজা—}{}\\
\bno{ছবির ফ্রেমে বাঁধিয়ে রাখে আমসত্ত্ব ভাজা?}{}\\
\bno{রানীর মাথায় অষ্টপ্রহর কেন বালিশ বাঁধা?}{}\\
\bno{পাঁউরুটিতে পেরেক ঠোকে কেন রানীর দাদা?}{}\\
\bno{কেন সেথায় সর্দি হ’লে ডিগবাজি খায় লোকে?}{}\\
\bno{জোছনা রাতে সবাই কেন আলতা মাখায় চোখে?}{}\\
\bno{ওস্তাদেরা লেপ মুড়ি দেয় কেন মাথায় ঘাড়ে?}{}\\
\bno{টাকের ’পরে পণ্ডিতেরা ডাকের টিকিট মারে!}{}\\
\bno{রাত্রে কেন ট্যাঁক্‌ঘড়িটা ডুবিয়ে রাখে ঘিয়ে?}{}\\
\bno{কেন রাজার বিছ্‌না পাতে শিরিষ কাগজ দিয়ে?}{}\\
\bno{সভায় কেন চেঁচায় রাজা ‘হুক্কা হুয়া’ ব’লে?}{}\\
\bno{মন্ত্রী কেন কল্‌সী বাজায় ব’সে রাজার কোলে?}{}\\
\bno{সিংহাসনে ঝোলায় কেন ভাঙা বোতল শিশি?}{}\\
\bno{কুমড়ো নিয়ে ক্রিকেট খেলে কেন রাজার পিসি?}{}\\
\bno{রাজার খুড়ো নাচেন কেন হুঁকোর মালা প’রে?}{}\\
\bno{এমন কেন ঘটছে তা কেউ বলতে পার মোরে?}{}
\end{verse}

\noindent\textbf{English translation:} \textit{The king of Bombagor}

\begin{verse}
Does anybody know why the king of Bombagor\\
Always keeps fried mango leather in a picture frame?\\
Why does the queen have a pillow tied to her head, day and night?\\
Why does the queen's elder brother hammer nails into a loaf of bread?\\
Why do people there turn somersaults whenever they catch a cold?\\
Why, on moonlit nights, does everyone paint their eyes with red alta?\\
Why do the masters wrap quilts around their heads and necks?\\
And the scholars stick postage stamps upon their bald heads!\\
Why do they leave their pocket watches immersed in ghee at night?\\
Why is the king's bed made with sheets of sandpaper?\\
Why does the king shout ``Hukka hua!'' in his royal court?\\
Why does the minister sit on the king's lap and play a water pot?\\
Why are broken bottles and little glass vials hung from the throne?\\
Why does the king's paternal aunt play cricket with a pumpkin?\\
Why does the king's uncle dance wearing a garland of hookahs?\\
Can anybody tell me why such things should happen?
\end{verse}

\subsubsection{\texorpdfstring{\bno{অন্য মা}{}}{Onno ma}}
\label{app:rhyme-onno-ma}

\noindent\bno{রবীন্দ্রনাথ ঠাকুর}{} (Rabindranath Tagore)

\noindent{\small\textit{5 verse cards; 20 lines}}

\begin{verse}
\bno{আমার মা না হয়ে তুমি}{}\\
\bno{আর কারো মা হলে}{}\\
\bno{ভাবছ তোমায় চিনতেম না,}{}\\
\bno{যেতেম না ঐ কোলে?}{}

\bno{মজা আরো হত ভারি,}{}\\
\bno{দুই জায়গায় থাকত বাড়ি,}{}\\
\bno{আমি থাকতেম এই গাঁয়েতে,}{}\\
\bno{তুমি পারের গাঁয়ে।}{}

\bno{এইখানেতে দিনের বেলা}{}\\
\bno{যা-কিছু সব হত খেলা}{}\\
\bno{দিন ফুরোলেই তোমার কাছে}{}\\
\bno{পেরিয়ে যেতেম নায়ে।}{}

\bno{হঠাৎ এসে পিছন দিকে}{}\\
\bno{আমি বলতেম, ‘বল্ দেখি কে?’}{}\\
\bno{তুমি ভাবতে, চেনার মতো,}{}\\
\bno{চিনি নে তো তবু।}{}

\bno{তখন কোলে ঝাঁপিয়ে পড়ে}{}\\
\bno{আমি বলতেম গলা ধরে—}{}\\
\bno{‘আমায় তোমার চিনতে হবেই,}{}\\
\bno{আমি তোমার অবু।’}{}
\end{verse}

\noindent\textbf{English translation:} \textit{Another mother}

\begin{verse}
If, instead of being my mother,\\
You were somebody else's mother,\\
Do you think I would not recognise you,\\
Would not come and climb into your lap?

Oh, what fun that would be,\\
To have a home in two different places!\\
I would live in this little village,\\
And you in the village across the river.

Here, throughout the hours of daylight,\\
Everything I did would be play.\\
And as soon as the day was over,\\
I would cross by boat to be with you.

Suddenly coming up behind you,\\
I would say, ``Now, guess who it is!''\\
You would think, ``This child seems familiar,\\
And yet I cannot tell who it is.''

Then I would leap into your lap,\\
Put my arms around your neck and say---\\
``You simply must recognise me,\\
I am your Obu.''
\end{verse}

\fi

\clearpage

\section{The letter on the app's welcome and about pages}\label{app:letter}

\ifPDFTeX
This appendix gives a Bangla text and needs XeLaTeX or LuaLaTeX.
\else

The letter on the app's welcome and about pages (Section~\ref{sec:welcome-and-about}), \bnt{বাংলা ভাষা আর এই অ্যাপ নিয়ে কিছু কথা}{Bangla bhasha ar ei ap niye kichhu kotha}{Some words about the Bangla language and this app} \citep{alam2026a}, is quoted and paraphrased at several points throughout this paper, particularly in Sections~\ref{sec:tool}, \ref{sec:familiar}, \ref{sec:familybangla} and~\ref{sec:memory}. I reproduce the letter here in full, as it stands in release 8.12.0, together with an English translation.

\subsection*{English translation}

This little endeavour, humble as it is, is for teaching Bangla to my little daughter (\bno{ছোট্টো মা}{chhotto ma}, literally ``little mother''), far from home. This much alone is pure; everything that follows is adulterated reading.

Bathed in the love of millions upon millions of people, the Bangla language flows ceaselessly through thousands of rivers of the heart, each uniquely beautiful, like the Buriganga of Dhaka, the Surma of Sylhet, the Karnafuli of Chattogram, the Karatoya of Rangpur, the Dhansiri of Barisal, the Madhumati of Kushtia, the Padma of Rajshahi and the Ganga of Kolkata. The true beauty of this language lies, therefore, in the diversity of its pronunciations, spellings, words, ways of forming sentences, idioms, songs, rhymes, stories, folk customs, culture and meanings.

I have fashioned the app with this in mind. I have tried to give its users the freedom to arrange it as they wish, in their own pronunciation, spelling, words and pictures, so that they can bring into it the warmth and familiarity of their own home.

Making the language one's own matters not only for its rhythm and sweetness, but even more for the learning of our little ones. Just imagine your little darling hearing ``\bno{অ তে অজগর}{o te ojogor}'' (o for python) and ``\bno{হাট্টিমা টিম্ টিম্ তারা মাঠে পাড়ে ডিম্}{Hattima tim tim, tara mathe pare dim}'' (Hattima tim tim, they lay their eggs in the fields) in the voices of mother, father, grandmothers and aunts on both sides of the family! What delight the child would find in it! Could anything ever take the place of a mother's tender voice or a father's encouraging one? ``\bno{ন-তে নানী}{no-te nani}'' (no for maternal grandmother): what more natural bridge could there be between a letter and a word when the child's own grandmother appears in the picture at the same time? Learning the language will then be all the more effective, all the more joyful and, at the end of the day, steeped in happy memories.

For those of us scattered across the world, carrying Bangla in our hearts, teaching our children the language is no easy task. All too often, we find ourselves unable to pass on to them the customs, history and culture that have flowed from one generation to the next. Teaching Bangla is therefore important not only for learning to read and write, but also for opening a door to another world, a world of \bn{মায়া}{maya}, of affection and enchantment. So let it be here, too, that your child first encounters literary giants such as Rabindranath, Nazrul and Sukumar, through new rhymes, rhythms and wondrously beautiful pictures fashioned by your own hands.

In shaping this app, I have therefore tried to give form to a dream of Bengal touched by magical realism. The Bengal of \bnt{রূপসী বাংলা}{Ruposhi Bangla}{Beautiful Bengal}, the Bengal of the embroidered quilt \bn{নকশী কাঁথা}{nokshi katha}, and that ever-familiar green Bengal nourished by its rivers. May the very first encounter awaken in the child a desire to know more of that land ``surrounded by memories''. That is all I hope for!

From various studies we now know that, for the children of immigrant parents growing up abroad, knowing their mother tongue is of great benefit to their cognitive development, critical thinking and emotional security, and also makes learning another language much easier. Being at home in Bangla will therefore stand your little darling in good stead for a bright future.

Finally, once more, a song of homecoming. At the end of the day, those little stories and memories are all we have to our name. May the sweetest moments of your child's life live on in the pages of this app, as a digital diary. The words and rhymes of grandmothers and grandfathers, the child's own sweet, half-formed words, the encouragement of mother and father, and these words spoken with a smile will one day become memories, become dreams, become stories. Let it be a lofty ambition; perhaps the greatest success of using this app will lie in being able to preserve this little dream.

May the days of your little darling's childhood unfold in a world of dreams.

\begin{flushright}
Anondo\\
Stockholm, Sweden\\
1 October 2026
\end{flushright}

\subsection*{About me}

\noindent Mahbub Ul Alam Anondo. By profession, I teach machines to dream. The rest of the time, borrowing a little of my little daughter's time: ``Life has flowed as free as the wind, the mind has lain asleep beneath the stars \ldots''

\clearpage

\subsection*{\bno{বাংলা ভাষা আর এই অ্যাপ নিয়ে কিছু কথা}{Some words about the Bangla language and this app}}

\medskip
{\bengalifont
প্রবাসে ছোট্টো মাকে বাংলা শেখানোর জন্য এই তুচ্ছ প্রয়াসটুকুন। এই এতটুকুই খাঁটি, নিচের বাদ-বাকি সব ভেজালপাঠ্য।

বাংলা ভাষা কোটি মানুষের ভালোবাসায় সিক্ত হয়ে ঢাকার বুড়িগঙ্গা, সিলেটের সুরমা, চট্টগ্রামের কর্ণফুলী, রংপুরের করতোয়া, বরিশালের ধানসিঁড়ি, কুষ্টিয়ার মধুমতী, রাজশাহীর পদ্মা, আর কোলকাতার গঙ্গার মতন হাজারো অনন্য সুন্দর মন-নদীতে নিরন্তর বয়ে চলে। এই ভাষার মূল সৌন্দর্য তাই উচ্চারণের, বানানের, শব্দের, বাক্যগঠনরীতির, বাগধারার, গানের, ছড়ার, গল্পের, লোকজ আচারের, সংস্কৃতির আর অর্থের বৈচিত্র্যময়তায়।

এই ব্যাপারটাকে মাথায় রেখে  অ্যাপটাকে সাজিয়েছি। ব্যবহারকারী তার যেভাবে ইচ্ছা উচ্চারণে, বানানে, শব্দে আর ছবিতে নিজের মতন করে সাজিয়ে যেনো এই অ্যাপে একেবারেই ঘরোয়া একটা আমেজ আনতে পারেন সেই চেষ্টাটি করেছি।

নিজস্বতা শুধু ভাষার ছন্দমাধুর্যের জন্যেই নয়, ছোট্টো সোনামণির শেখাতেও অনেক বেশি দরকারী। একবার ভাবুন তো, আপনার বাবুটা তার মা, বাবা, দাদী, নানী, ফুফু, খালা সবার কণ্ঠে শুনছে “অ তে অজগর” আর “হাট্টিমা টিম্ টিম্ তারা মাঠে পাড়ে ডিম্”! কী আমোদটাই না সে পাবে তখন! মায়ের কোমল আর বাবার উৎসাহী কণ্ঠের কি কোনো বিকল্প হয়? “ন-তে নানী”, এর চেয়ে স্বাভাবিক বর্ণ-শব্দের রূপান্তর আর কী আছে যখন নানীর ছবিটাও দেখা যাচ্ছে একই সাথে? ভাষা শেখাটাও তাই হবে অনেক বেশি কার্যকর, আনন্দময় আর দিন শেষে সুখস্মৃতিমেদুর।

আমরা যারা বুকের মাঝে বাংলা নিয়ে সারা বিশ্বে ছড়িয়ে ছিটিয়ে আছি তাদের জন্যে সন্তানদের ভাষা শেখানোটা একটু দুরূহই হয়ে যায়। প্রজন্ম থেকে প্রজন্মে বয়ে চলা আচার, ইতিহাস আর সংস্কৃতি তাই পৌঁছে দেওয়াও অনেকসময় আর হয়ে ওঠে না। লেখা আর পড়ার পাশাপাশি তাই আরেকটা মায়ার জগতের সাথে পরিচয় করিয়ে দেওয়ার জন্যেও বাংলা ভাষা শেখানোটা অনেক জরুরি। রবীন্দ্রনাথ, নজরুল আর সুকুমার এর মতো দিকপালদের সাথে প্রথম পরিচয়টাও তাই হয়ে যাক এখানেই আপনার নিজের হাতের নতুন ছড়ায়, ছন্দে আর অপূর্ব সুন্দর ছবিতে।

এই অ্যাপটা সাজানোর সময় তাই জাদুবাস্তব এক স্বপ্নের বাংলার রূপ দেওয়ার চেষ্টা করেছি। রূপসী বাংলা, নকশী কাঁথার বাংলা আর নদীমাতৃক সবুজ সেই চিরচেনা বাংলা। প্রথম পরিচয়েই যেনো সেই “স্মৃতি দিয়ে ঘেরা” দেশটাকে আরো জানার আগ্রহটা তৈরি হয় শিশুর। এটুকুই তো আশা!

নানা রকম গবেষণায় আমরা এখন জানি যে প্রবাসে অভিবাসী (ইমিগ্র‍্যান্ট) বাবা-মায়ের সন্তানের বুদ্ধির বিকাশ (কগনিটিভ ডেভেলপমেন্ট), সবিচার চিন্তন (ক্রিটিকাল থিংকিং), আর মানসিক নিরাপত্তার (ইমোশনাল সিকিউরিটি) উন্নতিতে মাতৃভাষা জানাটা অনেক বেশি উপকারী আর পাশাপাশি শিশুর আরেকটা ভাষা শেখাটাও অনেক সহজ হয়। আপনার সোনামণির সুন্দর ভবিষ্যতের জন্যেও তাই বাংলা ভাষায় সড়গড় থাকাটা অনেক কাজের হবে।

পরিশেষে আবার ঘরে ফেরার গান। দিন শেষে সম্বল তো ওই গল্প আর স্মৃতিটুকুনই। শিশুর সবচেয়ে মধুর ওই ক্ষণগুলো একটা ডিজিটাল ডায়েরি হয়ে রয়ে যাক এই অ্যাপের পাতায়। দাদী, নানী, দাদু, নানুর কথা আর ছড়াগুলো, নিজের আধো-আধো বুলিগুলো, বাবা-মা এর উৎসাহ আর হাসিমাখা এই বাক্যগুলোই একদিন স্মৃতি হয়ে যাবে, স্বপ্ন হয়ে যাবে, গল্প হয়ে যাবে। উচ্চাশা হলে হোক, এই স্বপ্নটুকু সংরক্ষণ করতে পারাটাই হয়তো সবচেয়ে বড়ো সাফল্য হবে এই অ্যাপের ব্যবহারের।

আপনার সোনামণির শৈশবের দিনগুলো স্বপ্নের জগতে কাটুক এই শুভকামনা জানাই।

\begin{flushright}
{\bengalifont
আনন্দ\\
স্টকহোম, সুইডেন\\
১ অক্টোবর, ২০২৬
}
\end{flushright}

\subsection*{\bno{আমার সম্পর্কে}{about me}}

\noindent মাহবুব উল আলম আনন্দ। পেশাগত ভাবে যন্ত্রকে স্বপ্ন দেখানো শেখাই। বাকিটা সময় আমার ছোট্টো মায়ের সময়টুকুন ধার করে “বাতাসের মতন অবাধ বয়েছে জীবন, নক্ষত্রের তলে শুয়ে ঘুমায়েছে মন......”\par}

\fi

\begin{figure}[!b]
  \centering
  \includegraphics[width=0.155\textwidth]{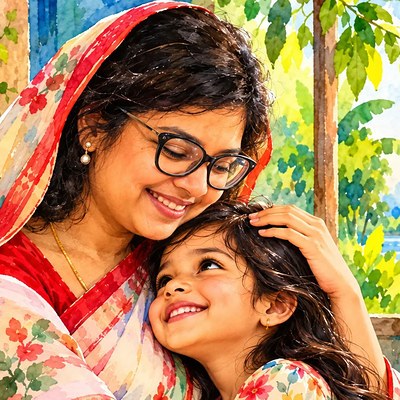}\hfill
  \includegraphics[width=0.155\textwidth]{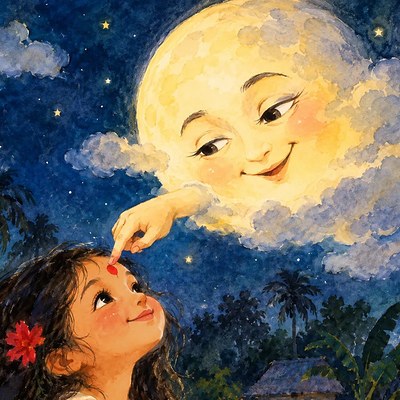}\hfill
  \includegraphics[width=0.155\textwidth]{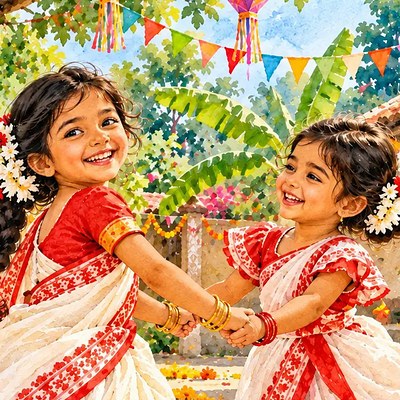}\hfill
  \includegraphics[width=0.155\textwidth]{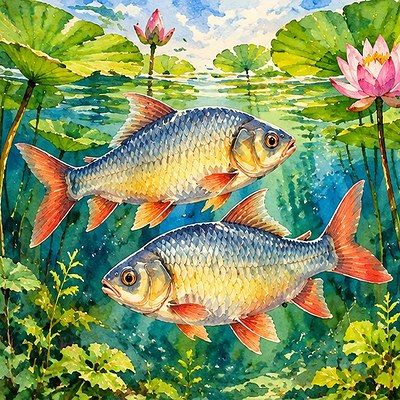}\hfill
  \includegraphics[width=0.155\textwidth]{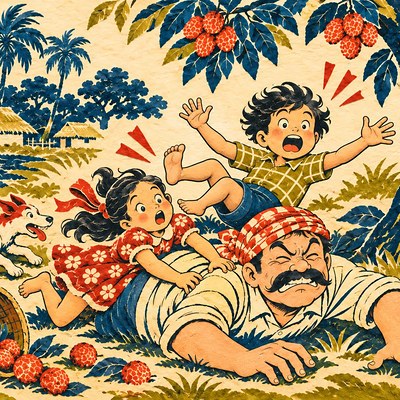}\hfill
  \includegraphics[width=0.155\textwidth]{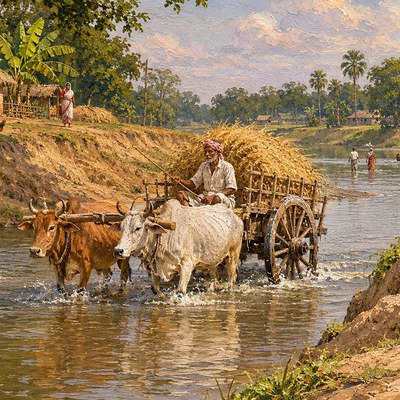}
\end{figure}
 
\end{document}